\RequirePackage{iftex}
\ifPDFTeX
  \documentclass[a4paper,11pt]{article}
\else
  \documentclass[a4paper,11pt,dvipdfmx]{article}
\fi
\usepackage{jheppub}

\usepackage{slashed}
\usepackage{bm}
\usepackage{physics}
\usepackage{graphicx} % Required for inserting images

\usepackage{amsmath}
\usepackage{amscd}
\usepackage{amsfonts}
\usepackage{amssymb}
\usepackage{mathrsfs}
\usepackage{fancybox} 
\usepackage{enumerate}
\usepackage[boxsize=0.8ex]{ytableau} %young diagram
\usepackage{youngtab}
\usepackage{bbm} % 数字の太字
\usepackage{graphicx}
\usepackage{slashed}
\usepackage{color}
 \usepackage[normalem]{ulem} % normalem: \emph をイタリックのまま保つ
\usepackage{tikz}
\usetikzlibrary{decorations.pathmorphing,decorations.markings}
\preprint{OU-HET-1332}

\title{Onsager ladders, taste-splitting mass and domain wall in Hamiltonian staggered fermions}

\author[a]{Tatsuhiro Misumi,\footnote{\it misumi@phys.kindai.ac.jp}  }
\affiliation[a]{Department of Physics, Kindai University, Higashi-Osaka, Osaka 577-8502, Japan}
\author[b]{Tetsuya Onogi,\footnote{\it onogi@het.phys.sci.osaka-u.ac.jp} }
\author[b]{Tatsuya Yamaoka\footnote{\it t\_yamaoka@het.phys.sci.osaka-u.ac.jp}}     
\affiliation[b]{Department of Physics, The University of Osaka, Toyonaka, Osaka 560-0043, Japan}

\abstract{
Hamiltonian staggered fermions in $d+1$ spacetime dimensions possess exactly conserved charges, called Onsager charges, which generate the Onsager algebra $\mathrm{\textbf{Ons}}\,d$ on the lattice. We study the symmetries generated by these charges and their 't Hooft anomalies for $d=2,3,4$, both in the bulk and on the boundary created by domain walls. We first classify all the bilinear mass terms within a unit cell according to their commutation relations with the Onsager charges and the discrete lattice symmetries. We then introduce domain walls using a one-link mass with a kink profile and uncover a nested structure, which we call the Onsager ladder. The surviving Onsager charges and discrete symmetries act on the boundary modes in the same way as those of a genuine $(d-1)+1$-dimensional staggered fermion system generating $\mathrm{\textbf{Ons}}\, (d-1)$. We show that the symmetries and 't~Hooft anomalies of the lower-dimensional system, including their order on the lattice, are reproduced on the domain wall. In particular, the chiral symmetries on the boundaries are generated by charges that remain exactly conserved even at finite lattice size, in contrast to conventional domain-wall fermions. These symmetries and anomalies are therefore emanant rather than emergent. Finally, we show that two taste-splitting two-link masses combined with a four-link mass with a kink profile yield a single Weyl fermion on the $3+1$-dimensional domain wall of the $4+1$-dimensional system, as far as the modes at zero momentum along the wall are concerned.
}

\begin{document}
\maketitle
\flushbottom

% ------------------------------------------------------------------
% 章 (chapters/ 以下に1章1ファイルで作成し、ここで \include する)
% jheppub.sty は \chapter を定義しない (JHEP論文用スタイルのため)。
% そのため各章の最上位見出しは \section を用いる。
% ------------------------------------------------------------------
% !TEX root = ../../main_v6.tex
\clearpage
\section{Introduction}
\label{sec:introduction}

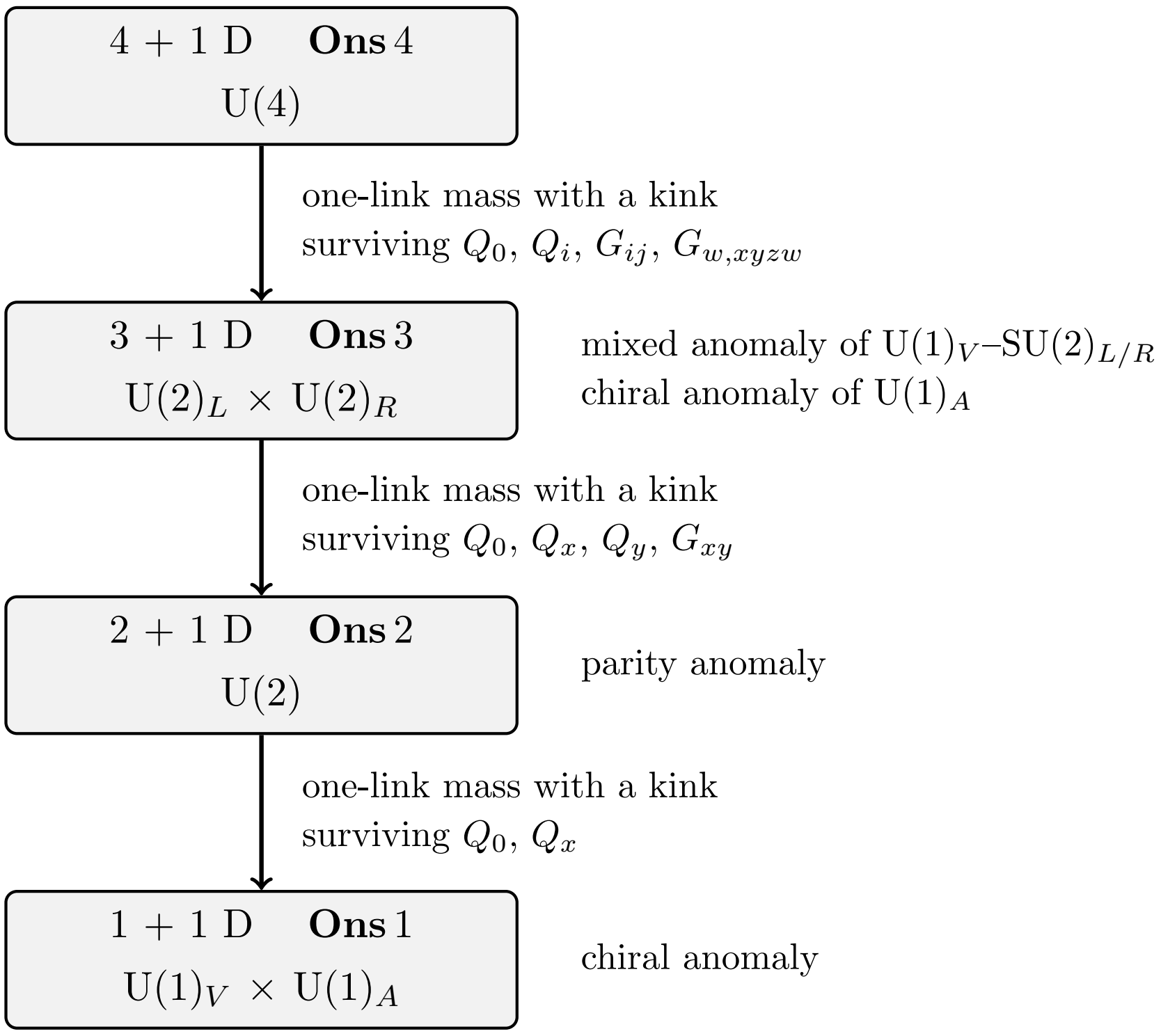
\begin{figure}[h!]
  \centering
  \begin{tikzpicture}[
      box/.style={draw, thick, rounded corners=3pt, align=center, text width=4.6cm, minimum height=1.3cm, fill=gray!10},
      anom/.style={align=left, text width=5.6cm, font=\small},
      rung/.style={align=left, text width=6.4cm, font=\small}]
    \node[box] (d4) at (0, 0)    {$4+1$~D \quad $\mathrm{\textbf{Ons}}\, 4$\\[2pt] $\mathrm{U}(4)$};
    \node[box] (d3) at (0, -2.8) {$3+1$~D \quad $\mathrm{\textbf{Ons}}\, 3$\\[2pt] $\mathrm{U}(2)_L \times \mathrm{U}(2)_R$};
    \node[box] (d2) at (0, -5.6) {$2+1$~D \quad $\mathrm{\textbf{Ons}}\, 2$\\[2pt] $\mathrm{U}(2)$};
    \node[box] (d1) at (0, -8.4) {$1+1$~D \quad $\mathrm{\textbf{Ons}}\, 1$\\[2pt] $\mathrm{U}(1)_V \times \mathrm{U}(1)_A$};
    \draw[->, very thick] (d4.south) -- (d3.north);
    \draw[->, very thick] (d3.south) -- (d2.north);
    \draw[->, very thick] (d2.south) -- (d1.north);
    \node[rung, anchor=west] at (0.25, -1.4) {one-link mass with a kink\\ surviving $Q_0$, $Q_i$, $G_{ij}$, $G_{w,xyzw}$};
    \node[rung, anchor=west] at (0.25, -4.2) {one-link mass with a kink\\ surviving $Q_0$, $Q_x$, $Q_y$, $G_{xy}$};
    \node[rung, anchor=west] at (0.25, -7.0) {one-link mass with a kink\\ surviving $Q_0$, $Q_x$};
    \node[anom, anchor=west] at (2.9, -2.8) {mixed anomaly of $\mathrm{U}(1)_V$--$\mathrm{SU}(2)_{L/R}$\\ chiral anomaly of $\mathrm{U}(1)_A$};
    \node[anom, anchor=west] at (2.9, -5.6) {parity anomaly};
    \node[anom, anchor=west] at (2.9, -8.4) {chiral anomaly};
  \end{tikzpicture}
  \caption{Schematic picture of the Onsager ladder.
  Each box shows a staggered fermion system in $d+1$~D, the Onsager algebra $\mathrm{\textbf{Ons}}\, d$ generated on the lattice, and the symmetry generated in the continuum limit by a subset of the Onsager charges, with its 't~Hooft anomaly on the right.
  A one-link mass with a kink profile (arrows) reduces the $d+1$~D system to a $(d-1)+1$~D system on the domain wall.
  The surviving Onsager charges listed along the arrows, with $i,j = x,y,z$, act on the boundary system in the same way as the Onsager charges generating $\mathrm{\textbf{Ons}}\, (d-1)$ of the genuine $(d-1)+1$~D system, so that its symmetry and anomaly, including the order, are reproduced on the lattice.}
  \label{fig:Onsager-ladder}
\end{figure}

Lattice field theory provides a nonperturbative formulation of quantum field theories~\cite{Wilson:1975id,Kogut:1974ag}, but constructing chiral gauge theories remains challenging because of the Nielsen--Ninomiya obstruction~\cite{Karsten:1980wd,Karsten:1981gd,Nielsen:1980rz,Nielsen:1981xu,Nielsen:1981hk}.
%Recent progress includes a nonperturbative gauge-invariant measure for a class of nonabelian chiral gauge theories~\cite{Craig:2026soq,Luscher:1998du,Luscher:2000zd} and formulations using continuum fermions coupled to interpolated lattice gauge fields~\cite{Hsu:2026gmi,Witten:2026ezr}.
Building on L\"uscher's construction~\cite{Luscher:1998du,Luscher:2000zd}, recent progress includes a nonperturbative gauge-invariant measure for a class of nonabelian chiral gauge theories~\cite{Craig:2026soq} and formulations using continuum fermions coupled to interpolated lattice gauge fields~\cite{Hsu:2026gmi,Witten:2026ezr}.
The complex fermion weight nevertheless remains an obstacle to conventional importance-sampling Monte Carlo calculations~\cite{Witten:2026ezr}.

Hamiltonian approaches to lattice theories~\cite{Kogut:1974ag}, including tensor networks and quantum simulation, have attracted renewed interest because they do not require a positive Euclidean sampling measure and can avoid the conventional Monte Carlo sign problem~\cite{Banuls:2019bmf,Banuls:2019rao,Bauer:2022hpo}.
In this formalism, the Nielsen--Ninomiya theorem~\cite{Nielsen:1980rz,Nielsen:1981xu,Nielsen:1981hk} forbids a locality-preserving, compact, continuous chiral symmetry with an 't~Hooft anomaly from being realized by non-interacting lattice fermions, and it has been extended to interacting lattice models with finite-dimensional local Hilbert spaces~\cite{Fidkowski:2023nogo,Kapustin:2024anom,Liu:2026nn}.
Various approaches have been proposed to evade these no-go theorems and to realize chiral gauge theories~\cite{Seifnashri:2026chiral,Lu:2026itw,Dharanikota:2026vik,Shao:2026rht}, many of which use infinite-dimensional local Hilbert spaces.
From the viewpoint of numerical implementation, however, it is important to understand how chiral symmetry can be realized with finite-dimensional local Hilbert spaces.
Interestingly, in the $1+1$~D staggered fermion system, whose local Hilbert spaces are finite-dimensional, the chiral symmetry is realized on the lattice by conserved charges generating the Onsager algebra~\cite{Onsager:1943jn,Chatterjee:2024gje}, which we call the Onsager charges.~\footnote{Besides the Onsager charges, there are other approaches with finite-dimensional local Hilbert spaces, such as the one based on minimally doubled fermions~\cite{Misumi:2025yjf}.}
Such Onsager charges have since been found in higher dimensions as well, where they generate the chiral or flavor symmetries of the continuum theory and reproduce their anomalies~\cite{Aoki:2025vtp,Gioia:2025bhl,Pace:2025rfu,Misumi:2026ckr,Kourkoulou:2026lzx,Lew-Smith:2026jqb,Nakayama:2025lyi,Yamaoka:2025sdm}.
They evade the no-go theorems above, since on the lattice they generate not a compact Lie group but the Onsager algebra, and the Lie group structure of the chiral symmetry appears only in the continuum limit.
The chiral symmetry and its anomaly are therefore not emergent but emanant~\cite{Cheng:2022sgb,Seiberg:2023cdc}, because they arise from symmetries that are exact on the lattice.

The purpose of this paper is to deepen the understanding of the Onsager charges, which play an important role in lattice systems with finite-dimensional local Hilbert spaces.
In a previous work~\cite{Misumi:2026ckr}, we discussed the physical role of the Onsager charges in the $3+1$~D staggered fermion system and on its $2+1$~D boundary, and found that the Onsager charges realize the expected symmetries and anomalies also in the boundary system.
In this paper, we extend the analysis to $d+1$ spacetime dimensions with $d=2,3,4$.
We study the symmetries generated by Onsager charges and their 't~Hooft anomalies, both in the bulk and on the boundaries created by domain walls.
To this end,
we identify the symmetries generated in the continuum limit by a subset of the Onsager charges, and, to diagnose their anomalies and the order of the anomalies on the lattice, we classify the bilinear mass terms constructed within a unit cell by their commutation relations with the Onsager charges and the discrete symmetries of the lattice.
For $d = 3$, these symmetries and anomalies in the bulk have been clarified in Refs.~\cite{Onogi:2025xir,Onogi:2026gig,Misumi:2026ckr,Aoki:2025vtp}.%
\footnote{While this paper was being prepared, the symmetries generated by $\mathrm{\textbf{Ons}}\, 2$ and $\mathrm{\textbf{Ons}}\, 3$ were discussed in detail in Ref.~\cite{Kourkoulou:2026lzx}. Our emphasis is on their behavior under dimensional reduction and the anomalies of the boundary theories.}
For $d = 2$, the Onsager charges in a honeycomb lattice system have been studied in Ref.~\cite{Pace:2025rfu}. See also Ref.~\cite{Seiberg:2026icc}.
We then introduce domain walls by a one-link mass with a kink profile, and study the Onsager charges that survive in the resulting $(d-1)+1$~D boundary system.
Our main result is the Onsager ladder, summarized in Fig.~\ref{fig:Onsager-ladder}. It connects staggered fermion systems in different dimensions through the conserved charges that survive the domain-wall reductions.
The remnant Onsager charges and the discrete symmetries preserved by each domain wall act on the boundary modes in the same way as those of a genuine $(d-1)+1$~D staggered fermion system generating $\mathrm{\textbf{Ons}}\, (d-1)$. In this way, the lower-dimensional symmetries and anomalies, including their order on the lattice, are reproduced on the boundary.
In contrast to conventional domain-wall fermions, the chiral symmetry of the boundary system is thus generated by charges that are exactly conserved at finite lattice size.
We also show that, in the Hamiltonian formalism, two taste-splitting two-link masses combined with a four-link mass with a kink profile yield a single Weyl fermion on the $3+1$~D domain wall of the $4+1$~D system, as far as the modes at zero momentum along the wall are concerned.

This paper is organized as follows.
In Sec.~\ref{sec:staggered-fermion-system-in-d+1D-spacetime}, we review the staggered fermion system in $d+1$~D spacetime, its discrete symmetries, and the Onsager charges generating $\mathrm{\textbf{Ons}}\, d$.
Sections~\ref{sec:2+1D-staggered-fermion}, \ref{sec:3+1D-staggered-fermion} and~\ref{sec:5d-Hamiltonian} treat the $2+1$~D, $3+1$~D and $4+1$~D systems, respectively. For each system, we study the Onsager symmetries, the bilinear mass terms, the anomalies and the domain-wall reduction.
In Sec.~\ref{sec:edge-modes-twolink-mass}, we study the domain wall created by the four-link mass with a step profile combined with the constant taste-splitting two-link masses in $4+1$~D.
Sec.~\ref{sec:conclusion} is devoted to the conclusion. In Appendix~\ref{appendix:gap-wall-deformation}, we establish the gap of the deformations on the domain walls.
The derivation of the edge modes with the two-link masses is given in Appendix~\ref{appendix:derivation-edgemodes-twolinkmass}.

% !TEX root = ../../main_v6.tex
\section{Hamiltonian of staggered fermion systems}
\label{sec:staggered-fermion-system-in-d+1D-spacetime}

In this paper, we consider staggered fermion Hamiltonian systems in general $d+1$~D spacetime~\cite{Kogut:1974ag,Susskind:1976jm}.
Our main goal is to explore the properties of the conserved charges, called Onsager charges, generating the Onsager algebra $\mathrm{\textbf{Ons}}\, d$, both in the $d+1$~D bulk and on the $(d-1)+1$~D boundary of the system~\cite{Onsager:1943jn,Chatterjee:2024gje,Aoki:2025vtp,Misumi:2026ckr}.

To this end, in this section, we first review the staggered fermion system in $d+1$~D spacetime and introduce the Onsager charges.
\begin{table}[htbp]
    \begin{center}
        \resizebox{\textwidth}{!}{
    \begin{tabular}{|c|c|c|c|c|c|c|}\hline
    Space dimension $d$ & $2n$ & $2n-1$& $4 \, , \, (n=2)$& $3 \, , \, (n=2)$ & $2 \, , \, (n=1)$ & $1 \, , \, (n=1)$ \\  \hline
    $\#$ of doublers   & $2^{2n}$ & $2^{2n-1}$ & $16$ & $8$ & $4$ & $2$ \\ \hline
    %dimensions of Dirac spinors & $2^{n}$ & $2^{n}$ & $4$ & $4$ & $2$ & $2$ \\ \hline
    $\#$ of Dirac fermions & $2^{n}$ & $2^{n-1}$ & $4$ & $2$ & $2$ & $1$ \\ \hline
    Onsager algebra & $\mathrm{\textbf{Ons}}\, {2n}$ & $\mathrm{\textbf{Ons}}\, ({2n-1})$ & $\mathrm{\textbf{Ons}}\, 4$ & $\mathrm{\textbf{Ons}}\, {3}$ & $\mathrm{\textbf{Ons}}\, {2}$ & $\mathrm{\textbf{Ons}}\, {1}$ \\ \hline
    Symmetries & $\mathrm{U}(2^n)^{\,\ast}$ & $\left(\mathrm{U}(2^{n-1})_L \times \mathrm{U}(2^{n-1})_R\right)^{\ast}$ & $\mathrm{U}(4)$ & $\mathrm{U}(2)_L \times \mathrm{U}(2)_R$ & $\mathrm{U}(2)$ & $\mathrm{U}(1)_V \times \mathrm{U}(1)_A $ \\ \hline
\end{tabular}}
\caption{Number of doublers, Dirac fermions, Onsager algebras, and symmetries in $d+1$~D spacetime.
The symmetries in the last row are generated in the continuum limit by a part of the Onsager charges generating $\mathrm{\textbf{Ons}}\, d$ on the lattice, and are therefore subgroups of the whole symmetry generated by $\mathrm{\textbf{Ons}}\, d$ in the continuum limit.
$^{\ast}$The symmetries for general $d=2n$ and $d=2n-1$ are a conjecture, extrapolated from the results for $d=1,2,3,4$ shown in the four rightmost columns.}
\label{table:number-of-doublers-Dirac-fermions-Onsager-algebras-symmetries}
\end{center}
\end{table}

\subsection{The Hamiltonian of the staggered fermion systems}
\label{subsec:staggered-fermion-Hamiltonian}
The Hamiltonian of the staggered fermion system in $d+1$~D spacetime is given by
\begin{align}
  \label{eq:staggered-fermion-Hamiltonian-d+1D}
  H&= \sum_{\boldsymbol{r}}^{L}\sum_{i=1}^{d} \mathrm{i}\, \eta_i (\boldsymbol{r}) 
    \left( \chi (\boldsymbol{r})^\dagger \chi (\boldsymbol{r}+ \hat{i}) 
    + \chi (\boldsymbol{r}) \chi^\dagger (\boldsymbol{r}+ \hat{i}) \right)  \, ,
\end{align}
where the spatial coordinate vector is denoted by $\boldsymbol{r}=(r_1, \dots , r_d)$. We impose periodic boundary conditions with an even number of sites $L_i$ in each spatial direction $i=1,\dots,d$. We take $L_i=L$ for simplicity when discussing the bulk continuum limit.
The lattice spacing is set to one throughout, unless explicitly restored.
The unit vector in the $i$-direction is denoted as $\hat{i}$ ($i = 1,\dots,d$) and
the staggered phase $\eta_i(\boldsymbol{r})$ is given by
% ~\footnote{
% In this paper, we employ the staggered phase~\eqref{eq:staggered-phase}, which generates a $\pi$ flux on each plane within a unit cell. As discussed in Sec.~\ref{subsec:two-flavorDirac}, this $\pi$ flux is essential to realize eight zero-modes, corresponding to two-flavor four-component Dirac fermions. This choice also naturally yields the standard finite-difference kinetic terms in the Hamiltonian~\eqref{eq:Hamiltonian-staggerd}. Up to the arbitrariness of unitary transformations associated with sublattice redefinitions, we refer to this specific class of phases as the ``normal definition.''
% \label{footnote:staggered-phase}
% }
\begin{align}
    \label{eq:staggered-phase}
    \eta_i(\boldsymbol{r}) = (-1)^{\sum_{\ell=1}^{i-1} r_\ell} \, .
\end{align}
The complex fermion $\chi$ satisfies the anticommutation relation
\begin{align}
    \{\chi (\boldsymbol{r}),\chi^\dagger (\boldsymbol{r}')\} = \delta_{\boldsymbol{r}, \boldsymbol{r}'} \, ,
\end{align}
and can be decomposed into two Majorana fermions $a$ and $b$, satisfying
\begin{align}
    a (\boldsymbol{r}) =  a^\dagger (\boldsymbol{r}), 
    \qquad 
    b (\boldsymbol{r}) = b^\dagger (\boldsymbol{r}), 
    \qquad 
    \{a (\boldsymbol{r}),a^\dagger (\boldsymbol{r}')\} 
    = \{b (\boldsymbol{r}),b^\dagger (\boldsymbol{r}')\} 
    = 2 \delta_{\boldsymbol{r}, \boldsymbol{r}'} \, ,
\end{align}
through
\begin{align}
    \chi(\boldsymbol{r}) = \frac{1}{2} \left( a (\boldsymbol{r}) + \mathrm{i} b (\boldsymbol{r}) \right) \, .
\end{align}
Substituting this expression into Eq.~\eqref{eq:staggered-fermion-Hamiltonian-d+1D}, the Hamiltonian can be rewritten as
\begin{align}
    \label{eq:Majorana-Hamiltonian}
    H &= H_a + H_b = \sum_{\boldsymbol{r}}\sum_{i=1}^{d} \frac{\mathrm{i}}{2} \eta_i(\boldsymbol{r}) 
      \left( a({\boldsymbol{r}}) a({\boldsymbol{r}+\hat{i}}) 
      + b({\boldsymbol{r}}) b({\boldsymbol{r}+\hat{i}}) \right) \, .
\end{align}

As we will see in detail below,
the Hamiltonian in $d+1$~D~\eqref{eq:staggered-fermion-Hamiltonian-d+1D} possesses $2^{d}$ doublers in the Brillouin zone (BZ) 
and describes a single Dirac fermion if $d=1$, two flavors of Dirac fermions if $d=2$ and $3$, and four flavors of Dirac fermions if $d=4$, as shown in Table~\ref{table:number-of-doublers-Dirac-fermions-Onsager-algebras-symmetries}.

%%%%%%%%%%%%%%%%%%%%%%%%%%%%%%%%%%%%%%%%%%%%%%%%%%%%%%%%%%%%%%%%%%
%%%%%%%%%%%%%%%%%%%%%%%%%%%%%%%%%%%%%%%%%%%%%%%%%%%%%%%%%%%%%%%%%%
%%%%%%%%%%%%%%%%%%%%%%%%%%%%%%%%%%%%%%%%%%%%%%%%%%%%%%%%%%%%%%%%%%
%%%%%%%%%%%%%%%%%%%%%%%%%%%%%%%%%%%%%%%%%%%%%%%%%%%%%%%%%%%%%%%%%%
\subsection{Discrete symmetries in $d+1$~D systems}
\label{subsec:d+1D-discretesymmetry}

Here, let us quickly review discrete symmetries in the $d+1$~D staggered fermion system~\cite{Li:2024dpq}.
% We denote the spatial coordinate vector of one-component staggered fermions by $\boldsymbol{r}=(r_1, \dots , r_d)$, and impose periodic boundary conditions with an even number of sites $L_i$ in each spatial direction $i=1,\dots,d$.
We use the sign functions
\begin{align}
  \label{eq:sign-functions-d+1D}
  % \eta_i(\boldsymbol{r}) = (-1)^{\sum_{\ell=1}^{i-1} r_\ell} \, ,
  % \qquad
  \zeta_i(\boldsymbol{r}) = (-1)^{\sum_{\ell=i+1}^{d} r_\ell} \, ,
  \qquad
  \epsilon(\boldsymbol{r}) = (-1)^{\sum_{\ell=1}^{d} r_\ell} \, ,
\end{align}
%where $\eta_i$ is the staggered phase appearing in the Hamiltonian~\eqref{eq:staggered-fermion-Hamiltonian-d+1D}.
in addition to the staggered phase $\eta_i (\boldsymbol{r})$ given by Eq.~\eqref{eq:staggered-phase}, and the projection operators onto the sites with even and odd $r_i$,
\begin{align}
  \label{eq:projection-d+1D}
  P_{i\pm}(\boldsymbol{r}) = \frac{1}{2} \big( 1 \pm (-1)^{r_i} \big) \, ,
\end{align}
which are used below to write the mass terms within a unit cell.
The Hamiltonian~\eqref{eq:staggered-fermion-Hamiltonian-d+1D} has parity symmetry $\mathbb{Z}_2^{\mathrm{P}}$ generated by $\mathrm{P}$,
reflection symmetry $\mathbb{Z}_2^{\mathrm{R}_i}$ generated by $\mathrm{R}_i$ in each spatial direction $i=1,\dots,d$,
time-reversal symmetry $\mathbb{Z}_2^{\mathrm{T}}$ generated by $\mathrm{T}$,
charge-conjugation symmetry $\mathbb{Z}_2^{\mathrm{C}}$ generated by $\mathrm{C}$,
and shift symmetries $\mathbb{Z}_{L_i}^{S}$ in each spatial direction $i=1,\dots,d$ generated by $S_i$~\cite{Chatterjee:2024gje,Catterall:2025vrx,Aoki:2025vtp,Misumi:2026ckr}.
%as in the case of $3+1$~D systems~\cite{Misumi:2026ckr}.
These symmetries act on the staggered fermions as follows.
\begin{align}
    \label{eq:lattice-parity-action}
    \mathrm{P}&: \quad \mathrm{P} \chi({\boldsymbol{r}}) \mathrm{P}^{-1}
    = \epsilon(\boldsymbol{r})\, \chi({-\boldsymbol{r}}) \, ,
    \qquad \text{with} \quad \mathrm{P} = \prod_{i=1}^{d} \mathrm{R}_i \, ,   \\
    \label{eq:lattice-reflection-action}
    \mathrm{R}_i&: \quad \mathrm{R}_i \chi({\boldsymbol{r}}) \mathrm{R}_i^{-1}
    = (-1)^{r_i}\, \chi({\tilde{R}_i(\boldsymbol{r})} )
    = \epsilon(\boldsymbol{r}) \eta_i (\boldsymbol{r})\zeta_i (\boldsymbol{r}) \chi({\tilde{R}_i(\boldsymbol{r})} ) \, , \\
    \label{eq:lattice-time-action}
    \mathrm{T}&: \quad \mathrm{T} \chi({\boldsymbol{r}} )\mathrm{T}^{-1}
    = \epsilon(\boldsymbol{r})\, \chi({\boldsymbol{r}}) \, ,
    \qquad \mathrm{T}\,\mathrm{i}\,\mathrm{T}^{-1} = -\mathrm{i} \, , \\
    \label{eq:lattice-charge-action}
    \mathrm{C}&: \quad \mathrm{C} \chi({\boldsymbol{r}}) \mathrm{C}^{-1}
    = \chi^{\dagger}({\boldsymbol{r}}) \, , \\
    \label{eq:lattice-shift-action}
    {S}_i&: \quad {S}_i \chi({\boldsymbol{r}}) {S}_i^{-1}
    = \zeta_i(\boldsymbol{r})\, \chi({\boldsymbol{r}+\hat{i}}) \, ,
    %\qquad {S}_i = T_{\hat{i}}^{(a)} T_{\hat{i}}^{(b)} \, ,
\end{align}
where $\tilde{R}_i(r_1, \dots , r_i, \dots , r_d) = (r_1, \dots , -r_i, \dots , r_d)$.
The second equality in Eq.~\eqref{eq:lattice-reflection-action} follows from $\epsilon(\boldsymbol{r})\eta_i(\boldsymbol{r})\zeta_i(\boldsymbol{r}) = (-1)^{r_i}$.

%%%%%%%%%%%%%%%%%%%%%%%%%%%%%%%%%%%%%%%%%%%%%%%%%%%%%%%%%%%%%%%%%%
%%%%%%%%%%%%%%%%%%%%%%%%%%%%%%%%%%%%%%%%%%%%%%%%%%%%%%%%%%%%%%%%%%
%%%%%%%%%%%%%%%%%%%%%%%%%%%%%%%%%%%%%%%%%%%%%%%%%%%%%%%%%%%%%%%%%%
%%%%%%%%%%%%%%%%%%%%%%%%%%%%%%%%%%%%%%%%%%%%%%%%%%%%%%%%%%%%%%%%%%

%%%%%%%%%%%%%%%%%%%%%%%%%%%%%%%%%%%%%%%%%%%%%%%%%%%%%%%%%%%%%%%%%%
%%%%%%%%%%%%%%%%%%%%%%%%%%%%%%%%%%%%%%%%%%%%%%%%%%%%%%%%%%%%%%%%%%
%%%%%%%%%%%%%%%%%%%%%%%%%%%%%%%%%%%%%%%%%%%%%%%%%%%%%%%%%%%%%%%%%%
%%%%%%%%%%%%%%%%%%%%%%%%%%%%%%%%%%%%%%%%%%%%%%%%%%%%%%%%%%%%%%%%%%
\subsection{Shift symmetry}
\label{subsec:shift-symmetry}
Before introducing the Onsager charges in $d+1$~D staggered fermion systems,
let us discuss the shift symmetries given by Eq.~\eqref{eq:lattice-shift-action} in detail.
%\begin{align}
%S_i \, : \, \chi(\boldsymbol{r}) \mapsto \zeta_i (\boldsymbol{r}) \chi(\boldsymbol{r} + \hat{i}) \, ,
%\end{align}
%where $\hat{i}, \, (i=1,\ldots,d)$, is the unit vector in the $i$-th spatial direction, and $\zeta_i(\boldsymbol{r})$ is given by $\zeta_i(\boldsymbol{r})=(-1)^{r_{i+1} + \dots + r_{d} }$.
% To see this, we can use $\eta_i(\hat{j})\zeta_j(\hat{i}) = 1$.
These operators generate a symmetry group $G_d$,
\begin{equation}
G_d=\big\langle\, -I,\ S_1,\dots,S_d \ \big|\ (-I)^2=I,\ \ -I \text{ central},\ \ S_i^{L_i}=I,\ \ S_iS_j=-S_jS_i\ (i\neq j)\,\big\rangle ,
\label{eq:def:shift-symmetry-group}
\end{equation}
where $-I$ acts as $\chi(\boldsymbol{r}) \mapsto -\chi(\boldsymbol{r})$, i.e., it is the fermion parity, and $-S_i$ means $(-I)S_i$.
The relation $S_i^{L_i}=I$ follows from the periodic boundary conditions with even $L_i$, since $\zeta_i(\boldsymbol{r})$ does not depend on $r_i$.
It is a central extension of $\mathbb{Z}_{L_1}\times\cdots\times\mathbb{Z}_{L_d}$ by $\mathbb{Z}_2$. For $d=1$
there is no relation of the last type and $G_1=\mathbb{Z}_{L_1}\times\mathbb{Z}_2$ is abelian.

We can define the multiple shift operators $g \in G_d$ as
\begin{align}
\label{eq:def:multiple-shift-op}
g&= S_{g_n} \cdots S_{g_2} S_{g_1} \, , \qquad g_i = 1, \ldots, d \, ,
\end{align}
which act on the staggered fermion $\chi$ as
\begin{align}
  \label{eq:def:multiple-shift-op-action}
  g \, : \, \chi(\boldsymbol{r}) \mapsto \zeta_g (\boldsymbol{r}) \chi(g(\boldsymbol{r})) \, ,
\end{align}
where $g(\boldsymbol{r})$ is the spatial coordinate vector after the shift operation $g$ and $\zeta_g(\boldsymbol{r})$ is a phase factor given by
\begin{align}
g(\boldsymbol{r}) &= \boldsymbol{r} +  \sum_{i=1}^{n} \hat{g_i} \, , \qquad
 \zeta_g(\boldsymbol{r}) = \prod_{i=1}^{n} \zeta_{g_i}(\boldsymbol{r} + \sum_{j=1}^{i-1} \hat{g_j}) \, .
\end{align}
The elements $\pm I$ also act in the form of Eq.~\eqref{eq:def:multiple-shift-op-action}, with $(\pm I)(\boldsymbol{r}) = \boldsymbol{r}$ and $\zeta_{\pm I}(\boldsymbol{r}) = \pm 1$.

From Eq.~\eqref{eq:Majorana-Hamiltonian}, it is straightforward to see that the shift operators $S_i$ can be decomposed as $S_i = T_{\hat{i}}^{(a)}T_{\hat{i}}^{(b)}$ where $T_{\hat{i}}^{(a)}$ and $T_{\hat{i}}^{(b)}$ are translation operators acting only on the Majorana fermions $a$ and $b$, respectively,
\begin{align}
\label{eq:def:translation-op-for-a-or-b}
    T_{\hat{i}}^{(a)} a({\boldsymbol{r}}) \left(T_{\hat{i}}^{(a)}\right)^{-1} &= \zeta_i(\boldsymbol{r}) \, a({\boldsymbol{r} + \hat{i}})\, , 
    \qquad 
    T_{\hat{i}}^{(a)} b({\boldsymbol{r}}) \left(T_{\hat{i}}^{(a)}\right)^{-1} = b({\boldsymbol{r}}) \, ,  \notag \\
    T_{\hat{i}}^{(b)} a({\boldsymbol{r}}) \left(T_{\hat{i}}^{(b)}\right)^{-1} &= a({\boldsymbol{r}}) \, , 
    \qquad 
    T_{\hat{i}}^{(b)} b({\boldsymbol{r}})  \left(T_{\hat{i}}^{(b)}\right)^{-1} = \zeta_i(\boldsymbol{r}) \, b({\boldsymbol{r} + \hat{i}})  \, ,
\end{align}
since the Hamiltonian~\eqref{eq:Majorana-Hamiltonian} is the sum of $H_a$ and $H_b$, each of which is separately invariant under the translations.
Then, the multiple shift operators $g \in G_d$ can also be decomposed into two translation operators $T_{g}^{(a)}$ and $T_{g}^{(b)}$ acting only on the Majorana fermions $a$ and $b$, respectively,
\begin{align}
\label{eq:def:multiple-translation-op-for-a-or-b}
    T_{g}^{(a)} a({\boldsymbol{r}}) \left(T_{g}^{(a)}\right)^{-1} &= \zeta_g(\boldsymbol{r}) \, a({g(\boldsymbol{r})})\, , 
    \qquad 
    T_{g}^{(a)} b({\boldsymbol{r}}) \left(T_{g}^{(a)}\right)^{-1} = b({\boldsymbol{r}}) \, ,  \notag \\
    T_{g}^{(b)} a({\boldsymbol{r}}) \left(T_{g}^{(b)}\right)^{-1} &= a({\boldsymbol{r}}) \, ,
    \qquad 
    T_{g}^{(b)} b({\boldsymbol{r}}) \left(T_{g}^{(b)}\right)^{-1} = \zeta_g(\boldsymbol{r}) \, b({g(\boldsymbol{r})}) \, .
\end{align}

%%%%%%%%%%%%%%%%%%%%%%%%%%%%%%%%%%%%%%%%%%%%%%%%%%%%%%%%%%%%%%%%%%
%%%%%%%%%%%%%%%%%%%%%%%%%%%%%%%%%%%%%%%%%%%%%%%%%%%%%%%%%%%%%%%%%%
%%%%%%%%%%%%%%%%%%%%%%%%%%%%%%%%%%%%%%%%%%%%%%%%%%%%%%%%%%%%%%%%%%
%%%%%%%%%%%%%%%%%%%%%%%%%%%%%%%%%%%%%%%%%%%%%%%%%%%%%%%%%%%%%%%%%%
\subsection{New conserved charges and Onsager algebra in $d+1$~D systems}
\label{subsec:new-conserved-charges-and-onsager-algebra-in-d+1D-systems}
In this subsection, let us find the conserved charges generating Onsager algebras $\mathrm{\textbf{Ons}}\, d$ in $d+1$~D systems~\cite{Onsager:1943jn,Chatterjee:2024gje,Nakayama:2025lyi,Yamaoka:2025sdm,Aoki:2025vtp,Gioia:2025bhl,Pace:2025rfu}.

The Hamiltonian~\eqref{eq:staggered-fermion-Hamiltonian-d+1D} has a manifest conserved charge defined by
\begin{align}
  \label{eq:def-conserved-charge-Q0}
  Q_0 &:= Q_I= \sum_{\boldsymbol{r}} \big(\chi^\dagger (\boldsymbol{r}) \chi (\boldsymbol{r})- \frac{1}{2} \big) = \frac{\mathrm{i}}{2}\sum_{\boldsymbol{r}}  a (\boldsymbol{r}) b (\boldsymbol{r} )  \, ,
\end{align}
where $I$ is the identity element of the shift symmetry group $G_d$~\eqref{eq:def:shift-symmetry-group}.
The conserved charge $Q_0$ acts on the staggered fermion $\chi$ as
\begin{align}
  \label{eq:action-Q0-on-staggeredfermion}
  [Q_0, \chi (\boldsymbol{r})] = - \chi (\boldsymbol{r}) \, ,
  \qquad
  [Q_0, \chi^\dagger (\boldsymbol{r})] = \chi^\dagger (\boldsymbol{r}) \, ,
\end{align}
showing that $Q_0$ generates the vector $\mathrm{U}(1)_V$ symmetry.

Using the conserved charge $Q_0$~\eqref{eq:def-conserved-charge-Q0} and the translation operator $T_{g}^{(b)}$~\eqref{eq:def:multiple-translation-op-for-a-or-b},
we can define new conserved charges in $d+1$~D staggered fermion systems as
\begin{align}
  \label{eq:def-onsagercharge-Qg-multishift}
  Q_g&:= T_{g}^{(b)} Q_0 \left(T_{g}^{(b)}\right)^{-1} = \frac{\mathrm{i}}{2}\sum_{\boldsymbol{r}} \zeta_g(\boldsymbol{r}) a (\boldsymbol{r}) b (g(\boldsymbol{r}))  \, ,
\end{align}
where $g \in G_d$, and $[H, Q_g] = 0$ since $[H, Q_0] = 0$ and $[H, T_{g}^{(b)}] = 0$.
The conserved charges $Q_g$ and $Q_h$ for $g,h\in G_d$ do not commute in general. Their commutators generate the Onsager algebra $\mathrm{\textbf{Ons}}\, d$ with the relations given below.
\begin{align}
  \label{eq:Onsd-Q-Q}
    [Q_g, Q_h]=&\mathrm{i} G_{g^{-1}h ,hg^{-1} },\\
  \label{eq:Onsd-Q-G}
    [Q_g, G_{h,k}]=&\mathrm{i}( Q_{gh^{-1}} + Q_{k^{-1}g} - Q_{gh}-Q_{kg}),\\
  \label{eq:Onsd-G-G}  
    [G_{g_1,h_1}, G_{g_2,h_2}]=& \mathrm{i} (G_{g_2g_1, h_1h_2} - G_{g_2^{-1}g_1, h_1h_2^{-1}} - G_{g_1g_2, h_2h_1} + G_{g_1g_2^{-1}, h_2^{-1}h_1} ) ,
\end{align}
where $G_{g,h}$ is also a conserved charge defined by
\begin{align}
  \label{eq:def-conserved-charge-G}
    G_{g,h}= \frac{\mathrm{i}}{2} \sum_{\boldsymbol{r}} \bigg[ \zeta_g(\boldsymbol{r}) a(\boldsymbol{r})a(g(\boldsymbol{r}))- \zeta_h(\boldsymbol{r}) b(\boldsymbol{r})b(h(\boldsymbol{r}))\bigg].
\end{align}
Therefore, the Hamiltonian in $d+1$~D spacetime possesses Onsager charges given by Eqs.~\eqref{eq:def-conserved-charge-Q0}, \eqref{eq:def-onsagercharge-Qg-multishift} and \eqref{eq:def-conserved-charge-G}.
We call the symmetries generated by these charges the Onsager symmetries.
Note that the algebra $\mathrm{\textbf{Ons}}\, d$ defined by Eqs.~\eqref{eq:Onsd-Q-Q}--\eqref{eq:Onsd-G-G} takes the same form as $\mathrm{\textbf{Ons}}\, 3$ proposed in Ref.~\cite{Aoki:2025vtp},
and for $d=1$ it reproduces $\mathrm{\textbf{Ons}}\, 1$ discussed in Ref.~\cite{Chatterjee:2024gje}.

In what follows, we focus on the Onsager charges $Q_i$ and $G_{ij}$
$(i,j = 1,\ldots,d)$ associated with a single shift,
\begin{align}
  \label{eq:def-onsagercharge-Qi-singleshift}
  Q_i &=  T_{\hat{i}}^{(b)} Q_0 \left(T_{\hat{i}}^{(b)}\right)^{-1} = \frac{\mathrm{i}}{2}\sum_{\boldsymbol{r}} \zeta_i(\boldsymbol{r}) a (\boldsymbol{r}) b (\boldsymbol{r} + \hat{i})  \, , \\
  \label{eq:def-onsagercharge-Gij-singleshift}
  G_{ij}&= -\mathrm{i} [Q_i , Q_j ] \notag \\
  &= - \frac{\mathrm{i}}{2} \sum_{\boldsymbol{r}} \bigg[ \zeta_i(\boldsymbol{r}) \zeta_j(\boldsymbol{r}+\hat{i}-\hat{j}) \, a(\boldsymbol{r})a(\boldsymbol{r} + \hat{i} - \hat{j}) + \zeta_i(\boldsymbol{r}) \zeta_j(\boldsymbol{r}) \, b(\boldsymbol{r}+\hat{i})b(\boldsymbol{r} + \hat{j})\bigg] \, .
\end{align}
Our main results are twofold.
First, we show that in the $d+1$~D staggered fermion system in each dimension, the Onsager charges
\eqref{eq:def-onsagercharge-Qi-singleshift} and
\eqref{eq:def-onsagercharge-Gij-singleshift}, which belong to $\mathrm{\textbf{Ons}}\, d$ on the lattice, generate in the continuum limit
the flavor symmetries listed in
Table~\ref{table:number-of-doublers-Dirac-fermions-Onsager-algebras-symmetries}.\footnote{While this paper was in preparation, Ref.~\cite{Kourkoulou:2026lzx} determined the full continuum symmetry generated by the Onsager charges. It is $\mathrm{SO}(4)$, acting on four Majorana fermions, for $d=2$, and $\mathrm{U}(4)$, acting on four Weyl fermions treated as having the same chirality, for $d=3$.}
The cases $d=1$ and $d=3$ reproduce the results of
Refs.~\cite{Chatterjee:2024gje} and~\cite{Misumi:2026ckr}, respectively.

Second, we show the existence of what we call an \textbf{Onsager ladder}
structure. We consider the $(d-1)+1$~D boundary system realized in a
$d+1$~D staggered fermion system by a one-link mass with a kink profile,
which is defined below. We find that this boundary system possesses
conserved charges identical to the Onsager charges related to
$\mathrm{\textbf{Ons}}\, (d-1)$ of a genuine, i.e.\ non-boundary,
$(d-1)+1$~D staggered fermion system, and that these charges generate the
same flavor symmetry in the continuum limit as the latter do, so that the
symmetry and its 't~Hooft anomaly of the genuine $(d-1)+1$~D system appear
on the boundary as well. We demonstrate the correspondence of the charges
and the symmetries explicitly and that of the anomaly,
including its order on the lattice, for $d=2,3,4$. These results suggest that the
structure of the Onsager charges and their anomalies is preserved under the dimensional
reduction induced by a one-link mass in arbitrary dimensions, and we refer
to this nested structure as an Onsager ladder.
With periodic boundary conditions, the kink profile is necessarily accompanied by an anti-kink, so that the system has two domain walls.
We take the two walls to be sufficiently far apart that the mixing between the modes localized on them can be neglected.
This assumption is needed to identify the boundary modes of a single wall, but the correspondence of the charges themselves does not rely on it.
Indeed, for walls normal to the last spatial direction, writing $\boldsymbol{r}=(\boldsymbol{r}_{\parallel},s)$ with $\boldsymbol{r}_{\parallel}=(r_1,\dots,r_{d-1})$ and $s=r_d$ gives $\zeta_i^{(d)}(\boldsymbol{r}_{\parallel},s)=(-1)^s\zeta_i^{(d-1)}(\boldsymbol{r}_{\parallel})$ for $i<d$, where the superscript denotes the number of spatial dimensions.
Thus the charges $Q_0$ and $Q_i$ can be written exactly as sums of the corresponding lower-dimensional lattice operators on fixed-$s$ layers, with a factor $(-1)^s$ for $Q_i$. Their commutators $G_{ij}$ have the same layerwise correspondence, with the factors $(-1)^s$ canceling. In particular, the action on each even-$s$ layer agrees exactly with that of the lower-dimensional Onsager charges. This is an operator correspondence, which holds for any positions of the walls.

% !TEX root = ../../main_v6.tex
\section{From $2+1$~D to $1+1$~D system}
\label{sec:2+1D-staggered-fermion}
\subsection{$2+1$~D Hamiltonian}
\label{susec:2+1D-Hamiltonian}
The Hamiltonian in $2+1$~D~\eqref{eq:staggered-fermion-Hamiltonian-d+1D} reads
\begin{align}
  \label{eq:staggeredfermion-Hamiltonian-2+1D}
  H&= \sum_{\boldsymbol{r}}\sum_{i=1}^{2}% TO: removed superscript L
    \mathrm{i}\, \eta_i (\boldsymbol{r}) 
    \left( \chi (\boldsymbol{r})^\dagger \chi (\boldsymbol{r}+ \hat{i}) 
    + \chi (\boldsymbol{r}) \chi^\dagger (\boldsymbol{r}+ \hat{i}) \right)  \, ,
\end{align}
where the spatial coordinate vector is defined as $\boldsymbol{r}= (r_1, r_2):=(x,y)$.
With the gamma matrices
\begin{align}
  \label{eq:def:gammamatrices-2+1}
  \alpha_i &= \gamma_0 \gamma_i \, , \quad \beta = \gamma_0 \, , \\
  \gamma_0 &= \sigma_1 \, , \quad \gamma_1 = -\mathrm{i} \sigma_2 \, , \quad \gamma_2 = \mathrm{i} \gamma_0 \gamma_1 = \mathrm{i} \sigma_3 \, ,
\end{align}
we can construct a two-flavor two-component Dirac fermion as
\begin{align}
    \label{eq:Matrix-Fermion-2+1D}
    \Psi ( \boldsymbol{R} ) 
    &=: \begin{pmatrix}
        \psi_{1+}(\boldsymbol{R}) & \psi_{2+}(\boldsymbol{R}) \\
        \psi_{1-}(\boldsymbol{R}) & \psi_{2-}(\boldsymbol{R})
    \end{pmatrix} 
    = N_0 \sum_{\{ \boldsymbol{b} \}} \chi(2\boldsymbol{R} + \boldsymbol{b}) \, \alpha^{b} \notag \\
    &= N_0 \begin{pmatrix}
      \chi (2\boldsymbol{R}) +  \chi (2\boldsymbol{R}+ \hat{x}) & - \mathrm{i} \bigg( \chi (2\boldsymbol{R} + \hat{y}) +  \chi (2\boldsymbol{R}+ \hat{x} + \hat{y}) \bigg) \\
      \mathrm{i} \bigg( \chi (2\boldsymbol{R} +\hat{y}) -  \chi (2\boldsymbol{R}+ \hat{x} + \hat{y}) \bigg) & \chi (2\boldsymbol{R}) - \chi (2\boldsymbol{R}+ \hat{x}) 
    \end{pmatrix} \, ,
\end{align}
where $\{\boldsymbol{b}\}$ denotes the set of $2^2$ vectors with components $b_i \in \{0,1\}$, $\alpha^{b} := \alpha_1^{b_1}\alpha_2^{b_2}$, 
$\boldsymbol{R} = (R_x, R_y)$ labeling the unit cell whose even site is $\boldsymbol{r}_e := 2\boldsymbol{R}$, i.e.\ $R_i = 0, 1, \dots, \frac{L_i}{2} - 1$,
and $N_0 = \frac{1}{\sqrt{2}}$ is a normalization constant. 
Then, the Hamiltonian~\eqref{eq:staggeredfermion-Hamiltonian-2+1D} can be rewritten as
\begin{align}
    \label{eq:Dirac-Hamiltonian-2+1D}
    H &= \mathrm{i} \sum_{\boldsymbol{R}} \Psi^{\dagger}(\boldsymbol{R}) \bigg[ (\alpha_i \otimes \mathbbm{1}_{2 \times 2}) \nabla_i + (\beta \otimes \alpha_{i}^{T}\beta^T) \Delta_i \bigg] \Psi(\boldsymbol{R})  \, ,
\end{align}
where
\begin{align}
    \label{eq:2+1D-derivative}
    \nabla_i \Psi(\boldsymbol{R}) &= \frac{1}{2} \bigg( \Psi(\boldsymbol{R} +  \hat{R}_i) - \Psi(\boldsymbol{R} -  \hat{R}_i)   \bigg) \,  , \\
    \label{eq:2+1D-second-derivative}
    \Delta_i  \Psi(\boldsymbol{R}) &= \frac{1}{2} \bigg( \Psi(\boldsymbol{R} +  \hat{R}_i) + \Psi(\boldsymbol{R} -  \hat{R}_i) -2  \Psi(\boldsymbol{R} )  \bigg) \,  ,
\end{align}
with $\hat{R}_i$ the unit vector of $\boldsymbol{R}$ in the $i$-direction, and we have used the relations% TO: the previous equation ends with a comma
\begin{align}
    \chi(2\boldsymbol{R} + \boldsymbol{b}) &= \frac{1}{2N_0} \tr \left[ \alpha^{b \dagger}  \Psi ( \boldsymbol{R} ) \right] \, , \qquad
    \chi^{\dagger}(2\boldsymbol{R} + \boldsymbol{b}) = \frac{1}{2N_0} \tr \left[  \Psi^{\dagger} ( \boldsymbol{R} ) (\alpha^b)  \right] \, , \notag \\
    \tr \frac{(\alpha^b)^{\dagger}\alpha^{b'}}{2} &= \delta_{b b'} \, , \qquad
    \sum_{\{ \boldsymbol{b} \}} \frac{(\alpha^b)_{\alpha i}(\alpha^{b \dagger})_{j,\beta}}{2} = \delta_{\alpha \beta} \delta_{ij} \, .
    \label{eq:2+1D-gamma-matrix-relation}
\end{align}

%%%%%%%%%%%%%%%%%%%%%%%%%%%%%%%%%%%%%%%%%%%%%%
%%%%%%%%%%%%%%%%%%%%%%%%%%%%%%%%%%%%%%%%%%%%%%
%%%%%%%%%%%%%%%%%%%%%%%%%%%%%%%%%%%%%%%%%%%%%%
%%%%%%%%%%%%%%%%%%%%%%%%%%%%%%%%%%%%%%%%%%%%%%
\subsection{Discrete symmetries in $2+1$~D}
\label{subsec:2+1D-discrete-symmetries}
The $2+1$~D Hamiltonian~\eqref{eq:staggeredfermion-Hamiltonian-2+1D} possesses the discrete symmetries $\mathrm{P}$, $\mathrm{R}_i$, $\mathrm{T}$, $\mathrm{C}$ and $S_i$ defined in Sec.~\ref{subsec:d+1D-discretesymmetry} with $d=2$, where, writing $\boldsymbol{r} = (x, y)$, the sign functions read
\begin{align}
  \label{eq:2+1D-sign-functions}
  \epsilon(\boldsymbol{r}) = (-1)^{x+y} \, , \qquad
  \zeta_x(\boldsymbol{r}) = (-1)^{y} \, , \qquad
  \zeta_y(\boldsymbol{r}) = 1 \, .
\end{align}
Note that in $2+1$~D the transformation $\mathrm{P} = \mathrm{R}_x \mathrm{R}_y$ is the rotation by $\pi$, and the orientation-reversing transformations are the single reflections $\mathrm{R}_i$.

In the continuum limit, $\mathrm{P}$, $\mathrm{R}_i$, $\mathrm{T}$ and $\mathrm{C}$ rotate not only the spinor index but also the flavor index of the Dirac fermion, as shown below.
Multiplying them by the shift symmetries, we can define the flavor-singlet discrete symmetries,
\begin{align}
  \label{eq:2+1D-Ccal}
  \mathcal{C} &:= \mathrm{C} S_x : \quad
  \mathcal{C} \chi(\boldsymbol{r}) \mathcal{C}^{-1} = (-1)^{y}\, \chi^\dagger(\boldsymbol{r}+\hat{x}) \, , \\
  \label{eq:2+1D-Rcalx}
  \mathcal{R}_x &:= \mathrm{R}_x S_y : \quad
  \mathcal{R}_x \chi(\boldsymbol{r}) \mathcal{R}_x^{-1} = (-1)^{x}\, \chi(\tilde{R}_x(\boldsymbol{r})+\hat{y}) \, , \\
  \label{eq:2+1D-Rcaly}
  \mathcal{R}_y &:= \mathrm{R}_y S_x : \quad
  \mathcal{R}_y \chi(\boldsymbol{r}) \mathcal{R}_y^{-1} = \chi(\tilde{R}_y(\boldsymbol{r})+\hat{x}) \, , \\
  \label{eq:2+1D-Tcal}
  \mathcal{T} &:= \mathrm{T} S_y : \quad
  \mathcal{T} \chi(\boldsymbol{r}) \mathcal{T}^{-1} = -(-1)^{x+y}\, \chi(\boldsymbol{r}+\hat{y}) \, ,
  \qquad \mathcal{T}\,\mathrm{i}\,\mathcal{T}^{-1} = -\mathrm{i} \, .
\end{align}
They satisfy
\begin{align}
  \label{eq:2+1D-singlet-discrete-algebra}
  \mathcal{C}^2 = S_x^2 \, , \qquad
  \mathcal{R}_x^2 = S_y^2 \, , \qquad
  \mathcal{R}_y^2 = S_x^2 \, , \qquad
  \mathcal{T}^2 = (-1)^F\, S_y^2 \, ,
\end{align}
where $S_i^2 \chi(\boldsymbol{r}) S_i^{-2} = \chi(\boldsymbol{r}+2\hat{i})$ is the translation by one unit cell, which acts trivially on the low-energy modes.
In particular, $\mathcal{T}$ generates the $\mathbb{Z}_4^{\mathcal{T}}$ time-reversal symmetry with $\mathcal{T}^2 = (-1)^F$ in the continuum limit, while $\mathrm{T}^2 = 1$.

In the continuum limit, these discrete symmetries act on the two-flavor two-component Dirac fermion~\eqref{eq:Matrix-Fermion-2+1D} as
\begin{align}
    \label{eq:2+1D-cont-parity-action}
    \mathrm{P} &: \quad
    \Psi(\boldsymbol{R}) \to (\beta \otimes \sigma_1^T)\, \Psi(-\boldsymbol{R}) \, ,
    \qquad \text{with} \quad \mathrm{P} = \mathrm{R}_x\mathrm{R}_y \, , \\
    \label{eq:2+1D-cont-reflection-X-action}
    \mathrm{R}_x &: \quad
    \Psi(\boldsymbol{R}) \to (\alpha_2 \otimes \sigma_2^T)\, \Psi(\tilde{R}_x(\boldsymbol{R})) \, , \\
    \label{eq:2+1D-cont-reflection-Y-action}
    \mathrm{R}_y &: \quad
    \Psi(\boldsymbol{R}) \to (\alpha_1 \otimes \sigma_3^T)\, \Psi(\tilde{R}_y(\boldsymbol{R})) \, , \\
    \label{eq:2+1D-cont-lattice-time-action}
    \mathrm{T} &: \quad
    \Psi(\boldsymbol{R}) \to (\alpha_2 \otimes \sigma_2^T)\, \Psi(\boldsymbol{R}) \, , \\
    \label{eq:2+1D-cont-lattice-charge-action}
    \mathrm{C} &: \quad
    \Psi(\boldsymbol{R}) \to (\alpha_1 \otimes \sigma_3^T)\, \Psi^{*}(\boldsymbol{R}) \, , \\
    \label{eq:2+1D-cont-shift-x-action}
    S_x &: \quad
    \Psi(\boldsymbol{R}) \to (\mathbbm{1} \otimes \sigma_3^T)\, \Psi(\boldsymbol{R}) \, , \\
    \label{eq:2+1D-cont-shift-y-action}
    S_y &: \quad
    \Psi(\boldsymbol{R}) \to (\mathbbm{1} \otimes \sigma_2^T)\, \Psi(\boldsymbol{R}) \, , \\
    \label{eq:2+1D-cont-charge-action}
    \mathcal{C} &: \quad
    \Psi(\boldsymbol{R}) \to (\alpha_1 \otimes \mathbbm{1})\, \Psi^{*}(\boldsymbol{R}) \, , \\
    \label{eq:2+1D-cont-reflection-x-action}
    \mathcal{R}_x &: \quad
    \Psi(\boldsymbol{R}) \to (\alpha_2 \otimes \mathbbm{1})\, \Psi(\tilde{R}_x(\boldsymbol{R})) \, , \\
    \label{eq:2+1D-cont-reflection-y-action}
    \mathcal{R}_y &: \quad
    \Psi(\boldsymbol{R}) \to (\alpha_1 \otimes \mathbbm{1})\, \Psi(\tilde{R}_y(\boldsymbol{R})) \, , \\
    \label{eq:2+1D-cont-time-action}
    \mathcal{T} &: \quad
    \Psi(\boldsymbol{R}) \to (-\alpha_2 \otimes \mathbbm{1})\, \Psi(\boldsymbol{R}) \, ,
\end{align}
where $(A \otimes B)\Psi := A \Psi B^T$, $\Psi^*$ denotes the matrix whose entries are $\psi_{i\pm}^\dagger$, and $\mathrm{T}$, $\mathcal{T}$ are anti-unitary.
Thus, while the lattice discrete symmetries $\mathrm{P}$, $\mathrm{R}_i$, $\mathrm{T}$ and $\mathrm{C}$ also rotate the flavor, their products with the shift symmetries, $\mathcal{C}$, $\mathcal{R}_i$ and $\mathcal{T}$, act only on the spinor index.
We also define the flavor-singlet rotation by $\pi$, $\mathcal{P} := \mathcal{R}_x \mathcal{R}_y$, which acts in the continuum limit as $\Psi(\boldsymbol{R}) \to -\mathrm{i}(\beta \otimes \mathbbm{1})\, \Psi(-\boldsymbol{R})$.

%%%%%%%%%%%%%%%%%%%%%%%%%%%%%%%%%%%%%%%%%%%%%%
%%%%%%%%%%%%%%%%%%%%%%%%%%%%%%%%%%%%%%%%%%%%%%
%%%%%%%%%%%%%%%%%%%%%%%%%%%%%%%%%%%%%%%%%%%%%%
%%%%%%%%%%%%%%%%%%%%%%%%%%%%%%%%%%%%%%%%%%%%%%
\subsection{Action of the Onsager charges}% TO: was \"The action of the Onsager charges\"
\label{subsec:2+1D-action-OnsagerCharges}
In the $2+1$~D staggered fermion system, there exist Onsager charges defined by Eqs.~\eqref{eq:def-onsagercharge-Qg-multishift} and \eqref{eq:def-onsagercharge-Gij-singleshift} generating $\mathrm{\textbf{Ons}}\, 2$ on the lattice.
Let us consider the action of the Onsager charges on the two-flavor two-component Dirac fermion~\eqref{eq:Matrix-Fermion-2+1D}.
In the continuum limit, the Onsager charges act on the Dirac fermion~\eqref{eq:Matrix-Fermion-2+1D} as
\begin{align}
  [ Q_x , \Psi (\boldsymbol{R}) ] &= - ( \mathbbm{1} \otimes \sigma_3 ^T) \Psi (\boldsymbol{R}) \, , \notag \\
  [ Q_y , \Psi (\boldsymbol{R}) ] &= - ( \mathbbm{1} \otimes \sigma_2 ^T) \Psi (\boldsymbol{R}) \, , \notag \\
  [ G_{xy} , \Psi (\boldsymbol{R}) ] &= - 2 ( \mathbbm{1} \otimes \sigma_1 ^T) \Psi (\boldsymbol{R})  \, ,
   \label{eq:2+1D-action-Onsager-charges-continuumlimit}
\end{align}
where we have dropped the terms involving the differences of $\Psi$ and $\Psi^{*}$ between neighboring unit cells.
These terms vanish in the continuum limit, i.e.\ for $L \to \infty$ with the momentum labels $n_i$ of the modes,
$k_i = \frac{2\pi n_i}{L}$ with $n_i \in \mathbb{Z}$, kept fixed.~\footnote{%
Since the Hamiltonian on the lattice does not contain the lattice spacing $a$, which is set to unity, the quantities computed on the lattice depend only on the integers $n_i$ and $L$.
For instance, the single-particle energy is $\varepsilon_{\boldsymbol{n}}(L) = 2 \sqrt{\sin^2 k_x + \sin^2 k_y}$ with $k_i = \frac{2\pi n_i}{L}$, and the physical energy is $E = \varepsilon_{\boldsymbol{n}}(L)/a$.
Keeping $n_i$ fixed while $L \to \infty$ can be regarded as the continuum limit $a \to 0$ at a fixed physical size $\ell := La$, where $E = L \varepsilon_{\boldsymbol{n}}(L)/\ell \to 4\pi \vert \boldsymbol{n} \vert / \ell$ remains finite, with $\vert \boldsymbol{n} \vert := \sqrt{n_x^2 + n_y^2}$.
It can also be regarded as the infrared limit at a fixed $a$, where $E \to 0$ but the energy in units of the system size, $E\, \ell = L \varepsilon_{\boldsymbol{n}}(L) \to 4\pi \vert \boldsymbol{n} \vert$, takes the same value.
For the massless staggered fermion, which has no other scale, the two limits are therefore equivalent~\cite{Chatterjee:2024gje}.
}
Therefore, the single-shift charges $Q_x$ and $Q_y$, together with $G_{xy}$,~\footnote{
The double-shift charge $Q_{xy} := T_{\hat{y}}^{(b)} T_{\hat{x}}^{(b)} Q_0 \big(T_{\hat{x}}^{(b)}\big)^{-1} \big(T_{\hat{y}}^{(b)}\big)^{-1} = \frac{\mathrm{i}}{2} \sum_{\boldsymbol{r}} (-1)^{y}\, a(\boldsymbol{r})\, b(\boldsymbol{r}+\hat{x}+\hat{y})$ acts as $\lim_{N \to \infty} [ Q_{xy} , \Psi (\boldsymbol{k}) ] = - ( \alpha_1 \otimes \sigma_2^T )\, \Psi^{*} (\boldsymbol{k})$, which mixes particles and antiparticles.
The charges $-\mathrm{i}[Q_x, Q_{xy}] = -\frac{\mathrm{i}}{2} \sum_{\boldsymbol{r}} \big[ a(\boldsymbol{r}) a(\boldsymbol{r}+\hat{y}) + b(\boldsymbol{r}) b(\boldsymbol{r}+\hat{y}) \big]$ and $-\mathrm{i}[Q_y, Q_{xy}] = \frac{\mathrm{i}}{2} \sum_{\boldsymbol{r}} (-1)^{y} \big[ a(\boldsymbol{r}) a(\boldsymbol{r}+\hat{x}) + b(\boldsymbol{r}) b(\boldsymbol{r}+\hat{x}) \big]$ act trivially on $\Psi$ in the continuum limit, so that $Q_{xy}$ commutes with the flavor $\mathrm{SU}(2)$ there.
On the other hand, $-\mathrm{i}[Q_0, Q_{xy}] = \frac{\mathrm{i}}{2} \sum_{\boldsymbol{r}} (-1)^{y} \big[ a(\boldsymbol{r}) a(\boldsymbol{r}+\hat{x}+\hat{y}) - b(\boldsymbol{r}) b(\boldsymbol{r}+\hat{x}+\hat{y}) \big]$ acts as $\lim_{N \to \infty} [ -\mathrm{i}[Q_0, Q_{xy}] , \Psi (\boldsymbol{k}) ] = 2\mathrm{i}( \alpha_1 \otimes \sigma_2^T )\, \Psi^{*} (\boldsymbol{k})$, and $Q_0$, $Q_{xy}$ and $-\mathrm{i}[Q_0, Q_{xy}]$ generate another $\mathrm{SU}(2)$ containing $\mathrm{U}(1)_V$ as its Cartan subgroup.
Hence the Onsager charges generate $[\mathrm{SU}(2) \times \mathrm{SU}(2)]/\mathbb{Z}_2 \cong \mathrm{SO}(4)$ rotating the four Majorana fermions in the continuum limit, as shown in Ref.~\cite{Kourkoulou:2026lzx}.} generate the $\mathrm{SU}(2)$ flavor symmetry
in the continuum limit.~\footnote{Similar results have been obtained for a $2+1$~D honeycomb lattice system in Ref.~\cite{Pace:2025rfu},
where the system has Onsager charges that generate $\mathrm{\textbf{Ons}}\, 2$ on the lattice and the flavor $\mathrm{SU}(2)$ symmetry in the continuum limit.}

%%%%%%%%%%%%%%%%%%%%%%%%%%%%%%%%%%%%%%%%%%%%%%
%%%%%%%%%%%%%%%%%%%%%%%%%%%%%%%%%%%%%%%%%%%%%%
%%%%%%%%%%%%%%%%%%%%%%%%%%%%%%%%%%%%%%%%%%%%%%
%%%%%%%%%%%%%%%%%%%%%%%%%%%%%%%%%%%%%%%%%%%%%%
\subsection{Classification of the bilinear mass in $2+1$~D}
\label{subsec:2+1D-bilinear-mass}
\begin{figure}[htbp]
  \centering
  \begin{tikzpicture}[scale=1.6,
      site/.style={circle, fill=black, inner sep=1.7pt},
      hop/.style={red!75!black, line width=1.6pt},
      edge/.style={black, thin}]
    %%%%% (a) on-site mass
    \begin{scope}[shift={(0,0)}]
      \node at (-0.25,1.35) {(a)};
      \draw[edge] (0,0) rectangle (1,1);
      \foreach \p in {(0,0),(1,0),(0,1),(1,1)} {
        \draw[hop] \p circle (4.5pt);
        \node[site] at \p {};
      }
    \end{scope}
    %%%%% (b) one-link mass
    \begin{scope}[shift={(2.2,0)}]
      \node at (-0.25,1.35) {(b)};
      \draw[edge] (0,0) rectangle (1,1);
      \draw[hop] (0,0) -- (1,0);
      \draw[hop] (0,1) -- (1,1);
      \foreach \p in {(0,0),(1,0),(0,1),(1,1)} { \node[site] at \p {}; }
    \end{scope}
    %%%%% (c) two-link mass
    \begin{scope}[shift={(4.4,0)}]
      \node at (-0.25,1.35) {(c)};
      \draw[edge] (0,0) rectangle (1,1);
      \draw[hop] (0,0) -- (1,1);
      \draw[hop] (1,0) -- (0,1);
      \foreach \p in {(0,0),(1,0),(0,1),(1,1)} { \node[site] at \p {}; }
    \end{scope}
  \end{tikzpicture}
  \caption{The hopping patterns within a unit cell correspond to (a) the on-site mass $\delta H^{(0)}$, (b) the one-link mass $\delta H^{(1)}_x$, and (c) the two-link mass $\delta H^{(2)}$. Black dots denote lattice sites, and thick red lines show the hopping interactions. The red circles in (a) indicate the on-site terms.}
  \label{fig:2+1D-bilinear-mass}
\end{figure}
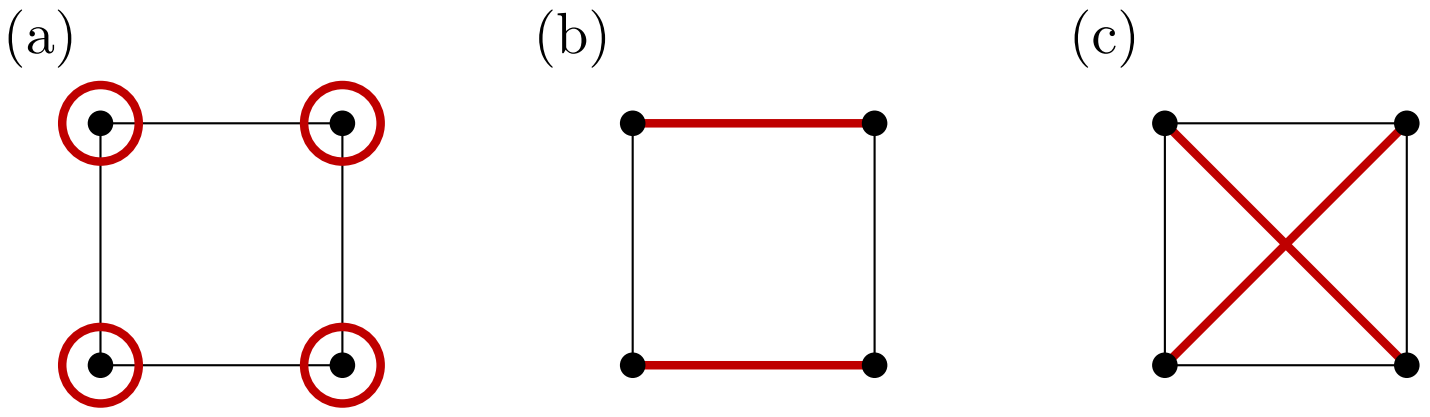

Here, we construct the bilinear mass terms which are Hermitian, preserve the particle number, are local within a unit cell, and gap out the Dirac fermions in the continuum limit, and classify them by their commutation relations with the Onsager charges and the discrete symmetries, as summarized in Table~\ref{table:mass-symmetry-2+1D}.
The same conditions are imposed in the other dimensions below.
The classification is used to diagnose the 't~Hooft anomalies on the lattice in Sec.~\ref{sec:Consistency-with-parity-anomaly}, and the one-link mass is used to create the domain walls in Sec.~\ref{subsec:2+1D-edgemode-onelinkmass}.
Since the unit cell of the $2+1$~D staggered fermion system~\eqref{eq:Dirac-Hamiltonian-2+1D} contains four sublattice sites, the allowed bilinear mass terms include one-link and two-link masses in addition to the on-site mass, as illustrated in Fig.~\ref{fig:2+1D-bilinear-mass}.
%%%%%%%%%%%%%%%%%%%%%%%%%%%%%%%%%%%%%%%%%%%%%%%%%%%
\begin{table}[htbp]
    \begin{center}
        \scalebox{0.85}{
    \begin{tabular}{|c||c|c|c|c||c|c|c|c||c|c|c|c||c|c||c|c|}\hline
     & $Q_0$ & $Q_x$ & $Q_y$ & $G_{xy}$ & $\mathrm{R}_x$ & $\mathrm{R}_y$ & $\mathrm{T}$ & $\mathrm{C}$ & $\mathcal{R}_x$ & $\mathcal{R}_y$ & $\mathcal{T}$ & $\mathcal{C}$ & $\mathrm{P}$ & $\mathcal{P}$ & $S_x$ & $S_y$ \\ \hline
    $\delta H^{(0)}$                 & $\circ$   & $\times$  & $\times$  & $\circ$   & $\circ$   & $\circ$   & $\circ$   & $\times$  & $\times$  & $\times$  & $\times$  & $\circ$   & $\circ$   & $\circ$   & $\times$  & $\times$  \\ \hline
    $\delta H^{(1)}_x$               & $\circ$   & $\times$  & $\circ$   & $\times$   & $\times$  & $\circ$   & $\circ$   & $\circ$   & $\times$  & $\times$  & $\circ$   & $\times$  & $\times$  & $\circ$   & $\times$  & $\circ$   \\ \hline
    $\delta H^{(1)}_y$               & $\circ$   & $\circ$   & $\times$  & $\times$   & $\circ$   & $\times$  & $\circ$   & $\circ$   & $\times$  & $\times$  & $\times$  & $\circ$   & $\times$  & $\circ$   & $\circ$   & $\times$  \\ \hline
    $\delta H^{(2)}$                 & $\circ$   & $\times$  & $\times$  & $\times$   & $\times$  & $\times$  & $\times$  & $\circ$   & $\times$  & $\times$  & $\times$  & $\times$  & $\times$  & $\circ$   & $\times$  & $\times$  \\ \hline
    $\delta H^{(2)}_{\mathrm{sym}}$  & $\circ$   & $\circ$   & $\circ$   & $\circ$   & $\times$  & $\times$  & $\times$  & $\circ$   & $\times$  & $\times$  & $\times$  & $\circ$   & $\circ$   & $\circ$   & $\circ$   & $\circ$   \\ \hline
\end{tabular}}
%\caption{Commutation relations between the mass terms and the symmetries in $2+1$~D.\TO{ $\circ$ denotes commutation and $\times$ denotes noncommutation.}}
\caption{Commutation relations between the mass terms and the symmetries in $2+1$~D. \\
An entry $\circ$ (resp.\ $\times$) indicates that the mass term in that row commutes (resp.\ does not commute) with the symmetry operator in that column.}
\label{table:mass-symmetry-2+1D}
%\revision{\sout{$\circ$ denotes commutation and $\times$ denotes noncommutation.}}% TO: moved into the caption (it was outside the caption)
\end{center}
\end{table}
%%%%%%%%%%%%%%%%%%%%%%%%%%%%%%%%%%%%%%%%%%%%%%%%%%%

\subsubsection{Dirac scalar mass}
\label{subsubsec:Dirac-scalarmass}
The flavor-singlet Dirac scalar mass, which is odd under the time reversal $\mathrm{T}$ and under each reflection $\mathrm{R}_i$, is the two-link mass connecting the diagonal sites of a unit cell,
\begin{align}
  \label{eq:2+1D-def-twolinkmass}
  \delta H^{(2)} &:= -\mathrm{i} \sum_{\boldsymbol{r}} P_{x+}(\boldsymbol{r}) P_{y+}(\boldsymbol{r})
  \bigg[ \Big( \chi (\boldsymbol{r})^\dagger \chi (\boldsymbol{r}+ \hat{x}+\hat{y})
       + \chi (\boldsymbol{r}) \chi^\dagger (\boldsymbol{r}+ \hat{x}+\hat{y}) \Big) \notag \\
  &\qquad\qquad\qquad
  - \Big( \chi (\boldsymbol{r}+\hat{x})^\dagger \chi (\boldsymbol{r}+ \hat{y})
       + \chi (\boldsymbol{r}+\hat{x}) \chi^\dagger (\boldsymbol{r}+ \hat{y}) \Big) \bigg] \notag \\
  &= \sum_{\boldsymbol{R}}  \Psi^{\dagger}(\boldsymbol{R}) (\beta \otimes  \mathbbm{1}_{2 \times 2}) \Psi (\boldsymbol{R}) \, ,
\end{align}
where $P_{i\pm}$ is the projection operator~\eqref{eq:projection-d+1D}.
Averaging $\delta H^{(2)}$ over the shift symmetries, we also obtain the two-link mass which involves the diagonal links of all plaquettes,
\begin{align}
  \label{eq:2+1D-def-twolinkmass-sym}
  \delta H^{(2)}_{\mathrm{sym}} &:= \frac{1}{4}\sum_{g \in \{I,\, S_x,\, S_y,\, S_x S_y\}}% TO: 1 -> I as in Eq. (def:shift-symmetry-group)
    g\, \delta H^{(2)} g^{-1} \notag \\
  &= -\frac{\mathrm{i}}{4} \sum_{\boldsymbol{r}} (-1)^{x}
  \sum_{s=\pm 1} \Big( \chi (\boldsymbol{r})^\dagger \chi (\boldsymbol{r}+ \hat{x}+s\hat{y})
       + \chi (\boldsymbol{r}) \chi^\dagger (\boldsymbol{r}+ \hat{x}+s\hat{y}) \Big) \notag \\
  &= \sum_{\boldsymbol{R}} \Psi^\dagger(\boldsymbol{R}) \Big[
    (\beta\otimes\mathbbm{1})\Big(1+\frac{1}{2}\Delta_1\Big)\Big(1+\frac{1}{2}\Delta_2\Big)
    - \frac{\mathrm{i}}{2}(\alpha_1\otimes\sigma_2)\Big(1+\frac{1}{2}\Delta_2\Big)\nabla_1 \notag \\
  &\qquad\qquad\qquad
    - \frac{\mathrm{i}}{2}(\alpha_2\otimes\sigma_3)\Big(1+\frac{1}{2}\Delta_1\Big)\nabla_2
    + \frac{1}{4}(\mathbbm{1}\otimes\sigma_1)\nabla_1\nabla_2 \Big] \Psi(\boldsymbol{R}) \, .
\end{align}
It reduces to the same flavor-singlet Dirac mass $\Psi^\dagger(\beta\otimes\mathbbm{1})\Psi$ up to the derivative terms, which vanish in the continuum limit, and it commutes exactly with $S_i$ and the Onsager charges $Q_0$, $Q_x$, $Q_y$ on the lattice.\footnote{
Writing $H = \sum_{\boldsymbol{r},\boldsymbol{t}} \chi^\dagger(\boldsymbol{r})\, h_{\boldsymbol{r}\boldsymbol{t}}\, \chi(\boldsymbol{t})$ and $\delta H^{(2)}_{\mathrm{sym}} = \sum_{\boldsymbol{r},\boldsymbol{t}} \chi^\dagger(\boldsymbol{r})\, (h_M)_{\boldsymbol{r}\boldsymbol{t}}\, \chi(\boldsymbol{t})$ for the Hamiltonian~\eqref{eq:staggeredfermion-Hamiltonian-2+1D} and the mass term, the one-particle Hamiltonians anticommute, $\{ h , h_M \} = 0$, and in terms of the momentum $\boldsymbol{k} = (k_x, k_y)$ of $\chi$, $h^2 = 4 \big( \sin^2 k_x + \sin^2 k_y \big)$ and $h_M^2 = \cos^2 k_x \cos^2 k_y$.
Hence the one-particle energies of $H + m\, \delta H^{(2)}_{\mathrm{sym}}$ are $\pm E(\boldsymbol{k})$ with
$E(\boldsymbol{k})^2 = 4 \big( \sin^2 k_x + \sin^2 k_y \big) + m^2 \cos^2 k_x \cos^2 k_y$.
At the four zero modes $\boldsymbol{K} \in \{0, \pi\}^2$, $\cos^2 K_x \cos^2 K_y = 1$, so that all of them acquire the same mass $\vert m \vert$.
Restoring the lattice spacing $a$ by $\boldsymbol{k} = \boldsymbol{K} + a \boldsymbol{p}$, $m = a M$ and $E = a \mathcal{E}$, we obtain $\mathcal{E}^2 = M^2 + (4 - a^2 M^2)\, \boldsymbol{p}^2 + O(a^2 \vert\boldsymbol{p}\vert^4)$.
Thus the rest energy $\mathcal{E}(\boldsymbol{p}=0) = M$ does not depend on $a$, whereas the lattice artifacts appear in the dispersion relation at $O(a^2)$, e.g.\ as the velocity $v^2 = 4 - a^2 M^2$, which is the same at all the zero modes and isotropic.}
It is consistent with the parity anomaly with the flavor $\mathrm{SU}(2)$ symmetry generated by the Onsager charges and the spacetime reflections $\mathrm{T}$, $\mathcal{T}$, $\mathrm{R}_i$ and $\mathcal{R}_i$, as will be discussed in Sec.~\ref{sec:Consistency-with-parity-anomaly}.

\subsubsection{Flavor twisted Dirac mass}
\label{subsubsec:flavor-twisted-Dirac-mass}
The flavor non-singlet Dirac masses, which are invariant under the time reversal $\mathrm{T}$, are given by the on-site and one-link masses as follows,
\begin{align}
  \label{eq:2+1D-def-onsitemass}
  \delta H ^{(0)} &:= \sum_{\boldsymbol{r}} \epsilon(\boldsymbol{r}) \chi (\boldsymbol{r})^\dagger \chi (\boldsymbol{r})
  = \sum_{\boldsymbol{R}}  \Psi^{\dagger}(\boldsymbol{R}) (\beta \otimes  \beta ^T) \Psi (\boldsymbol{R}) \, , \\
  \label{eq:2+1D-def-onelinkmass}
  \delta H_i ^{(1)} &:= - \mathrm{i}  \sum_{\boldsymbol{r}} P_{i+} (\boldsymbol{r}) \eta_i (\boldsymbol{r})
  \Big( \chi (\boldsymbol{r})^\dagger \chi (\boldsymbol{r}+ \hat{i}) + \chi (\boldsymbol{r}) \chi^\dagger (\boldsymbol{r}+ \hat{i}) \Big) \notag \\
  &= \sum_{\boldsymbol{R}}  \Psi^{\dagger}(\boldsymbol{R}) (\beta \otimes  \mathrm{i} \alpha_i^T \beta ^T) \Psi (\boldsymbol{R}) \, ,
\end{align}
with $\epsilon(\boldsymbol{r})$ in Eq.~\eqref{eq:2+1D-sign-functions}.
The on-site mass $\delta H^{(0)}$ is invariant under all the reflections $\mathrm{R}_i$, while the one-link mass $\delta H^{(1)}_i$ is odd under $\mathrm{R}_i$ and invariant under $\mathrm{R}_j$ ($j\neq i$).
Note that the one-link mass term along the $i$-direction always preserves the shift symmetries in the directions $\hat{j} \neq \hat{i}$, since
\begin{align}
    \zeta_j(\boldsymbol{r})\zeta_j(\boldsymbol{r}+\hat{i})\, \eta_i(\boldsymbol{r}+\hat{j}) = \eta_i(\boldsymbol{r}) \, , \quad
    P_{i+}(\boldsymbol{r}+\hat{j}) = P_{i+}(\boldsymbol{r}) \, ,
\end{align}
while it breaks $S_i$ because $P_{i+}(\boldsymbol{r}+\hat{i}) = P_{i-}(\boldsymbol{r})$.
Table~\ref{table:mass-symmetry-2+1D} shows the exact commutation relations on the lattice.
For $\delta H^{(2)}$, the noncommuting entries for $\mathrm{P}$, $\mathcal{C}$, $S_i$, $Q_i$ and $G_{xy}$ arise
because these transformations move diagonal links into neighboring unit cells. The symmetrized mass $\delta H^{(2)}_{\mathrm{sym}}$~\eqref{eq:2+1D-def-twolinkmass-sym} commutes with these operators exactly.

%%%%%%%%%%%%%%%%%%%%%%%%%%%%%%%%%%%%%%%%%%%%%%
%%%%%%%%%%%%%%%%%%%%%%%%%%%%%%%%%%%%%%%%%%%%%%

%%%%%%%%%%%%%%%%%%%%%%%%%%%%%%%%%%%%%%%%%%%%%%
%%%%%%%%%%%%%%%%%%%%%%%%%%%%%%%%%%%%%%%%%%%%%%
\subsection{Onsager charges in $1+1$~D boundary theory}
\label{subsec:2+1D-edgemode-onelinkmass}
\subsubsection{Derivation of the edge modes}
\label{subsubsec:derivation-1+1Dedgemodes}
We take the lattice size in the $y$-direction as $L_y = 2N_y$ with $N_y$ even, i.e.\ $L_y \in 4\mathbb{Z}$, and impose the periodic boundary condition.
We add to the Hamiltonian~\eqref{eq:Dirac-Hamiltonian-2+1D} a one-link mass in the $y$-direction with a kink profile,
\begin{align}
  \label{eq:2+1D-DW-Hamiltonian}
  H_{DW}:= H + M_1\, ,
\end{align}
with
\begin{align}
  \label{eq:2+1D-kinkmass}
  M_1 &= - m_1 \sum_{\boldsymbol{R}} \theta (R_y)\, \Psi^\dagger(\boldsymbol{R}) \big( \beta \otimes \mathrm{i} \alpha_2^{T} \beta^{T} \big) \Psi (\boldsymbol{R}) \, ,
\end{align}
i.e.\ the one-link mass $\delta H^{(1)}_y$ in Eq.~\eqref{eq:2+1D-def-onelinkmass} with the coefficient $-m_1 \theta(R_y)$ in each unit cell, which changes the hopping amplitude on the links $(y, y+1)$ with $y = 2R_y$ to $1 + m_1 \theta(R_y)$,
where $m_1$ is a constant and $\theta(R_y)$ is a step function defined as
\begin{align}
  \label{eq:2+1D-kink-profile}
  \theta(R_y) &= \begin{cases}
        1 & 0 \leq R_y \leq \frac{N_y}{2} - 1  \, , \\
        -1 & \frac{N_y}{2} \leq R_y \leq N_y - 1  \, . 
    \end{cases}
\end{align}

To obtain the edge modes localized at the domain wall, we begin by performing a Wick rotation from the Hamiltonian~\eqref{eq:2+1D-DW-Hamiltonian} to the Euclidean action,~\footnote{
  \label{footnote:from-Minkowski-Euclidean action}
  The Euclidean action is defined as
   \begin{align}
    S_E = - \mathrm{i} S_M = \int \mathrm{d} \tau \sum_{\boldsymbol{R}} \bigg[ \Psi^\dagger(\boldsymbol{R})  \partial_\tau \Psi(\boldsymbol{R}) +  \Psi^\dagger(\boldsymbol{R})  \hat{h}_E \Psi(\boldsymbol{R}) \bigg] \, ,
   \end{align}
   where $S_M$ is the Minkowski action, $\partial_0 := \partial_{\tau}$ and $\hat{h}_E$ is the Euclidean Hamiltonian with Euclidean gamma matrices~\eqref{eq:2+1D-gamma-matrices-Minkowski-Euclidean} given by
   
   \begin{align}
   \hat{h}_E&= \gamma_0 \bigg(\gamma_1\nabla_1+\xi_1\Delta_1-\gamma_5\nabla_2-\xi_5\Delta_2+(m_1\xi_5)\,\theta(R_y) \bigg) \, .
   \end{align}
}
\begin{align}
  \label{2+1D-Euclidean-action}
  S_E&= \int \mathrm{d} \tau\sum_{\boldsymbol R}\overline\Psi(\boldsymbol R)\Big[\gamma_0\partial_0+\Big(\gamma_1\nabla_1+\xi_1\Delta_1-\gamma_5\nabla_2-\xi_5\Delta_2+(m_1\xi_5)\,\theta(R_y)\Big)\Big]\Psi(\boldsymbol R) \, ,
\end{align}
where $\overline\Psi(\boldsymbol R):=\Psi^\dagger(\boldsymbol R)\gamma_0$, and we have used the Euclidean gamma matrices defined below, omitting the superscript $(E)$ in the action and in what follows,
\begin{align}
  \label{eq:2+1D-gamma-matrices-Minkowski-Euclidean}
  \mathrm{i}\,\alpha_i^{(M)}=\alpha_i^{(E)}\, ,\quad \mathrm{i}\,\gamma_i^{(M)}=\gamma_i^{(E)}\, ,\qquad
\beta^{(M)}=\beta^{(E)}\, ,\quad \gamma_5^{(M)}=: -\mathrm{i} \gamma_2^{(M)} =\gamma_5^{(E)}\, ,
\end{align}
for $i=1,2$. The matrices $(\gamma_i^{(E)})^T=:\xi_i$ and $(\gamma_5^{(E)})^T=:\xi_5$ act on the flavor index. Explicitly,
\begin{align}
\gamma^{(E)}_1&=\mathrm{i}\gamma_1=\sigma_2\, ,\qquad
\gamma^{(E)}_2=\mathrm{i}\gamma_2=\mathrm{i}\cdot\mathrm{i}\gamma_5=-\gamma_5=-\sigma_3\, ,\nonumber\\
\xi_1&=-\sigma_2\, ,\qquad \xi_2=-\xi_5\, ,\qquad \xi_5=\sigma_3\, .
\label{eq:2+1D-explicitform-Euclidean-gamma}
\end{align}

After performing a Fourier transformation in the $\tau$ and $x$ directions ($\partial_0\to\mathrm{i}p_0$, $\nabla_1\to\mathrm{i}\sin p_1$, $\Delta_1\to\cos p_1-1$), the action becomes
\begin{align}
 S_E&=\int\mathrm dp^0\sum_{p_1}\sum_{R_y}\overline\Psi(p,R_y)\big[\slashed{D}^p(p)+\slashed{D}^y(R_y)\big]\Psi(p,R_y)\, ,
\end{align}
where we have defined the Dirac operators as follows,
\begin{align}
\label{eq:2+1D-Diracop-tx}
\slashed{D}^p(p)&:=\mathrm{i}\gamma_0p_0+\mathrm{i}\gamma_1\sin(p_1)-\xi_1\big(1-\cos(p_1)\big)\, ,\\
\label{eq:2+1D-Diracop-y}
\slashed{D}^y(R_y)&:=-\gamma_5\nabla_2-\xi_5\Delta_2+m_1\xi_5\,\theta(R_y)\, .
\end{align}
Since $\gamma_\mu$ and $\xi_\mu$ are Hermitian, the $\gamma_\mu$ mutually anticommute, the $\xi_\mu$ mutually anticommute, $\gamma_\mu$ and $\xi_{\mu'}$ commute, and $\nabla_2$ is anti-Hermitian, the cross terms cancel and
\begin{align}
\label{eq:2+1D-DdaggerD-decomposition}
\big(\slashed{D}^p+\slashed{D}^y\big)^\dagger\big(\slashed{D}^p+\slashed{D}^y\big)
=\slashed{D}^{p\dagger}\slashed{D}^p+\slashed{D}^{y\dagger}\slashed{D}^y\, ,\qquad
\slashed{D}^{p\dagger}\slashed{D}^p=p_0^2+2\big(1-\cos(p_1)\big)\, .
\end{align}
Both terms are positive semi-definite, and the first one vanishes only at $p=0$.
The zero modes therefore satisfy $p=0$ and
\begin{align}
\big(\gamma_5\nabla_2+\xi_5\Delta_2-m_1\xi_5\,\theta(R_y)\big)\Psi(R_y)=-\slashed{D}^y(R_y)\,\Psi(R_y)=0\, .
\label{eq:2+1D-EOM-to-obtain-edgemodes}
\end{align}
Using Eqs.~\eqref{eq:2+1D-derivative} and~\eqref{eq:2+1D-second-derivative}, the EOM~\eqref{eq:2+1D-EOM-to-obtain-edgemodes} reads
\begin{align}
\frac12\Big\{\big(\gamma_5+\xi_5\big)\Psi(R_y+1)-\big(\gamma_5-\xi_5\big)\Psi(R_y-1)\Big\}-\big(\xi_5+m_1\xi_5\theta(R_y)\big)\Psi(R_y)=0\, .
\label{eq:2+1D-v2-EOM}
\end{align}
The matrices $\gamma_5$ and $\xi_5$ act on the spinor and flavor indices, respectively, and commute. We can therefore decompose $\Psi$ into simultaneous eigenstates with eigenvalues $(\gamma_5,\xi_5)\in\{\pm1\}\times\{\pm1\}$. 
\begin{align}
\gamma_5\Psi_{\eta\zeta}=\eta\,\Psi_{\eta\zeta}\, ,\qquad \xi_5\Psi_{\eta\zeta}=\zeta\,\Psi_{\eta\zeta}\, ,\qquad (\eta,\zeta)=(\pm,\pm)\, .% TO: eta, zeta clash with the staggered phase eta_i and sign function zeta_i; use e.g. (s,t)
\end{align}
Since $\gamma_5=\sigma_3$ acts as $\Psi\mapsto\sigma_3\Psi$ and $\xi_5=\sigma_3$ acts as $\Psi\mapsto\Psi\sigma_3^T$, Eq.~\eqref{eq:Matrix-Fermion-2+1D} gives the identification
\begin{align}
\Psi_{++}=\psi_{1+}\, ,\qquad \Psi_{+-}=\psi_{2+}\, ,\qquad \Psi_{-+}=\psi_{1-}\, ,\qquad \Psi_{--}=\psi_{2-}\, .
\label{eq:identification}
\end{align}
In each sector, $\frac{1}{2}(\gamma_5+\xi_5)=\frac{1}{2}(\eta+\zeta)$ and $\frac{1}{2}(\gamma_5-\xi_5)=\frac{1}{2}(\eta-\zeta)$ are $\pm1$ or $0$. From Eq.~\eqref{eq:2+1D-v2-EOM} we obtain
\begin{align}
\psi_{1+}(R_y+1)-\big(1+m_1\theta(R_y)\big)\psi_{1+}(R_y)&=0\, ,\label{eq:Psi++eom}\\
-\psi_{2+}(R_y-1)-\big(-1-m_1\theta(R_y)\big)\psi_{2+}(R_y)&=0\, ,\label{eq:Psi+-eom}\\
\psi_{1-}(R_y-1)-\big(1+m_1\theta(R_y)\big)\psi_{1-}(R_y)&=0\, ,\label{eq:Psi-+eom}\\
-\psi_{2-}(R_y+1)-\big(-1-m_1\theta(R_y)\big)\psi_{2-}(R_y)&=0\, .\label{eq:Psi--eom}
\end{align}
Equations~\eqref{eq:Psi++eom} and~\eqref{eq:Psi--eom} are the same recursion,
$\psi(R_y+1)=(1+m_1\theta(R_y))\psi(R_y)$. Equations~\eqref{eq:Psi+-eom} and~\eqref{eq:Psi-+eom} are the same recursion,
$\psi(R_y-1)=(1+m_1\theta(R_y))\psi(R_y)$. This form also applies at $m_1=1$.

As a result, if we take the mass parameter $m_1$ to be $0 < m_1 < 2 $, so that $1+m_1>1$ and $|1-m_1|<1$,
we obtain solutions of the zero-mode recurrences localized near $R_y = \frac{N_y}{2}$ in the $\psi_{1+}$ and $\psi_{2-}$ sectors and near $R_y=0$ in the $\psi_{2+}$ and $\psi_{1-}$ sectors, in the isolated-wall limit.
For a finite periodic lattice, these localized solutions need not have exactly zero energy because the wall and anti-wall modes can mix. For example, a nonzero periodic solution of $\psi(R_y+1)=(1+m_1\theta(R_y))\psi(R_y)$ requires $(1-m_1^2)^{N_y/2}=1$, which fails for generic $0<m_1<2$. The deviation decays exponentially in $L_y$ and vanishes in the continuum limit, in which $L_y \to \infty$ in lattice units, so that the edge modes are massless there. The exact conservation of $Q_0$ and $Q_x$ does not depend on this zero-mode condition.

\subsubsection{Onsager ladder from $2+1$~D to $1+1$~D}
\label{subsubsec:2+1Dto1+1D-OnsagerLadder}
Let us now discuss the action of the remnant Onsager charges $Q_0$ and $Q_x$ on the edge modes $\psi_{1+}$ and $\psi_{2-}$ localized at the domain wall $R_y = \frac{N_y}{2}$.
In the continuum limit, the remnant Onsager charge $Q_x$ acts on the edge modes $\psi_{1+}$ and $\psi_{2-}$ as
\begin{align}
  [Q_x, \psi_{1+}] &= - \psi_{1+} \, , \notag \\
  [Q_x, \psi_{2-}] &= \psi_{2-} \, ,
\end{align}
as follows from Eq.~\eqref{eq:2+1D-action-Onsager-charges-continuumlimit}.
Therefore, the remnant Onsager charge $Q_x$ generates the axial $\mathrm{U}(1)_A$ symmetry on the wall, while $Q_0$ generates the vector $\mathrm{U}(1)_V$ symmetry.
We emphasize that this chiral symmetry is emanant rather than emergent~\cite{Cheng:2022sgb,Seiberg:2023cdc}.
In the conventional domain-wall fermion~\cite{Kaplan:1992bt,Shamir:1993zy}, the chiral symmetry is not generated by any exact symmetry of the lattice system at a finite extent $L_s$ of the extra dimension, and is recovered only for $L_s \to \infty$ as the Ginsparg--Wilson symmetry~\cite{Ginsparg:1981bj,Luscher:1998pqa,Neuberger:1998wv}.
In contrast, the generator $Q_x$ here is defined on the whole $2+1$~D lattice and commutes exactly with the Hamiltonian~\eqref{eq:2+1D-DW-Hamiltonian} including the domain walls, without taking the limit $L_y \to \infty$.
Furthermore, imposing simultaneously the symmetries generated by $Q_0$ and $Q_x$ prohibits any bilinear mass term on a single wall, i.e.\ for $L_y \to \infty$, which reflects the chiral anomaly between $\mathrm{U}(1)_V$ and $\mathrm{U}(1)_A$, as in the $1+1$~D staggered fermion~\cite{Chatterjee:2024gje,Misumi:2026ckr,Lew-Smith:2026jqb}.

This provides the first example of the Onsager ladder introduced in Sec.~\ref{subsec:new-conserved-charges-and-onsager-algebra-in-d+1D-systems}. The remnant charges $Q_0$ and $Q_x$ act as the charges $Q_0$ and $Q_1$ of the $1+1$~D staggered fermion system, which generate $\mathrm{\textbf{Ons}}\, 1$ on the lattice and become the generators of $\mathrm{U}(1)_V$ and $\mathrm{U}(1)_A$ with the chiral anomaly in the continuum limit~\cite{Chatterjee:2024gje}.

\subsubsection{Order of the anomaly on the domain wall}
\label{subsubsec:2+1D-edge-anomaly-order}
The Onsager ladder reproduces not only the anomaly on the wall but also its order.
For the $1+1$~D staggered fermion, the anomaly of the Onsager symmetry generated by $Q_0$ and $Q_1$ is of order two, whereas it becomes of infinite order, as the chiral anomaly in the continuum, once a lattice CPT symmetry is imposed in addition~\cite{Lew-Smith:2026jqb}.
Indeed, for two copies $\chi_I = \frac{1}{2}(a_I + \mathrm{i} b_I)$ ($I = 1, 2$) of the chain with $Q_0 := Q_0^{(1)} + Q_0^{(2)}$ and $Q_1 := Q_1^{(1)} + Q_1^{(2)}$, the coupling
\begin{align}
  \label{eq:2+1D-edge-two-copy-mass}
  V &:= \frac{\mathrm{i} g}{2} \sum_{x} \Big( a_1(x)\, a_2(x) + b_1(x)\, b_2(x) \Big)
  = g \sum_{x} \Big( \chi_+^\dagger(x) \chi_+(x) - \chi_-^\dagger(x) \chi_-(x) \Big) \, ,
\end{align}
with $\chi_\pm := \frac{1}{\sqrt{2}} \big( \chi_1 \pm \mathrm{i} \chi_2 \big)$, commutes with $Q_0$, $Q_1$ and the Hamiltonian, and gives a unique gapped ground state for $\vert g \vert > \max_k \vert \varepsilon(k) \vert$, where $\varepsilon(k)$ is the single-particle energy of one chain.
It is a chemical potential of opposite signs for $\chi_\pm$, not a Dirac mass, and does not gap the theory in the continuum limit.
It is odd under the lattice CPT symmetry, and $Q_0$, $Q_1$ and the lattice CPT symmetry together forbid any mass term for any number of copies~\cite{Lew-Smith:2026jqb}.

On the wall, the edge modes $\psi_{1+}$ and $\psi_{2-}$ consist of the fermions $\chi$ on the rows with even $y$, as seen from Eq.~\eqref{eq:Matrix-Fermion-2+1D}, and $\zeta_x(\boldsymbol{r}) = (-1)^y = 1$ there, so that $Q_0$ and $Q_x$ act on each such row as $Q_0$ and $Q_1$ of the $1+1$~D staggered fermion~\cite{Chatterjee:2024gje}.
The kink mass~\eqref{eq:2+1D-kinkmass} commutes with $\mathrm{C}$, $\mathrm{R}_x$ and $\mathrm{T}$ (Table~\ref{table:mass-symmetry-2+1D}), and $\theta(R_y)$ does not depend on $x$, so that they are exact symmetries of the Hamiltonian~\eqref{eq:2+1D-DW-Hamiltonian}.
On the rows with even $y$, their product acts as
\begin{align}
  \label{eq:2+1D-edge-CRT}
  \Pi := \mathrm{C}\, \mathrm{R}_x\, \mathrm{T} : \ a(x) \to a(-x) \, , \quad b(x) \to b(-x) \, , \quad \mathrm{i} \to -\mathrm{i} \, ,
\end{align}
which differs from the lattice CPT symmetry of Ref.~\cite{Lew-Smith:2026jqb} only by the translation by one site, and hence acts on $Q_0$ and $Q_x$ in the same way.
The anomaly on the wall is therefore expected to be of order two with $Q_0$ and $Q_x$ alone, and of infinite order with $\Pi$ in addition.
The order-two statement is tested directly by the two-copy deformation below, while the infinite-order statement with $\Pi$ uses its correspondence with the lattice CPT symmetry of the $1+1$~D system~\cite{Lew-Smith:2026jqb}.

\begin{figure}[tbp]
  \centering
  \begin{tikzpicture}[
      x=1.1cm, y=1cm,
      even/.style={circle, fill=black, draw=black, inner sep=0pt, minimum size=6pt},
      odd/.style={circle, fill=white, draw=black, inner sep=0pt, minimum size=6pt},
      gone/.style={circle, draw=black, dashed, inner sep=0pt, minimum size=9pt},
      strong/.style={line width=2.2pt},
      weak/.style={line width=0.5pt},
      lab/.style={font=\scriptsize}
    ]
    %%%%% (a) before
    \begin{scope}[shift={(0,2.1)}]
      \node[anchor=west] at (-1.6,0.75) {(a)};
      \draw[gray, dashed] (3.5,-0.15) -- (3.5,0.85);
      \node[lab, gray] at (1.5,0.7) {$\theta = +1$};
      \node[lab, gray] at (5.5,0.7) {$\theta = -1$};
      \draw[strong] (0,0) -- (1,0); \draw[weak] (1,0) -- (2,0);
      \draw[strong] (2,0) -- (3,0); \draw[weak] (3,0) -- (4,0);
      \draw[weak] (4,0) -- (5,0); \draw[strong] (5,0) -- (6,0);
      \draw[weak] (6,0) -- (7,0); \draw[strong] (7,0) -- (8,0);
      \draw[weak] (-0.6,0) -- (0,0); \draw[weak] (8,0) -- (8.6,0);
      \node at (-0.9,0) {$\cdots$}; \node at (8.9,0) {$\cdots$};
      \foreach \xx in {0,2,4,6,8} { \node[even] at (\xx,0) {}; }
      \foreach \xx in {1,3,5,7} { \node[odd] at (\xx,0) {}; }
      \draw[red, thick] (4,0) circle (0.2);
      \node[lab] at (2.5,-0.35) {$1 + m_1$}; \node[lab] at (3.5,-0.35) {$1$};
      \node[lab] at (4.5,-0.35) {$1 - m_1$}; \node[lab] at (5.5,-0.35) {$1$};
    \end{scope}
    %%%%% (b) after
    \begin{scope}[shift={(0,0)}]
      \node[anchor=west] at (-1.6,0.65) {(b)};
      \draw[gray, dashed] (3.5,-0.15) -- (3.5,0.55);
      \draw[strong] (0,0) -- (1,0); \draw[weak] (1,0) -- (2,0);
      \draw[strong] (2,0) -- (3,0);
      \draw[strong] (5,0) -- (6,0);
      \draw[weak] (6,0) -- (7,0); \draw[strong] (7,0) -- (8,0);
      \draw[weak] (-0.6,0) -- (0,0); \draw[weak] (8,0) -- (8.6,0);
      \node at (-0.9,0) {$\cdots$}; \node at (8.9,0) {$\cdots$};
      \foreach \xx in {0,2,6,8} { \node[even] at (\xx,0) {}; }
      \foreach \xx in {1,3,5,7} { \node[odd] at (\xx,0) {}; }
      \node[gone] at (4,0) {};
      \node[lab] at (2.5,-0.35) {$1 + m_1$}; \node[lab] at (5.5,-0.35) {$1$};
      \foreach \xx/\yy in {0/$N_y-4$, 2/$N_y-2$, 4/$N_y$, 6/$N_y+2$, 8/$N_y+4$} {
        \node[lab] at (\xx,-0.75) {\yy};
      }
    \end{scope}
  \end{tikzpicture}
  \caption{The chain along $y$ near the wall $N_y - 1 < y < N_y$ (vertical dashed line), (a) before and (b) after adding $V_{\mathrm{wall}}$ with $\vert g \vert \to \infty$.
  Filled and open circles denote the sites with even and odd $y$, and thick and thin lines denote the strong and weak links, with some of the amplitudes indicated.
  (a) The site $y = N_y$ (red circle) is not paired by any strong link, and the zero mode of the wall takes its largest value there.
  (b) $V_{\mathrm{wall}}$ removes the site $y = N_y$ (dashed circle), so that every remaining site is paired by a strong link and no zero mode remains.
  The anti-wall at $y = L_y - 1$ is treated in the same way with the roles of even and odd $y$ exchanged.}
  \label{fig:2+1D-wall-deformation}
\end{figure}
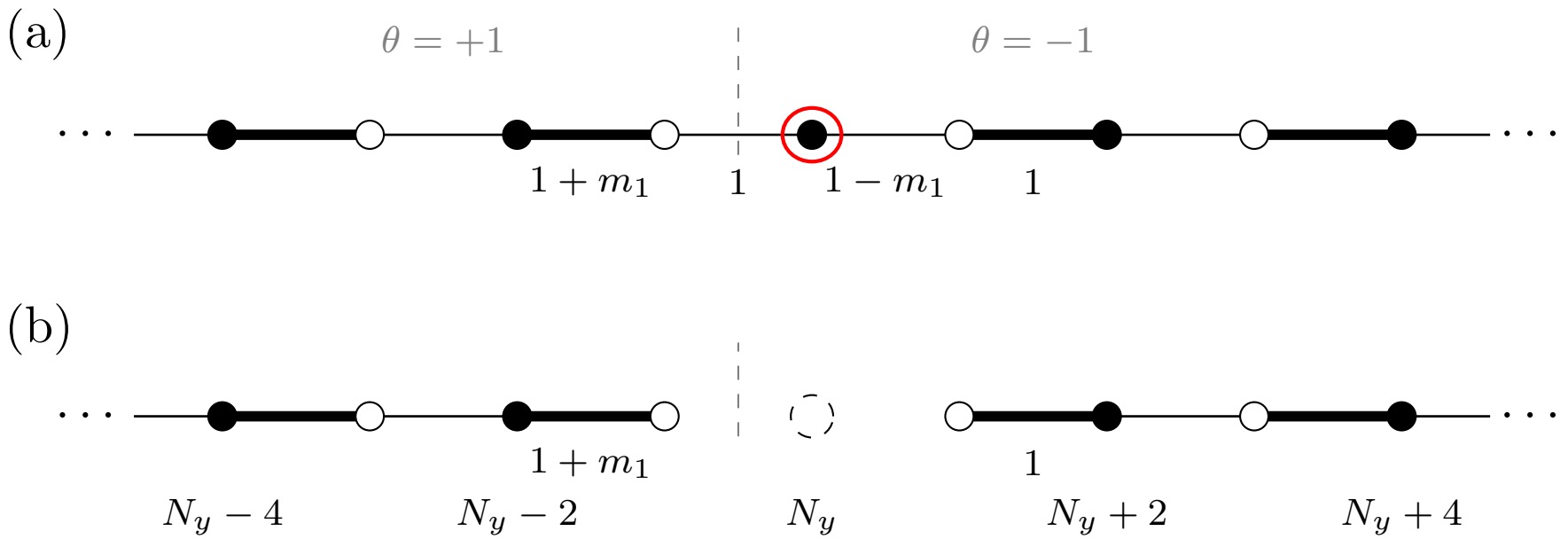

We show that the deformation $V_{\mathrm{wall}}$ defined below commutes with $Q_0$ and $Q_x$ and, for $\vert g \vert$ larger than a constant depending only on $m_1$, gaps out the edge modes of the two copies without leaving zero modes elsewhere.
We outline the proof here and give the details in Appendix~\ref{appendix:gap-wall-deformation}.
The proof holds for any $L_y\geq8$ with $L_y\in4\mathbb{Z}$. We take $L_y\to\infty$ only to isolate a single wall.
In this limit, since the hoppings in the $x$- and $y$-directions anticommute as single-particle operators, the edge modes have the single-particle energies $E = \pm \varepsilon(k)$, while all the other states are gapped.
We add $V$~\eqref{eq:2+1D-edge-two-copy-mass} only on the rows on which the edge modes take their largest values, i.e.\ $y = N_y$, the site with even $y$ in the unit cell $R_y = \frac{N_y}{2}$, for $\psi_{1+}$ and $\psi_{2-}$, and $y = L_y - 1$, the site with odd $y$ in the unit cell $R_y = N_y - 1$ next to $R_y = 0$, for $\psi_{2+}$ and $\psi_{1-}$, whose solutions localized near $R_y = 0$ in Sec.~\ref{subsubsec:derivation-1+1Dedgemodes} take their largest value in this unit cell,
\begin{align}
  \label{eq:2+1D-wall-two-copy-mass}
  V_{\mathrm{wall}} := \frac{\mathrm{i} g}{2} \sum_{x} \sum_{y = N_y,\, L_y - 1} \Big( a_1(x, y)\, a_2(x, y) + b_1(x, y)\, b_2(x, y) \Big) \, .
\end{align}
Since $Q_0$ and $Q_x$ consist of bilinears within each row and act on the two copies in the same way, $V_{\mathrm{wall}}$ commutes with them.
To see that $V_{\mathrm{wall}}$ gaps out the edge modes, note that it acts as $\pm g$ on $\chi_\pm$ on these rows, so that the single-particle Hamiltonian of $\chi_\pm$ is $h \pm g P_{\mathrm{wall}}$, where $h$ is the single-particle Hamiltonian of one copy, $H_{DW} = \sum_{\boldsymbol{r},\boldsymbol{t}} \chi^\dagger(\boldsymbol{r})\, h_{\boldsymbol{r}\boldsymbol{t}}\, \chi(\boldsymbol{t})$, and $P_{\mathrm{wall}}$ is the projector onto the rows $y = N_y, L_y - 1$.
We write $h = h_x + h_y$, where $h_x$ and $h_y$ consist of the hoppings in the $x$- and $y$-directions, the latter including the kink mass. These operators anticommute, and $h_y$ is a set of Su--Schrieffer--Heeger chains~\cite{Su:1979ss} along $y$ with the amplitudes $1 + m_1 \theta(R_y)$ on the links $(2R_y, 2R_y + 1)$, as stated below Eq.~\eqref{eq:2+1D-kinkmass}, and $1$ on the links $(2R_y + 1, 2R_y + 2)$.
The zero mode of $h_y$ at the wall (anti-wall) is supported only on the sites with even (odd) $y$ and takes its largest value at $y = N_y$ ($y = L_y - 1$), the site next to the wall that is not paired by any strong link (Fig.~\ref{fig:2+1D-wall-deformation}(a)).
For $\vert g \vert \to \infty$, the sites on the rows $y = N_y$ and $y = L_y - 1$ acquire the energies $\pm g$ and decouple, so that the edge modes are removed from the low-energy spectrum, which is then given by $h$ restricted to the remaining rows.
Removing these rows cuts each chain into pieces that terminate on strong links, $1 + m_1$ or $1$, at both ends, so that all their sites are paired by strong links (Fig.~\ref{fig:2+1D-wall-deformation}(b)), and the single-particle energies on the remaining rows are bounded from below by $\Delta_0 := \min(m_1, 2 - m_1)$ for $0 < m_1 < 2$.
For sufficiently large $\vert g \vert$ at fixed $m_1\in(0,2)$, the Schur complement gives a correction of order $1/\vert g \vert$ to the effective Hamiltonian near zero energy. The gap remains bounded from below by $\Delta_0/2$, uniformly in $L_x$ and $L_y$, as shown in Appendix~\ref{appendix:gap-wall-deformation}.
If $V$ were instead added on the rows next to them, e.g.\ $y = N_y + 1$, where the zero mode of the wall vanishes, the pieces would terminate on weak links and zero modes would remain at the cut, so that the choice of the rows is essential.

Hence the two copies have a unique gapped ground state. This establishes that the wall anomaly for $Q_0$ and $Q_x$ has order at most two. Together with the nontrivial single-copy anomaly identified from the boundary symmetry and fermion content, this gives the order-two result.
Since this requires $\vert g \vert$ of the lattice scale, $V_{\mathrm{wall}}$ reduces to a chemical potential and does not gap the edge modes in the continuum limit, and since $V_{\mathrm{wall}}$ is odd under $\Pi$, this deformation is forbidden once $\Pi$ is imposed.

The wall theory is not simply a staggered fermion system defined on a single row, since its localized modes extend over several rows. Nevertheless, the remnant charges $Q_0$ and $Q_x$ are exactly conserved by the full $2+1$~D Hamiltonian at finite lattice size. The local deformation~\eqref{eq:2+1D-wall-two-copy-mass} preserves these charges and gives a unique gapped ground state for two copies of the full system, as shown in Appendix~\ref{appendix:gap-wall-deformation}. The order-two gapping structure is thus realized directly on the higher-dimensional lattice without truncation to an effective boundary theory.

%%%%%%%%%%%%%%%%%%%%%%%%%%%%%%%%%%%%%%%%%%%%%%%%%%%%%%%%%%%%%%%%%%%%%%%%%%%%%%%%%%%%%%%%%%%
%%%%%%%%%%%%%%%%%%%%%%%%%%%%%%%%%%%%%%%%%%%%%%%%%%%%%%%%%%%%%%%%%%%%%%%%%%%%%%%%%%%%%%%%%%%
%%%%%%%%%%%%%%%%%%%%%%%%%%%%%%%%%%%%%%%%%%%%%%%%%%%%%%%%%%%%%%%%%%%%%%%%%%%%%%%%%%%%%%%%%%%
%%%%%%%%%%%%%%%%%%%%%%%%%%%%%%%%%%%%%%%%%%%%%%%%%%%%%%%%%%%%%%%%%%%%%%%%%%%%%%%%%%%%%%%%%%%
\subsection{Consistency with the parity anomaly}
\label{sec:Consistency-with-parity-anomaly}
The bilinear mass classification in Table~\ref{table:mass-symmetry-2+1D} provides a lattice diagnostic for 't~Hooft anomalies~\cite{Lieb:1961fr,Affleck:1986pq,Oshikawa2000TopologicalAT,Hastings:2003zx,Chang:2018iay,Wen:2018zux,Thorngren:2019iar}. An anomaly obstructs a symmetric, trivially gapped phase. The absence of a symmetric bilinear mass is consistent with an anomaly but does not, by itself, prove one.
The same diagnosis is applied in the other dimensions below.
We use it to examine whether anomalies of the two-flavor Dirac fermion obtained in the continuum limit are emergent, i.e.\ appear only in the continuum limit, or emanant, i.e.\ arise from symmetries already present on the lattice~\cite{Cheng:2022sgb,Seiberg:2023cdc}.

We first recall the anomalies of the discrete symmetries of the two-flavor Dirac fermion.
Some of the spacetime symmetries are anomalous by themselves.
An antiunitary symmetry squaring to $(-1)^F$ and, via the CRT theorem, a reflection squaring to $1$ can have a gravitational anomaly $\nu \in \mathbb{Z}_{16}$, whereas an antiunitary symmetry squaring to $1$ has none~\cite{Seiberg:2016rsg,Cordova:2017kue}.
The anomaly $\nu$ is detected by coupling the theory to a background for the reflection, i.e.\ by placing it on non-orientable spacetimes, but it obstructs a symmetric trivially gapped phase also on the spatial torus.
For the two-flavor Dirac fermion, $\nu=\pm4$ for $\mathcal{C}\mathcal{T}$ and $\mathcal{R}_i$. These symmetries therefore forbid a symmetric continuum bilinear mass by themselves.
Indeed, no bilinear mass term in Table~\ref{table:mass-symmetry-2+1D} commutes with $\mathcal{R}_x$ or $\mathcal{R}_y$.
On the other hand, $\mathcal{T}$, $\mathrm{T}$ and $\mathrm{R}_i$ have no such gravitational anomaly.
$\delta H^{(1)}_x$ commutes with $\mathcal{T}$,\footnote{
Although $\mathcal{T}^2 = (-1)^F$, the existence of this $\mathcal{T}$-invariant mass term shows $\nu = 0$.
Equivalently, in the presence of the flavor $\mathrm{SU}(2)$ symmetry, $\mathcal{T}$ may be replaced by $\mathcal{T}' = \mathcal{T} g$ with a $\pi$ rotation $g \in \mathrm{SU}(2)$, which satisfies $\mathcal{T}'^2 = 1$.}
and $\delta H^{(0)}$ commutes with $\mathrm{T}$, $\mathrm{R}_x$ and $\mathrm{R}_y$.

The flavor $\mathrm{SU}(2)$ symmetry generated by Onsager charges in the continuum limit, as shown in Eq.~\eqref{eq:2+1D-action-Onsager-charges-continuumlimit}, also has an anomaly.
Indeed, the two-flavor Dirac fermion in $2+1$~D has the parity anomaly, i.e.\ a mixed 't~Hooft anomaly of order two between the flavor $\mathrm{SU}(2)$ symmetry and any spacetime reflection~\cite{Redlich:1983dv,Redlich:1983kn,Seiberg:2016rsg,Pace:2025rfu}.
The order is two whether time reversal squares to $1$, as for $\mathrm{T}$, or to $(-1)^F$, as for $\mathcal{T}$. The anomaly is detected on orientable spacetimes. The two-flavor Dirac fermion is the boundary of a four-dimensional $\mathrm{SU}(2)$ $\theta$ term at $\theta=\pi$. Reflection symmetry permits only $\theta=0$ or $\pi$, and $N$ copies give $\theta=N\pi$~\cite{Witten:2015aba,Seiberg:2016rsg,Witten:2016cio,Pace:2025rfu}.
Every Dirac mass therefore breaks at least one of these symmetries. The flavor-singlet Dirac mass $\Psi^\dagger (\beta \otimes \mathbbm{1}) \Psi$ is odd under spacetime reflections. The flavor non-singlet masses $\Psi^\dagger (\beta \otimes \sigma_a) \Psi$ ($a=1,2,3$) can be invariant under a reflection combined with a flavor rotation, but break flavor $\mathrm{SU}(2)$.
In conventional condensed-matter realizations, the parity anomaly has been regarded as an emergent 't~Hooft anomaly, since the flavor $\mathrm{SU}(2)$ symmetry is absent on the lattice and appears only in the infrared~\cite{Pace:2025rfu}.
Recent studies have shown that this symmetry and its anomaly are instead emanant, because they arise from Onsager charges that are exactly conserved on the lattice and generate the Onsager algebra rather than $\mathfrak{su}(2)$~\cite{Pace:2025rfu,Misumi:2026ckr}.

The same holds for the $2+1$~D staggered fermion.
Table~\ref{table:mass-symmetry-2+1D} shows that no classified bilinear mass commutes with $Q_0$, $Q_x$, $Q_y$ and any of the spacetime reflections $\mathrm{T}$, $\mathcal{T}$, $\mathrm{R}_i$ and $\mathcal{R}_i$ simultaneously.
Indeed, the only mass term commuting with all the Onsager charges,% TO: sentence started with lowercase
 $\delta H^{(2)}_{\mathrm{sym}}$, is odd under all of them, while the other mass terms break $Q_x$ or $Q_y$.
This is consistent with the parity anomaly being realized already by the exact symmetries on the lattice, as proven for the honeycomb lattice system in Ref.~\cite{Pace:2025rfu}.

For $\mathrm{R}_i$, imposing $Q_0$ together with the flavor $\mathrm{SU}(2)$ symmetry leads to a stronger anomaly.
In the continuum limit, the shift $S_j$ acts as a flavor rotation multiplied by the phase $\mathrm{i}$, i.e.\ as an element of $\mathrm{U}(1)_V \times \mathrm{SU}(2)$, where $\mathrm{U}(1)_V$ is generated by $Q_0$.
Hence, in the presence of both $Q_0$ and the flavor $\mathrm{SU}(2)$, $\mathrm{R}_i = \mathcal{R}_i S_j^{-1}$ ($j \neq i$) and $\mathcal{R}_i$ generate the same symmetry group, which therefore carries $\nu = \pm 4$ and forbids any mass term even for two copies.
Both conditions are necessary. The mass $\delta H^{(0)}$ commutes with $Q_0$, $\mathrm{R}_x$ and $\mathrm{R}_y$, but breaks $Q_x$ and $Q_y$.
The $\nu=\pm4$ gravitational anomaly here and the order-two $\mathrm{SU}(2)$ parity anomaly discussed above refer to different sets of symmetries. In particular, the gapping terms for two copies considered below do not preserve all the listed charges and reflections simultaneously.

To show that the order is two on the lattice, consider two copies of the staggered fermion, $\chi_f(\boldsymbol{r}) = \frac{1}{2}\big(a_f(\boldsymbol{r}) + \mathrm{i}\, b_f(\boldsymbol{r})\big)$ with $f = 1, 2$, and the corresponding two-flavor Dirac fermions $\Psi_1(\boldsymbol{R})$ and $\Psi_2(\boldsymbol{R})$ defined as in Eq.~\eqref{eq:Matrix-Fermion-2+1D}.
On the two copies, the Onsager charges are defined as the sums of those of each copy,
\begin{align}
  \label{eq:2+1D-two-copy-Onsager-charges}
  Q_0 &:= Q_0^{(1)} + Q_0^{(2)} \, , \qquad
  Q_0^{(f)} := \frac{\mathrm{i}}{2} \sum_{\boldsymbol{r}} a_f(\boldsymbol{r})\, b_f(\boldsymbol{r}) \, , \notag \\
  Q_i &:= Q_i^{(1)} + Q_i^{(2)} \, , \qquad
  Q_i^{(f)} := \frac{\mathrm{i}}{2} \sum_{\boldsymbol{r}} \zeta_i(\boldsymbol{r})\, a_f(\boldsymbol{r})\, b_f(\boldsymbol{r}+\hat{i}) \qquad (i = x, y) \, ,
\end{align}
and the spacetime symmetries act on each copy as in Sec.~\ref{subsec:2+1D-discrete-symmetries}.
Without $Q_0$, the two copies are gapped by the flavor-singlet Majorana mass
\begin{align}
  \label{eq:2+1D-doubled-pairing-mass}
  \delta H_{\mathrm{M}} &:= \frac{\mathrm{i}}{2} \sum_{\boldsymbol{r}} \epsilon(\boldsymbol{r}) \big[ a_1(\boldsymbol{r})\, a_2(\boldsymbol{r}) - b_1(\boldsymbol{r})\, b_2(\boldsymbol{r}) \big] \notag \\
  &= \mathrm{i} \sum_{\boldsymbol{r}} \epsilon(\boldsymbol{r}) \big[ \chi_1(\boldsymbol{r}) \chi_2(\boldsymbol{r}) + \chi_1^\dagger(\boldsymbol{r}) \chi_2^\dagger(\boldsymbol{r}) \big] \notag \\
  &= \sum_{\boldsymbol{R}} \Big( \mathrm{i}\, \tr \big[ \Psi_1(\boldsymbol{R}) (\alpha_1 \beta) \Psi_2^T(\boldsymbol{R}) (\beta \alpha_1) \big] + \mathrm{h.c.} \Big) \, .
\end{align}
It commutes with $Q_x$, $Q_y$, $G_{xy}$, $\mathcal{T}$, $\mathrm{R}_x$ and $\mathrm{R}_y$, while it does not commute with $Q_0$ and is odd under $\mathrm{T} = \mathcal{T} S_y^{-1}$, since it is odd under $S_y$.
The breaking of $\mathrm{U}(1)_V$ is unavoidable for a mass term invariant under $\mathrm{R}_i$ and the flavor $\mathrm{SU}(2)$, since these symmetries carry $\nu = \pm 4$ in the presence of $Q_0$.

A mass term preserving $Q_0$ and $\mathrm{T}$ requires modifying $Q_x$ and $Q_y$, since no bilinear mass term of the two copies% TO: sentence started with lowercase; alternatively swap the two sentences
 commutes with $Q_x$, $Q_y$ in Eq.~\eqref{eq:2+1D-two-copy-Onsager-charges} and $\mathrm{T}$.\footnote{
Write a bilinear term as $\frac{\mathrm{i}}{4} \gamma^T h \gamma$ with $\gamma = (a, b)$ and a real antisymmetric matrix $h$ whose $ab$ block is $M_{ab}$, and $Q_i = \frac{\mathrm{i}}{2} a^T \mathsf{S}_i b$, where the orthogonal matrix $\mathsf{S}_i$ shifts the site by $\hat{i}$ with the sign $\zeta_i$.
The commutation with $Q_x$ and $Q_y$ requires that $N := M_{ab} \mathsf{S}_x^T$ and $N W$ with $W := \mathsf{S}_x \mathsf{S}_y^T$ be symmetric, i.e.\ $N W = W^{-1} N$.
For a term periodic in the unit cells, $N$ commutes with $W^2$, which is the translation by $2(\hat{x} - \hat{y})$ up to a sign, so that $(W^4 - 1) N = 0$.
Since $W^4$ is a nontrivial translation, $N = 0$ for a finite-range term on a sufficiently large lattice, i.e.\ $M_{ab} = 0$. Here locality requires that the range remain bounded as the lattice size increases.
On the other hand, in the continuum limit any two-copy mass term invariant under $Q_x$, $Q_y$ and $\mathrm{T}$ is purely of the form $ab$, while the lattice fields $a$ and $b$ reduce to those of the continuum.
Hence no such mass term exists on the lattice.}
We therefore replace $Q_i$ by $\tilde{Q}_i := (Q_i + Q_{-i})/2$, where
\begin{align}
  \label{eq:2+1D-two-copy-Q-minus}
  Q_{-i} := Q_{-i}^{(1)} + Q_{-i}^{(2)} \, , \qquad
  Q_{-i}^{(f)} := \frac{\mathrm{i}}{2} \sum_{\boldsymbol{r}} \zeta_i(\boldsymbol{r})\, a_f(\boldsymbol{r})\, b_f(\boldsymbol{r}-\hat{i}) \, ,
\end{align}
is obtained by replacing $\hat{i}$ with $-\hat{i}$ in $Q_i$.
Since $Q_{-i}$ and $Q_i$ act identically on the low-energy modes, $\tilde{Q}_i$ generate the same flavor $\mathrm{SU}(2)$ symmetry in the continuum limit, and they commute with $Q_0$.
The Dirac mass
\begin{align}
  \label{eq:2+1D-doubled-Dirac-mass}
  \delta H_{\mathrm{D}} &:= \frac{\mathrm{i}}{8} \sum_{\boldsymbol{r}} (-1)^{x} \sum_{s = \pm 1} \Big\{ \big[ a_1(\boldsymbol{r}')\, b_2(\boldsymbol{r}) - a_1(\boldsymbol{r})\, b_2(\boldsymbol{r}') \big] \notag \\
  &\qquad\qquad\qquad\qquad\qquad\quad - \big[ a_2(\boldsymbol{r}')\, b_1(\boldsymbol{r}) - a_2(\boldsymbol{r})\, b_1(\boldsymbol{r}') \big] \Big\} \notag \\
  &= - \frac{1}{4} \sum_{\boldsymbol{r}} (-1)^{x} \sum_{s = \pm 1} \Big[ \chi_1^\dagger(\boldsymbol{r}) \chi_2(\boldsymbol{r}') - \chi_2^\dagger(\boldsymbol{r}) \chi_1(\boldsymbol{r}') + \mathrm{h.c.} \Big] \notag \\
  &= \sum_{\boldsymbol{R}} \bigg( -\mathrm{i}\, \Psi_1^\dagger(\boldsymbol{R}) \Big[
    (\beta\otimes\mathbbm{1})\Big(1+\frac{1}{2}\Delta_1\Big)\Big(1+\frac{1}{2}\Delta_2\Big)
    - \frac{\mathrm{i}}{2}(\alpha_1\otimes\sigma_2)\Big(1+\frac{1}{2}\Delta_2\Big)\nabla_1 \notag \\
  &\qquad\qquad
    - \frac{\mathrm{i}}{2}(\alpha_2\otimes\sigma_3)\Big(1+\frac{1}{2}\Delta_1\Big)\nabla_2
    + \frac{1}{4}(\mathbbm{1}\otimes\sigma_1)\nabla_1\nabla_2 \Big] \Psi_2(\boldsymbol{R}) + \mathrm{h.c.} \bigg) \, , \\
  \label{eq:2+1D-doubled-Dirac-mass-rotated}
  U \delta H_{\mathrm{D}} U^{-1} &= \frac{\mathrm{i}}{8} \sum_{\boldsymbol{r}} (-1)^{x} \sum_{s = \pm 1} \Big\{ \big[ a_1(\boldsymbol{r}')\, a_2(\boldsymbol{r}) - a_1(\boldsymbol{r})\, a_2(\boldsymbol{r}') \big] \notag \\
  &\qquad\qquad\qquad\qquad\qquad\quad + \big[ b_1(\boldsymbol{r}')\, b_2(\boldsymbol{r}) - b_1(\boldsymbol{r})\, b_2(\boldsymbol{r}') \big] \Big\} \, ,
\end{align}
with $\boldsymbol{r}' := \boldsymbol{r} + \hat{x} + s\hat{y}$, is obtained by multiplying the hopping amplitudes of $\delta H^{(2)}_{\mathrm{sym}}$ by $\sigma_2$ on the copy index.
It reduces to $-\mathrm{i}\, \Psi_1^\dagger (\beta \otimes \mathbbm{1}) \Psi_2 + \mathrm{h.c.}$ up to the derivative terms, which vanish in the continuum limit, and commutes on the lattice with $\tilde{Q}_i$, $Q_0$, $\mathrm{T}$ and $\mathcal{T}$.
In Eq.~\eqref{eq:2+1D-doubled-Dirac-mass-rotated}, $U := e^{-\mathrm{i}\pi Q_0^{(2)}/2}$ maps $\chi_2 \to \mathrm{i}\chi_2$, and $\delta H_{\mathrm{D}}$ takes the form $aa + bb$ with equal coefficients, as required by $Q_0$.
This $U$ maps $\hat{Q}_i := Q_i^{(1)} + Q_{-i}^{(2)}$, with which $\delta H_{\mathrm{D}}$ also commutes, to $Q_i$, and $\mathrm{T}$ to $\mathrm{T}(-1)^{F_2}$, where $(-1)^{F_2}$ is the fermion parity of the second copy, consistently with the absence of a mass term invariant under $Q_x$, $Q_y$ and $\mathrm{T}$.
Being a Dirac mass, $\delta H_{\mathrm{D}}$ is odd under $\mathrm{R}_x$ and $\mathrm{R}_y$, in accordance with $\nu = \pm 4$ of $\mathrm{R}_i$ in the presence of $Q_0$ and the flavor $\mathrm{SU}(2)$.

%%%%%%%%%%%%%%%%%%%%%%%%%%%%%%%%%%%%%%%%%%%%%%%%%%%
\begin{table}[htbp]
    \begin{center}
    \begin{tabular}{|c||c|c|c|c|c||c|c|c|c||c|c|c|}\hline
     & $Q_0$ & $Q_x, Q_y$ & $G_{xy}$ & $\tilde{Q}_i$ & $\hat{Q}_i$ & $\mathrm{T}$ & $\mathrm{C}$ & $\mathrm{R}_x, \mathrm{R}_y$ & $S_x, S_y$ & $\mathcal{T}$ & $\mathcal{C}$ & $\mathcal{R}_x, \mathcal{R}_y$ \\ \hline
    $\delta H_{\mathrm{M}}$ & $\times$ & $\circ$  & $\circ$ & $\circ$ & $\times$ & $\times$ & $\circ$ & $\circ$ & $\times$ & $\circ$ & $\times$ & $\times$ \\ \hline
    $\delta H_{\mathrm{D}}$ & $\circ$  & $\times$ & $\circ$ & $\circ$ & $\circ$  & $\circ$ & $\times$ & $\times$ & $\circ$ & $\circ$ & $\times$ & $\times$ \\ \hline
    \end{tabular}
    \caption{Commutation relations between the two-copy mass terms~\eqref{eq:2+1D-doubled-pairing-mass}, \eqref{eq:2+1D-doubled-Dirac-mass} and the symmetries in $2+1$~D, where $Q_0$ and $Q_i$ are given in Eq.~\eqref{eq:2+1D-two-copy-Onsager-charges}, $\tilde{Q}_i := (Q_i + Q_{-i})/2$ with Eq.~\eqref{eq:2+1D-two-copy-Q-minus}, and $\hat{Q}_i := Q_i^{(1)} + Q_{-i}^{(2)}$.
    The symbol $\circ$ denotes commutation and $\times$ denotes noncommutation.}
    \label{table:mass-symmetry-2+1D-two-copy}
    \end{center}
\end{table}
%%%%%%%%%%%%%%%%%%%%%%%%%%%%%%%%%%%%%%%%%%%%%%%%%%%

Table~\ref{table:mass-symmetry-2+1D-two-copy} summarizes the symmetries of the two mass terms.
Both are odd under $\mathcal{R}_x$ and $\mathcal{R}_y$, consistently with $\nu = \pm 4$.
They trivially gap the two copies preserving the flavor $\mathrm{SU}(2)$ together with $\mathcal{T}$ and $\mathrm{R}_i$ ($\delta H_{\mathrm{M}}$), or together with $\mathcal{T}$ and $\mathrm{T}$ ($\delta H_{\mathrm{D}}$), consistently with the mixed anomaly between the flavor $\mathrm{SU}(2)$ symmetry and $\mathcal{T}$, $\mathrm{T}$ or $\mathrm{R}_i$ being of order two.
A mass term of the same type, which preserves $Q_0$ and the twisted charges $\hat{Q}_i$ rather than $Q_i$, was constructed for two copies of the honeycomb lattice system in Ref.~\cite{Pace:2025rfu}.
%%%%%%%%%%%%%%%%%%%%%%%%%%%%%%%%%%%%%%%%%%%%%%
%%%%%%%%%%%%%%%%%%%%%%%%%%%%%%%%%%%%%%%%%%%%%%
% !TEX root = ../../main_v6.tex
\section{From $3+1$~D to $2+1$~D system}
\label{sec:3+1D-staggered-fermion}
In this section, we review and extend the analysis of the $3+1$~D staggered fermion system in Ref.~\cite{Misumi:2026ckr}.
The Hamiltonian~\eqref{eq:staggered-fermion-Hamiltonian-3+1D} is equivalent, up to a gauge transformation, to the tight-binding model of spinless fermions on the cubic lattice with $\pi$ flux through each plaquette studied in Ref.~\cite{Hosur_2010}, whose low-energy theory consists of two flavors of four-component Dirac fermions.
In particular, the bilinear mass terms within a unit cell classified in Sec.~\ref{subsec:3+1D-bilinear-mass} and in Ref.~\cite{Misumi:2026ckr} correspond to the competing orders discussed in Ref.~\cite{Hosur_2010}.
While Ref.~\cite{Hosur_2010} classifies them by time reversal and the chiral (sublattice) symmetry to identify topological phases, we classify them by their commutation relations with the Onsager charges and the discrete symmetries on the lattice, in order to diagnose the 't~Hooft anomalies and their order.
\subsection{$3+1$~D Hamiltonian}
\label{subsec:3+1D-Hamiltonian}
Let us start with the Hamiltonian in $3+1$~D given by Eq.~\eqref{eq:staggered-fermion-Hamiltonian-d+1D} as
\begin{align}
  \label{eq:staggered-fermion-Hamiltonian-3+1D}
  H&= \sum_{\boldsymbol{r}}^{L}\sum_{i=1}^{3} \mathrm{i}\, \eta_i (\boldsymbol{r}) 
    \left( \chi (\boldsymbol{r})^\dagger \chi (\boldsymbol{r}+ \hat{i}) 
    + \chi (\boldsymbol{r}) \chi^\dagger (\boldsymbol{r}+ \hat{i}) \right)  \, ,
\end{align}
where the spatial coordinates are denoted by $\boldsymbol{r} = (x,y,z)$.
In this section, we use the following gamma matrices in the Weyl representation,
\begin{align}
    \label{eq:gamma-WeylRep-3+1D}
    \beta := \gamma_0 &= \mathbbm{1}_{2\times 2} \otimes \sigma_1 
    = \begin{pmatrix}
        0 & \mathbbm{1}_{2\times 2} \\
        \mathbbm{1}_{2\times 2} & 0
    \end{pmatrix} \, , \quad \gamma_i = \sigma_i \otimes \mathrm{i} \sigma_2 
    = \begin{pmatrix}
        0 & \sigma_i \\
        - \sigma_i & 0
    \end{pmatrix} \, ,
\end{align}
which leads to
\begin{align}
    \gamma_5 &= \mathrm{i} \alpha_1 \alpha_2 \alpha_3 
    = -\mathrm{i} \gamma_0 \gamma_1 \gamma_2 \gamma_3 
    = \mathbbm{1}_{2\times 2} \otimes \sigma_3 
    = \begin{pmatrix}
        \mathbbm{1}_{2\times 2} & 0 \\
        0 & - \mathbbm{1}_{2\times 2}
    \end{pmatrix} \, , \\
    \alpha_i &:= \gamma_0 \gamma_i =  - \sigma_i \otimes \sigma_3 
    = \begin{pmatrix}
        - \sigma_i & 0 \\
        0 & \sigma_i
    \end{pmatrix} \, .
\end{align}
In the tensor products of $2\times 2$ matrices above, the first factor acts on the spin index and the second on the chirality index, and the matrices are displayed with the chirality index labeling the blocks.
As in Eq.~\eqref{eq:Matrix-Fermion-2+1D}, we label the eight one-component fermions in the unit cube labeled by $\boldsymbol{R}$, whose even site is $\boldsymbol{r}_e := 2\boldsymbol{R}$, by
$\chi(2\boldsymbol{R}+\boldsymbol{b}) =: \chi_{(b_1b_2b_3)}(\boldsymbol{R})$, where $\boldsymbol{b}=(b_1,b_2,b_3)$ with $b_i \in \{0,1\}$
(e.g., $\chi_{(001)}(\boldsymbol{R}) = \chi(2\boldsymbol{R}+\hat{z})$ and $\chi_{(111)}(\boldsymbol{R}) = \chi(2\boldsymbol{R}+\hat{x}+\hat{y}+\hat{z})$),
and define the matrix fermion
\begin{align}
  \label{eq:Matrix-Fermion-3+1D}
  \Psi' (\boldsymbol{R})
  := N_0 \sum_{\boldsymbol{b}} \chi(2\boldsymbol{R}+\boldsymbol{b}) \, \alpha^{\boldsymbol{b}}
  = N_0 \begin{pmatrix}
        \psi_{1+}(\boldsymbol{R}) & \psi_{2+}(\boldsymbol{R}) & 0 & 0 \\
        0 & 0 & \psi_{3-}(\boldsymbol{R}) & \psi_{4-}(\boldsymbol{R})
    \end{pmatrix} ,
\end{align}
with $\alpha^{\boldsymbol{b}} := \alpha_1^{b_1}\alpha_2^{b_2}\alpha_3^{b_3}$.
The two-component Weyl fermions are
\begin{align}
    \psi_{1+}(\boldsymbol{R}) &= \begin{pmatrix}
        \chi_{(000)}(\boldsymbol{R}) - \chi_{(001)}(\boldsymbol{R}) + \mathrm{i} \left( \chi_{(110)}(\boldsymbol{R}) - \chi_{(111)}(\boldsymbol{R}) \right) \\
        -\left( \chi_{(100)}(\boldsymbol{R}) - \chi_{(101)}(\boldsymbol{R}) \right) - \mathrm{i} \left( \chi_{(010)}(\boldsymbol{R}) - \chi_{(011)}(\boldsymbol{R}) \right)
    \end{pmatrix} , \nonumber \\
    \psi_{2+}(\boldsymbol{R}) &= \begin{pmatrix}
        -\left( \chi_{(100)}(\boldsymbol{R}) + \chi_{(101)}(\boldsymbol{R}) \right) + \mathrm{i} \left( \chi_{(010)}(\boldsymbol{R}) + \chi_{(011)}(\boldsymbol{R}) \right) \\
        \chi_{(000)}(\boldsymbol{R}) + \chi_{(001)}(\boldsymbol{R}) - \mathrm{i} \left( \chi_{(110)}(\boldsymbol{R}) + \chi_{(111)}(\boldsymbol{R}) \right)
    \end{pmatrix} , \nonumber \\
    \psi_{3-}(\boldsymbol{R}) &= \begin{pmatrix}
        \chi_{(000)}(\boldsymbol{R}) + \chi_{(001)}(\boldsymbol{R}) + \mathrm{i} \left( \chi_{(110)}(\boldsymbol{R}) + \chi_{(111)}(\boldsymbol{R}) \right) \\
        \chi_{(100)}(\boldsymbol{R}) + \chi_{(101)}(\boldsymbol{R}) + \mathrm{i} \left( \chi_{(010)}(\boldsymbol{R}) + \chi_{(011)}(\boldsymbol{R}) \right)
    \end{pmatrix} , \nonumber \\
    \psi_{4-}(\boldsymbol{R}) &= \begin{pmatrix}
        \chi_{(100)}(\boldsymbol{R}) - \chi_{(101)}(\boldsymbol{R}) - \mathrm{i} \left( \chi_{(010)}(\boldsymbol{R}) - \chi_{(011)}(\boldsymbol{R}) \right) \\
        \chi_{(000)}(\boldsymbol{R}) - \chi_{(001)}(\boldsymbol{R}) - \mathrm{i} \left( \chi_{(110)}(\boldsymbol{R}) - \chi_{(111)}(\boldsymbol{R}) \right)
    \end{pmatrix} .
    \label{eq:Weyl-components-3+1D}
\end{align}
Recombining them into two Dirac flavors, $\psi_1 = (\psi_{1+}, \psi_{3-})^T$ and $\psi_2 = (\psi_{2+}, \psi_{4-})^T$, we obtain
\begin{align}
    \label{eq:Matrix-Fermion-3+1D-2-flavor}
    \Psi (\boldsymbol{R})
    = N_0 \begin{pmatrix} \psi_1(\boldsymbol{R}) & \psi_2(\boldsymbol{R}) \end{pmatrix}
    = N_0 \begin{pmatrix}
        \psi_{1+}(\boldsymbol{R}) & \psi_{2+}(\boldsymbol{R}) \\
        \psi_{3-}(\boldsymbol{R}) & \psi_{4-}(\boldsymbol{R})
    \end{pmatrix} ,
\end{align}
in terms of which, with $N_0 = \frac{1}{2}$, the Hamiltonian reads
\begin{align}
    \label{eq:Dirac-Hamiltonian-3+1D}
    H = \mathrm{i} \sum_{\boldsymbol{R}}
    \Psi^\dagger(\boldsymbol{R})
    \left[
        (\alpha_i \otimes \mathbbm{1}_{2 \times 2}) \nabla_i
        + (\beta \gamma_5 \otimes \sigma_i^T) \Delta_i
    \right]
    \Psi(\boldsymbol{R}) ,
\end{align}
where $\nabla_i$ and $\Delta_i$ are the first- and second-order difference operators defined in Eqs.~\eqref{eq:2+1D-derivative} and~\eqref{eq:2+1D-second-derivative}.
In each tensor product, the first factor acts on the spin indices and the second on the flavor indices.
%%%%%%%%%%%%%%%%%%%%%%%%%%%%%%%%%%%%%%%%%%%%%%
%%%%%%%%%%%%%%%%%%%%%%%%%%%%%%%%%%%%%%%%%%%%%%
%%%%%%%%%%%%%%%%%%%%%%%%%%%%%%%%%%%%%%%%%%%%%%
%%%%%%%%%%%%%%%%%%%%%%%%%%%%%%%%%%%%%%%%%%%%%%
\subsection{Discrete symmetries in $3+1$~D}
\label{subsec:Discrete-symmetries-3+1D}
The $3+1$~D Hamiltonian~\eqref{eq:staggered-fermion-Hamiltonian-3+1D} possesses the discrete symmetries $\mathrm{P}$, $\mathrm{R}_i$, $\mathrm{T}$, $\mathrm{C}$ and $S_i$ defined in Sec.~\ref{subsec:d+1D-discretesymmetry} with $d=3$, where, writing $\boldsymbol{r} = (x, y, z)$, the sign functions read
\begin{align}
  \label{eq:3+1D-sign-functions}
  \epsilon(\boldsymbol{r}) = (-1)^{x+y+z} \, , \qquad
  \zeta_x(\boldsymbol{r}) = (-1)^{y+z} \, , \qquad
  \zeta_y(\boldsymbol{r}) = (-1)^{z} \, , \qquad
  \zeta_z(\boldsymbol{r}) = 1 \, .
\end{align}
As in $2+1$~D, multiplying $\mathrm{R}_i$, $\mathrm{T}$ and $\mathrm{C}$ by the shift symmetries, we define the flavor-singlet discrete symmetries
\begin{align}
  \label{eq:3+1D-Rcal}
  \mathcal{R}_i &:= S_i \mathrm{R}_i : \quad
  \mathcal{R}_i \chi(\boldsymbol{r}) \mathcal{R}_i^{-1} = (-1)^{r_i} \zeta_i(\boldsymbol{r})\, \chi(\tilde{R}_i(\boldsymbol{r})+\hat{i}) \, , \\
  \label{eq:3+1D-Tcal}
  \mathcal{T} &:= S_x S_z \mathrm{T} : \quad
  \mathcal{T} \chi(\boldsymbol{r}) \mathcal{T}^{-1} = -(-1)^{x}\, \chi(\boldsymbol{r}+\hat{x}+\hat{z}) \, ,
  \qquad \mathcal{T}\,\mathrm{i}\,\mathcal{T}^{-1} = -\mathrm{i} \, , \\
  \label{eq:3+1D-Ccal}
  \mathcal{C} &:= S_y \mathrm{C} : \quad
  \mathcal{C} \chi(\boldsymbol{r}) \mathcal{C}^{-1} = (-1)^{z}\, \chi^\dagger(\boldsymbol{r}+\hat{y}) \, .
\end{align}
They satisfy
\begin{align}
  \label{eq:3+1D-singlet-discrete-algebra}
  \mathcal{R}_i^2 = (-1)^F \, , \qquad
  \mathcal{C}^2 = S_y^2 \, , \qquad
  \mathcal{T}^2 = (-1)^F\, S_x^2 S_z^2 \, ,
\end{align}
where $S_i^2$ is the translation by one unit cell.
In the continuum limit, the discrete symmetries act on the two-flavor Dirac fermion $\Psi$ in Eq.~\eqref{eq:Matrix-Fermion-3+1D-2-flavor} as
\begin{align}
    \label{eq:3+1D-cont-parity-action}
    \mathrm{P} &: \quad
    \Psi(\boldsymbol{R}) \to (\beta \otimes \mathbbm{1})\, \Psi(-\boldsymbol{R}) \, ,
    \qquad \text{with} \quad \mathrm{P} = \mathrm{R}_x\mathrm{R}_y\mathrm{R}_z \, , \\
    \label{eq:3+1D-cont-reflection-action}
    \mathrm{R}_i &: \quad
    \Psi(\boldsymbol{R}) \to (-\beta \gamma_5 \alpha_i \otimes \sigma_i^T)\, \Psi(\tilde{R}_i(\boldsymbol{R})) \, , \\
    \label{eq:3+1D-cont-lattice-time-action}
    \mathrm{T} &: \quad
    \Psi(\boldsymbol{R}) \to (\mathrm{i} \alpha_1 \alpha_3 \otimes \sigma_2^T)\, \Psi(\boldsymbol{R}) \, , \\
    \label{eq:3+1D-cont-lattice-charge-action}
    \mathrm{C} &: \quad
    \Psi(\boldsymbol{R}) \to (-\mathrm{i} \beta \alpha_3 \alpha_1 \otimes \sigma_2^T)\, \Psi^{*}(\boldsymbol{R}) \, , \\
    \label{eq:3+1D-cont-shift-action}
    S_i &: \quad
    \Psi(\boldsymbol{R}) \to (-\gamma_5 \otimes \sigma_i^T)\, \Psi(\boldsymbol{R}) \, , \qquad \text{with rotation angle } \frac{\pi}{2}\\
    \label{eq:3+1D-cont-singlet-reflection-action}
    \mathcal{R}_i &: \quad
    \Psi(\boldsymbol{R}) \to (\beta \alpha_i \otimes \mathbbm{1})\, \Psi(\tilde{R}_i(\boldsymbol{R})) \, , \\
    \label{eq:3+1D-cont-time-action}
    \mathcal{T} &: \quad
    \Psi(\boldsymbol{R}) \to (\alpha_1 \alpha_3 \otimes \mathbbm{1})\, \Psi(\boldsymbol{R}) \, , \\
    \label{eq:3+1D-cont-charge-action}
    \mathcal{C} &: \quad
    \Psi(\boldsymbol{R}) \to (-\beta \alpha_2 \otimes \mathbbm{1})\, \Psi^{*}(\boldsymbol{R}) \, ,
\end{align}
with the notation of Sec.~\ref{subsec:2+1D-discrete-symmetries}.
Unlike in $2+1$~D, the parity $\mathrm{P}$ acts only on the spinor index, and the shift $S_i$ acts as the chiral flavor rotation $\gamma_5 \otimes \sigma_i^T$ up to a sign.
Note that the expressions for $\mathrm{T}$ and $\mathrm{C}$ hold already on the lattice, since these symmetries act on each site, while those for the others, which do not map each unit cell to a unit cell, hold only in the continuum limit.\footnote{We can also define a time-reversal symmetry $\mathbb{Z}_4^{\tilde{\mathrm{T}}}$ generated by $\tilde{\mathrm{T}} := \mathrm{C}\mathrm{T}$, whose action on the Dirac fermion is given by $\Psi (\boldsymbol{R}) \to (\mathrm{i}\beta \otimes \mathbbm{1})\, \Psi^{*}(\boldsymbol{R})$, or
$\mathbb{Z}_2^{\tilde{\mathcal{T}}}$ generated by $\tilde{\mathcal{T}} := \mathcal{C}\mathcal{T}$, whose action on the Dirac fermion is given by $\Psi (\boldsymbol{R}) \to (-\beta \alpha_1 \alpha_2 \alpha_3 \otimes \mathbbm{1})\, \Psi^{*}(\boldsymbol{R})$.
}

%%%%%%%%%%%%%%%%%%%%%%%%%%%%%%%%%%%%%%%%%%%%%%
%%%%%%%%%%%%%%%%%%%%%%%%%%%%%%%%%%%%%%%%%%%%%%
%%%%%%%%%%%%%%%%%%%%%%%%%%%%%%%%%%%%%%%%%%%%%%
\subsection{Onsager charges and the $\mathrm{SU(2)}_L \times \mathrm{SU(2)}_R$ chiral flavor symmetry}
\label{subsec:Onsager-charges-3+1D}
In this system, the Onsager charges $Q_i$ and $G_{ij}$ given by Eqs.~\eqref{eq:def-onsagercharge-Qi-singleshift} and~\eqref{eq:def-onsagercharge-Gij-singleshift} generate $\mathrm{\textbf{Ons}}\, 3$~\cite{Aoki:2025vtp},
and in the continuum limit, they act on the Dirac fermion $\Psi$ given by~\eqref{eq:Matrix-Fermion-3+1D-2-flavor} as
\begin{align}
  \label{eq:3+1D-action-Onsager-charges-continuumlimit}
  [Q_i , \Psi(\boldsymbol{R})] &= (\gamma_5 \otimes \sigma_i^T) \Psi(\boldsymbol{R}) \, , \quad
  [G_{ij} , \Psi(\boldsymbol{R})] = 2 \epsilon_{ijk} (\mathbbm{1}_{4 \times 4} \otimes \sigma_k^T) \Psi(\boldsymbol{R}) \, , 
\end{align}
where $\epsilon_{ijk}$ is the Levi-Civita symbol.
Hence the combinations
\begin{align}
  \label{eq:3+1D-chiral-charges}
  \mathcal{Q}^{L/R}_i := \frac{1}{2} \Big( \frac{1}{2} G_{jk} \pm Q_i \Big) \, , \qquad (i,j,k) = (x,y,z), (y,z,x), (z,x,y) \, ,
\end{align}
act as $[\mathcal{Q}^{L/R}_i , \Psi(\boldsymbol{R})] = (P_{L/R} \otimes \sigma_i^T) \Psi(\boldsymbol{R})$ in the continuum limit, where $P_{L/R} := (1 \pm \gamma_5)/2$ projects onto the left-handed components $\psi_{1+}$, $\psi_{2+}$ (right-handed components $\psi_{3-}$, $\psi_{4-}$), and $\mathcal{Q}^{L/R}_i/2$ obey $\mathfrak{su}(2) \oplus \mathfrak{su}(2)$ there, although they do not close on the lattice.
Therefore, the Onsager charges $Q_i$ and $G_{ij}$ generate the $\mathrm{SU(2)}_L \times \mathrm{SU(2)}_R$ chiral flavor symmetry in the continuum limit.
This means that the chiral flavor symmetry is not an emergent symmetry in the continuum limit but an `emanant' symmetry of the $3+1$~D staggered fermion system~\cite{Misumi:2026ckr}.
Note that the conserved charges $G_{ij}$ commute with $Q_0$, which generates the $\mathrm{U(1)}_V$ fermion-number symmetry, consistently with the fact that the vector-like flavor symmetry $\mathrm{SU}(2)_V$ can coexist with the $\mathrm{U}(1)_V$ symmetry in the continuum theory, while the conserved charges $Q_i$ do not commute with $Q_0$.

Alternatively, we can also define unquantized conserved charges as
\begin{align}
  \label{eq:3+1D-unquantized-tilde-Qi}
  \tilde{Q}_i = \frac{Q_i + Q_{-i}}{2} \, , 
\end{align}
whose action on the Dirac fermion $\Psi$ in the continuum limit is equivalent to that of $Q_i$ in Eq.~\eqref{eq:3+1D-action-Onsager-charges-continuumlimit}, and which commute with $Q_0$.
Here $Q_{-i}$ is obtained by replacing $\hat{i}$ with $-\hat{i}$ in $Q_i$.
The charges $\tilde{\mathcal{Q}}^{L/R}_i := \frac{1}{2} ( \frac{1}{2} G_{jk} \pm \tilde{Q}_i )$ thus generate $\mathrm{SU(2)}_L \times \mathrm{SU(2)}_R$ in the continuum limit and commute with $Q_0$.

These charges are sums of local densities $q(\boldsymbol{r})$ obeying exact continuity equations on the lattice,
\begin{align}
  \label{eq:3+1D-lattice-continuity}
  \partial_t q(\boldsymbol{r}) + \sum_{l} \big[ J^l(\boldsymbol{r}) - J^l(\boldsymbol{r}-\hat{l}) \big] = 0 \, , \qquad \partial_t q(\boldsymbol{r}) := \mathrm{i} [H, q(\boldsymbol{r})] \, ,
\end{align}
which is the lattice counterpart of $\partial_t q + \nabla \cdot \boldsymbol{J}=0$. The spatial current $J^l(\boldsymbol{r})$ describes the flow of charge from $\boldsymbol{r}$ to $\boldsymbol{r}+\hat{l}$ ($l=x,y,z$).
The densities are the local terms entering the charges. For $Q_{\pm i}$ they are $q_{\pm i}(\boldsymbol{r}) := \frac{\mathrm{i}}{2} \zeta_i(\boldsymbol{r})\, a(\boldsymbol{r})\, b(\boldsymbol{r} \pm \hat{i})$. For $G_{jk}$ the density is $g_{jk}(\boldsymbol{r})$, as defined by the summand in Eq.~\eqref{eq:def-onsagercharge-Gij-singleshift}.
Since $H$ commutes with $T^{(b)}_{\pm\hat{i}}$, we obtain the currents of $q_{\pm i}$ by conjugating the fermion-number current $J^l_V(\boldsymbol{r}):=-\frac{\mathrm{i}}{2}\eta_l(\boldsymbol{r})[a(\boldsymbol{r})b(\boldsymbol{r}+\hat{l})-b(\boldsymbol{r})a(\boldsymbol{r}+\hat{l})]$ with $T^{(b)}_{\pm\hat{i}}$. The current of $g_{jk}$ follows from a direct calculation.
\begin{align}
  \label{eq:3+1D-density-current-Qi}
  J^l_{\pm i}(\boldsymbol{r}) &= -\frac{\mathrm{i}}{2} \eta_l(\boldsymbol{r}) \Big[ \zeta_i(\boldsymbol{r}+\hat{l})\, a(\boldsymbol{r})\, b(\boldsymbol{r}+\hat{l} \pm \hat{i}) - \zeta_i(\boldsymbol{r})\, b(\boldsymbol{r} \pm \hat{i})\, a(\boldsymbol{r}+\hat{l}) \Big] \, , \notag \\
  J^l_{jk}(\boldsymbol{r}) &= \frac{\mathrm{i}}{2} \eta_l(\boldsymbol{r}) \Big[
    \zeta_j(\boldsymbol{r}+\hat{l})\, \zeta_k(\boldsymbol{r}+\hat{l}+\hat{j}-\hat{k})\, a(\boldsymbol{r})\, a(\boldsymbol{r}+\hat{l}+\hat{j}-\hat{k}) \notag \\
  &\qquad\qquad\quad
    + \zeta_j(\boldsymbol{r}+\hat{l})\, \zeta_k(\boldsymbol{r})\, b(\boldsymbol{r}+\hat{l}+\hat{j})\, b(\boldsymbol{r}+\hat{k}) \notag \\
  &\qquad\qquad\quad
    + \zeta_j(\boldsymbol{r})\, \zeta_k(\boldsymbol{r}+\hat{j}-\hat{k})\, a(\boldsymbol{r}+\hat{l})\, a(\boldsymbol{r}+\hat{j}-\hat{k}) \notag \\
  &\qquad\qquad\quad
    + \zeta_j(\boldsymbol{r})\, \zeta_k(\boldsymbol{r}+\hat{l})\, b(\boldsymbol{r}+\hat{j})\, b(\boldsymbol{r}+\hat{l}+\hat{k}) \Big] \, .
\end{align}
Then the density and current of $\mathcal{Q}^{L/R}_i$ are
\begin{align}
  \label{eq:3+1D-chiral-density-current}
  q^{L/R}_i(\boldsymbol{r}) = \frac{1}{2} \Big[ \frac{1}{2} g_{jk}(\boldsymbol{r}) \pm q_{+i}(\boldsymbol{r}) \Big] \, , \qquad
  J^{L/R,l}_i(\boldsymbol{r}) = \frac{1}{2} \Big[ \frac{1}{2} J^l_{jk}(\boldsymbol{r}) \pm J^l_{+i}(\boldsymbol{r}) \Big] \, ,
\end{align}
with $(i,j,k)$ cyclic, and those of $\tilde{\mathcal{Q}}^{L/R}_i$ are obtained by replacing $q_{+i}$ and $J^l_{+i}$ with $(q_{+i}+q_{-i})/2$ and $(J^l_{+i}+J^l_{-i})/2$, respectively.
They become the densities and currents of $\mathrm{SU(2)}_L \times \mathrm{SU(2)}_R$ in the continuum limit.

In addition to the chiral flavor symmetry, the chiral $\mathrm{U}(1)_A$ symmetry is also generated by a conserved charge on the lattice~\cite{Aoki:2025vtp,Kourkoulou:2026lzx},
\begin{align}
  \label{eq:3+1D-QA}
  Q_A := -\frac{\mathrm{i}}{4} \sum_{\boldsymbol{r}} (-1)^{y} \Big[ a(\boldsymbol{r})\, a(\boldsymbol{r}+\hat{x}+\hat{y}+\hat{z}) + b(\boldsymbol{r})\, b(\boldsymbol{r}+\hat{x}+\hat{y}+\hat{z}) \Big] \, ,
\end{align}
where $(-1)^y = \zeta_x(\boldsymbol{r})\, \zeta_y(\boldsymbol{r}+\hat{x})\, \zeta_z(\boldsymbol{r}+\hat{x}+\hat{y})$ is the staggered phase of the shift $S_T := S_z S_y S_x$ along the body diagonal.
This charge is itself one of the Onsager charges~\eqref{eq:def-conserved-charge-G}, $Q_A = -\frac{1}{2} G_{S_T, -S_T}$.
Since $S_T$ commutes with all $S_i$ in $G_3$, $Q_A$ lies in the center of $\mathrm{\textbf{Ons}}\, 3$~\cite{Aoki:2025vtp}. In particular, it commutes with $Q_0$, all $Q_i$ and $G_{ij}$, and the Hamiltonian $H$.
It acts as $\lim_{N \to \infty} [Q_A, \Psi(\boldsymbol{k})] = -(\gamma_5 \otimes \mathbbm{1}_{2\times 2}) \Psi(\boldsymbol{k})$ in the continuum limit, while it is not quantized, in accordance with the no-go theorem of Ref.~\cite{Gioia:2025bhl}.

%%%%%%%%%%%%%%%%%%%%%%%%%%%%%%%%%%%%%%%%%%%%%%%%%%%%%%%%%%%%
%%%%%%%%%%%%%%%%%%%%%%%%%%%%%%%%%%%%%%%%%%%%%%%%%%%%%%%%%%%%
%%%%%%%%%%%%%%%%%%%%%%%%%%%%%%%%%%%%%%%%%%%%%%%%%%%%%%%%%%%%
\subsection{Classification of the bilinear mass in $3+1$~D}
\label{subsec:3+1D-bilinear-mass}

%%%%%%%%%%%%%%%%%%%%%%%%%%%%%%%%%%%%%%%%%%%%%%%%%%%
%%%%%%%%%%%%%%%%%%%%%%%%%%%%%%%%%%%%%%%%%%%%%%%%%%%
%%%%%%%%%%%%%%%%%%%%%%%%%%%%%%%%%%%%%%%%%%%%%%%%%%%
\begin{table}[htbp]
    \begin{center}
        \resizebox{\textwidth}{!}{
    \begin{tabular}{|c|c|c|c|c|c|c|c|c|c|c|c|c|c|c|c|c|c|c|}\hline
                       & $\mathrm{P}$ & $\mathrm{R}_x$ & $\mathrm{R}_y$ & $\mathrm{R}_z$ & $\mathrm{T}$ & $\mathrm{C}$ & $\mathcal{T}$ & $\mathcal{C}$ & $S_x$ & $S_y$ & $S_z$ & $Q_0$ & $Q_x$ & $Q_y$ & $Q_z$ & $G_{xy}$ & $G_{yz}$ & $G_{zx}$ \\ \hline
    $\delta H^{(0)}$     & $\circ$ & $\circ$ & $\circ$ & $\circ$ & $\circ$ & $\times$ & $\circ$ & $\circ$ & $\times$ & $\times$ & $\times$ & $\circ$ & $\times$ & $\times$ & $\times$ & $\circ$ & $\circ$ & $\circ$ \\ \hline
    $\delta H^{(1)}_x$   & $\times$ & $\times$ & $\circ$ & $\circ$ & $\circ$ & $\circ$ & $\times$ & $\circ$ & $\times$ & $\circ$ & $\circ$ & $\circ$ & $\times$ & $\circ$ & $\circ$ & $\times$ & $\circ$ & $\times$ \\ \hline
    $\delta H^{(1)}_y$   & $\times$ & $\circ$ & $\times$ & $\circ$ & $\circ$ & $\circ$ & $\circ$ & $\times$ & $\circ$ & $\times$ & $\circ$ & $\circ$ & $\circ$ & $\times$ & $\circ$ & $\times$ & $\times$ & $\circ$ \\ \hline
    $\delta H^{(1)}_z$   & $\times$ & $\circ$ & $\circ$ & $\times$ & $\circ$ & $\circ$ & $\times$ & $\circ$ & $\circ$ & $\circ$ & $\times$ & $\circ$ & $\circ$ & $\circ$ & $\times$ & $\circ$ & $\times$ & $\times$ \\ \hline
    $\delta H^{(2)}_x$   & $\times$ & $\circ$ & $\times$ & $\times$ & $\times$ & $\circ$ & $\times$ & $\times$ & $\times$ & $\times$ & $\times$ & $\circ$ & $\times$ & $\times$ & $\times$ & $\times$ & $\times$ & $\times$ \\ \hline
    $\delta H^{(2)}_y$   & $\times$ & $\times$ & $\circ$ & $\times$ & $\times$ & $\circ$ & $\times$ & $\times$ & $\times$ & $\times$ & $\times$ & $\circ$ & $\times$ & $\times$ & $\times$ & $\times$ & $\times$ & $\times$ \\ \hline
    $\delta H^{(2)}_z$   & $\times$ & $\times$ & $\times$ & $\circ$ & $\times$ & $\circ$ & $\times$ & $\times$ & $\times$ & $\times$ & $\times$ & $\circ$ & $\times$ & $\times$ & $\times$ & $\times$ & $\times$ & $\times$ \\ \hline
    $\delta H^{(3)}$     & $\times$ & $\times$ & $\times$ & $\times$ & $\times$ & $\times$ & $\times$ & $\times$ & $\times$ & $\times$ & $\times$ & $\circ$ & $\times$ & $\times$ & $\times$ & $\times$ & $\times$ & $\times$ \\ \hline
\end{tabular}}
\caption{Commutation relations between the mass terms and the symmetries on the lattice in $3+1$~D. The symbol $\circ$ denotes commutation and $\times$ denotes noncommutation.}
\label{table:mass-symmetry-3+1D}
\end{center}
\end{table}

%%%%%%%%%%%%%%%%%%%%%%%%%%%%%%%%%%%%%%%%%%%%%%%%%%%%

%%%%%%%%%%%%%%%%%%%%%%%%%%%%%%%%%%%%%%%%%%%%%%%%%%%%

%%%%%%%%%%%%%%%%%%%%%%%%%%%%%%%%%%%%%%%%%%%%%%%%%%%%
%%%%%%%%%%%%%%%%%%%%%%%%%%%%%%%%%%%%%%%%%%%%%%%%%%%%

\begin{figure}[htbp]
    \centering
    \begin{tikzpicture}[
        scale=1.6,
        x={(1cm, 0cm)}, y={(0.5cm, 0.4cm)}, z={(0cm, 1cm)},
        vertex/.style={circle, fill=black, inner sep=1.8pt},
        edge/.style={thick, black},
        hidden edge/.style={thick, dashed, black},
        hopping/.style={ultra thick, red!85!black}
    ]

    \begin{scope}[xshift=0cm]
        \node[anchor=south, font=\small] at (0.0, 0.0, 1.5) {(a)};
        \draw[hidden edge] (0,0,0) -- (0,1,0);
        \draw[hidden edge] (0,1,0) -- (1,1,0);
        \draw[hidden edge] (0,1,0) -- (0,1,1);
        
        \draw[edge] (0,0,0) -- (1,0,0) -- (1,0,1) -- (0,0,1) -- cycle; % 前面
        \draw[edge] (1,0,0) -- (1,1,0) -- (1,1,1) -- (1,0,1); % 右面
        \draw[edge] (0,0,1) -- (0,1,1) -- (1,1,1); % 上面
        
        \foreach \x in {0,1} {
            \foreach \y in {0,1} {
                \foreach \z in {0,1} {
                    \node[vertex] at (\x,\y,\z) {};
                }
            }
        }
    
        \draw[hopping] (0,0,0) -- (1,0,0);
        \draw[hopping] (0,1,0) -- (1,1,0);
        \draw[hopping] (0,0,1) -- (1,0,1);
        \draw[hopping] (0,1,1) -- (1,1,1);
    \end{scope}

    \begin{scope}[xshift=3cm]
        \node[anchor=south, font=\small] at (0.0, 0.0, 1.5) {(b)};
        \draw[hidden edge] (0,0,0) -- (0,1,0);
        \draw[hidden edge] (0,1,0) -- (1,1,0);
        \draw[hidden edge] (0,1,0) -- (0,1,1);
        
        \draw[edge] (0,0,0) -- (1,0,0) -- (1,0,1) -- (0,0,1) -- cycle; % 前面
        \draw[edge] (1,0,0) -- (1,1,0) -- (1,1,1) -- (1,0,1); % 右面
        \draw[edge] (0,0,1) -- (0,1,1) -- (1,1,1); % 上面
        
        \foreach \x in {0,1} {
            \foreach \y in {0,1} {
                \foreach \z in {0,1} {
                    \node[vertex] at (\x,\y,\z) {};
                }
            }
        }
    
        \draw[hopping] (0,0,1) -- (0,1,0); % 前面の対角線
        \draw[hopping] (0,1,1) -- (0,0,0); % 後面の対角線
        \draw[hopping] (1,0,1) -- (1,1,0); % 前面の対角線
        \draw[hopping] (1,1,1) -- (1,0,0); % 後面の対角線
    \end{scope}

    \begin{scope}[xshift=6cm]
        \node[anchor=south, font=\small] at (0.0, 0.0, 1.5  ) {(c)};
        \draw[hidden edge] (0,0,0) -- (0,1,0);
        \draw[hidden edge] (0,1,0) -- (1,1,0);
        \draw[hidden edge] (0,1,0) -- (0,1,1);
        
        \draw[edge] (0,0,0) -- (1,0,0) -- (1,0,1) -- (0,0,1) -- cycle; % 前面
        \draw[edge] (1,0,0) -- (1,1,0) -- (1,1,1) -- (1,0,1); % 右面
        \draw[edge] (0,0,1) -- (0,1,1) -- (1,1,1); % 上面
        
        \foreach \x in {0,1} {
            \foreach \y in {0,1} {
                \foreach \z in {0,1} {
                    \node[vertex] at (\x,\y,\z) {};
                }
            }
        }
    
        \draw[hopping] (0,0,0) -- (1,1,1);
        \draw[hopping] (1,0,0) -- (0,1,1);
        \draw[hopping] (0,1,0) -- (1,0,1);
        \draw[hopping] (0,0,1) -- (1,1,0);
    \end{scope}

    \end{tikzpicture}
    \caption{The hopping patterns within a unit cube correspond to (a) the one-link mass $\delta H_x^{(1)}$, (b) the two-link mass $\delta H_x^{(2)}$, and (c) the three-link mass $\delta H^{(3)}$. Black dots denote lattice sites, and thick red lines show the hopping interactions.}
    \label{fig:mass_terms_hoppings}
\end{figure}
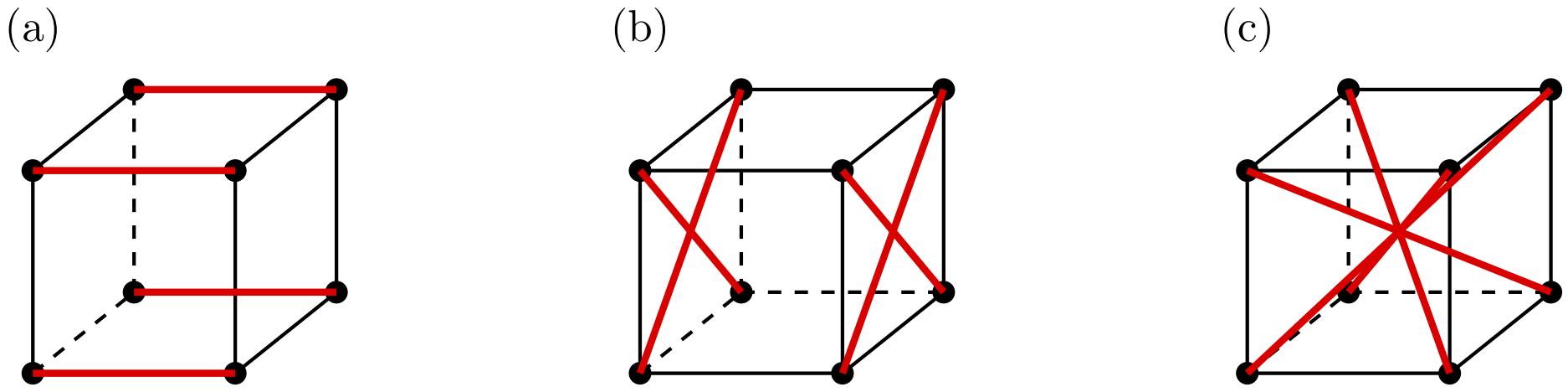
%%%%%%%%%%%%%%%%%%%%%%%%%%%%%%%%%%%%%%%%%%%%%%%%%%%%
%%%%%%%%%%%%%%%%%%%%%%%%%%%%%%%%%%%%%%%%%%%%%%%%%%%%

We next classify the bilinear mass terms of the $3+1$~D staggered fermion system~\eqref{eq:Dirac-Hamiltonian-3+1D} under the conditions of Sec.~\ref{subsec:2+1D-bilinear-mass}.
In the terminology of Ref.~\cite{Hosur_2010}, the on-site, one-link, two-link and three-link masses correspond to the charge-density wave, the valence-bond solid, the layered quantum Hall states and the chiral topological insulator, respectively.
In $3+1$~D the unit cell is a cube containing eight sublattice sites. Besides the on-site mass, one can therefore construct one-link, two-link, and three-link masses inside the cube, as illustrated in Fig.~\ref{fig:mass_terms_hoppings}.
Counting them, we find one on-site, three one-link, three two-link, and one three-link mass, which exhaust the eight independent Dirac mass matrices $\{\gamma_0,\, \mathrm{i}\gamma_0\gamma_5\} \otimes \{\mathbbm{1}_{2\times 2},\, \sigma_i\}$ of the two-flavor theory.
This classification was carried out in Ref.~\cite{Misumi:2026ckr}. Here we revisit it, treating every symmetry as an exact symmetry of the lattice Hamiltonian and including the conserved charges $G_{ij}$ in addition to $Q_0$ and $Q_i$. The results are summarized in Table~\ref{table:mass-symmetry-3+1D}.

\subsubsection{On-site mass}
\label{subsubsec:on-site-mass-3+1D}
The on-site mass is given by
\begin{align}
    \label{eq:on-site-mass-3+1D}
    \delta H^{(0)} = m \sum_{\boldsymbol{r}} \epsilon(\boldsymbol{r})\, \chi^{\dagger}(\boldsymbol{r}) \chi(\boldsymbol{r})
    = m \sum_{\boldsymbol{R}} \Psi^{\dagger}(\boldsymbol{R}) \left( \gamma_0 \otimes \mathbbm{1}_{2\times 2} \right) \Psi(\boldsymbol{R}) \, ,
\end{align}
with $\epsilon(\boldsymbol{r})$ in Eq.~\eqref{eq:3+1D-sign-functions}.
It therefore corresponds to the flavor-singlet Dirac mass.
As shown in Table~\ref{table:mass-symmetry-3+1D}, the on-site mass breaks the shift symmetries $S_i$ and the Onsager symmetries generated by $Q_i$ ($i = x,y,z$), whereas it preserves the symmetries generated by $Q_0$ and $G_{ij}$.
Since $Q_i$ and $G_{ij}$ become the generators of $\mathrm{SU}(2)_L \times \mathrm{SU}(2)_R$ in the continuum limit, this implies that the on-site mass explicitly breaks $\mathrm{SU}(2)_L \times \mathrm{SU}(2)_R$ down to its diagonal subgroup $\mathrm{SU}(2)_V$ generated by $G_{ij}$, while the $\mathrm{U}(1)_V$ symmetry generated by $Q_0$ remains unbroken.

\subsubsection{One-link mass}
\label{subsubsec:one-link-mass-3+1D}
The one-link mass connects the two sites at the ends of an edge of the unit cube and is given by\footnote{
  The expressions for $\delta H^{(1)}_y$ and $\delta H^{(1)}_z$ given in Ref.~\cite{Misumi:2026ckr} lack the staggered phases $\eta_y(\boldsymbol{r})$ and $\eta_z(\boldsymbol{r})$. Without them, these operators merely shift the Dirac points and do not gap out the Dirac fermions. The corresponding entries of the symmetry table are corrected accordingly.
}
\begin{align}
    \label{eq:one-link-mass-3+1D}
    \delta H^{(1)}_i
    &= - \sum_{\boldsymbol{r}} \mathrm{i} m\, \eta_i(\boldsymbol{r})\, P_{i+}(\boldsymbol{r}) \left[ \chi^{\dagger}(\boldsymbol{r}) \chi(\boldsymbol{r}+\hat{i}) + \chi(\boldsymbol{r}) \chi^{\dagger}(\boldsymbol{r}+\hat{i}) \right] \notag \\
    &= m \sum_{\boldsymbol{R}} \Psi^{\dagger}(\boldsymbol{R}) \left( \mathrm{i}\gamma_0\gamma_5 \otimes \sigma_i^T \right) \Psi(\boldsymbol{R}) \, ,
\end{align}
where $\eta_i(\boldsymbol{r})$ is the staggered phase~\eqref{eq:staggered-phase}, $\sigma_{x,y,z} \equiv \sigma_{1,2,3}$, and $P_{i\pm}$ is the projection operator~\eqref{eq:projection-d+1D}.
The one-link masses thus correspond to the flavor-nonsinglet pseudoscalar masses.
As shown in Table~\ref{table:mass-symmetry-3+1D}, the one-link mass $\delta H^{(1)}_i$ commutes with the Onsager charges $Q_0$, $Q_j$ ($j \neq i$), and $G_{jk}$ ($j,k \neq i$), but not with $Q_i$ or $G_{ij}$ ($j \neq i$).
Accordingly, in contrast to the on-site mass, it preserves the shift symmetries $S_j$ in the two directions perpendicular to $\hat{i}$.

\subsubsection{Two-link mass}
\label{subsubsec:two-link-mass-3+1D}
For each direction $i \in \{x,y,z\}$, let $j$ and $k$ ($j<k$ in the order $x<y<z$) denote the two directions perpendicular to $\hat{i}$, i.e., $(i,j,k) = (x,y,z)$, $(y,x,z)$, and $(z,x,y)$.
The two-link mass $\delta H^{(2)}_i$ consists of hoppings along the face diagonals $\hat{j}\pm\hat{k}$ in the plane perpendicular to $\hat{i}$.\footnote{
  In Ref.~\cite{Misumi:2026ckr}, the expression for $\delta H^{(2)}_y$ contains a spurious factor $(-1)^y$, which prevents it from gapping out the Dirac fermions. In addition, the coefficient $4\mathrm{i}m$ used there must be replaced by $\mathrm{i}m$ ($-\mathrm{i}m$ for $\delta H^{(2)}_y$) for the equalities in Eq.~\eqref{eq:two-link-mass-explicit} to hold.
}
\begin{align}
    \label{eq:two-link-mass-3+1D}
    \delta H^{(2)}_i
    &= -\mathrm{i}m \sum_{\boldsymbol{r}} \Theta_i(\boldsymbol{r})\, P_{j+}(\boldsymbol{r})\, \chi^{\dagger}(\boldsymbol{r}) \left[ P_{k+}(\boldsymbol{r})\, \chi(\boldsymbol{r}+\hat{j}+\hat{k}) + P_{k-}(\boldsymbol{r})\, \chi(\boldsymbol{r}+\hat{j}-\hat{k}) \right] + \text{h.c.} \notag \\
    &= m \sum_{\boldsymbol{R}} \Psi^{\dagger}(\boldsymbol{R}) \left( \gamma_0 \otimes \sigma_i^T \right) \Psi(\boldsymbol{R}) \, ,
\end{align}
with the phase factor
\begin{align}
    \label{eq:two-link-phase}
    \Theta_i(\boldsymbol{r}) = (-1)^{r_i}\, \eta_j(\boldsymbol{r})\, \eta_k(\boldsymbol{r}+\hat{j})\, \eta_i(\boldsymbol{r})\, \eta_i(\boldsymbol{r}+\hat{j}+\hat{k}) \, .
\end{align}
Here $\eta_j(\boldsymbol{r})\,\eta_k(\boldsymbol{r}+\hat{j})$ is the product of staggered phases along $\boldsymbol{r}\to\boldsymbol{r}+\hat{j}\to\boldsymbol{r}+\hat{j}\pm\hat{k}$. The factor $\eta_i(\boldsymbol{r})\,\eta_i(\boldsymbol{r}+\hat{j}+\hat{k})$ is the product of $\eta_i$ at the two endpoints. Since $\eta_i$ does not depend on $r_k$, the products agree for both choices of the $k$-direction.
The two-link masses therefore correspond to the flavor-nonsinglet scalar masses.
On the sites with even $r_j$, the phase factor reduces to $\Theta_x = -(-1)^{x}$, $\Theta_y = 1$, and $\Theta_z = -(-1)^{z}$, so that explicitly
\begin{align}
    \label{eq:two-link-mass-explicit}
    \delta H^{(2)}_x
    &= \mathrm{i}m \sum_{\boldsymbol{r}} (-1)^{x}\, P_{y+}(\boldsymbol{r})\, \chi^{\dagger}(\boldsymbol{r}) \left[ P_{z+}(\boldsymbol{r})\, \chi(\boldsymbol{r}+\hat{y}+\hat{z}) + P_{z-}(\boldsymbol{r})\, \chi(\boldsymbol{r}+\hat{y}-\hat{z}) \right] + \text{h.c.} \notag \\
    &= m \sum_{\boldsymbol{R}} \Psi^{\dagger}(\boldsymbol{R}) \left( \gamma_0 \otimes \sigma_1^T \right) \Psi(\boldsymbol{R}) \, , \notag \\
    \delta H^{(2)}_y
    &= -\mathrm{i}m \sum_{\boldsymbol{r}} P_{x+}(\boldsymbol{r})\, \chi^{\dagger}(\boldsymbol{r}) \left[ P_{z+}(\boldsymbol{r})\, \chi(\boldsymbol{r}+\hat{x}+\hat{z}) + P_{z-}(\boldsymbol{r})\, \chi(\boldsymbol{r}+\hat{x}-\hat{z}) \right] + \text{h.c.} \notag \\
    &= m \sum_{\boldsymbol{R}} \Psi^{\dagger}(\boldsymbol{R}) \left( \gamma_0 \otimes \sigma_2^T \right) \Psi(\boldsymbol{R}) \, , \notag \\
    \delta H^{(2)}_z
    &= \mathrm{i}m \sum_{\boldsymbol{r}} (-1)^{z}\, P_{x+}(\boldsymbol{r})\, \chi^{\dagger}(\boldsymbol{r}) \left[ P_{y+}(\boldsymbol{r})\, \chi(\boldsymbol{r}+\hat{x}+\hat{y}) + P_{y-}(\boldsymbol{r})\, \chi(\boldsymbol{r}+\hat{x}-\hat{y}) \right] + \text{h.c.} \notag \\
    &= m \sum_{\boldsymbol{R}} \Psi^{\dagger}(\boldsymbol{R}) \left( \gamma_0 \otimes \sigma_3^T \right) \Psi(\boldsymbol{R}) \, .
\end{align}
As shown in Table~\ref{table:mass-symmetry-3+1D}, each two-link mass $\delta H^{(2)}_i$ breaks all shift and Onsager symmetries except $\mathrm{U}(1)_V$, generated by $Q_0$. Among the discrete symmetries, it preserves only charge conjugation $\mathrm{C}$ and the reflection $\mathrm{R}_i$.

\subsubsection{Three-link mass}
\label{subsubsec:three-link-mass-3+1D}
The three-link mass connects each site with even $y$ to the site at the opposite end of the body diagonal of the same unit cube
\begin{align}
    \label{eq:three-link-mass-3+1D}
    \delta H^{(3)}
    &= m \sum_{\boldsymbol{r}} (-1)^{x+z}\, P_{y+}(\boldsymbol{r})\, \chi^{\dagger}(\boldsymbol{r})\, \chi\big(\boldsymbol{r} + (-1)^{x}\hat{x} + \hat{y} + (-1)^{z}\hat{z}\big) + \text{h.c.} \notag \\
    &= m \sum_{\boldsymbol{R}} \left[ \chi^{\dagger}_{(000)}\chi_{(111)} - \chi^{\dagger}_{(100)}\chi_{(011)} - \chi^{\dagger}_{(001)}\chi_{(110)} + \chi^{\dagger}_{(101)}\chi_{(010)} \right](\boldsymbol{R}) + \text{h.c.} \notag \\
    &= m \sum_{\boldsymbol{R}} \Psi^{\dagger}(\boldsymbol{R}) \left( \mathrm{i}\gamma_0\gamma_5 \otimes \mathbbm{1}_{2\times 2} \right) \Psi(\boldsymbol{R}) \, ,
\end{align}
where all the fermions in the second line are located in the same unit cube $\boldsymbol{R}$, with $\chi_{(b_1b_2b_3)}(\boldsymbol{R}) = \chi(2\boldsymbol{R}+\boldsymbol{b})$.
The three-link mass thus corresponds to the flavor-singlet pseudoscalar mass.
As shown in Table~\ref{table:mass-symmetry-3+1D}, like the two-link masses, it breaks all the symmetries listed there except for the $\mathrm{U}(1)_V$ symmetry generated by $Q_0$.
Moreover, it breaks even the charge conjugation $\mathrm{C}$ and all the reflections $\mathrm{R}_{x,y,z}$, which are partially preserved by the two-link masses.
In particular, it is not invariant even under the $\pi$ rotations $\mathrm{R}_i \mathrm{R}_j$ ($i \neq j$), so that none of the lattice rotations generated by the reflections survives.

%%%%%%%%%%%%%%%%%%%%%%%%%%%%%%%%%%%%%%%%%%%%%%%%%%%%%%%%%%%%
%%%%%%%%%%%%%%%%%%%%%%%%%%%%%%%%%%%%%%%%%%%%%%%%%%%%%%%%%%%%
%%%%%%%%%%%%%%%%%%%%%%%%%%%%%%%%%%%%%%%%%%%%%%%%%%%%%%%%%%%%
\subsection{Anomalies of Onsager symmetries in $3+1$~D}
\label{subsec:3+1D-anomaly-U1V-SU2}
As in Sec.~\ref{sec:Consistency-with-parity-anomaly}, we use the mass classification in Table~\ref{table:mass-symmetry-3+1D} to diagnose the 't~Hooft anomalies on the lattice. The anomaly identification combines this classification with the known continuum fermion content and the exact lattice symmetries.

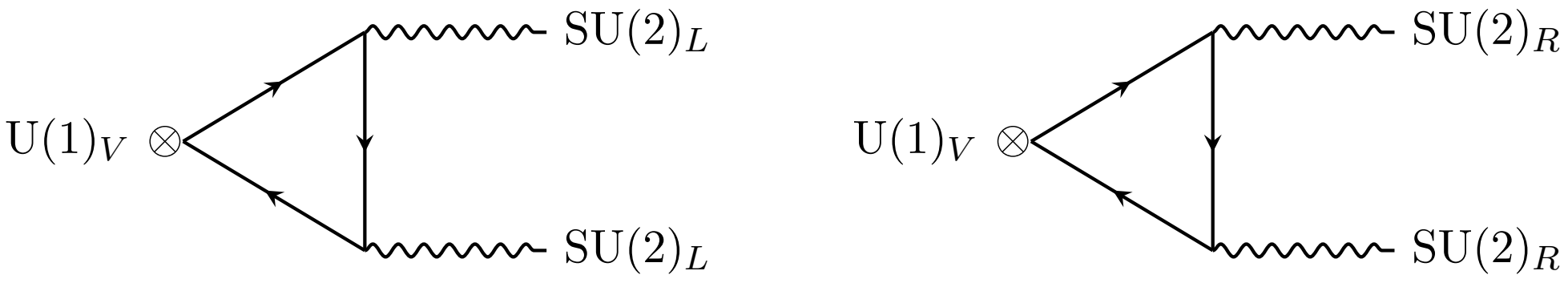
\begin{figure}[htbp]
  \centering
  \begin{tikzpicture}[scale=1.0,
      fermion/.style={thick, postaction={decorate}, decoration={markings, mark=at position 0.55 with {\arrow{stealth}}}},
      gauge/.style={thick, decorate, decoration={snake, amplitude=1.5pt, segment length=6pt}}]
    \begin{scope}[shift={(0,0)}]
      \node at (-0.15,0) {$\otimes$};
      \node[left] at (-0.3,0) {$\mathrm{U}(1)_V$};
      \draw[fermion] (0,0) -- (1.5,0.9);
      \draw[fermion] (1.5,0.9) -- (1.5,-0.9);
      \draw[fermion] (1.5,-0.9) -- (0,0);
      \draw[gauge] (1.5,0.9) -- (3.0,0.9) node[right] {$\mathrm{SU}(2)_L$};
      \draw[gauge] (1.5,-0.9) -- (3.0,-0.9) node[right] {$\mathrm{SU}(2)_L$};
    \end{scope}
    \begin{scope}[shift={(7,0)}]
      \node at (-0.15,0) {$\otimes$};
      \node[left] at (-0.3,0) {$\mathrm{U}(1)_V$};
      \draw[fermion] (0,0) -- (1.5,0.9);
      \draw[fermion] (1.5,0.9) -- (1.5,-0.9);
      \draw[fermion] (1.5,-0.9) -- (0,0);
      \draw[gauge] (1.5,0.9) -- (3.0,0.9) node[right] {$\mathrm{SU}(2)_R$};
      \draw[gauge] (1.5,-0.9) -- (3.0,-0.9) node[right] {$\mathrm{SU}(2)_R$};
    \end{scope}
  \end{tikzpicture}
  \caption{Triangle diagrams giving the mixed 't~Hooft anomaly between $\mathrm{U}(1)_V$ and $\mathrm{SU}(2)_L$ (left) and between $\mathrm{U}(1)_V$ and $\mathrm{SU}(2)_R$ (right) in the continuum theory.}
  \label{fig:3+1D-triangle-U1V-SU2}
\end{figure}

In the continuum, the left-handed Weyl fermions $\psi_{1+}$ and $\psi_{2+}$ form a doublet of $\mathrm{SU}(2)_L$, the right-handed ones $\psi_{3-}$ and $\psi_{4-}$ form a doublet of $\mathrm{SU}(2)_R$, and all of them have charge one under $\mathrm{U}(1)_V$.
The triangle diagrams in Fig.~\ref{fig:3+1D-triangle-U1V-SU2} then give a mixed 't~Hooft anomaly between $\mathrm{U}(1)_V$ and $\mathrm{SU}(2)_{L/R}$, whose coefficient is proportional to $\mathrm{tr}_{L/R} [ Q_V T^a T^b ] = \frac{1}{2} \delta^{ab}$ with $T^a = \sigma_a/2$, with opposite signs for $L$ and $R$~\cite{Adler:1969gk,Bell:1969ts,tHooft:1979rat}.
Moreover, since each of $\mathrm{SU}(2)_L$ and $\mathrm{SU}(2)_R$ acts on a single Weyl doublet, each of them also has the global anomaly of Ref.~\cite{Witten:1982fp}.
On the other hand, the diagonal subgroup $\mathrm{SU}(2)_V$ acts on two Weyl doublets of opposite chirality, so that $\mathrm{U}(1)_V \times \mathrm{SU}(2)_V$ is free of anomalies.
Accordingly, the system cannot be trivially gapped without breaking $\mathrm{SU}(2)_L \times \mathrm{SU}(2)_R$ down to a subgroup free of these anomalies.

On the lattice, $\mathrm{U}(1)_V$ and $\mathrm{SU}(2)_{L/R}$ are generated in the continuum limit by $Q_0$ and $\mathcal{Q}^{L/R}_i$ in Eq.~\eqref{eq:3+1D-chiral-charges}, as seen in Sec.~\ref{subsec:Onsager-charges-3+1D}.
Table~\ref{table:mass-symmetry-3+1D} shows that the structure expected from the continuum is realized by these exact symmetries of the lattice Hamiltonian.
The on-site mass $\delta H^{(0)}$ given by~\eqref{eq:on-site-mass-3+1D} commutes with $Q_0$ and all $G_{ij}$ but with none of $Q_i$, i.e.\ it explicitly breaks $\mathrm{SU}(2)_L \times \mathrm{SU}(2)_R$ down to $\mathrm{SU}(2)_V$ while preserving $\mathrm{U}(1)_V$, which is consistent with the absence of anomalies of $\mathrm{U}(1)_V \times \mathrm{SU}(2)_V$.
Within the classification in the table, no bilinear mass term commutes with all of $\mathcal{Q}^{L}_i$ or with all of $\mathcal{Q}^{R}_i$ ($i = x, y, z$) on the lattice.
This is consistent with the anomalies of $\mathrm{U}(1)_V$ and $\mathrm{SU}(2)_{L/R}$ in the continuum limit, whose symmetries are generated by the exactly conserved Onsager charges, i.e.\ these symmetries are emanant~\cite{Cheng:2022sgb,Seiberg:2023cdc}.
Note, however, that the table contains only the bilinear mass terms within a unit cell.
As shown below, the symmetries generated by all the Onsager charges, without the lattice $\mathrm{C}\mathrm{P}\mathrm{T}$ symmetry, admit a deformation commuting with all the Onsager charges that gaps the system at a coupling of the lattice scale.
Hence, with the Onsager charges alone, the anomaly is trivial on the lattice, i.e.\ of order one, in contrast to its infinite order in the continuum~\cite{Lew-Smith:2026jqb}, so that the anomaly is not emanant from the Onsager symmetries alone.
As in $1+1$~D~\cite{Lew-Smith:2026jqb}, the lattice $\mathrm{C}\mathrm{P}\mathrm{T}$ symmetry is needed to reproduce the anomaly on the lattice.
In this sense, the anomaly is emanant from the Onsager symmetries together with the lattice $\mathrm{C}\mathrm{P}\mathrm{T}$ symmetry.

The chiral $\mathrm{U}(1)_A$ symmetry is generated by the conserved charge $Q_A$ given by Eq.~\eqref{eq:3+1D-QA} in Sec.~\ref{subsec:Onsager-charges-3+1D}.
It is straightforward to check that $Q_A$ commutes with none of the mass terms in Table~\ref{table:mass-symmetry-3+1D},
which is consistent with the chiral anomalies of $\mathrm{U}(1)_A$~\cite{Adler:1969gk,Bell:1969ts}.\footnote{
The chiral anomaly of the staggered fermion system in the Hamiltonian formalism has been computed explicitly from the conserved currents in Ref.~\cite{Aoki:2025vtp}.}

We next discuss the order of these anomalies.
In the continuum, the chiral anomaly and the anomalies of $\mathrm{U}(1)_V$ and $\mathrm{SU}(2)_{L/R}$ in Fig.~\ref{fig:3+1D-triangle-U1V-SU2} are of infinite order, whereas on the lattice the anomalies of the Onsager symmetries can be of finite order, as in the $1+1$~D staggered fermion~\cite{Lew-Smith:2026jqb}.

Indeed, already a single copy of the $3+1$~D system admits a deformation of the Hamiltonian that commutes with all the Onsager charges,
\begin{align}
  \label{eq:3+1D-single-copy-MW}
  M_{\mathrm{W}} &:= -\mathrm{i} g \sum_{\boldsymbol{r}} (-1)^{x} \Big[ a(\boldsymbol{r})\, a(\boldsymbol{r}+\hat{x}+\hat{y}) + b(\boldsymbol{r})\, b(\boldsymbol{r}+\hat{x}+\hat{y}) \Big] \notag \\
  &= -2\mathrm{i} g \sum_{\boldsymbol{r}} (-1)^{x} \Big( \chi^\dagger(\boldsymbol{r})\, \chi(\boldsymbol{r}+\hat{x}+\hat{y}) - \chi^\dagger(\boldsymbol{r}+\hat{x}+\hat{y})\, \chi(\boldsymbol{r}) \Big) \, ,
\end{align}
with a real coupling $g$.
It commutes with $Q_0$, and is invariant under the translations $T^{(b)}_{\hat{i}}$ in Eq.~\eqref{eq:def:translation-op-for-a-or-b} and their inverses, since the sign $\zeta_i(\boldsymbol{r})\,\zeta_i(\boldsymbol{r}+\hat{x}+\hat{y})$ compensates the change of $(-1)^x$.
Every charge in Eq.~\eqref{eq:def-onsagercharge-Qg-multishift} is obtained by conjugating $Q_0$ with a product of these translations, and hence commutes with $M_{\mathrm{W}}$, and so do their commutators~\eqref{eq:Onsd-Q-Q} and all the charges in Eq.~\eqref{eq:def-conserved-charge-G}.
These include $Q_0$, $Q_i$, $G_{ij}$, and also the axial charge $Q_A$ in Eq.~\eqref{eq:3+1D-QA}, which is one of the charges in Eq.~\eqref{eq:def-conserved-charge-G}.

On the other hand, $M_{\mathrm{W}}$ does not commute with the Hamiltonian $H$ given by Eq.~\eqref{eq:staggered-fermion-Hamiltonian-3+1D}.
As single-particle matrices, the hopping terms $h_x$, $h_y$ and $h_z$ of $H$ along $\hat{x}$, $\hat{y}$ and $\hat{z}$ anticommute with each other, and $M_{\mathrm{W}}$ anticommutes with $h_x$ and $h_y$ but commutes with $h_z$.
Therefore, the square of the single-particle matrix of $H + M_{\mathrm{W}}$ is $h_x^2 + h_y^2 + (h_z + M_{\mathrm{W}})^2$, and its eigenvalues, the single-particle energies $\varepsilon$, satisfy
\begin{align}
  \label{eq:3+1D-single-copy-MW-dispersion}
  \varepsilon(\boldsymbol{k})^2 = 4 \sin^2 k_x + 4 \sin^2 k_y + \big( 2 \sin k_z + 4 g \cos (k_x + k_y) \big)^2 \, ,
\end{align}
where $\boldsymbol{k}$ runs over the momenta of the original lattice.
For $g = 0$, the spectrum vanishes at the eight momenta $\boldsymbol{k} \in \{0,\pi\}^3$, which we call the Dirac points, since the low-energy Dirac fermions in Eq.~\eqref{eq:Matrix-Fermion-3+1D-2-flavor} are built from the modes there.
For $\vert g \vert \le 1/2$, the spectrum has zeros at $k_x, k_y \in \{0, \pi\}$ and $\sin k_z = - 2 g \cos(k_x+k_y)$, i.e.\ the zeros at $k_z = 0$ and $k_z = \pi$ move along $k_z$ and merge at $\sin k_z = \pm 1$ when $\vert g \vert = 1/2$.
For $\vert g \vert > 1/2$, the condition $\sin k_z = - 2 g \cos(k_x+k_y) = \mp 2g$ has no solution, so that there is no zero-energy single-particle state and the system is gapped with a unique ground state.
Therefore, the anomaly of the symmetries generated by the Onsager charges is of order one, i.e.\ trivial, on the lattice.
Since $M_{\mathrm{W}}$ commutes with $Q_A$, this holds even for the anomaly involving $Q_0$ and $Q_A$, which carries the chiral anomaly in the continuum.

This does not contradict the infinite order of the anomalies in the continuum.
In the continuum limit, $M_{\mathrm{W}}$ becomes the flavor-singlet axial-vector term,
\begin{align}
  4g \sum_{\boldsymbol{R}} \Psi^{\dagger}(\boldsymbol{R}) \left( \gamma_5 \alpha_3 \otimes \mathbbm{1}_{2\times 2} \right) \Psi(\boldsymbol{R}) \, ,
\end{align}
%$4g \sum_{\boldsymbol{R}} \Psi^{\dagger}(\boldsymbol{R}) \left( \gamma_5 \alpha_3 \otimes \mathbbm{1}_{2\times 2} \right) \Psi(\boldsymbol{R})$,
which is not a mass term.
It preserves $\mathrm{U}(1)_V \times \mathrm{SU}(2)_L \times \mathrm{SU}(2)_R$ and only displaces the gapless points, so that the system remains gapless.
The gap opens only for $\vert g \vert > 1/2$, i.e.\ at a coupling of the lattice scale.
In the continuum theory, the axial-vector term only moves the zeros of the spectrum apart and never removes them.\footnote{A similar situation arises already in quantum mechanics, where an anomaly-free symmetry becomes anomalous in the infrared (see Sec.~II and App.~B of~\cite{Lew-Smith:2026jqb}), and in the $1+1$~D staggered fermion, where the $\mathrm{U}(1) \times \mathbb{R}$ symmetry generated by the vector charge and an unquantized charge flowing to the axial charge is anomaly-free on the lattice but carries the chiral anomaly in the continuum limit (see Sec.~IV~C of~\cite{Lew-Smith:2026jqb}).}

More generally, consider $N_f$ copies $\chi_f = \frac{1}{2}(a_f + \mathrm{i}\, b_f)$ ($f = 1, \dots, N_f$) of the $3+1$~D system with the Onsager charges $Q_0 := \sum_f Q_0^{(f)}$ and $Q_i := \sum_f Q_i^{(f)}$, where $Q^{(f)}$ denotes the charge~\eqref{eq:def-onsagercharge-Qi-singleshift} of the $f$-th copy.
The most general local deformation of the Hamiltonian commuting with $Q_0$ and $Q_i$ ($i = x,y,z$) is
\begin{align}
  \label{eq:3+1D-general-Onsager-deformation}
  \delta H = - \frac{\mathrm{i}}{2} \sum_{f,f'=1}^{N_f} \sum_{\boldsymbol{n} \in \mathbb{Z}^3} \sum_{\boldsymbol{r}} g^{ff'}_{\boldsymbol{n}}\, (-1)^{x(n_y+n_z) + y\, n_z} \Big[ a_f(\boldsymbol{r})\, a_{f'}(\boldsymbol{r}+\boldsymbol{n}) + b_f(\boldsymbol{r})\, b_{f'}(\boldsymbol{r}+\boldsymbol{n}) \Big] \, ,
\end{align}
with real couplings $g^{ff'}_{\boldsymbol{n}}$. Since the terms with $(f,f',\boldsymbol{n})$ and $(f',f,-\boldsymbol{n})$ represent the same operator, we fix this redundancy by $g^{f'f}_{-\boldsymbol{n}} = -(-1)^{s(\boldsymbol{n})} g^{ff'}_{\boldsymbol{n}}$ with $s(\boldsymbol{n}) := n_x n_y + n_y n_z + n_z n_x$.
As in Ref.~\cite{Lew-Smith:2026jqb}, the operator $e^{\mathrm{i}\pi Q_i/2}e^{-\mathrm{i}\pi Q_0/2}$ shifts $a_f$ by $\hat{i}$ and $b_f$ by $-\hat{i}$. This excludes local terms mixing $a$ and $b$ and also excludes interactions, for local deformations on a sufficiently large lattice. The remaining condition fixes the phase factor through the sign functions~\eqref{eq:3+1D-sign-functions}.
$M_{\mathrm{W}}$ in Eq.~\eqref{eq:3+1D-single-copy-MW} is the case $N_f = 1$ with $g_{\pm(\hat{x}+\hat{y})} = g$ as the only nonzero couplings.
Since $s(\hat{x}+\hat{y}) = 1$, the above convention gives $g_{-\boldsymbol{n}} = g_{\boldsymbol{n}}$, which is allowed.
In contrast, in $1+1$~D the couplings within a single copy are odd in $\boldsymbol{n}$, $g_{-\boldsymbol{n}} = -g_{\boldsymbol{n}}$, and a single copy cannot be gapped~\cite{Lew-Smith:2026jqb}.
% \begin{align}
%   \label{eq:3+1D-two-copy-mass}
%   M_\mu := \frac{\mathrm{i} g}{2} \sum_{\boldsymbol{r}} \Big( a_1(\boldsymbol{r})\, a_2(\boldsymbol{r}) + b_1(\boldsymbol{r})\, b_2(\boldsymbol{r}) \Big)
%   = \mathrm{i} g \sum_{\boldsymbol{r}} \Big( \chi_1^\dagger(\boldsymbol{r}) \chi_2(\boldsymbol{r}) - \chi_2^\dagger(\boldsymbol{r}) \chi_1(\boldsymbol{r}) \Big) \, ,
% \end{align}

We further impose the lattice $\mathrm{C}\mathrm{P}\mathrm{T}$ symmetry, which acts as $a_f(\boldsymbol{r}) \to a_f(-\boldsymbol{r})$, $b_f(\boldsymbol{r}) \to b_f(-\boldsymbol{r})$ and $\mathrm{i} \to -\mathrm{i}$, in the same way as the lattice CPT symmetry of Ref.~\cite{Lew-Smith:2026jqb}.
It requires $g^{ff'}_{-\boldsymbol{n}} = - g^{ff'}_{\boldsymbol{n}}$.

In particular, $g^{ff'}_{\boldsymbol{0}} = 0$, and $g^{ff}_{\boldsymbol{n}} = 0$ for odd $s(\boldsymbol{n})$, so that $M_{\mathrm{W}}$ is $\mathrm{C}\mathrm{P}\mathrm{T}$-odd.
In momentum space, the phase factor in Eq.~\eqref{eq:3+1D-general-Onsager-deformation} only shifts the momentum by a vector whose components are $0$ or $\pi$.
The single-particle Hamiltonian thus maps the Dirac points $\boldsymbol{k} \in \{0,\pi\}^3$ among themselves, and on them the terms with $\boldsymbol{n}$ and $-\boldsymbol{n}$ cancel because $g^{ff'}_{\boldsymbol{n}} + g^{ff'}_{-\boldsymbol{n}} = 0$.
The single-particle Hamiltonian thus vanishes at the Dirac points for any couplings, and zero modes remain for any $N_f$.
Here we assume periodic boundary conditions with even $L_i$, local deformations on a sufficiently large lattice, and $\mathrm{C}\mathrm{P}\mathrm{T}$ acting in the same way on every copy.
Therefore, no deformation that preserves the Onsager charges and $\mathrm{C}\mathrm{P}\mathrm{T}$ gaps the system for any $N_f$. 
The Onsager symmetries together with $\mathrm{C}\mathrm{P}\mathrm{T}$ thus reproduce the infinite order of the continuum anomalies already on the lattice.
Hence, to reproduce on the lattice the infinite order of the anomalies of $\mathrm{U}(1)_V$ and $\mathrm{SU}(2)_{L/R}$, the lattice $\mathrm{C}\mathrm{P}\mathrm{T}$ symmetry is necessary. With the Onsager charges alone, the anomaly is trivial on the lattice already for a single copy.
This is in contrast to $1+1$~D, where the Onsager charges alone give an anomaly of order two and $\mathrm{C}\mathrm{P}\mathrm{T}$ raises it to infinite order~\cite{Lew-Smith:2026jqb}.

Note that this argument relies on imposing $Q_0$ and all $Q_i$ ($i = x,y,z$) simultaneously.
The chiral anomaly of $\mathrm{U}(1)_A$ with $\mathrm{C}\mathrm{P}\mathrm{T}$ is not covered by this argument.
As shown above, without $\mathrm{C}\mathrm{P}\mathrm{T}$, the anomaly involving $Q_0$ and $Q_A$ is of order one on the lattice, since $M_{\mathrm{W}}$ commutes with $Q_A$.
With $\mathrm{C}\mathrm{P}\mathrm{T}$, however, $Q_A$ is not quantized, and $e^{\mathrm{i}\theta Q_A}$ does not shift the Majorana fermions, so that it excludes neither interactions nor translation-breaking terms, and the argument above does not apply.
We leave the order of the anomaly of $Q_0$, $Q_A$ and $\mathrm{C}\mathrm{P}\mathrm{T}$ for future work.

%%%%%%%%%%%%%%%%%%%%%%%%%%%%%%%%%%%%%%%%%%%%%%%%%%%%%%%%%%%%%%%%%%%%%%%
%%%%%%%%%%%%%%%%%%%%%%%%%%%%%%%%%%%%%%%%%%%%%%%%%%%%%%%%%%%%%%%%%%%%%%%
%%%%%%%%%%%%%%%%%%%%%%%%%%%%%%%%%%%%%%%%%%%%%%%%%%%%%%%%%%%%%%%%%%%%%%%

\subsection{Onsager charges in $2+1$~D boundary theory}
\label{subsec:3+1D-edgemode-onelinkmass}
Here, we derive the edge modes on the $2+1$~D boundary of the $3+1$~D system with a one-link mass $\delta H^{(1)}_z$ given by Eq.~\eqref{eq:one-link-mass-3+1D} in the same way as in Sec.~\ref{subsec:2+1D-edgemode-onelinkmass},
and show that the Onsager ladder is realized in the $2+1$~D boundary theory as we have seen in the $1+1$~D case.
\subsubsection{Derivation of the edge modes}
\label{subsubsec:derivation-2+1Dedgemodes}
As in Sec.~\ref{subsubsec:derivation-1+1Dedgemodes}, we take $L_z = 2N_z$ with $N_z$ even and impose the periodic boundary condition.
We consider the Hamiltonian
\begin{align}
  H_{DW} = H + M_z \, ,
\end{align}
where $H$ is the Hamiltonian of the $3+1$~D staggered fermion system~\eqref{eq:Dirac-Hamiltonian-3+1D} and $M_z$ is defined by
\begin{align}
  M_z &:= \mathrm{i}  \sum_{\boldsymbol{R}} m \theta(R_z) \Psi ^{\dagger} (\boldsymbol{R}) ( \gamma_0 \gamma_5  \otimes \sigma_3  )  \Psi  (\boldsymbol{R}) \, ,
\end{align}
i.e.\ the one-link mass $\delta H^{(1)}_z$ in Eq.~\eqref{eq:one-link-mass-3+1D} with $m$ replaced by $m \theta(R_z)$ in each unit cell, which changes the hopping on the links $(z, z+1)$ with $z = 2R_z$ to $1 - m \theta(R_z)$,
with
\begin{align}
    \label{eq:3+1D-mass-profile}
    \theta(R_z) &= \begin{cases}
        1 & 0 \leq R_z \leq \frac{N_z}{2}-1  \, , \\
        -1 & \frac{N_z}{2} \leq R_z \leq N_z - 1  \, . 
    \end{cases}
\end{align}
By performing the Wick rotation of the Hamiltonian $H_{DW}$, we obtain the Euclidean action of the domain-wall fermion system, which is given by
\begin{align}
\label{eq:3+1D-DW-Euclidean-action}
S&= \int \mathrm{d}t \sum _{\boldsymbol{R}} \bar{\Psi} (\boldsymbol{R},t) \Big[ (\gamma_0   \otimes \mathbbm{1}_{2\times 2}) \partial_t + \sum_{i=1}^3 \big( (\gamma_i \otimes \mathbbm{1}_{2\times 2} ) \nabla_i + \mathrm{i} \Gamma^i \Delta_i \big) + \mathrm{i} \Gamma^3 m \theta(R_z)  \Big] \Psi (\boldsymbol{R},t) \, ,
\end{align}
where $\Gamma^i =  \gamma_5 \otimes \sigma_i^T$ and $\Gamma^3 =  \gamma_5 \otimes \sigma_3^T$,
and we have used the gamma matrices in the Euclidean space defined by $\gamma_0^E = \gamma_0$, $\gamma_i^E = \mathrm{i} \gamma_i$ ($i=1,2,3$) and we omitted the superscript $E$ for simplicity.
After the Fourier transformation in the $x$ and $y$ directions, the action can be rewritten as
\begin{align}
  \label{eq:3+1D-DW-Euclidean-action-Fourier}
  S &= \int \mathrm{d} p^0 \sum_{p_x,p_y \in \mathrm{BZ}} \sum_{R_z=0}^{N_z-1} \bar{\Psi} (p, R_z) \big( \slashed{D}^p(p) + \slashed{D}^z ( R_z)   \big) \Psi (p, R_z) \, , 
\end{align}
where we denote momentum $p = (p^0, p_x, p_y)$ in the Brillouin zone (BZ) given by $p_i \in [-\pi, \pi]$ ($i=x,y$), and we have defined the Dirac operators as follows,
\begin{align}
  \label{eq:3+1D-Diracop-txy}
    \slashed{D}^p(p) &:= \mathrm{i} \slashed{p} _0  + \sum_{i=1,2} \mathrm{i} \big( \gamma_i \sin (p_i) - \Gamma^i (1 - \cos (p_i))  \big) \, , \\
    \label{eq:3+1D-Diracop-z}
    \slashed{D}^z (R_z) &:=  \gamma_3 \nabla_3 + \mathrm{i} \Gamma^3  \big( \Delta_3 +  m\theta(R_z) \big) \, .
\end{align}

Since the gamma matrices and $\Gamma^i$ mutually anticommute, the cross terms cancel and
\begin{align}
  \label{eq:3+1D-DdaggerD-decomposition}
  \big( \slashed{D}^p + \slashed{D}^z \big)^\dagger \big( \slashed{D}^p + \slashed{D}^z \big)
  = \slashed{D}^{p\dagger} \slashed{D}^p + \slashed{D}^{z\dagger} \slashed{D}^z \, , \qquad
  \slashed{D}^{p\dagger} \slashed{D}^p = p_0^2 + 2 \sum_{i=1,2} \big( 1 - \cos (p_i) \big) \, .
\end{align}
Both terms are positive semi-definite, and the first one vanishes only at $p = 0$.
The zero modes therefore satisfy $p = 0$ and
\begin{align}
  \label{eq:3+1D-reduced-eom-Dz}
  \slashed{D}^z(R_z)\, \Psi(R_z) = 0 \, .
\end{align}

Let us compute the equation of motion (EOM) for the zero modes in Eq.~\eqref{eq:3+1D-reduced-eom-Dz}.
The EOM can be rewritten as
\begin{align}
  P_+ \Psi(R_z+1) + P_- \Psi(R_z-1) - ( 1 - m \theta(R_z) ) \Psi(R_z) = 0 \, ,
\end{align}
where the projection operators are defined by
\begin{align}
  P_{\pm} :=   \frac{1}{2} \big( \mathbbm{1}_{8\times 8} \pm (  \sigma_3 \otimes \sigma_1 \otimes \sigma_3 ) \big) \, .
\end{align}
Accordingly, by denoting the eigenmode of $P_{\pm}$ as $P_{\pm} \Psi_{\pm} = \Psi_{\pm}$,
we obtain the following two equations,
\begin{align}
  \label{eq:3+1D-eom-Psi+}
   \Psi_+(R_z+1)  - ( 1 - m \theta(R_z) ) \Psi_+(R_z) &= 0 \, , \\
  \label{eq:3+1D-eom-Psi-}
   \Psi_-(R_z-1) - ( 1 - m \theta(R_z) ) \Psi_-(R_z) &= 0 \, .
\end{align}
From these equations~\eqref{eq:3+1D-eom-Psi+}\eqref{eq:3+1D-eom-Psi-},
we find that
\begin{align}
  \text{if $ 0 < m < 2$,} \quad \begin{cases}
    \text{$\Psi_+$ is localized around $R_z \sim 0$,} \\
    \text{$\Psi_-$ is localized around $R_z \sim \frac{N_z}{2}$,}
  \end{cases} \\
  \text{if $ -2 < m < 0$,} \quad \begin{cases}
    \text{$\Psi_-$ is localized around $R_z \sim 0$,} \\
    \text{$\Psi_+$ is localized around $R_z \sim \frac{N_z}{2}$,}
  \end{cases} 
\end{align}

In the following, we take $0 < m < 2$ and use the isolated-wall limit, in which $\Psi_+$ and $\Psi_-$ are localized around $R_z \sim 0$ and $R_z \sim \frac{N_z}{2}$, respectively.

To identify the localized fermions, we perform the unitary transformation $\Psi \to U \Psi$ with
\begin{align}
  \label{eq:3+1D-unitarymatrix-U-lambda1}
  U &= \mathbbm{1}_{2\times 2 } \otimes \Lambda_1 \otimes \mathbbm{1}_{2\times 2 } \, , \quad \text{with} \quad \Lambda_1 = \frac{1}{\sqrt{2}} \begin{pmatrix}
    1 & 1 \\
    1 & -1
  \end{pmatrix} \, ,
\end{align}
which satisfies $\Lambda_1 \sigma_1 \Lambda_1 ^{-1} = \sigma_3$, $\Lambda_1 \sigma_2 \Lambda_1 ^{-1} = -\sigma_2$ and $\Lambda_1 \sigma_3 \Lambda_1 ^{-1} = \sigma_1$.
Here and in the projection operators $P_\pm$, the first, second and third factors of the tensor products act on the spin, chirality and flavor indices of $\Psi$, respectively, and the flavor matrix $C$ acts as $(A \otimes B \otimes C) \Psi := (A \otimes B) \Psi C^T$.
The unitary transformation diagonalizes the projection operators as
\begin{align}
  \label{eq:3+1D-diagonalized-projection}
  U P_\pm U^{-1} = \frac{1}{2} \big( \mathbbm{1}_{8\times 8} \pm ( \sigma_3 \otimes \sigma_3 \otimes \sigma_3 ) \big) \, ,
\end{align}
and the fermion becomes
\begin{align}
  \label{eq:3+1D-U-Psi}
  U \Psi = \frac{N_0}{\sqrt{2}} \begin{pmatrix}
    \psi_{1+} + \psi_{3-} & \psi_{2+} + \psi_{4-} \\
    \psi_{1+} - \psi_{3-} & \psi_{2+} - \psi_{4-}
  \end{pmatrix} \, .
\end{align}
Since $\sigma_3 \otimes \sigma_3 \otimes \sigma_3$ multiplies each component of $U\Psi$ by the product of the signs of its spin, chirality and flavor indices, $U P_+ U^{-1}$ and $U P_- U^{-1}$ each pick out four of the eight components of $U \Psi$.
Writing the upper and lower components of the two-component spinors in Eq.~\eqref{eq:Weyl-components-3+1D} as $\psi_{1+}=(\psi_{1+}^{\uparrow},\psi_{1+}^{\downarrow})^T$ and similarly for the other spinors, we obtain a two-flavor two-component Dirac fermion localized on each wall.
\begin{align}
  \label{eq:3+1D-edge-fermion-0}
  \hat{\Psi} &:= \begin{pmatrix}
    \hat{\psi}_{1+} & \hat{\psi}_{2+} \\
    \hat{\psi}_{1-} & \hat{\psi}_{2-}
  \end{pmatrix}
  = \frac{1}{2} \begin{pmatrix}
    \psi_{1+}^{\uparrow} + \psi_{3-}^{\uparrow} &&& \psi_{2+}^{\uparrow} - \psi_{4-}^{\uparrow} \\
    \psi_{1+}^{\downarrow} - \psi_{3-}^{\downarrow} &&& \psi_{2+}^{\downarrow} + \psi_{4-}^{\downarrow}
  \end{pmatrix}
  \quad \text{at} \ R_z \sim 0 \, , \\
  \label{eq:3+1D-edge-fermion-Nz2}
  \check{\Psi} &:= \begin{pmatrix}
    \check{\psi}_{1+} & \check{\psi}_{2+} \\
    \check{\psi}_{1-} & \check{\psi}_{2-}
  \end{pmatrix}
  = \frac{1}{2} \begin{pmatrix}
    \psi_{1+}^{\uparrow} - \psi_{3-}^{\uparrow} &&& \psi_{2+}^{\uparrow} + \psi_{4-}^{\uparrow} \\
    \psi_{1+}^{\downarrow} + \psi_{3-}^{\downarrow} &&& \psi_{2+}^{\downarrow} - \psi_{4-}^{\downarrow}
  \end{pmatrix}
  \quad \text{at} \ R_z \sim \frac{N_z}{2} \, .
\end{align}
The components of $\hat{\Psi}$ and $\check{\Psi}$ are those of $U \Psi_+$ and $U \Psi_-$, respectively, up to the factor $\sqrt{2}$.
In both cases, the row index of $\hat{\Psi}$ and $\check{\Psi}$ is the spin index and the column index is the flavor index.

We return to the Minkowski gamma matrices of Eq.~\eqref{eq:Dirac-Hamiltonian-3+1D}. For the $2+1$~D fermions on the walls, we define
\begin{align}
  \label{eq:3+1D-edge-gamma}
  \hat{\gamma}_0 := \sigma_3 \, , \qquad
  \hat{\gamma}_1 := - \mathrm{i} \sigma_2 \, , \qquad
  \hat{\gamma}_2 := \mathrm{i} \sigma_1 \, ,
\end{align}
These matrices obey $\{\hat{\gamma}_\mu,\hat{\gamma}_\nu\}=2\eta_{\mu\nu}$ with $\eta_{\mu\nu}=\mathrm{diag}(1,-1,-1)$. We set $\hat{\beta}=\hat{\gamma}_0$ and $\hat{\alpha}_i=\hat{\gamma}_0\hat{\gamma}_i$, so that $\hat{\alpha}_1=-\sigma_1$ and $\hat{\alpha}_2=-\sigma_2$. Projecting the wall-parallel kinetic terms $(\alpha_i\otimes\mathbbm{1}_{2\times2})\nabla_i$ ($i=x,y$) of Eq.~\eqref{eq:Dirac-Hamiltonian-3+1D} onto the zero modes~\eqref{eq:3+1D-edge-fermion-0} and \eqref{eq:3+1D-edge-fermion-Nz2} gives the following continuum expression.
\begin{align}
  \label{eq:3+1D-edge-Hamiltonian-continuum}
  H_{0} &= \frac{\mathrm{i}}{2} \int \mathrm{d}^2 R \sum_{i=1,2} \hat{\Psi}^\dagger (\hat{\alpha}_i \otimes \mathbbm{1}_{2\times 2}) \partial_i \hat{\Psi} \, , \notag \\
  H_{N_z/2} &= \frac{\mathrm{i}}{2} \int \mathrm{d}^2 R \sum_{i=1,2} \check{\Psi}^\dagger (\hat{\alpha}_i \otimes \mathbbm{1}_{2\times 2}) \partial_i \check{\Psi} \, ,
\end{align}
for the walls at $R_z \sim 0$ and $R_z \sim \frac{N_z}{2}$, respectively, where $\partial_{1,2} \equiv \partial_{x,y}$.
Each wall thus hosts a two-flavor two-component Dirac fermion in $2+1$~D.

%%%%%%%%%%%%%%%%%%%%%%%%%%%%%%%%%%%%%%%%%%%%%%%%%%%%%%%%%%%%%%%%%%%%%%%
%%%%%%%%%%%%%%%%%%%%%%%%%%%%%%%%%%%%%%%%%%%%%%%%%%%%%%%%%%%%%%%%%%%%%%%
\subsubsection{Onsager ladder from $3+1$~D to $2+1$~D}
\label{subsubsec:3+1Dto2+1D-OnsagerLadder}
So far, we have seen that the one-link mass $\delta H^{(1)}_z$ with the kink profile yields on each of the two domain walls a $2+1$~D boundary system consisting of a two-flavor two-component Dirac fermion.
As shown in Table~\ref{table:mass-symmetry-3+1D}, $\delta H^{(1)}_z$ preserves several discrete symmetries of the $3+1$~D lattice. They include the shifts $S_x$ and $S_y$ along the wall, the reflections $\mathrm{R}_x$ and $\mathrm{R}_y$, time reversal $\mathrm{T}$, and charge conjugation $\mathrm{C}$ and $\mathcal{C}$.
Since the kink profile $\theta(R_z)$ depends only on $z$ and none of these symmetries changes the $z$-coordinate, they remain exact symmetries of the whole system including the domain walls and act on the boundary systems.
On the other hand, $S_z$, $\mathrm{R}_z$, $\mathrm{P}$ and $\mathcal{T}$, which involve the $z$-direction, are broken.
Furthermore, the Onsager charges $Q_0$, $Q_x$, $Q_y$ and $G_{xy}$ are also exactly conserved.

Here, we discuss the physical meaning of these Onsager charges in the $2+1$~D boundary systems.
We then show that the Onsager charges reproduce in the boundary systems the same structure of the symmetries and the anomalies as in the genuine $2+1$~D staggered fermion system, i.e.\ that the Onsager ladder introduced in Sec.~\ref{subsec:new-conserved-charges-and-onsager-algebra-in-d+1D-systems} and first realized in Sec.~\ref{subsubsec:2+1Dto1+1D-OnsagerLadder} is realized from $3+1$~D to $2+1$~D.

In the following, we take $0 < m < 2$ and focus on the boundary system around $R_z \sim 0$.
In the continuum limit, the remnant Onsager charges $Q_x$, $Q_y$ and $G_{xy}$ act on the boundary modes~\eqref{eq:3+1D-edge-fermion-0} as
\begin{align}
  \label{eq:3+1D-edge-Onsager-action}
  \lim_{N \to \infty} [ Q_x , \hat{\Psi} ] &= ( \mathbbm{1}_{2\times 2} \otimes \sigma_1^T )\, \hat{\Psi} \, , \notag \\
  \lim_{N \to \infty} [ Q_y , \hat{\Psi} ] &= ( \mathbbm{1}_{2\times 2} \otimes \sigma_2^T )\, \hat{\Psi} \, , \notag \\
  \lim_{N \to \infty} [ G_{xy} , \hat{\Psi} ] &= 2 ( \mathbbm{1}_{2\times 2} \otimes \sigma_3^T )\, \hat{\Psi} \, ,
\end{align}
where the first and second factors of the tensor products act on the spin and flavor indices of $\hat{\Psi}$, respectively, as $(A \otimes B) \hat{\Psi} := A \hat{\Psi} B^T$.
Therefore, the three remnant Onsager charges generate the flavor $\mathrm{SU}(2)$ symmetry of the two-flavor Dirac fermion in the boundary system~\cite{Misumi:2026ckr}.

In addition, the exact discrete symmetries defined in the bulk act on the boundary modes~\eqref{eq:3+1D-edge-fermion-0} as
\begin{align}
  \label{eq:3+1D-edge-discrete-action}
  S_x &: \quad \hat{\Psi}(\boldsymbol{R}) \to - ( \mathbbm{1}_{2\times 2} \otimes \sigma_1^T )\, \hat{\Psi}(\boldsymbol{R}) \, , \notag \\
  S_y &: \quad \hat{\Psi}(\boldsymbol{R}) \to - ( \mathbbm{1}_{2\times 2} \otimes \sigma_2^T )\, \hat{\Psi}(\boldsymbol{R}) \, , \notag \\
  \mathrm{R}_x &: \quad \hat{\Psi}(\boldsymbol{R}) \to ( \sigma_2 \otimes \sigma_2^T )\, \hat{\Psi}(\tilde{R}_x(\boldsymbol{R})) \, , \notag \\
  \mathrm{R}_y &: \quad \hat{\Psi}(\boldsymbol{R}) \to ( \sigma_1 \otimes \sigma_1^T )\, \hat{\Psi}(\tilde{R}_y(\boldsymbol{R})) \, , \notag \\
  \mathrm{T} &: \quad \hat{\Psi}(\boldsymbol{R}) \to ( \sigma_2 \otimes \sigma_2^T )\, \hat{\Psi}(\boldsymbol{R}) \, , \qquad \mathrm{i} \to - \mathrm{i} \, , \notag \\
  \mathrm{C} &: \quad \hat{\Psi}(\boldsymbol{R}) \to ( \sigma_1 \otimes \sigma_1^T )\, \hat{\Psi}^{*}(\boldsymbol{R}) \, , \notag \\
  \mathcal{C} &: \quad \hat{\Psi}(\boldsymbol{R}) \to - \mathrm{i} ( \sigma_1 \otimes \sigma_3^T )\, \hat{\Psi}^{*}(\boldsymbol{R}) \, ,
\end{align}
where $\boldsymbol{R} = (R_x, R_y)$ denotes the position on the wall and $\tilde{R}_i(\boldsymbol{R})$ is the reflection of the $i$-th component.
Among them, the expressions for $\mathrm{T}$ and $\mathrm{C}$ hold already on the lattice, since these symmetries act on each site, while those for $S_x$, $S_y$, $\mathrm{R}_x$, $\mathrm{R}_y$ and $\mathcal{C}$, which do not map each unit cell to a unit cell, hold only in the continuum limit.

As in Eqs.~\eqref{eq:2+1D-Ccal}--\eqref{eq:2+1D-Tcal}, the products of the symmetries preserved by the domain walls define the flavor-singlet discrete symmetries on the boundary,
\begin{align}
  \label{eq:3+1D-edge-singlet-discrete}
  \mathcal{C}^{\mathrm{bdy}} := \mathrm{C} S_x \, , \qquad
  \mathcal{R}^{\mathrm{bdy}}_x := \mathrm{R}_x S_y \, , \qquad
  \mathcal{R}^{\mathrm{bdy}}_y := \mathrm{R}_y S_x \, , \qquad
  \mathcal{T}^{\mathrm{bdy}} := \mathrm{T} S_y \, ,
\end{align}
together with $\mathrm{P}^{\mathrm{bdy}} := \mathrm{R}_x \mathrm{R}_y$ and $\mathcal{P}^{\mathrm{bdy}} := \mathcal{R}^{\mathrm{bdy}}_x \mathcal{R}^{\mathrm{bdy}}_y$, which are exact symmetries of the lattice Hamiltonian with the domain walls.
They are different from $\mathcal{C}$, $\mathcal{R}_i$, $\mathcal{T}$ and $\mathrm{P}$ of the $3+1$~D system defined in Sec.~\ref{subsec:Discrete-symmetries-3+1D}.
By Eq.~\eqref{eq:3+1D-edge-discrete-action}, they act on the boundary fermion in the continuum limit as
\begin{align}
  \label{eq:3+1D-edge-singlet-discrete-action}
  \mathcal{C}^{\mathrm{bdy}} &: \quad \hat{\Psi}(\boldsymbol{R}) \to - ( \sigma_1 \otimes \mathbbm{1}_{2\times 2} )\, \hat{\Psi}^{*}(\boldsymbol{R}) \, , \notag \\
  \mathcal{R}^{\mathrm{bdy}}_x &: \quad \hat{\Psi}(\boldsymbol{R}) \to - ( \sigma_2 \otimes \mathbbm{1}_{2\times 2} )\, \hat{\Psi}(\tilde{R}_x(\boldsymbol{R})) \, , \notag \\
  \mathcal{R}^{\mathrm{bdy}}_y &: \quad \hat{\Psi}(\boldsymbol{R}) \to - ( \sigma_1 \otimes \mathbbm{1}_{2\times 2} )\, \hat{\Psi}(\tilde{R}_y(\boldsymbol{R})) \, , \notag \\
  \mathcal{T}^{\mathrm{bdy}} &: \quad \hat{\Psi}(\boldsymbol{R}) \to ( \sigma_2 \otimes \mathbbm{1}_{2\times 2} )\, \hat{\Psi}(\boldsymbol{R}) \, ,
\end{align}
i.e.\ in the same way as $\mathcal{C}$, $\mathcal{T}$ and $\mathcal{R}_i$ act on the $2+1$~D Dirac fermion in Eqs.~\eqref{eq:2+1D-cont-charge-action}--\eqref{eq:2+1D-cont-time-action} up to a change of basis, where $\mathcal{T}^{\mathrm{bdy}}$ is anti-unitary. On the lattice, $(\mathcal{T}^{\mathrm{bdy}})^2=(-1)^F S_y^2$. Since $S_y^2$ acts trivially on the low-energy modes in the continuum limit, $(\mathcal{T}^{\mathrm{bdy}})^2=(-1)^F$ in that limit.

The bilinear mass terms of the boundary fermion~\eqref{eq:3+1D-edge-fermion-0} are given by
\begin{align}
  \delta H^{(0)\mathrm{bdy}}
    &:= \frac{m}{2}\sum_{\boldsymbol{R}} \hat{\Psi}^{\dagger}(\boldsymbol{R}) ( \hat{\beta} \otimes \sigma_3 ) \hat{\Psi}(\boldsymbol{R}) \notag \\
    &= m \sum_{\boldsymbol{r}} \epsilon(\boldsymbol{r})\, P_{z+}(\boldsymbol{r})\, \chi^{\dagger}(\boldsymbol{r}) \chi(\boldsymbol{r}) \, ,
  \label{eq:2+1D-boundary-mass-3--onsite} \\
  \delta H^{(1)\mathrm{bdy}}_y
    &:= \frac{m}{2}\sum_{\boldsymbol{R}} \hat{\Psi}^{\dagger}(\boldsymbol{R}) ( \hat{\beta} \otimes \sigma_1 ) \hat{\Psi}(\boldsymbol{R}) \notag \\
    &= \mathrm{i} m \sum_{\boldsymbol{r}} \eta_y(\boldsymbol{r})\, P_{y+}(\boldsymbol{r})\, P_{z+}(\boldsymbol{r}) \left[ \chi^{\dagger}(\boldsymbol{r}) \chi(\boldsymbol{r}+\hat{y}) + \chi(\boldsymbol{r}) \chi^{\dagger}(\boldsymbol{r}+\hat{y}) \right] \, ,
  \label{eq:2+1D-boundary-mass-1--y-hopping} \\
  \delta H^{(1)\mathrm{bdy}}_x
    &:= \frac{m}{2}\sum_{\boldsymbol{R}} \hat{\Psi}^{\dagger}(\boldsymbol{R}) ( \hat{\beta} \otimes \sigma_2 ) \hat{\Psi}(\boldsymbol{R}) \notag \\
    &= \mathrm{i} m \sum_{\boldsymbol{r}} \eta_x(\boldsymbol{r})\, P_{x+}(\boldsymbol{r})\, P_{z+}(\boldsymbol{r}) \left[ \chi^{\dagger}(\boldsymbol{r}) \chi(\boldsymbol{r}+\hat{x}) + \chi(\boldsymbol{r}) \chi^{\dagger}(\boldsymbol{r}+\hat{x}) \right] \, ,
  \label{eq:2+1D-boundary-mass-2--x-hopping} \\
  \delta H^{(2)\mathrm{bdy}}
    &:= \frac{m}{2}\sum_{\boldsymbol{R}} \hat{\Psi}^{\dagger}(\boldsymbol{R}) ( \hat{\beta} \otimes \mathbbm{1}_{2\times 2} ) \hat{\Psi}(\boldsymbol{R}) \notag \\
    &= \mathrm{i} m \sum_{\boldsymbol{r}} P_{x+}(\boldsymbol{r})\, P_{y+}(\boldsymbol{r})\, P_{z+}(\boldsymbol{r})
    \bigg[ \Big( \chi^{\dagger}(\boldsymbol{r}) \chi(\boldsymbol{r}+\hat{x}+\hat{y}) + \chi(\boldsymbol{r}) \chi^{\dagger}(\boldsymbol{r}+\hat{x}+\hat{y}) \Big) \notag \\
    &\qquad\qquad\qquad\qquad
    - \Big( \chi^{\dagger}(\boldsymbol{r}+\hat{x}) \chi(\boldsymbol{r}+\hat{y}) + \chi(\boldsymbol{r}+\hat{x}) \chi^{\dagger}(\boldsymbol{r}+\hat{y}) \Big) \bigg] \, ,
  \label{eq:2+1D-boundary-mass-4--twolink} \\
  \delta H^{(2)\mathrm{bdy}}_{\mathrm{sym}}
    &:= \frac{1}{4}\sum_{g \in \{1,\, S_x,\, S_y,\, S_x S_y\}} g\, \delta H^{(2)\mathrm{bdy}} g^{-1} \notag \\
    &= \frac{\mathrm{i} m}{4} \sum_{\boldsymbol{r}} (-1)^{x}\, P_{z+}(\boldsymbol{r})
    \sum_{s=\pm 1} \Big[ \chi^{\dagger}(\boldsymbol{r}) \chi(\boldsymbol{r}+ \hat{x}+s\hat{y})
       + \chi(\boldsymbol{r}) \chi^{\dagger}(\boldsymbol{r}+ \hat{x}+s\hat{y}) \Big] \, .
  \label{eq:2+1D-boundary-mass-4sym--twolink}
\end{align}
The on-site mass $\delta H^{(0)\mathrm{bdy}}$ and the one-link masses $\delta H^{(1)\mathrm{bdy}}_i$ ($i=x,y$) correspond to flavor-nonsinglet Dirac masses,
and the two-link masses $\delta H^{(2)\mathrm{bdy}}$ and $\delta H^{(2)\mathrm{bdy}}_{\mathrm{sym}}$ are flavor-singlet Dirac masses.
Since the zero modes extend in the $z$-direction, the mass terms projected onto the zero modes are the sums of the above terms on the even-$z$ layers around $R_z \sim 0$ weighted by the profile of the zero modes in the $z$-direction.

The commutation relations between the boundary masses and the symmetries preserved by the domain walls on the lattice are summarized in Table~\ref{table:mass-symmetry-2+1D-boundary}.
%%%%%%%%%%%%%%%%%%%%%%%%%%%%%%%%%%%%%%%%%%%%%%%%%%%
\begin{table}[htbp]
    \begin{center}
        \resizebox{\textwidth}{!}{
    \begin{tabular}{|c||c|c|c|c||c|c|c|c||c|c|c|c||c|c||c|c|}\hline
     & $Q_0$ & $Q_x$ & $Q_y$ & $G_{xy}$ & $\mathrm{R}_x$ & $\mathrm{R}_y$ & $\mathrm{T}$ & $\mathrm{C}$ & $\mathcal{R}^{\mathrm{bdy}}_x$ & $\mathcal{R}^{\mathrm{bdy}}_y$ & $\mathcal{T}^{\mathrm{bdy}}$ & $\mathcal{C}^{\mathrm{bdy}}$ & $\mathrm{P}^{\mathrm{bdy}}$ & $\mathcal{P}^{\mathrm{bdy}}$ & $S_x$ & $S_y$ \\ \hline
    $\delta H^{(0)\mathrm{bdy}}$                 & $\circ$   & $\times$  & $\times$  & $\circ$   & $\circ$   & $\circ$   & $\circ$   & $\times$  & $\times$  & $\times$  & $\times$  & $\circ$   & $\circ$   & $\circ$   & $\times$  & $\times$  \\ \hline
    $\delta H^{(1)\mathrm{bdy}}_x$               & $\circ$   & $\times$  & $\circ$   & $\times$  & $\times$  & $\circ$   & $\circ$   & $\circ$   & $\times$  & $\times$  & $\circ$   & $\times$  & $\times$  & $\circ$   & $\times$  & $\circ$   \\ \hline
    $\delta H^{(1)\mathrm{bdy}}_y$               & $\circ$   & $\circ$   & $\times$  & $\times$  & $\circ$   & $\times$  & $\circ$   & $\circ$   & $\times$  & $\times$  & $\times$  & $\circ$   & $\times$  & $\circ$   & $\circ$   & $\times$  \\ \hline
    $\delta H^{(2)\mathrm{bdy}}$                 & $\circ$   & $\times$  & $\times$  & $\times$  & $\times$  & $\times$  & $\times$  & $\circ$   & $\times$  & $\times$  & $\times$  & $\times$  & $\times$  & $\circ$   & $\times$  & $\times$  \\ \hline
    $\delta H^{(2)\mathrm{bdy}}_{\mathrm{sym}}$  & $\circ$   & $\circ$   & $\circ$   & $\circ$   & $\times$  & $\times$  & $\times$  & $\circ$   & $\times$  & $\times$  & $\times$  & $\circ$   & $\circ$   & $\circ$   & $\circ$   & $\circ$   \\ \hline
\end{tabular}}
\caption{Commutation relations between the boundary mass terms~\eqref{eq:2+1D-boundary-mass-3--onsite}--\eqref{eq:2+1D-boundary-mass-4sym--twolink} and the symmetries in the $2+1$~D boundary lattice, with the remnant Onsager charges $Q_0$, $Q_x$, $Q_y$ and $G_{xy}$ of Sec.~\ref{subsubsec:3+1Dto2+1D-OnsagerLadder}. The symbol $\circ$ denotes commutation and $\times$ denotes noncommutation.}
\label{table:mass-symmetry-2+1D-boundary}
\end{center}
\end{table}
%%%%%%%%%%%%%%%%%%%%%%%%%%%%%%%%%%%%%%%%%%%%%%%%%%%
Note that the commutation relations in the $2+1$~D boundary system coincide with Table~\ref{table:mass-symmetry-2+1D} of the $2+1$~D system.
Accordingly, the parity anomaly involving flavor $\mathrm{SU}(2)$ and the boundary spacetime reflections $\mathrm{T}$, $\mathcal{T}^{\mathrm{bdy}}$ and $\mathrm{R}_i$ ($i=x,y$) is realized by exact symmetries defined in the $3+1$~D bulk lattice system.

As in the $2+1$~D system, the anomaly is of order two.
To show this, consider two copies $\chi_f(\boldsymbol{r}) = \frac{1}{2}\big(a_f(\boldsymbol{r}) + \mathrm{i}\, b_f(\boldsymbol{r})\big)$ ($f = 1, 2$) of the $3+1$~D system with the domain walls, and denote the corresponding boundary fermions~\eqref{eq:3+1D-edge-fermion-0} by $\hat{\Psi}_1$ and $\hat{\Psi}_2$.
As in Sec.~\ref{sec:Consistency-with-parity-anomaly}, the Onsager charges are defined as the sums over the copies,
\begin{align}
  \label{eq:3+1D-edge-two-copy-Onsager-charges}
  Q_0 &:= \sum_{f=1,2} \frac{\mathrm{i}}{2} \sum_{\boldsymbol{r}} a_f(\boldsymbol{r})\, b_f(\boldsymbol{r}) \, , \notag \\
  Q_{\pm i} &:= \sum_{f=1,2} Q_{\pm i}^{(f)} \, , \qquad
  Q_{\pm i}^{(f)} := \frac{\mathrm{i}}{2} \sum_{\boldsymbol{r}} \zeta_i(\boldsymbol{r})\, a_f(\boldsymbol{r})\, b_f(\boldsymbol{r} \pm \hat{i}) \qquad (i = x, y) \, ,
\end{align}
with $Q_i \equiv Q_{+i}$ and the sign functions~\eqref{eq:3+1D-sign-functions}, together with $G_{xy} := -\mathrm{i}[Q_x, Q_y]$, $\tilde{Q}_i := (Q_i + Q_{-i})/2$ and $\hat{Q}_i := Q_i^{(1)} + Q_{-i}^{(2)}$, and the discrete symmetries act on each copy.
The mass terms corresponding to $\delta H_{\mathrm{M}}$~\eqref{eq:2+1D-doubled-pairing-mass} and $\delta H_{\mathrm{D}}$~\eqref{eq:2+1D-doubled-Dirac-mass} are obtained by restricting them to the even-$z$ layers,
\begin{align}
  \label{eq:3+1D-edge-doubled-pairing-mass}
  \delta H^{\mathrm{bdy}}_{\mathrm{M}} &:= \frac{\mathrm{i}}{2} \sum_{\boldsymbol{r}} \epsilon(\boldsymbol{r})\, P_{z+}(\boldsymbol{r}) \big[ a_1(\boldsymbol{r})\, a_2(\boldsymbol{r}) - b_1(\boldsymbol{r})\, b_2(\boldsymbol{r}) \big] \notag \\
  &= \mathrm{i} \sum_{\boldsymbol{r}} \epsilon(\boldsymbol{r})\, P_{z+}(\boldsymbol{r}) \big[ \chi_1(\boldsymbol{r}) \chi_2(\boldsymbol{r}) + \chi_1^\dagger(\boldsymbol{r}) \chi_2^\dagger(\boldsymbol{r}) \big] \notag \\
  &= \sum_{\boldsymbol{R}} \Big( \frac{\mathrm{i}}{2}\, \tr \big[ \hat{\Psi}_1^T(\boldsymbol{R})\, \sigma_2\, \hat{\Psi}_2(\boldsymbol{R})\, \sigma_2 \big] + \mathrm{h.c.} \Big) \, , \\
  \label{eq:3+1D-edge-doubled-Dirac-mass}
  \delta H^{\mathrm{bdy}}_{\mathrm{D}} &:= \frac{\mathrm{i}}{8} \sum_{\boldsymbol{r}} (-1)^{x}\, P_{z+}(\boldsymbol{r}) \sum_{s = \pm 1} \Big\{ \big[ a_1(\boldsymbol{r}')\, b_2(\boldsymbol{r}) - a_1(\boldsymbol{r})\, b_2(\boldsymbol{r}') \big] \notag \\
  &\qquad\qquad\qquad\qquad\qquad\qquad\quad - \big[ a_2(\boldsymbol{r}')\, b_1(\boldsymbol{r}) - a_2(\boldsymbol{r})\, b_1(\boldsymbol{r}') \big] \Big\} \notag \\
  &= - \frac{1}{4} \sum_{\boldsymbol{r}} (-1)^{x}\, P_{z+}(\boldsymbol{r}) \sum_{s = \pm 1} \Big[ \chi_1^\dagger(\boldsymbol{r}) \chi_2(\boldsymbol{r}') - \chi_2^\dagger(\boldsymbol{r}) \chi_1(\boldsymbol{r}') + \mathrm{h.c.} \Big] \, ,
\end{align}
with $\boldsymbol{r}' := \boldsymbol{r} + \hat{x} + s\hat{y}$.
The former is the flavor-singlet Majorana mass, and the latter reduces to the Dirac mass $\frac{\mathrm{i}}{2} \hat{\Psi}_1^\dagger (\hat{\beta} \otimes \mathbbm{1}_{2\times 2}) \hat{\Psi}_2 + \mathrm{h.c.}$ up to the derivative terms, which vanish in the continuum limit.
As in the $2+1$~D system, a mass term preserving $Q_0$ and $\mathrm{T}$ requires $Q_i$ to be replaced by $\tilde{Q}_i$.
The commutation relations between these mass terms and the symmetries on the lattice are summarized in Table~\ref{table:mass-symmetry-2+1D-boundary-two-copy}.
%%%%%%%%%%%%%%%%%%%%%%%%%%%%%%%%%%%%%%%%%%%%%%%%%%%
\begin{table}[htbp]
    \begin{center}
        \resizebox{\textwidth}{!}{
    \begin{tabular}{|c||c|c|c|c|c||c|c|c|c||c|c|c|}\hline
     & $Q_0$ & $Q_x, Q_y$ & $G_{xy}$ & $\tilde{Q}_i$ & $\hat{Q}_i$ & $\mathrm{T}$ & $\mathrm{C}$ & $\mathrm{R}_x, \mathrm{R}_y$ & $S_x, S_y$ & $\mathcal{T}^{\mathrm{bdy}}$ & $\mathcal{C}^{\mathrm{bdy}}$ & $\mathcal{R}^{\mathrm{bdy}}_x, \mathcal{R}^{\mathrm{bdy}}_y$ \\ \hline
    $\delta H^{\mathrm{bdy}}_{\mathrm{M}}$ & $\times$ & $\circ$  & $\circ$ & $\circ$ & $\times$ & $\times$ & $\circ$ & $\circ$ & $\times$ & $\circ$ & $\times$ & $\times$ \\ \hline
    $\delta H^{\mathrm{bdy}}_{\mathrm{D}}$ & $\circ$  & $\times$ & $\circ$ & $\circ$ & $\circ$  & $\circ$ & $\times$ & $\times$ & $\circ$ & $\circ$ & $\times$ & $\times$ \\ \hline
    \end{tabular}}
    \caption{Commutation relations between the two-copy boundary mass terms~\eqref{eq:3+1D-edge-doubled-pairing-mass}, \eqref{eq:3+1D-edge-doubled-Dirac-mass} and the symmetries in the $2+1$~D boundary lattice, with the charges~\eqref{eq:3+1D-edge-two-copy-Onsager-charges}.
   The symbol $\circ$ denotes commutation and $\times$ denotes noncommutation.}
    \label{table:mass-symmetry-2+1D-boundary-two-copy}
    \end{center}
\end{table}
%%%%%%%%%%%%%%%%%%%%%%%%%%%%%%%%%%%%%%%%%%%%%%%%%%%
Table~\ref{table:mass-symmetry-2+1D-boundary-two-copy} coincides with Table~\ref{table:mass-symmetry-2+1D-two-copy} of the $2+1$~D system.
On the even-$z$ layers, the sign functions of the $3+1$~D system reduce to those of the $2+1$~D system. The corresponding mass terms, discrete symmetries and Onsager charges therefore have the same forms on these layers.
Thus $\delta H^{\mathrm{bdy}}_{\mathrm{M}}$ and $\delta H^{\mathrm{bdy}}_{\mathrm{D}}$ gap the two copies of the modes on the wall described by Eq.~\eqref{eq:3+1D-edge-fermion-0}, preserving the respective symmetry sets in Table~\ref{table:mass-symmetry-2+1D-boundary-two-copy}. In contrast, Table~\ref{table:mass-symmetry-2+1D-boundary} shows that a single copy has no bilinear mass preserving the corresponding symmetries, consistently with the parity anomaly. This gapping construction reproduces the order-two parity anomaly of the genuine $2+1$~D system. Neither mass term preserves all the symmetries in the two-copy table at once.

We have thus shown that, in the $2+1$~D boundary theory of the $3+1$~D system, the Onsager charges and the discrete symmetries defined exactly on the $3+1$~D bulk lattice reproduce the whole structure of the symmetries and the anomalies of the genuine $2+1$~D system, including the order of the anomaly.
The $3+1$~D to $2+1$~D reduction gives the next step of the Onsager ladder, following the $2+1$~D to $1+1$~D example in Sec.~\ref{subsubsec:2+1Dto1+1D-OnsagerLadder}. The charges $Q_0$, $Q_x$, $Q_y$ and $G_{xy}$ of $\mathrm{\textbf{Ons}}\, 3$ act as the corresponding charges of $\mathrm{\textbf{Ons}}\, 2$ on the boundary, yielding the flavor $\mathrm{SU}(2)$ symmetry and its parity anomaly.
These symmetries and anomalies are therefore emanant rather than emergent, since they follow from operators defined exactly on the $3+1$~D bulk lattice.

%%%%%%%%%%%%%%%%%%%%%%%%%%%%%%%%%%%%%%%%%%%%%%%%%%%%%%%%%%%%%%%%%%%%%%%%%%%%%%%%%%%%%%%%%%%%%%%%%%%%%%%%
%%%%%%%%%%%%%%%%%%%%%%%%%%%%%%%%%%%%%%%%%%%%%%%%%%%%%%%%%%%%%%%%%%%%%%%%%%%%%%%%%%%%%%%%%%%%%%%%%%%%%%%%
%%%%%%%%%%%%%%%%%%%%%%%%%%%%%%%%%%%%%%%%%%%%%%%%%%%%%%%%%%%%%%%%%%%%%%%%%%%%%%%%%%%%%%%%%%%%%%%%%%%%%%%%
%%%%%%%%%%%%%%%%%%%%%%%%%%%%%%%%%%%%%%%%%%%%%%%%%%%%%%%%%%%%%%%%%%%%%%%%%%%%%%%%%%%%%%%%%%%%%%%%%%%%%%%%
\section{From $4+1$~D to $3+1$~D system}
\label{sec:5d-Hamiltonian}

%%%%%%%%%%%%%%%%%%%%%%%%%%%%%%%%%%%%%%%%%%%%%%%%%%%%%%%%%%%%%%%%%%%%%%%%%%%%%%%%%%%%%%%%%%%%%%%%%%%%%%%%
%%%%%%%%%%%%%%%%%%%%%%%%%%%%%%%%%%%%%%%%%%%%%%%%%%%%%%%%%%%%%%%%%%%%%%%%%%%%%%%%%%%%%%%%%%%%%%%%%%%%%%%%

%%%%%%%%%%%%%%%%%%%%%%%%%%%%%%%%%%%%%%%%%%%%%%%%%%%%%%%%%%%%%%%%%%%%%%%%%%%%%%%%%%%%%%%%%%%%%%%%%%%%%%%%
%%%%%%%%%%%%%%%%%%%%%%%%%%%%%%%%%%%%%%%%%%%%%%%%%%%%%%%%%%%%%%%%%%%%%%%%%%%%%%%%%%%%%%%%%%%%%%%%%%%%%%%%
\subsection{$4+1$~D Hamiltonian}
\label{subsec:two-flavorDirac}
Let us consider the $4+1$~D staggered fermion system, in which the Hamiltonian~\eqref{eq:staggered-fermion-Hamiltonian-d+1D} reads
\begin{align}
    \label{eq:4+1d-staggerd-Hamiltonian}
    H = \mathrm{i}\sum_{\boldsymbol{r}} \sum_{i=1}^{4} \eta_i (\boldsymbol{r})\left(\chi^{\dagger}(\boldsymbol{r}) \chi(\boldsymbol{r} + \hat{i})  + \chi(\boldsymbol{r}) \chi^{\dagger} (\boldsymbol{r} + \hat{i}) \right) \, ,
\end{align}
where the spatial coordinate vector is denoted by $\boldsymbol{r}=(r_1, r_2, r_3 , r_4) = (x,y,z,w)$.
The unit vector in the $i$-direction is denoted as $\hat{i}$ ($i =1,2,3,4 =x, y, z, w$).

We now show that the Hamiltonian~\eqref{eq:4+1d-staggerd-Hamiltonian} describes four flavors of free, massless Dirac fermions. 
We begin by introducing the following matrices constructed from the gamma matrices,
\begin{align}
    \label{eq:alphaI-alphaR}
    \alpha_i &= \gamma_0 \gamma_i \, , \quad \alpha_4 = \mathrm{i}\gamma_0 \gamma_5 \, , \quad \beta = \gamma_0 \, ,
\end{align}
which satisfy the algebraic relations
\begin{align}
    \{ \alpha_i , \alpha_j \} = 2 \delta_{ij} \ , \quad 
    \{ \alpha_i , \beta \} = 0 \ , \quad 
    \alpha_i^\dagger = \alpha_i \ .
\end{align}
Throughout this section, we work in the Weyl representation given by Eq.~\eqref{eq:gamma-WeylRep-3+1D}
which leads to
\begin{align}
    \gamma_5 &= \mathrm{i} \alpha_1 \alpha_2 \alpha_3 
    = -\mathrm{i} \gamma_0 \gamma_1 \gamma_2 \gamma_3 
    = \mathbbm{1}_{2\times 2} \otimes \sigma_3 
    = \begin{pmatrix}
        \mathbbm{1}_{2\times 2} & 0 \\
        0 & - \mathbbm{1}_{2\times 2}
    \end{pmatrix} \, , \\
    \alpha_i &= - \sigma_i \otimes \sigma_3 
    = \begin{pmatrix}
        - \sigma_i & 0 \\
        0 & \sigma_i
    \end{pmatrix} \, , \, \alpha_4 = \mathbbm{1} \otimes \sigma_2 
    = \begin{pmatrix}
       0 & -\mathrm{i} \, \mathbbm{1}_{2\times2} \\
        \mathrm{i} \, \mathbbm{1}_{2\times2} & 0
    \end{pmatrix}
     \, .
\end{align}

As in Eq.~\eqref{eq:Matrix-Fermion-3+1D}, we label the sixteen one-component fermions in the unit hypercube labeled by $\boldsymbol{R}$, whose even site is $\boldsymbol{r}_e := 2\boldsymbol{R}$, by
$\chi(2\boldsymbol{R}+\boldsymbol{b}) =: \chi_{(b_1b_2b_3b_4)}(\boldsymbol{R})$, where $\boldsymbol{b}=(b_1,b_2,b_3,b_4)$ with $b_i \in \{0,1\}$
(e.g., $\chi_{(0001)}(\boldsymbol{R}) = \chi(2\boldsymbol{R}+\hat{w})$ and $\chi_{(1111)}(\boldsymbol{R}) = \chi(2\boldsymbol{R}+\hat{x}+\hat{y}+\hat{z}+\hat{w})$),
and define the matrix fermion~\cite{Catterall:2025vrx,Onogi:2025xir}
\begin{align}
    \label{eq:Matrix-Fermion-4+1D}
    \Psi ( \boldsymbol{R} )
    := N_0 \sum_{\boldsymbol{b}} \chi(2\boldsymbol{R} + \boldsymbol{b}) \, \alpha^{\boldsymbol{b}}
    = N_0 \begin{pmatrix}
        \psi_{1+}(\boldsymbol{R}) & \psi_{2+}(\boldsymbol{R}) & \psi_{3+}(\boldsymbol{R}) & \psi_{4+}(\boldsymbol{R}) \\
        \psi_{1-}(\boldsymbol{R}) & \psi_{2-}(\boldsymbol{R}) & \psi_{3-}(\boldsymbol{R}) & \psi_{4-}(\boldsymbol{R})
    \end{pmatrix} ,
\end{align}
with $\alpha^{\boldsymbol{b}} := \alpha_1^{b_1}\alpha_2^{b_2}\alpha_3^{b_3}\alpha_4^{b_4}$ and a normalization constant $N_0$.
The two-component fermions are
\begin{align}
    \label{eq:diagonal-fermion-component-1+}
    \psi_{1+}(\boldsymbol{R}) &= \begin{pmatrix}
        \chi_{(0000)}(\boldsymbol{R}) - \chi_{(0010)}(\boldsymbol{R}) + \mathrm{i} \left( \chi_{(1100)}(\boldsymbol{R}) - \chi_{(1110)}(\boldsymbol{R}) \right) \\
        -\left( \chi_{(1000)}(\boldsymbol{R}) - \chi_{(1010)}(\boldsymbol{R}) \right) - \mathrm{i} \left( \chi_{(0100)}(\boldsymbol{R}) - \chi_{(0110)}(\boldsymbol{R}) \right)
    \end{pmatrix} , \\
    \label{eq:diagonal-fermion-component-2+}
    \psi_{2+}(\boldsymbol{R}) &= \begin{pmatrix}
        -\left( \chi_{(1000)}(\boldsymbol{R}) + \chi_{(1010)}(\boldsymbol{R}) \right) + \mathrm{i} \left( \chi_{(0100)}(\boldsymbol{R}) + \chi_{(0110)}(\boldsymbol{R}) \right) \\
        \chi_{(0000)}(\boldsymbol{R}) + \chi_{(0010)}(\boldsymbol{R}) - \mathrm{i} \left( \chi_{(1100)}(\boldsymbol{R}) + \chi_{(1110)}(\boldsymbol{R}) \right)
    \end{pmatrix} , \\
    \label{eq:diagonal-fermion-component-3-}
    \psi_{3-}(\boldsymbol{R}) &= \begin{pmatrix}
        \chi_{(0000)}(\boldsymbol{R}) + \chi_{(0010)}(\boldsymbol{R}) + \mathrm{i} \left( \chi_{(1100)}(\boldsymbol{R}) + \chi_{(1110)}(\boldsymbol{R}) \right) \\
        \chi_{(1000)}(\boldsymbol{R}) + \chi_{(1010)}(\boldsymbol{R}) + \mathrm{i} \left( \chi_{(0100)}(\boldsymbol{R}) + \chi_{(0110)}(\boldsymbol{R}) \right)
    \end{pmatrix} , \\
    \label{eq:diagonal-fermion-component-4-}
    \psi_{4-}(\boldsymbol{R}) &= \begin{pmatrix}
        \chi_{(1000)}(\boldsymbol{R}) - \chi_{(1010)}(\boldsymbol{R}) - \mathrm{i} \left( \chi_{(0100)}(\boldsymbol{R}) - \chi_{(0110)}(\boldsymbol{R}) \right) \\
        \chi_{(0000)}(\boldsymbol{R}) - \chi_{(0010)}(\boldsymbol{R}) - \mathrm{i} \left( \chi_{(1100)}(\boldsymbol{R}) - \chi_{(1110)}(\boldsymbol{R}) \right)
    \end{pmatrix} ,
\end{align}
which consist of the fermions with $b_4 = 0$, and
\begin{align}
    \label{eq:off-diagonal-fermion-component}
    \psi_{1-}(\boldsymbol{R}) &= \begin{pmatrix}
        \mathrm{i} \left( \chi_{(0001)}(\boldsymbol{R}) + \chi_{(0011)}(\boldsymbol{R}) \right) - \left( \chi_{(1101)}(\boldsymbol{R}) + \chi_{(1111)}(\boldsymbol{R}) \right) \\
        \mathrm{i} \left( \chi_{(1001)}(\boldsymbol{R}) + \chi_{(1011)}(\boldsymbol{R}) \right) - \left( \chi_{(0101)}(\boldsymbol{R}) + \chi_{(0111)}(\boldsymbol{R}) \right)
    \end{pmatrix} , \notag \\
    \psi_{2-}(\boldsymbol{R}) &= \begin{pmatrix}
        \mathrm{i} \left( \chi_{(1001)}(\boldsymbol{R}) - \chi_{(1011)}(\boldsymbol{R}) \right) + \chi_{(0101)}(\boldsymbol{R}) - \chi_{(0111)}(\boldsymbol{R}) \\
        \mathrm{i} \left( \chi_{(0001)}(\boldsymbol{R}) - \chi_{(0011)}(\boldsymbol{R}) \right) + \chi_{(1101)}(\boldsymbol{R}) - \chi_{(1111)}(\boldsymbol{R})
    \end{pmatrix} , \notag \\
    \psi_{3+}(\boldsymbol{R}) &= \begin{pmatrix}
        -\mathrm{i} \left( \chi_{(0001)}(\boldsymbol{R}) - \chi_{(0011)}(\boldsymbol{R}) \right) + \chi_{(1101)}(\boldsymbol{R}) - \chi_{(1111)}(\boldsymbol{R}) \\
        \mathrm{i} \left( \chi_{(1001)}(\boldsymbol{R}) - \chi_{(1011)}(\boldsymbol{R}) \right) - \left( \chi_{(0101)}(\boldsymbol{R}) - \chi_{(0111)}(\boldsymbol{R}) \right)
    \end{pmatrix} , \notag \\
    \psi_{4+}(\boldsymbol{R}) &= \begin{pmatrix}
        \mathrm{i} \left( \chi_{(1001)}(\boldsymbol{R}) + \chi_{(1011)}(\boldsymbol{R}) \right) + \chi_{(0101)}(\boldsymbol{R}) + \chi_{(0111)}(\boldsymbol{R}) \\
        -\mathrm{i} \left( \chi_{(0001)}(\boldsymbol{R}) + \chi_{(0011)}(\boldsymbol{R}) \right) - \left( \chi_{(1101)}(\boldsymbol{R}) + \chi_{(1111)}(\boldsymbol{R}) \right)
    \end{pmatrix} ,
\end{align}
which consist of those with $b_4 = 1$.
The four fermions $\psi_{1+}$, $\psi_{2+}$, $\psi_{3-}$ and $\psi_{4-}$ are identical to those of the $3+1$~D system~\eqref{eq:Weyl-components-3+1D}, with $\chi_{(b_1b_2b_3)}$ replaced by $\chi_{(b_1b_2b_30)}$~\cite{Onogi:2025xir,Misumi:2026ckr}.

By using the following equations,
\begin{align}
    \chi(2\boldsymbol{R} + \boldsymbol{b}) &= \frac{1}{4N_0} \tr \left[ \alpha^{b \dagger}  \Psi ( \boldsymbol{R} ) \right] \, , \quad
    \chi^{\dagger}(2\boldsymbol{R} + \boldsymbol{b}) = \frac{1}{4N_0} \tr \left[  \Psi^{\dagger} ( \boldsymbol{R} ) (\alpha^b)  \right] \, , \\
    \tr \frac{(\alpha^b)^{\dagger}\alpha^{b'}}{4} &= \delta_{b b'} \, , \quad
    \sum_{\{ \boldsymbol{b} \}} \frac{(\alpha^b)_{\alpha i}(\alpha^{b \dagger})_{j\beta}}{4} = \delta_{\alpha \beta} \delta_{ij} \, ,
\end{align}
the Hamiltonian~\eqref{eq:4+1d-staggerd-Hamiltonian} can be rewritten as
\begin{align}
    \label{eq:4by4-Dirac-Hamiltonian}
    H &= \mathrm{i} \sum_{\boldsymbol{R}} \Psi^{\dagger}(\boldsymbol{R}) \left[ (\alpha_i \otimes \mathbbm{1}_{4\times4}) \nabla_i +  (\beta \otimes \alpha_i^T \beta^T) \Delta_i   \right] \Psi(\boldsymbol{R}) \, ,
\end{align}
where
\begin{align}
    \nabla_i \Psi(\boldsymbol{R}) &= \frac{1}{2} \left( \Psi(\boldsymbol{R} +  \hat{R}_i) - \Psi(\boldsymbol{R} -  \hat{R}_i)   \right) \,  , \\
     \Delta_i  \Psi(\boldsymbol{R}) &= \frac{1}{2} \left( \Psi(\boldsymbol{R} +  \hat{R}_i) + \Psi(\boldsymbol{R} -  \hat{R}_i) -2  \Psi(\boldsymbol{R} )  \right) \,  ,
\end{align}
with $\hat{R}_i$ the unit vector of $\boldsymbol{R}$ in the $i$-direction and $N_0 = \frac{1}{2}$.

%%%%%%%%%%%%%%%%%%%%%%%%%%%%%%%%%%%%%%%%%%%%%%%%%%%%%%
%%%%%%%%%%%%%%%%%%%%%%%%%%%%%%%%%%%%%%%%%%%%%%%%%%%%%%

%%%%%%%%%%%%%%%%%%%%%%%%%%%%%%%%%%%%%%%%%%%%%%%%%%%%%%
%%%%%%%%%%%%%%%%%%%%%%%%%%%%%%%%%%%%%%%%%%%%%%%%%%%%%%
%%%%%%%%%%%%%%%%%%%%%%%%%%%%%%%%%%%%%%%%%%%%%%%%%%%%%%%%%%%%%%%%%%%%%%%%%%%%%%%%%%%%%%%%%%%%%%%%%%%%%%%%
%%%%%%%%%%%%%%%%%%%%%%%%%%%%%%%%%%%%%%%%%%%%%%%%%%%%%%%%%%%%%%%%%%%%%%%%%%%%%%%%%%%%%%%%%%%%%%%%%%%%%%%%

%%%%%%%%%%%%%%%%%%%%%%%%%%%%%%%%%%%%%%%%%%%%%%%%%%%%%%%%%%%%%%%%%%%%%%%%%%%%%%%%%%%%%%%%%%%%%%%%%%%%%%%%
%%%%%%%%%%%%%%%%%%%%%%%%%%%%%%%%%%%%%%%%%%%%%%%%%%%%%%%%%%%%%%%%%%%%%%%%%%%%%%%%%%%%%%%%%%%%%%%%%%%%%%%%
\subsection{Discrete symmetries in $4+1$~D}
\label{subsec:Discrete-symmetries-4+1D}
The $4+1$~D Hamiltonian~\eqref{eq:4+1d-staggerd-Hamiltonian} possesses the discrete symmetries $\mathrm{P}$, $\mathrm{R}_i$, $\mathrm{T}$, $\mathrm{C}$ and $S_i$ defined in Sec.~\ref{subsec:d+1D-discretesymmetry} with $d=4$, where, writing $\boldsymbol{r} = (x, y, z, w)$, the sign functions read
\begin{align}
  \label{eq:4+1D-sign-functions}
  \epsilon(\boldsymbol{r}) &= (-1)^{x+y+z+w} \, , \qquad
  \zeta_i(\boldsymbol{r}) = (-1)^{\sum_{k>i}^d r_k} \, .
\end{align}
As in $2+1$~D and $3+1$~D, multiplying $\mathrm{R}_i$, $\mathrm{T}$, $\mathrm{C}$ and $\mathrm{P}$ by the shift symmetries, we define the flavor-singlet discrete symmetries
\begin{align}
  \label{eq:4+1D-Rcal}
  \mathcal{R}_x &:= S_y S_z S_w \mathrm{R}_x : \quad
  \mathcal{R}_x \chi(\boldsymbol{r}) \mathcal{R}_x^{-1} = -(-1)^{x+z}\, \chi(\tilde{R}_x(\boldsymbol{r})+\hat{y}+\hat{z}+\hat{w}) \, , \notag \\
  \mathcal{R}_y &:= S_x S_z S_w \mathrm{R}_y : \quad
  \mathcal{R}_y \chi(\boldsymbol{r}) \mathcal{R}_y^{-1} = -(-1)^{z}\, \chi(\tilde{R}_y(\boldsymbol{r})+\hat{x}+\hat{z}+\hat{w}) \, , \notag \\
  \mathcal{R}_z &:= S_x S_y S_w \mathrm{R}_z : \quad
  \mathcal{R}_z \chi(\boldsymbol{r}) \mathcal{R}_z^{-1} = -(-1)^{y+z}\, \chi(\tilde{R}_z(\boldsymbol{r})+\hat{x}+\hat{y}+\hat{w}) \, , \notag \\
  \mathcal{R}_w &:= S_x S_y S_z \mathrm{R}_w : \quad
  \mathcal{R}_w \chi(\boldsymbol{r}) \mathcal{R}_w^{-1} = -(-1)^{y}\, \chi(\tilde{R}_w(\boldsymbol{r})+\hat{x}+\hat{y}+\hat{z}) \, , \\
  \label{eq:4+1D-Tcal}
  \mathcal{T} &:= S_x S_z \mathrm{T} : \quad
  \mathcal{T} \chi(\boldsymbol{r}) \mathcal{T}^{-1} = -(-1)^{x+w}\, \chi(\boldsymbol{r}+\hat{x}+\hat{z}) \, ,
  \qquad \mathcal{T}\,\mathrm{i}\,\mathcal{T}^{-1} = -\mathrm{i} \, , \\
  \label{eq:4+1D-Ccal}
  \mathcal{C} &:= S_y S_w \mathrm{C} : \quad
  \mathcal{C} \chi(\boldsymbol{r}) \mathcal{C}^{-1} = -(-1)^{z+w}\, \chi^\dagger(\boldsymbol{r}+\hat{y}+\hat{w}) \, , \\
  \label{eq:4+1D-Pcal}
  \mathcal{P} &:= S_x S_y S_z S_w \mathrm{P} : \quad
  \mathcal{P} \chi(\boldsymbol{r}) \mathcal{P}^{-1} = (-1)^{x+z}\, \chi(-\boldsymbol{r}+\hat{x}+\hat{y}+\hat{z}+\hat{w}) \, .
\end{align}
They satisfy
\begin{align}
  \label{eq:4+1D-singlet-discrete-algebra}
  \mathcal{R}_i^2 = (-1)^F \prod_{j \neq i} S_j^2 \, , \qquad
  \mathcal{T}^2 = (-1)^F\, S_x^2 S_z^2 \, , \qquad
  \mathcal{C}^2 = (-1)^F\, S_y^2 S_w^2 \, , \qquad
  \mathcal{P}^2 = 1 \, ,
\end{align}
where $S_i^2$ is the translation by one unit cell, which acts trivially on the low-energy modes.
In particular, $\mathcal{T}$ generates the $\mathbb{Z}_4^{\mathcal{T}}$ time-reversal symmetry with $\mathcal{T}^2 = (-1)^F$ in the continuum limit, while $\mathrm{T}^2 = 1$.
In the continuum limit, the discrete symmetries act on the four-flavor Dirac fermion~\eqref{eq:Matrix-Fermion-4+1D} as
\begin{align}
    \label{eq:4+1D-cont-parity-action}
    \mathrm{P} &: \quad
    \Psi(\boldsymbol{R}) \to (\beta \otimes \beta^T)\, \Psi(-\boldsymbol{R}) \, ,
    \qquad \text{with} \quad \mathrm{P} = \mathrm{R}_x\mathrm{R}_y\mathrm{R}_z\mathrm{R}_w \, , \\
    \label{eq:4+1D-cont-reflection-action}
    \mathrm{R}_i &: \quad
    \Psi(\boldsymbol{R}) \to (-\beta \alpha_i \otimes \alpha_i^T \beta^T)\, \Psi(\tilde{R}_i(\boldsymbol{R})) \, , \\
    \label{eq:4+1D-cont-lattice-time-action}
    \mathrm{T} &: \quad
    \Psi(\boldsymbol{R}) \to \big(-\alpha_1 \alpha_3 \otimes (\alpha_1 \alpha_3)^T\big)\, \Psi(\boldsymbol{R}) \, , \\
    \label{eq:4+1D-cont-lattice-charge-action}
    \mathrm{C} &: \quad
    \Psi(\boldsymbol{R}) \to \big(\beta \alpha_1 \alpha_3 \otimes (\alpha_2 \alpha_4)^T\big)\, \Psi^{*}(\boldsymbol{R}) \, , \\
    \label{eq:4+1D-cont-shift-action}
    S_i &: \quad
    \Psi(\boldsymbol{R}) \to (\mathbbm{1} \otimes \alpha_i^T)\, \Psi(\boldsymbol{R}) \, , \\
    \label{eq:4+1D-cont-singlet-reflection-action}
    \mathcal{R}_x &: \quad
    \Psi(\boldsymbol{R}) \to (\beta \alpha_1 \otimes \mathbbm{1})\, \Psi(\tilde{R}_x(\boldsymbol{R})) \, , \qquad
    \mathcal{R}_y : \quad
    \Psi(\boldsymbol{R}) \to (-\beta \alpha_2 \otimes \mathbbm{1})\, \Psi(\tilde{R}_y(\boldsymbol{R})) \, , \notag \\
    \mathcal{R}_z &: \quad
    \Psi(\boldsymbol{R}) \to (\beta \alpha_3 \otimes \mathbbm{1})\, \Psi(\tilde{R}_z(\boldsymbol{R})) \, , \qquad
    \mathcal{R}_w : \quad
    \Psi(\boldsymbol{R}) \to (-\beta \alpha_4 \otimes \mathbbm{1})\, \Psi(\tilde{R}_w(\boldsymbol{R})) \, , \\
    \label{eq:4+1D-cont-time-action}
    \mathcal{T} &: \quad
    \Psi(\boldsymbol{R}) \to (\alpha_1 \alpha_3 \otimes \mathbbm{1})\, \Psi(\boldsymbol{R}) \, , \\
    \label{eq:4+1D-cont-charge-action}
    \mathcal{C} &: \quad
    \Psi(\boldsymbol{R}) \to (-\beta \alpha_1 \alpha_3 \otimes \mathbbm{1})\, \Psi^{*}(\boldsymbol{R}) \, , \\
    \label{eq:4+1D-cont-singlet-parity-action}
    \mathcal{P} &: \quad
    \Psi(\boldsymbol{R}) \to (-\beta \otimes \mathbbm{1})\, \Psi(-\boldsymbol{R}) \, ,
\end{align}
where
$\mathrm{T}$, $\mathcal{T}$ are anti-unitary.
Comparing with Eq.~\eqref{eq:4+1D-Onsager-on-Psi}, the single shift $S_i$ realizes the $\pi/2$ rotation of the flavor $\mathrm{SU}(4)$ symmetry generated by $Q_i$.
As in $2+1$~D and unlike in $3+1$~D, the parity $\mathrm{P}$ rotates the flavor as well as $\mathrm{R}_i$, $\mathrm{T}$ and $\mathrm{C}$, while the flavor-singlet symmetries $\mathcal{R}_i$, $\mathcal{T}$, $\mathcal{C}$ and $\mathcal{P}$ act only on the spinor index.
Among them, the expressions for $\mathrm{T}$ and $\mathrm{C}$ hold already on the lattice, since these symmetries act on each site, while those for the others, which do not map each unit cell to a unit cell, hold only in the continuum limit.

%%%%%%%%%%%%%%%%%%%%%%%%%%%%%%%%%%%%%%%%%%%%%%%%%%%%%%%%%%%%%%%%%%%%%%%%%%%%%%%%%%%%%%%%%%%%%%%%%%%%%%%
%%%%%%%%%%%%%%%%%%%%%%%%%%%%%%%%%%%%%%%%%%%%%%%%%%%%%%%%%%%%%%%%%%%%%%%%%%%%%%%%%%%%%%%%%%%%%%%%%%%%%%%

\subsection{Conserved charges related to Onsager algebras}
\label{subsec:Onsager-Conserved-Charge}

The Hamiltonian~\eqref{eq:4+1d-staggerd-Hamiltonian} possesses Onsager charges generating $\mathrm{\textbf{Ons}}\, 4$, whose definitions are given by Eqs.~\eqref{eq:def-onsagercharge-Qg-multishift},\eqref{eq:def-conserved-charge-G}.
In particular, we focus on the following Onsager charges associated with the on-site, single and four-fold shifts,
\begin{align}
    \label{eq:def-onsagercharge-Q0-4+1D}
    Q_0 &= \sum_{\boldsymbol{r}} \left(\chi^{\dagger}({\boldsymbol{r}}) \chi({\boldsymbol{r}}) - \frac{1}{2} \right) 
    = \sum_{\boldsymbol{r} } \frac{\mathrm{i}}{2} a_{\boldsymbol{r}} b_{\boldsymbol{r}} \, , \\
    \label{eq:def-Onsagercharge-QI-4+1D}
    Q_i&= T_{\hat{i}}^{(b)} Q_0 \left(T_{\hat{i}}^{(b)}\right)^{-1} \notag \\ 
    &= \frac{1}{2} \sum_{\boldsymbol{r} } 
   \zeta_i(\boldsymbol{r})
    \left(\chi({\boldsymbol{r}}) + \chi^{\dagger}({\boldsymbol{r}}) \right)
    \left(\chi({\boldsymbol{r}+\hat{i}}) - \chi^{\dagger}({\boldsymbol{r}+\hat{i}}) \right) \notag \\
    &= \frac{\mathrm{i}}{2} \sum_{\boldsymbol{r} } \zeta_i(\boldsymbol{r}) a(\boldsymbol{r})b(\boldsymbol{r} + \hat{i}) \, , \\
    \label{eq:def-Onsagercharge-Qayzw-fourshift-4+1D}
    Q_{xyzw} &:= T^{(b)}_{\hat{w}} T^{(b)}_{\hat{z}} T^{(b)}_{\hat{y}} T^{(b)}_{\hat{x}} \, Q_0 \,
    \big( T^{(b)}_{\hat{x}} \big)^{-1} \big( T^{(b)}_{\hat{y}} \big)^{-1}
    \big( T^{(b)}_{\hat{z}} \big)^{-1} \big( T^{(b)}_{\hat{w}} \big)^{-1} \notag \\
    &= \frac{\mathrm{i}}{2} \sum_{\boldsymbol{r}}  \,\zeta_x (\boldsymbol{r}) \, \zeta_y (\boldsymbol{r}+\hat{x}) \,    \zeta_z (\boldsymbol{r}+\hat{x}+\hat{y}) \, \zeta_w (\boldsymbol{r}+\hat{x}+\hat{y}+\hat{z})
    a(\boldsymbol{r}) \, b (\boldsymbol{r} + \hat{T}) \, , 
\end{align}
where $\hat{T} := \hat{x}+\hat{y}+\hat{z}+\hat{w}$
and charges given by their commutation relations,
\begin{align}
    G_{ij} := -\mathrm{i} [Q_i, Q_j] \, , \quad G_{i, xyzw} := -\mathrm{i} [Q_{i}, Q_{xyzw} ] \, , \quad (i \neq j) \, .
\end{align}

In the continuum limit,
these conserved charges act on the Dirac fermion~\eqref{eq:Matrix-Fermion-4+1D} as follows.
\begin{align}
    \label{eq:4+1D-Onsager-on-Psi}
    [\, Q_0 , \Psi \,] &= - \Psi \, , \notag \\ 
    [\, Q_i , \Psi \,] &= \big( \mathbbm{1} \otimes ( \sigma_i\otimes\sigma_3 )^{T} \big) \Psi \, , \quad
    [\, Q_w , \Psi \,] = - \big( \mathbbm{1} \otimes ( \mathbbm{1}\otimes\sigma_2 )^{T} \big) \Psi \, , \notag \\
    [\, Q_{xyzw} , \Psi \,] &= \big( \mathbbm{1} \otimes ( \mathbbm{1}\otimes\sigma_1 )^{T} \big) \Psi \, , \notag \\
    [\, G_{ij} , \Psi \,] &= 2 \epsilon_{ijk} \big( \mathbbm{1} \otimes ( \sigma_k\otimes\mathbbm{1} )^{T} \big) \Psi \, , \quad
    [\, G_{iw} , \Psi \,] = 2 \big( \mathbbm{1} \otimes ( \sigma_i\otimes\sigma_1 )^{T} \big) \Psi \, , \notag \\
    [\, G_{i,xyzw} , \Psi \,] &= 2 \big( \mathbbm{1} \otimes ( \sigma_i\otimes\sigma_2 )^{T} \big) \Psi \, , \qquad
    [\, G_{w,xyzw} , \Psi \,] = 2 \big( \mathbbm{1} \otimes ( \mathbbm{1}\otimes\sigma_3 )^{T} \big) \Psi \, ,
\end{align}
where $i, j, k \in \{x, y, z\}$ with $(\sigma_x, \sigma_y, \sigma_z) := (\sigma_1, \sigma_2, \sigma_3)$, $\epsilon_{ijk}$ is the totally antisymmetric tensor with $\epsilon_{xyz} = 1$, and the summation over $k$ is implied.
In each tensor product, the first factor acts on the Dirac indices and the second factor $(\sigma \otimes \sigma)^T$ acts on the flavor indices of the fermion $\Psi$ as in Eq.~\eqref{eq:2+1D-action-Onsager-charges-continuumlimit}, where the $4 \times 4$ matrices $\sigma_a \otimes \sigma_b$ are understood in the same way as the gamma matrices~\eqref{eq:gamma-WeylRep-3+1D}.
Therefore, the fifteen Onsager charges $Q_{i}$, $Q_{xyzw}$, $G_{ij}$ and $G_{i,xyzw}$ ($i, j = x, y, z, w$) generate the flavor $\mathrm{SU}(4)$ symmetry in the continuum limit, and belong to $\mathrm{\textbf{Ons}}\, 4$ on the lattice.
$Q_0$ generates the vector $\mathrm{U}(1)_V$ symmetry as in the other dimensional systems.\footnote{
The algebra $\mathrm{\textbf{Ons}}\, 4$ is generated not only by these charges but also by the charges $Q_g$ associated with the double and triple shifts, $g = S_i S_j$ and $S_i S_j S_k$, defined by Eq.~\eqref{eq:def-onsagercharge-Qg-multishift}, and the charges $G_{g,h}$~\eqref{eq:def-conserved-charge-G} given by their commutation relations.
As in the lower-dimensional systems, where all the Onsager charges generate $[\mathrm{SU}(2) \times \mathrm{SU}(2)]/\mathbb{Z}_2 \cong \mathrm{SO}(4)$ in $2+1$~D and $\mathrm{U}(4)$ in $3+1$~D in the continuum limit~\cite{Kourkoulou:2026lzx}, including them is expected to give a symmetry larger than $\mathrm{U}(1)_V \times \mathrm{SU}(4)$.}
The 't~Hooft anomalies of these symmetries in the $4+1$~D bulk are beyond the scope of this paper. We examine the anomalies of the $3+1$~D boundary theory in Sec.~\ref{subsec:edge-mode-onelink}.
%%%%%%%%%%%%%%%%%%%%%%%%%%%%%%%%%%%%%%%%%%%
%%%%%%%%%%%%%%%%%%%%%%%%%%%%%%%%%%%%%%%%%%%
%%%%%%%%%%%%%%%%%%%%%%%%%%%%%%%%%%%%%%%%%%%%%%%%%%%%%%%%%%%%%%%%%%%%%%%%%%%%%%%%
%%%%%%%%%%%%%%%%%%%%%%%%%%%%%%%%%%%%%%%%%%%%%%%%%%%%%%%%%%%%%%%%%%%%%%%%%%%%%%%%%%%%%%%%%%%%%%%%%%%%%%%%
%%%%%%%%%%%%%%%%%%%%%%%%%%%%%%%%%%%%%%%%%%%%%%%%%%%%%%%%%%%%%%%%%%%%%%%%%%%%%%%%%%%%%%%%%%%%%%%%%%%%%%%%
%%%%%%%%%%%%%%%%%%%%%%%%%%%%%%%%%%%%%%%%%%%%%%%%%%%%%%%%%%%%%%%%%%%%%%%%%%%%%%%%
\subsection{Classification of the bilinear mass in $4+1$~D}
\label{subsec:4+1D-bilinear-mass}
\label{subsec:mass-4+1D}

\begin{table}[htbp]
    \begin{center}
        \scalebox{0.7}{
    \begin{tabular}{|c|c|c|c|c|c|c|c|c|c|c|c|c|c|}\hline
     & $\mathrm{P}$ & $\mathrm{R}_x$ & $\mathrm{R}_y$ & $\mathrm{R}_z$ & $\mathrm{R}_w$ & $\mathrm{T}$ & $\mathrm{C}$ & $\mathcal{T}$ & $\mathcal{C}$ & $S_x$ & $S_y$ & $S_z$ & $S_w$ \\ \hline
    $\delta H^{(0)}$                  & $\circ$ & $\circ$ & $\circ$ & $\circ$ & $\circ$ & $\circ$ & $\times$ & $\circ$ & $\times$ & $\times$ & $\times$ & $\times$ & $\times$ \\ \hline
    $\delta H^{(1)}_x$                & $\times$ & $\times$ & $\circ$ & $\circ$ & $\circ$ & $\circ$ & $\circ$ & $\times$ & $\circ$ & $\times$ & $\circ$ & $\circ$ & $\circ$ \\ \hline
    $\delta H^{(1)}_y$                & $\times$ & $\circ$ & $\times$ & $\circ$ & $\circ$ & $\circ$ & $\circ$ & $\circ$ & $\times$ & $\circ$ & $\times$ & $\circ$ & $\circ$ \\ \hline
    $\delta H^{(1)}_z$                & $\times$ & $\circ$ & $\circ$ & $\times$ & $\circ$ & $\circ$ & $\circ$ & $\times$ & $\circ$ & $\circ$ & $\circ$ & $\times$ & $\circ$ \\ \hline
    $\delta H^{(1)}_w$                & $\times$ & $\circ$ & $\circ$ & $\circ$ & $\times$ & $\circ$ & $\circ$ & $\circ$ & $\times$ & $\circ$ & $\circ$ & $\circ$ & $\times$ \\ \hline
    $\delta H^{(2)}_{xy}$             & $\times$ & $\times$ & $\times$ & $\circ$ & $\circ$ & $\times$ & $\circ$ & $\times$ & $\times$ & $\times$ & $\times$ & $\times$ & $\times$ \\ \hline
    $\delta H^{(2)}_{xz}$             & $\times$ & $\times$ & $\circ$ & $\times$ & $\circ$ & $\times$ & $\circ$ & $\times$ & $\circ$ & $\times$ & $\times$ & $\times$ & $\times$ \\ \hline
    $\delta H^{(2)}_{xw}$             & $\times$ & $\times$ & $\circ$ & $\circ$ & $\times$ & $\times$ & $\circ$ & $\times$ & $\times$ & $\times$ & $\times$ & $\times$ & $\times$ \\ \hline
    $\delta H^{(2)}_{yz}$             & $\times$ & $\circ$ & $\times$ & $\times$ & $\circ$ & $\times$ & $\circ$ & $\times$ & $\times$ & $\times$ & $\times$ & $\times$ & $\times$ \\ \hline
    $\delta H^{(2)}_{yw}$             & $\times$ & $\circ$ & $\times$ & $\circ$ & $\times$ & $\times$ & $\circ$ & $\times$ & $\times$ & $\times$ & $\times$ & $\times$ & $\times$ \\ \hline
    $\delta H^{(2)}_{zw}$             & $\times$ & $\circ$ & $\circ$ & $\times$ & $\times$ & $\times$ & $\circ$ & $\times$ & $\times$ & $\times$ & $\times$ & $\times$ & $\times$ \\ \hline
    $\delta H^{(3)}_x$                & $\times$ & $\circ$ & $\times$ & $\times$ & $\times$ & $\times$ & $\times$ & $\times$ & $\times$ & $\circ$ & $\times$ & $\times$ & $\times$ \\ \hline
    $\delta H^{(3)}_y$                & $\times$ & $\times$ & $\circ$ & $\times$ & $\times$ & $\times$ & $\times$ & $\times$ & $\times$ & $\times$ & $\circ$ & $\times$ & $\times$ \\ \hline
    $\delta H^{(3)}_z$                & $\times$ & $\times$ & $\times$ & $\circ$ & $\times$ & $\times$ & $\times$ & $\times$ & $\times$ & $\times$ & $\times$ & $\circ$ & $\times$ \\ \hline
    $\delta H^{(3)}_w$                & $\times$ & $\times$ & $\times$ & $\times$ & $\circ$ & $\times$ & $\times$ & $\times$ & $\times$ & $\times$ & $\times$ & $\times$ & $\circ$ \\ \hline
    $\delta H^{(4)}$                  & $\times$ & $\times$ & $\times$ & $\times$ & $\times$ & $\circ$ & $\times$ & $\times$ & $\times$ & $\times$ & $\times$ & $\times$ & $\times$ \\ \hline
    $\delta H^{(4)}_{\mathrm{sym}}$   & $\circ$ & $\times$ & $\times$ & $\times$ & $\times$ & $\circ$ & $\times$ & $\circ$ & $\times$ & $\circ$ & $\circ$ & $\circ$ & $\circ$ \\ \hline
    \end{tabular}}

        \vspace{3mm}
        \scalebox{0.7}{
    \begin{tabular}{|c|c|c|c|c|c|c|c|c|c|c|c|c|c|c|c|c|}\hline
     & $Q_0$ & $Q_x$ & $Q_y$ & $Q_z$ & $Q_w$ & $Q_{xyzw}$ & $G_{xy}$ & $G_{xz}$ & $G_{xw}$ & $G_{yz}$ & $G_{yw}$ & $G_{zw}$ & $G_{x,xyzw}$ & $G_{y,xyzw}$ & $G_{z,xyzw}$ & $G_{w,xyzw}$ \\ \hline
    $\delta H^{(0)}$                  & $\circ$ & $\times$ & $\times$ & $\times$ & $\times$ & $\times$ & $\circ$ & $\circ$ & $\circ$ & $\circ$ & $\circ$ & $\circ$ & $\times$ & $\times$ & $\times$ & $\times$ \\ \hline
    $\delta H^{(1)}_x$                & $\circ$ & $\times$ & $\circ$ & $\circ$ & $\circ$ & $\times$ & $\times$ & $\times$ & $\times$ & $\circ$ & $\circ$ & $\circ$ & $\circ$ & $\times$ & $\times$ & $\times$ \\ \hline
    $\delta H^{(1)}_y$                & $\circ$ & $\circ$ & $\times$ & $\circ$ & $\circ$ & $\times$ & $\times$ & $\circ$ & $\circ$ & $\times$ & $\times$ & $\circ$ & $\times$ & $\circ$ & $\times$ & $\times$ \\ \hline
    $\delta H^{(1)}_z$                & $\circ$ & $\circ$ & $\circ$ & $\times$ & $\circ$ & $\times$ & $\circ$ & $\times$ & $\circ$ & $\times$ & $\circ$ & $\times$ & $\times$ & $\times$ & $\circ$ & $\times$ \\ \hline
    $\delta H^{(1)}_w$                & $\circ$ & $\circ$ & $\circ$ & $\circ$ & $\times$ & $\times$ & $\circ$ & $\circ$ & $\times$ & $\circ$ & $\times$ & $\times$ & $\times$ & $\times$ & $\times$ & $\circ$ \\ \hline
    $\delta H^{(2)}_{xy}$             & $\circ$ & $\times$ & $\times$ & $\times$ & $\times$ & $\times$ & $\times$ & $\times$ & $\times$ & $\times$ & $\times$ & $\circ$ & $\times$ & $\times$ & $\times$ & $\times$ \\ \hline
    $\delta H^{(2)}_{xz}$             & $\circ$ & $\times$ & $\times$ & $\times$ & $\times$ & $\times$ & $\times$ & $\times$ & $\times$ & $\times$ & $\circ$ & $\times$ & $\times$ & $\times$ & $\times$ & $\times$ \\ \hline
    $\delta H^{(2)}_{xw}$             & $\circ$ & $\times$ & $\times$ & $\times$ & $\times$ & $\times$ & $\times$ & $\times$ & $\times$ & $\circ$ & $\times$ & $\times$ & $\times$ & $\times$ & $\times$ & $\times$ \\ \hline
    $\delta H^{(2)}_{yz}$             & $\circ$ & $\times$ & $\times$ & $\times$ & $\times$ & $\times$ & $\times$ & $\times$ & $\circ$ & $\times$ & $\times$ & $\times$ & $\times$ & $\times$ & $\times$ & $\times$ \\ \hline
    $\delta H^{(2)}_{yw}$             & $\circ$ & $\times$ & $\times$ & $\times$ & $\times$ & $\times$ & $\times$ & $\circ$ & $\times$ & $\times$ & $\times$ & $\times$ & $\times$ & $\times$ & $\times$ & $\times$ \\ \hline
    $\delta H^{(2)}_{zw}$             & $\circ$ & $\times$ & $\times$ & $\times$ & $\times$ & $\times$ & $\circ$ & $\times$ & $\times$ & $\times$ & $\times$ & $\times$ & $\times$ & $\times$ & $\times$ & $\times$ \\ \hline
    $\delta H^{(3)}_x$                & $\circ$ & $\times$ & $\times$ & $\times$ & $\times$ & $\times$ & $\times$ & $\times$ & $\times$ & $\times$ & $\times$ & $\times$ & $\times$ & $\times$ & $\times$ & $\times$ \\ \hline
    $\delta H^{(3)}_y$                & $\circ$ & $\times$ & $\times$ & $\times$ & $\times$ & $\times$ & $\times$ & $\times$ & $\times$ & $\times$ & $\times$ & $\times$ & $\times$ & $\times$ & $\times$ & $\times$ \\ \hline
    $\delta H^{(3)}_z$                & $\circ$ & $\times$ & $\times$ & $\times$ & $\times$ & $\times$ & $\times$ & $\times$ & $\times$ & $\times$ & $\times$ & $\times$ & $\times$ & $\times$ & $\times$ & $\times$ \\ \hline
    $\delta H^{(3)}_w$                & $\circ$ & $\times$ & $\times$ & $\times$ & $\times$ & $\times$ & $\times$ & $\times$ & $\times$ & $\times$ & $\times$ & $\times$ & $\times$ & $\times$ & $\times$ & $\times$ \\ \hline
    $\delta H^{(4)}$                  & $\circ$ & $\times$ & $\times$ & $\times$ & $\times$ & $\times$ & $\times$ & $\times$ & $\times$ & $\times$ & $\times$ & $\times$ & $\times$ & $\times$ & $\times$ & $\times$ \\ \hline
    $\delta H^{(4)}_{\mathrm{sym}}$   & $\circ$ & $\times$ & $\times$ & $\times$ & $\times$ & $\times$ & $\circ$ & $\circ$ & $\circ$ & $\circ$ & $\circ$ & $\circ$ & $\circ$ & $\circ$ & $\circ$ & $\circ$ \\ \hline
    \end{tabular}}
\caption{Commutation relation between masses and symmetries on the lattice.}
\label{table:mass-symmetry-4+1D}
The symbol $\circ$ denotes commutation and $\times$ denotes noncommutation.
\end{center}
\end{table}

We next classify the bilinear mass terms of the $4+1$~D staggered fermion system~\eqref{eq:4by4-Dirac-Hamiltonian} under the conditions of Sec.~\ref{subsec:2+1D-bilinear-mass}.
In $4+1$~D the unit cell is a hypercube containing sixteen sublattice sites. Besides the on-site mass, one can therefore construct one-link, two-link, three-link, and four-link masses inside the hypercube.
Counting them, we find one on-site, four one-link, six two-link, four three-link, and one four-link mass, which exhaust the sixteen independent Dirac mass matrices $\beta \otimes X$ of the four-flavor theory, with the taste matrices $X = \beta^{T}$, $\mathrm{i}\beta^{T}\alpha_i^{T}$, $\mathrm{i}\beta^{T}\alpha_i^{T}\alpha_j^{T}$, $\alpha_i^{T}$ and $\mathbbm{1}$, respectively.
The commutation relations of these masses with the symmetries on the lattice are summarized in Table~\ref{table:mass-symmetry-4+1D}.
In the continuum limit, each of the fifteen flavor-nonsinglet taste matrices $X\neq\mathbbm{1}$ above is Hermitian, traceless and squares to $\mathbbm{1}$. Its eigenvalues are $(+1,+1,-1,-1)$. The corresponding mass gives mass $+m$ to two flavors and $-m$ to the other two. It breaks flavor $\mathrm{SU}(4)$ to the subgroup commuting with $X$,
\begin{align}
    \mathrm{S}(\mathrm{U}(2) \times \mathrm{U}(2)) &:= \big\{ (U_+, U_-) \in \mathrm{U}(2) \times \mathrm{U}(2) \, \big| \, \det U_+ \det U_- = 1 \big\} \notag \\
    \label{eq:SU4-to-SU2SU2U1}
    &\cong \big[ \mathrm{SU}(2) \times \mathrm{SU}(2) \times \mathrm{U}(1)_X \big] / \mathbb{Z}_2 \, ,
\end{align}
where $U_\pm$ act on the eigenspaces of $X$ with the eigenvalues $\pm 1$, $\mathrm{U}(1)_X$ is generated by $X$ itself, and $\mathbb{Z}_2$ is generated by the element $(-\mathbbm{1}, -\mathbbm{1}, -1)$, which acts trivially.
This subgroup has seven generators. Including $\mathrm{U}(1)_V$ generated by $Q_0$, the unbroken symmetry is $\mathrm{U}(2) \times \mathrm{U}(2)$.
On the lattice, Table~\ref{table:mass-symmetry-4+1D} shows that all eight generators of $\mathrm{U}(2)\times\mathrm{U}(2)$ are realized by exactly conserved charges only for the one-link masses $\delta H^{(1)}_i$. These masses commute with $Q_0$, $Q_j$, $G_{jk}$ for $j,k\neq i$, and $G_{i,xyzw}$. For the other flavor-nonsinglet masses, some of the generators are broken on the lattice.
In Sec.~\ref{subsec:edge-mode-onelink}, studying the edge theory with the one-link mass $\delta H^{(1)}_w$ with a kink profile, we will see that the generators of $\mathrm{U}(2) \times \mathrm{U}(2)$ are realized by the remnant Onsager charges.

\subsubsection{On-site mass}
\label{subsubsec:4+1D-on-site-mass}
The on-site mass is given by
\begin{align}
    \label{eq:on-site-mass}
    \delta H^{(0)} = m \sum_{\boldsymbol{r}} \epsilon (\boldsymbol{r}) \, \chi^{\dagger}(\boldsymbol{r}) \chi (\boldsymbol{r})
    = m \sum_{\boldsymbol{R}} \Psi^{\dagger}(\boldsymbol{R}) \big( \beta \otimes \beta^{T} \big) \Psi(\boldsymbol{R}) \, ,
\end{align}
where we have used $\beta \alpha^{\boldsymbol{b}} \beta = \epsilon(\boldsymbol{b}) \, \alpha^{\boldsymbol{b}}$.
It therefore corresponds to the flavor-nonsinglet Dirac mass with the taste matrix $\beta^{T}$, not to the flavor-singlet one, in contrast to $3+1$~D.
As shown in Table~\ref{table:mass-symmetry-4+1D}, the on-site mass breaks the shift symmetries $S_i$ and the Onsager symmetries generated by $Q_i$, $Q_{xyzw}$ and $G_{i,xyzw}$, whereas it preserves the symmetries generated by $Q_0$ and $G_{ij}$ ($i,j = x,y,z,w$).
In the continuum limit, $Q_{xyzw}$, whose flavor matrix is $\beta^{T}$, also commutes with $\delta H^{(0)}$ and generates $\mathrm{U}(2) \times \mathrm{U}(2)$ together with $Q_0$ and $G_{ij}$. On the lattice, however, $Q_{xyzw}$ is broken.
Hence, among the Onsager symmetries, only those generated by $Q_0$ and $G_{ij}$ survive on the lattice, which become $\mathrm{U}(1)_V \times \mathrm{SU}(2) \times \mathrm{SU}(2)$ in the continuum limit, i.e.\ $\mathrm{U}(2) \times \mathrm{U}(2)$ without its $\mathrm{U}(1)_X$ part generated by $\beta^{T}$.
Among the discrete symmetries, it preserves $\mathrm{P}$, $\mathrm{R}_i$, $\mathrm{T}$ and $\mathcal{T}$, and breaks $\mathrm{C}$ and $\mathcal{C}$.

\subsubsection{One-link mass}
\label{subsubsec:4+1D-one-link-mass}
The one-link mass connects the two sites at the ends of an edge of the unit hypercube and is given by
\begin{align}
    \label{eq:one-link-mass}
    \delta H_i^{(1)} &= \sum_{\boldsymbol{r}} \mathrm{i}m\, \eta_i (\boldsymbol{r})\, P_{i+}(\boldsymbol{r}) \left[ \chi^{\dagger} (\boldsymbol{r}) \chi (\boldsymbol{r} + \hat{i}) + \chi (\boldsymbol{r}) \chi ^{\dagger} (\boldsymbol{r} + \hat{i})  \right]  \notag \\
    &= m\sum_{\boldsymbol{R}}  \Psi ^{\dagger} (\boldsymbol{R}) \big(\mathrm{i} \beta  \otimes \beta^T\alpha_i^T  \big)  \Psi  (\boldsymbol{R}) \, ,
\end{align}
with the projection operator $P_{i+}$ in Eq.~\eqref{eq:projection-d+1D}.
The one-link masses thus correspond to the flavor-nonsinglet Dirac masses with the taste matrices $\mathrm{i}\beta^{T}\alpha_i^{T}$.
As shown in Table~\ref{table:mass-symmetry-4+1D}, the one-link mass $\delta H^{(1)}_i$ commutes with the Onsager charges $Q_0$, $Q_j$ ($j \neq i$), $G_{jk}$ ($j,k \neq i$) and $G_{i,xyzw}$, but not with $Q_i$, $Q_{xyzw}$, $G_{ij}$ ($j \neq i$) or $G_{j,xyzw}$ ($j \neq i$).
These seven commuting charges $Q_j$, $G_{jk}$ and $G_{i,xyzw}$ are exactly the generators of $\mathrm{S}(\mathrm{U}(2) \times \mathrm{U}(2))$ preserved by $\mathrm{i}\beta^{T}\alpha_i^{T}$ in the continuum limit, so that, unlike the on-site mass, the one-link mass preserves the lattice counterparts of all the generators of its unbroken flavor symmetry.
Accordingly, it preserves the shift symmetries $S_j$ in the three directions perpendicular to $\hat{i}$.
Among the discrete symmetries, this mass breaks $\mathrm{P}$ and $\mathrm{R}_i$ but preserves $\mathrm{R}_j$ for $j\neq i$, along with $\mathrm{T}$ and $\mathrm{C}$. Consequently, $\delta H^{(1)}_x$ and $\delta H^{(1)}_z$ break $\mathcal{T}$ and preserve $\mathcal{C}$, whereas $\delta H^{(1)}_y$ and $\delta H^{(1)}_w$ preserve $\mathcal{T}$ and break $\mathcal{C}$.
Constructing the edge theory with this highly symmetric one-link mass with a kink profile, the Onsager ladder realized in the lower-dimensional systems (Secs.~\ref{subsubsec:2+1Dto1+1D-OnsagerLadder} and~\ref{subsubsec:3+1Dto2+1D-OnsagerLadder}) is realized in the same way from $4+1$~D to $3+1$~D, as we will see in Sec.~\ref{subsec:edge-mode-onelink}.

\subsubsection{Two-link mass}
\label{subsubsec:4+1D-Two-link-mass}
For $1 \leq i < j \leq 4$, we define
\begin{align}
    \label{eq:eta-IJ}
    \eta_{ij} (\boldsymbol{r}) &:= (-1)^{r_i + r_j} \eta_i(\boldsymbol{r}) \eta_j(\boldsymbol{r}) = (-1)^{r_{i+1} + \dots + r_j} \, , \qquad
    \rho _{ij} (\boldsymbol{r}) := (-1)^{r_i + r_j} \eta_i (\boldsymbol{r}) \zeta_j (\boldsymbol{r}) \, , \\
    \label{eq:C-I}
    V_i \chi (\boldsymbol{r}) &:= \chi (\boldsymbol{r} + \hat{i}) \, , \qquad
    C_i := \frac{1}{2} \left( P_{i+}(\boldsymbol{r}) V_i + P_{i-}(\boldsymbol{r}) V_i^\dagger \right) , \qquad
    C_{ij} := \frac{1}{2} \left( C_{i}C_{j} + C_{j}C_{i} \right) ,
\end{align}
where $\zeta_j(\boldsymbol{r})$ is the sign function defined in Sec.~\ref{subsec:Discrete-symmetries-4+1D}.
The two-link mass $\delta H^{(2)}_{ij}$ consists of hoppings along the face diagonals $\pm\hat{i} \pm \hat{j}$ in the plane spanned by $\hat{i}$ and $\hat{j}$.\footnote{
With $\eta_{ij}$ in place of $\rho_{ij}(-1)^{r_j}$, one obtains instead the two-link chemical potential
\begin{align}
    \label{eq:two-link-mass}
    \delta \mu _{ij}^{(2)} &= \mathrm{i} m \sum_{\boldsymbol{r}}  \chi^\dagger (\boldsymbol{r}) \, \eta_{ij} (\boldsymbol{r}) \, C_{ij}  \chi (\boldsymbol{r}) + \mathrm{h.c.}
    = \frac{m}{2} \sum_{\boldsymbol{R}}  \Psi ^{\dagger} (\boldsymbol{R}) \big( \mathbbm{1} \otimes  \mathrm{i}\alpha_i^T\alpha_j^T  \big)  \Psi  (\boldsymbol{R}) \, ,
\end{align}
which, unlike $\delta H^{(2)}_{ij}$, breaks only $S_i$ and $S_j$.
}
\begin{align}
    \label{eq:two-link-mass-H}
    \delta H_{ij}^{(2)} &= \mathrm{i} m \sum_{\boldsymbol{r}}  \chi^\dagger (\boldsymbol{r}) \, \rho_{ij} (\boldsymbol{r}) (-1)^{r_j} C_{ij}  \chi (\boldsymbol{r}) + \mathrm{h.c.}  \notag \\
    &= \frac{\mathrm{i} m}{4} \sum_{\boldsymbol{r}}  \chi^\dagger (\boldsymbol{r}) \, \rho_{ij}(\boldsymbol{r}) \Big[P_{i+}(\boldsymbol{r})P_{j+}(\boldsymbol{r}) \chi (\boldsymbol{r} + \hat{i}+\hat{j} )  -P_{i+}(\boldsymbol{r})P_{j-}(\boldsymbol{r}) \chi (\boldsymbol{r} + \hat{i} - \hat{j}) \notag \\
    & \qquad \qquad +  P_{i-}(\boldsymbol{r})P_{j+}(\boldsymbol{r})\chi (\boldsymbol{r} - \hat{i}+\hat{j} )  - P_{i-}(\boldsymbol{r})P_{j-}(\boldsymbol{r})\chi (\boldsymbol{r} - \hat{i} - \hat{j}) \Big]  + \mathrm{h.c.} \notag \\
    &= \frac{m}{2} \sum_{\boldsymbol{R}}  \Psi ^{\dagger} (\boldsymbol{R}) \big( \beta \otimes  \mathrm{i}\beta^T \alpha_i^T\alpha_j^T  \big)  \Psi  (\boldsymbol{R}) \, .
\end{align}
The two-link masses therefore correspond to the flavor-nonsinglet Dirac masses with the taste matrices $\mathrm{i}\beta^{T}\alpha_i^{T}\alpha_j^{T}$.
As shown in Table~\ref{table:mass-symmetry-4+1D}, each two-link mass $\delta H^{(2)}_{ij}$ breaks all the shift symmetries and all the Onsager symmetries except for those generated by $Q_0$ and by $G_{kl}$, where $\{k,l\}$ is the complement of $\{i,j\}$ in $\{x,y,z,w\}$.
Among the discrete symmetries, it preserves only the charge conjugation $\mathrm{C}$ and the reflections $\mathrm{R}_k$ and $\mathrm{R}_l$, together with $\mathcal{C}$ for $\delta H^{(2)}_{xz}$.

%%%%%%%%%%%%%%%%%%%%%%%%%%%%%%%%%%%%%%%%%%
\subsubsection{Three-link mass}
\label{subsubsec:4+1D-three-link-mass}
The remaining four Dirac masses, with the taste matrices $\alpha_i^{T}$ ($i = 1,2,3,4 = x,y,z,w$), are realized by three-link hoppings.
In the Weyl representation~\eqref{eq:gamma-WeylRep-3+1D}, one has
\begin{align}
    \label{eq:alpha1234-beta}
    \alpha_1 \alpha_2 \alpha_3 \alpha_4 &= - \beta \, , \\
    \label{eq:beta-alpha-c}
    \beta \, \alpha^{\boldsymbol{b}} &= - (-1)^{b_1+b_3} \, \alpha^{\bar{\boldsymbol{b}}} \, , \qquad \bar{b}_k := 1 - b_k \, ,
\end{align}
for the unit-cell vector $\boldsymbol{b} \in \{0,1\}^4$ in Eq.~\eqref{eq:Matrix-Fermion-4+1D}, where the sign $(-1)^{b_1+b_3} = (-1)^{3b_1+2b_2+b_3}$ in Eq.~\eqref{eq:beta-alpha-c} arises from moving the factors $\alpha_j^{b_j}$ through $\alpha_1\alpha_2\alpha_3\alpha_4$.
Multiplying Eq.~\eqref{eq:beta-alpha-c} by $\alpha_i$ from the right and moving $\alpha_i$ to the left through $\alpha_k^{\bar{b}_k}$ with $k > i$, we obtain
\begin{align}
    \label{eq:beta-alpha-c-alpha-l}
    \beta \, \alpha^{\boldsymbol{b}} \alpha_i = - (-1)^{b_1+b_3} (-1)^{\sum_{k>i} \bar{b}_k} \, \alpha^{\boldsymbol{b}^{(i)}} \, , \qquad
    b^{(i)}_k := \begin{cases} 1 - b_k & (k \neq i) \, , \\ b_i & (k = i) \, . \end{cases}
\end{align}
Therefore $\Psi^{\dagger}(\beta \otimes \alpha_i^{T})\Psi = \tr [ \Psi^{\dagger} \beta \Psi \alpha_i ]$ connects $\chi^{\dagger}(2\boldsymbol{R}+\boldsymbol{b}^{(i)})$ only with $\chi(2\boldsymbol{R}+\boldsymbol{b})$, i.e.\ the two sites at the ends of a body diagonal of the three-dimensional cube perpendicular to $\hat{i}$ in the same unit cell, and we obtain the three-link mass
\begin{align}
    \label{eq:three-link-mass}
    \delta H^{(3)}_i &= - m \sum_{\boldsymbol{r}} (-1)^{x+z} \, \zeta_i \big( \boldsymbol{r}^{(i)} \big) \, \chi^{\dagger}(\boldsymbol{r}) \, \chi \big( \boldsymbol{r}^{(i)} \big)
    = m \sum_{\boldsymbol{R}} \Psi^{\dagger}(\boldsymbol{R}) \big( \beta \otimes \alpha_i^{T} \big) \Psi(\boldsymbol{R}) \, , \\
    \boldsymbol{r}^{(i)} &:= 2\boldsymbol{R} + \boldsymbol{b}^{(i)} \quad \text{for} \quad \boldsymbol{r} = 2\boldsymbol{R} + \boldsymbol{b} \, , \notag
\end{align}
where we have used $(-1)^{b_1+b_3} = (-1)^{x+z}$ and $(-1)^{\sum_{k>i} \bar{b}_k} = \zeta_i(\boldsymbol{r}^{(i)})$ for $\boldsymbol{r} = 2\boldsymbol{R} + \boldsymbol{b}$.
Explicitly, the coefficients $-(-1)^{x+z}\zeta_i(\boldsymbol{r}^{(i)})$ read $(-1)^{x+y+w}$, $-(-1)^{x+w}$, $(-1)^{x+z+w}$ and $-(-1)^{x+z}$ for $i = x, y, z, w$, respectively.
The hopping coefficient is real and takes the same value at $\boldsymbol{r}$ and $\boldsymbol{r}^{(i)}$, so that $\delta H^{(3)}_i$ is Hermitian.
The three-link masses thus correspond to the flavor-nonsinglet Dirac masses with the taste matrices $\alpha_i^{T}$, which are proportional to the flavor matrices of $Q_i$ in Eq.~\eqref{eq:4+1D-Onsager-on-Psi}, so that $\delta H^{(3)}_i$ commutes with $Q_i$ in the continuum limit.
As shown in Table~\ref{table:mass-symmetry-4+1D}, however, on the lattice $\delta H^{(3)}_i$ commutes with none of the Onsager charges except for $Q_0$, in accordance with the general property of mass terms with real hopping coefficients shown in Sec.~\ref{subsubsec:4+1D-singlet-Dirac-mass}.
Among the discrete symmetries, it preserves only the reflection $\mathrm{R}_i$ and the shift symmetry $S_i$ in the direction $\hat{i}$ along which it does not hop.

%%%%%%%%%%%%%%%%%%%%%%%%%%%%%%%%%%%%%%%%%%
\subsubsection{Four-link mass}
\label{subsubsec:4+1D-singlet-Dirac-mass}
None of the above mass terms is a flavor singlet.
By Eq.~\eqref{eq:beta-alpha-c}, $\Psi^{\dagger}(\beta \otimes \mathbbm{1})\Psi = \tr [ \Psi^{\dagger} \beta \Psi ]$ connects $\chi^{\dagger}(2\boldsymbol{R}+\boldsymbol{b})$ only with $\chi(2\boldsymbol{R}+\bar{\boldsymbol{b}})$, i.e.\ the two sites at the ends of a body diagonal of the unit hypercube, and we obtain the four-link mass
\begin{align}
    \label{eq:four-link-mass}
    \delta H^{(4)} &= - m \sum_{\boldsymbol{r}} (-1)^{x+z} \, \chi^{\dagger}(\boldsymbol{r}) \, \chi \big( \boldsymbol{r}^{\mathrm{op}} \big)
    = m \sum_{\boldsymbol{R}} \Psi^{\dagger}(\boldsymbol{R}) \big( \beta \otimes \mathbbm{1} \big) \Psi(\boldsymbol{R}) \, , \\
    \boldsymbol{r}^{\mathrm{op}} &:= 2\boldsymbol{R} + \bar{\boldsymbol{b}} \quad \text{for} \quad \boldsymbol{r} = 2\boldsymbol{R} + \boldsymbol{b} \, . \notag
\end{align}
The four-link mass thus corresponds to the flavor-singlet Dirac mass.
Since $\delta H^{(4)}$ breaks all the shift symmetries $S_i$, we also define, as in Eq.~\eqref{eq:2+1D-def-twolinkmass-sym}, the shift-symmetrized four-link mass
\begin{align}
    \label{eq:four-link-mass-sym}
    \delta H^{(4)}_{\mathrm{sym}} := \frac{1}{16} \sum_{\boldsymbol{c} \in \{0,1\}^4} S^{\boldsymbol{c}} \, \delta H^{(4)} \, ( S^{\boldsymbol{c}} )^{-1}
    = - \frac{m}{16} \sum_{\boldsymbol{r}} (-1)^{x+z} \sum_{\boldsymbol{s} \in \{ \pm 1 \}^4} \chi^{\dagger}(\boldsymbol{r}) \, \chi \Big( \boldsymbol{r} + \sum_{k=1}^{4} s_k \hat{k} \Big) \, ,
\end{align}
with $S^{\boldsymbol{c}} := S_x^{c_1} S_y^{c_2} S_z^{c_3} S_w^{c_4}$, which is invariant under all $S_i$ and coincides with $\delta H^{(4)}$ in the continuum limit, where the shifts act only on the taste index.

As shown in Table~\ref{table:mass-symmetry-4+1D}, the four-link mass $\delta H^{(4)}$ breaks all the symmetries listed there except for the $\mathrm{U}(1)_V$ symmetry generated by $Q_0$ and the time reversal $\mathrm{T}$.
The shift-symmetrized four-link mass $\delta H^{(4)}_{\mathrm{sym}}$ preserves, in addition, $S_i$, $\mathrm{P}$, $\mathcal{T}$, and the Onsager symmetries generated by the ten charges $G_{ij}$ and $G_{i,xyzw}$, which generate $\mathrm{Spin}(5) \cong \mathrm{USp}(4) \subset \mathrm{SU}(4)$ in the continuum limit, while it breaks $\mathrm{R}_i$, $\mathrm{C}$ and $\mathcal{C}$.
Although both commute with all the Onsager charges in the continuum limit, they commute with none of $Q_i$ and $Q_{xyzw}$ on the lattice.
This holds for local mass terms with real hopping coefficients. We write $\delta H=\frac{\mathrm{i}}{2}\sum_{\boldsymbol r,\boldsymbol t}a(\boldsymbol r)M_{\boldsymbol r\boldsymbol t}b(\boldsymbol t)+\text{const.}$, where $M$ is real and symmetric, and $Q_i=\frac{\mathrm{i}}{2}\sum_{\boldsymbol r,\boldsymbol t}a(\boldsymbol r)(N_i)_{\boldsymbol r\boldsymbol t}b(\boldsymbol t)$, with $(N_i)_{\boldsymbol r\boldsymbol t}:=\zeta_i(\boldsymbol r)\delta_{\boldsymbol t,\boldsymbol r+\hat i}$. Then
\begin{align}
    \label{eq:commutator-real-mass-Qi}
    [ \, \delta H , Q_i \, ] = \frac{1}{2} \sum_{\boldsymbol{r},\boldsymbol{t}} \Big[ a(\boldsymbol{r}) \big( M N_i^{T} \big)_{\boldsymbol{r}\boldsymbol{t}} a(\boldsymbol{t}) - b(\boldsymbol{r}) \big( N_i^{T} M \big)_{\boldsymbol{r}\boldsymbol{t}} b(\boldsymbol{t}) \Big] \, ,
\end{align}
which vanishes only if $N_i M N_i = M$, or equivalently $M_{\boldsymbol{r}\boldsymbol{t}} = \pm M_{\boldsymbol{r}+k\hat{i}, \, \boldsymbol{t}-k\hat{i}}$ for all integers $k$. This is impossible for a nonzero finite-range $M$ on a sufficiently large lattice, since locality requires that the range remain bounded as the lattice size increases. The same argument applies to $Q_{xyzw}$.
In contrast, the one-link masses, whose hopping coefficients are purely imaginary, commute with $Q_j$ ($j \neq i$).
Since every bilinear term commuting with $Q_i$ must thus have purely imaginary coefficients and is therefore $\mathrm{C}$-even, i.e.\ $\mathrm{C}\, \delta H \, \mathrm{C}^{-1} = + \delta H$, while the flavor-singlet Dirac mass is $\mathrm{C}$-odd, i.e.\ $\mathrm{C}\, \delta H \, \mathrm{C}^{-1} = - \delta H$, no lattice realization of it commutes with $Q_i$, unlike in $2+1$~D, where $\beta = \mathrm{i}\alpha_1\alpha_2$ leads to the $\mathrm{C}$-even mass $\delta H^{(2)}_{\mathrm{sym}}$ with imaginary coefficients.

%%%%%%%%%%%%%%%%%%%%%%%%%%%%%%%%%%%%%%%%%%
%%%%%%%%%%%%%%%%%%%%%%%%%%%%%%%%%%%%%%%%%%

%%%%%%%%%%%%%%%%%%%%%%%%%%%%%%%%%%%%%%%%%%%%%%%%%%%%%%%%%%%%%%%%%%%%%%%%%%%%%%%%%%%%%%%%%%%%%%%%%%%%%%%%
%%%%%%%%%%%%%%%%%%%%%%%%%%%%%%%%%%%%%%%%%%%%%%%%%%%%%%%%%%%%%%%%%%%%%%%%%%%%%%%%%%%%%%%%%%%%%%%%%%%%%%%%
%%%%%%%%%%%%%%%%%%%%%%%%%%%%%%%%%%%%%%%%%%%%%%%%%%%%%%%%%%%%%%%%%%%%%%%%%%%%%%%%%%%%%%%%%%%%%%%%%%%%%%%%
%%%%%%%%%%%%%%%%%%%%%%%%%%%%%%%%%%%%%%%%%%%%%%%%%%%%%%%%%%%%%%%%%%%%%%%%%%%%%%%%%%%%%%%%%%%%%%%%%%%%%%%%

%%%%%%%%%%%%%%%%%%%%%%%%%%%%%%%%%%%%%%%%%%%%%%%%%%%%%%%%%%%%%%%%%%%%%%%%%%%%%%%%
%%%%%%%%%%%%%%%%%%%%%%%%%%%%%%%%%%%%%%%%%%%%%%%%%%%%%%%%%%%%%%%%%%%%%%%%%%%%%%%%
\subsection{Onsager charges in $3+1$~D boundary theory}
\label{subsec:edge-mode-onelink}
Here, we derive the edge modes on the $3+1$~D boundary of the $4+1$~D system with the one-link mass $\delta H^{(1)}_w$ given by Eq.~\eqref{eq:one-link-mass} in the same way as in Secs.~\ref{subsec:2+1D-edgemode-onelinkmass} and~\ref{subsec:3+1D-edgemode-onelinkmass},
and show that the Onsager ladder is realized in the $3+1$~D boundary theory as we have seen in the lower-dimensional cases.
\subsubsection{Derivation of the edge modes}
\label{subsubsec:derivation-3+1Dedgemodes}
As in Sec.~\ref{subsubsec:derivation-1+1Dedgemodes}, we take $L_w = 2N_w$ with $N_w$ even and impose the periodic boundary condition.
We consider the Hamiltonian
\begin{align}
    \label{eq:DW-Hamiltonian-onelink}
    H_{DW} = H + M_w \, ,
\end{align}
where $H$ is the Hamiltonian of the $4+1$~D staggered fermion system~\eqref{eq:4by4-Dirac-Hamiltonian} and $M_w$ is defined by
\begin{align}
    \label{eq:DW-one-linkmass-onelink}
    M_w := \sum_{\boldsymbol{R}} m \theta(R_w) \Psi^\dagger(\boldsymbol{R}) \big( \mathrm{i} \beta \otimes \beta^T\alpha_{4}^T \big) \Psi(\boldsymbol{R}) \, ,
\end{align}
i.e.\ the one-link mass $\delta H^{(1)}_w$ in Eq.~\eqref{eq:one-link-mass} with $m$ replaced by $m \theta(R_w)$ in each unit cell, which changes the hopping on the links $(w, w+1)$ with $w = 2R_w$ to $1 + m \theta(R_w)$,
with
\begin{align}
    \label{eq:mass-profile-onelink}
    \theta(R_w) &= \begin{cases}
        1 & 0 \leq R_w \leq \frac{N_w}{2}-1  \, , \\
        -1 & \frac{N_w}{2} \leq R_w \leq N_w - 1  \, .
    \end{cases}
\end{align}
By performing the Wick rotation of the Hamiltonian $H_{DW}$, we obtain the Euclidean action of the domain-wall fermion system,
\begin{align}
    \label{eq:Euclidean-action-onelink}
    S = \int \mathrm{d}t \sum_{\boldsymbol{R}} \bar{\Psi}(\boldsymbol{R},t) \Big[ \gamma_0 \partial_t + \sum_{i=1}^{3} \big( \gamma_i \nabla_i + \xi_i \Delta_i \big) - \gamma_5 \nabla_w - \xi_5 \big( \Delta_w - m \theta(R_w) \big) \Big] \Psi(\boldsymbol{R},t) \, ,
\end{align}
where we have used the gamma matrices in the Euclidean space defined by $\gamma_0^E = \gamma_0$, $\gamma_i^E = \mathrm{i}\gamma_i$ ($i=1,2,3$) and $\gamma_5^E = \gamma_5$, omitting the superscript $E$ for simplicity, and $\xi_\mu := \gamma_\mu^T$ ($\mu = 1,2,3,5$) act on the flavor index of $\Psi$.
The flavor matrices $\xi_i$ and $\xi_5$ arise from $\mathrm{i}\alpha_i^T\beta^T = \xi_i$, $\mathrm{i}\alpha_4^T\beta^T = -\xi_5$ and $\mathrm{i}\beta^T\alpha_4^T = \xi_5$, which follow from $\alpha_i = \gamma_0 \gamma_i$ and $\alpha_4 = \mathrm{i}\gamma_0\gamma_5$.
After the Fourier transformation in the $x$, $y$ and $z$ directions, the action can be rewritten as
\begin{align}
    \label{eq:Euclidean-action-momentum-onelink}
    S = \int \mathrm{d} p^0 \sum_{p_x,p_y,p_z \in \mathrm{BZ}} \sum_{R_w=0}^{N_w-1} \bar{\Psi}(p, R_w) \big( \slashed{D}^p(p) + \slashed{D}^w(R_w) \big) \Psi(p, R_w) \, ,
\end{align}
where we denote momentum $p = (p^0, p_x, p_y, p_z)$ in the Brillouin zone (BZ) given by $p_i \in [-\pi,\pi]$ ($i = x,y,z$), and we have defined the Dirac operators as follows,
\begin{align}
    \label{eq:4+1D-Diracop-txyz}
    \slashed{D}^p(p) &:= \mathrm{i} \gamma_0 p_0 + \sum_{i=1}^{3} \big( \mathrm{i} \gamma_i \sin(p_i) - \xi_i (1 - \cos(p_i)) \big) \, , \\
    \label{eq:4+1D-Diracop-w}
    \slashed{D}^w(R_w) &:= - \gamma_5 \nabla_w - \xi_5 \big( \Delta_w - m \theta(R_w) \big) \, .
\end{align}

Since $\gamma_\mu$ and $\xi_\mu$ are Hermitian, the $\gamma_\mu$ mutually anticommute, the $\xi_\mu$ mutually anticommute, $\gamma_\mu$ and $\xi_\nu$ commute, and $\nabla_w$ is anti-Hermitian, the cross terms cancel and
\begin{align}
    \label{eq:4+1D-DdaggerD-decomposition}
    \big( \slashed{D}^p + \slashed{D}^w \big)^\dagger \big( \slashed{D}^p + \slashed{D}^w \big)
    = \slashed{D}^{p\dagger} \slashed{D}^p + \slashed{D}^{w\dagger} \slashed{D}^w \, , \qquad
    \slashed{D}^{p\dagger} \slashed{D}^p = p_0^2 + 2 \sum_{i=1}^{3} \big( 1 - \cos (p_i) \big) \, .
\end{align}
Both terms are positive semi-definite, and the first one vanishes only at $p = 0$.
The zero modes therefore satisfy $p = 0$ and
\begin{align}
    \label{eq:EOM-to-obtain-edgemodes-onelink}
    \slashed{D}^w(R_w) \, \Psi(R_w) = 0 \, .
\end{align}

Let us compute the EOM for the zero modes in Eq.~\eqref{eq:EOM-to-obtain-edgemodes-onelink}.
Multiplying it by $-\xi_5$, the EOM can be rewritten as
\begin{align}
    \label{eq:v2-EOM-to-obtain-edgemodes-onelink}
    P_+ \Psi(R_w+1) + P_- \Psi(R_w-1) - \big( 1 + m \theta(R_w) \big) \Psi(R_w) = 0 \, ,
\end{align}
where the projection operators are defined by
\begin{align}
    \label{eq:4+1D-projection-onelink}
    P_\pm := \frac{1}{2} \big( \mathbbm{1}_{16 \times 16} \pm \gamma_5 \otimes \xi_5 \big) \, ,
\end{align}
with $(\gamma_5 \otimes \xi_5)\Psi = \gamma_5 \Psi \gamma_5$.
Accordingly, by denoting the eigenmode of $P_{\pm}$ as $P_{\pm} \Psi_{\pm} = \Psi_{\pm}$,
we obtain the following two equations,
\begin{align}
    \label{eq:4+1D-eom-Psi+}
    \Psi_+(R_w+1) - \big( 1 + m \theta(R_w) \big) \Psi_+(R_w) &= 0 \, , \\
    \label{eq:4+1D-eom-Psi-}
    \Psi_-(R_w-1) - \big( 1 + m \theta(R_w) \big) \Psi_-(R_w) &= 0 \, .
\end{align}
From these equations~\eqref{eq:4+1D-eom-Psi+}\eqref{eq:4+1D-eom-Psi-},
we find that
\begin{align}
  \text{if $ 0 < m < 2$,} \quad \begin{cases}
    \text{$\Psi_-$ is localized around $R_w \sim 0$,} \\
    \text{$\Psi_+$ is localized around $R_w \sim \frac{N_w}{2}$,}
  \end{cases} \\
  \text{if $ -2 < m < 0$,} \quad \begin{cases}
    \text{$\Psi_+$ is localized around $R_w \sim 0$,} \\
    \text{$\Psi_-$ is localized around $R_w \sim \frac{N_w}{2}$.}
  \end{cases}
\end{align}

In the following, we take $0 < m < 2$ and use the isolated-wall limit, in which $\Psi_-$ and $\Psi_+$ are localized around $R_w \sim 0$ and $R_w \sim \frac{N_w}{2}$, respectively.

To identify the localized fermions, we decompose $\Psi$ into the simultaneous eigenstates of $\gamma_5$ and $\xi_5$,
\begin{align}
    \label{eq:eigenstates-onelink}
    \gamma_5 \Psi_{\eta\zeta} = \eta \, \Psi_{\eta\zeta} \, , \qquad
    \xi_5 \Psi_{\eta\zeta} = \zeta \, \Psi_{\eta\zeta} \, , \qquad
    (\eta,\zeta) = (\pm,\pm) \, ,
\end{align}
so that $\Psi_+$ consists of $\Psi_{++}$ and $\Psi_{--}$, and $\Psi_-$ of $\Psi_{+-}$ and $\Psi_{-+}$.
In the Weyl representation~\eqref{eq:gamma-WeylRep-3+1D}, $\gamma_5 = \mathbbm{1} \otimes \sigma_3$, so that $\gamma_5 \Psi \gamma_5$ multiplies the component $\psi_{a\pm}$ of Eq.~\eqref{eq:Matrix-Fermion-4+1D} by $\pm 1$ for $a = 1,2$ and by $\mp 1$ for $a = 3,4$.
Hence a two-flavor four-component Dirac fermion is localized on each wall, as follows.
\begin{align}
    \label{eq:4+1D-edge-fermion-Nw2}
    \hat{\Psi} &:= \begin{pmatrix}
        \psi_{1+} & \psi_{2+} \\
        \psi_{3-} & \psi_{4-}
    \end{pmatrix}
    \quad \text{at} \ R_w \sim \frac{N_w}{2} \, , \\
    \label{eq:4+1D-edge-fermion-0}
    \check{\Psi} &:= \begin{pmatrix}
        \psi_{3+} & \psi_{4+} \\
        \psi_{1-} & \psi_{2-}
    \end{pmatrix}
    \quad \text{at} \ R_w \sim 0 \, ,
\end{align}
where the row index is the Dirac index and the column index is the flavor index.
By Eqs.~\eqref{eq:diagonal-fermion-component-1+}--\eqref{eq:off-diagonal-fermion-component}, $\hat{\Psi}$ consists of the fermions on the even sites $b_4 = 0$ along the $w$ direction, and coincides, up to normalization, with the matrix fermion~\eqref{eq:Matrix-Fermion-3+1D-2-flavor} of the $3+1$~D staggered fermion system with $\chi_{(b_1b_2b_3)}$ replaced by $\chi_{(b_1b_2b_30)}$, while $\check{\Psi}$ consists of those on the odd sites $b_4 = 1$.
Since $\alpha_i$ ($i = 1,2,3$) commute with $\gamma_5$, the kinetic terms of the Hamiltonian~\eqref{eq:4by4-Dirac-Hamiltonian} along the walls, $(\alpha_i \otimes \mathbbm{1}_{4\times 4}) \nabla_i$ with $i = x, y, z$, projected onto the zero modes~\eqref{eq:4+1D-edge-fermion-Nw2} and~\eqref{eq:4+1D-edge-fermion-0} become in the continuum limit
\begin{align}
    \label{eq:4+1D-edge-Hamiltonian-continuum}
    H_{N_w/2} &= \frac{\mathrm{i}}{4} \int \mathrm{d}^3 R \sum_{i=1}^{3} \hat{\Psi}^\dagger (\alpha_i \otimes \mathbbm{1}_{2\times 2}) \partial_i \hat{\Psi} \, , \notag \\
    H_{0} &= \frac{\mathrm{i}}{4} \int \mathrm{d}^3 R \sum_{i=1}^{3} \check{\Psi}^\dagger (\alpha_i \otimes \mathbbm{1}_{2\times 2}) \partial_i \check{\Psi} \, ,
\end{align}
for the walls at $R_w \sim \frac{N_w}{2}$ and $R_w \sim 0$, respectively, where $\partial_{1,2,3} \equiv \partial_{x,y,z}$ and $\alpha_i = \gamma_0 \gamma_i$ are the same matrices as in Eq.~\eqref{eq:alphaI-alphaR}, written with the gamma matrices in the Minkowski space as in the Hamiltonian~\eqref{eq:4by4-Dirac-Hamiltonian}, so that no new gamma matrices are needed.
Each wall thus hosts a two-flavor four-component Dirac fermion in $3+1$~D, and the fermion localized on the wall at $R_w \sim \frac{N_w}{2}$ is identical to that of the pure $3+1$~D staggered fermion system.

\subsubsection{Onsager ladder from $4+1$~D to $3+1$~D}
\label{subsubsec:4+1Dto3+1D-OnsagerLadder}
So far, we have seen that the one-link mass $\delta H^{(1)}_w$ with the kink profile yields on each of the two domain walls a $3+1$~D boundary system consisting of a two-flavor four-component Dirac fermion.
As shown in Table~\ref{table:mass-symmetry-4+1D}, $\delta H^{(1)}_w$ preserves several discrete symmetries of the $4+1$~D lattice. They include the shifts $S_x$, $S_y$ and $S_z$ along the wall, the reflections $\mathrm{R}_x$, $\mathrm{R}_y$ and $\mathrm{R}_z$, time reversal $\mathrm{T}$ and charge conjugation $\mathrm{C}$.
Since the kink profile $\theta(R_w)$ depends only on $w$ and none of these symmetries changes the $w$-coordinate, they remain exact symmetries of the whole system including the domain walls and act on the boundary systems.
On the other hand, $S_w$, $\mathrm{R}_w$ and $\mathrm{P}$, which involve the $w$-direction, are broken.
Furthermore, as shown in Table~\ref{table:mass-symmetry-4+1D}, besides $Q_0$, the following seven Onsager charges are also exactly conserved,
\begin{align}
    \label{eq:remnant-Onsager-charges-onelink}
    Q_i \, ,  \quad G_{ij} := -\mathrm{i}[ Q_i , Q_j ] \, ,  \quad (i,j=x,y,z) \, , \qquad
    G_{w,xyzw} := -\mathrm{i}[ Q_w , Q_{xyzw} ] \, ,
\end{align}
where $Q_i$, $Q_w$ and $Q_{xyzw}$ are defined by Eqs.~\eqref{eq:def-Onsagercharge-QI-4+1D} and~\eqref{eq:def-Onsagercharge-Qayzw-fourshift-4+1D}.
Using the Majorana form of $Q_w$ and $Q_{xyzw}$, one finds the explicit form of $G_{w,xyzw}$,
\begin{align}
    G_{w,xyzw} &= \mathrm{i} \sum_{\boldsymbol{r}} (-1)^{y+w} \, \chi^{\dagger}(\boldsymbol{r}) \big[ \chi(\boldsymbol{r}+\boldsymbol{d}) + \chi(\boldsymbol{r}-\boldsymbol{d}) \big] \, , \qquad \boldsymbol{d} := \hat{x}+\hat{y}+\hat{z} \, , \notag \\
    \label{eq:Gwxyzw-explicit}
    &= -2 \sum_{w} (-1)^{w} \, Q_A^{(w)} \, ,
\end{align}
where $Q_A^{(w)}$ denotes the $3+1$~D chiral charge~\eqref{eq:3+1D-QA} on the $w$-th layer.

Here, we discuss the actions of these Onsager charges and discrete symmetries on the $3+1$~D boundary systems.
In the following, we take $0 < m < 2$ and focus on the boundary system around $R_w \sim \frac{N_w}{2}$, whose fermion $\hat{\Psi}$ in Eq.~\eqref{eq:4+1D-edge-fermion-Nw2} consists of the fermions on the even-$w$ layers.
On these layers, the sign functions~\eqref{eq:4+1D-sign-functions} reduce to those of the $3+1$~D system~\eqref{eq:3+1D-sign-functions}, $\epsilon(\boldsymbol{r}) = (-1)^{x+y+z}$, $\zeta_x(\boldsymbol{r}) = (-1)^{y+z}$, $\zeta_y(\boldsymbol{r}) = (-1)^{z}$ and $\zeta_z(\boldsymbol{r}) = 1$.
Therefore, the discrete symmetries $S_i$, $\mathrm{R}_i$, $\mathrm{T}$, $\mathrm{C}$ and the Onsager charges $Q_i$, $G_{ij}$ ($i,j = x,y,z$) act on the even-$w$ layers exactly as those of the $3+1$~D staggered fermion system, and $G_{w,xyzw}$ acts as $-2Q_A$ by Eq.~\eqref{eq:Gwxyzw-explicit}.

Accordingly, in the continuum limit, the remnant Onsager charges act on the boundary mode~\eqref{eq:4+1D-edge-fermion-Nw2} as
\begin{align}
    \label{eq:4+1D-edge-Onsager-action}
    \lim_{N \to \infty} [ Q_i , \hat{\Psi} ] &= ( \gamma_5 \otimes \sigma_i^T )\, \hat{\Psi} \, , \notag \\
    \lim_{N \to \infty} [ G_{ij} , \hat{\Psi} ] &= 2 \epsilon_{ijk} ( \mathbbm{1}_{4\times 4} \otimes \sigma_k^T )\, \hat{\Psi} \, , \notag \\
    \lim_{N \to \infty} [ G_{w,xyzw} , \hat{\Psi} ] &= 2 ( \gamma_5 \otimes \mathbbm{1}_{2\times 2} )\, \hat{\Psi} \, ,
\end{align}
as in Eq.~\eqref{eq:3+1D-action-Onsager-charges-continuumlimit} and for $Q_A$ in Sec.~\ref{subsec:Onsager-charges-3+1D}, where the first and second factors of the tensor products act on the spinor and flavor indices of $\hat{\Psi}$, respectively, as $(A \otimes B) \hat{\Psi} := A \hat{\Psi} B^T$.
These are consistent with Eq.~\eqref{eq:4+1D-Onsager-on-Psi} restricted to the components of $\hat{\Psi}$.
The charges $Q_i$ and $G_{ij}$ generate chiral flavor $\mathrm{SU}(2)_L\times\mathrm{SU}(2)_R$ through the combinations~\eqref{eq:3+1D-chiral-charges}. The charge $G_{w,xyzw}/2$ generates $\mathrm{U}(1)_A$ for the two-flavor Dirac fermion on the boundary. Together with $Q_0$, these charges generate $\mathrm{U}(2)_L\times\mathrm{U}(2)_R$.
This chiral symmetry is emanant rather than emergent. Its generators are defined on the full $4+1$~D lattice and commute exactly with the Hamiltonian including the domain walls, without requiring infinite wall separation, as in Sec.~\ref{subsubsec:2+1Dto1+1D-OnsagerLadder}.

In addition, the exact discrete symmetries defined in the bulk act on the boundary mode~\eqref{eq:4+1D-edge-fermion-Nw2} as
\begin{align}
    \label{eq:4+1D-edge-discrete-action}
    \mathrm{R}_i &: \quad \hat{\Psi}(\boldsymbol{R}) \to (-\beta \gamma_5 \alpha_i \otimes \sigma_i^T)\, \hat{\Psi}(\tilde{R}_i(\boldsymbol{R})) \, , \notag \\
    \mathrm{T} &: \quad \hat{\Psi}(\boldsymbol{R}) \to (\mathrm{i} \alpha_1 \alpha_3 \otimes \sigma_2^T)\, \hat{\Psi}(\boldsymbol{R}) \, , \qquad \mathrm{i} \to - \mathrm{i} \, , \notag \\
    \mathrm{C} &: \quad \hat{\Psi}(\boldsymbol{R}) \to (-\mathrm{i} \beta \alpha_3 \alpha_1 \otimes \sigma_2^T)\, \hat{\Psi}^{*}(\boldsymbol{R}) \, , \notag \\
    S_i &: \quad \hat{\Psi}(\boldsymbol{R}) \to (-\gamma_5 \otimes \sigma_i^T)\, \hat{\Psi}(\boldsymbol{R}) \, ,
\end{align}
with $i = x,y,z$, as in Eqs.~\eqref{eq:3+1D-cont-reflection-action}--\eqref{eq:3+1D-cont-shift-action}, where $\boldsymbol{R} = (R_x, R_y, R_z)$ denotes the position on the wall and $\tilde{R}_i(\boldsymbol{R})$ is the reflection of the $i$-th component.
Among them, the expressions for $\mathrm{T}$ and $\mathrm{C}$ hold already on the lattice, since these symmetries act on each site, while those for $S_i$ and $\mathrm{R}_i$, which do not map each unit cell to a unit cell, hold only in the continuum limit.

As in Eqs.~\eqref{eq:3+1D-Rcal}--\eqref{eq:3+1D-Ccal}, the products of the symmetries preserved by the domain walls define the flavor-singlet discrete symmetries on the boundary,
\begin{align}
    \label{eq:4+1D-edge-singlet-discrete}
    \mathcal{R}^{\mathrm{bdy}}_i := S_i \mathrm{R}_i \, , \qquad
    \mathcal{T}^{\mathrm{bdy}} := S_x S_z \mathrm{T} \, , \qquad
    \mathcal{C}^{\mathrm{bdy}} := S_y \mathrm{C} \, ,
\end{align}
together with $\mathrm{P}^{\mathrm{bdy}} := \mathrm{R}_x \mathrm{R}_y \mathrm{R}_z$, which are exact symmetries of the lattice Hamiltonian with the domain walls.
Among them, $\mathcal{T}^{\mathrm{bdy}}$ coincides with $\mathcal{T}$ of the $4+1$~D system~\eqref{eq:4+1D-Tcal}, while $\mathcal{R}^{\mathrm{bdy}}_i$, $\mathcal{C}^{\mathrm{bdy}}$ and $\mathrm{P}^{\mathrm{bdy}}$ are different from $\mathcal{R}_i$, $\mathcal{C}$ and $\mathrm{P}$ of the $4+1$~D system defined in Sec.~\ref{subsec:Discrete-symmetries-4+1D}.
By Eq.~\eqref{eq:4+1D-edge-discrete-action}, they act on the boundary fermion in the continuum limit as
\begin{align}
    \label{eq:4+1D-edge-singlet-discrete-action}
    \mathrm{P}^{\mathrm{bdy}} &: \quad \hat{\Psi}(\boldsymbol{R}) \to (\beta \otimes \mathbbm{1}_{2\times 2})\, \hat{\Psi}(-\boldsymbol{R}) \, , \notag \\
    \mathcal{R}^{\mathrm{bdy}}_i &: \quad \hat{\Psi}(\boldsymbol{R}) \to (\beta \alpha_i \otimes \mathbbm{1}_{2\times 2})\, \hat{\Psi}(\tilde{R}_i(\boldsymbol{R})) \, , \notag \\
    \mathcal{T}^{\mathrm{bdy}} &: \quad \hat{\Psi}(\boldsymbol{R}) \to (\alpha_1 \alpha_3 \otimes \mathbbm{1}_{2\times 2})\, \hat{\Psi}(\boldsymbol{R}) \, , \notag \\
    \mathcal{C}^{\mathrm{bdy}} &: \quad \hat{\Psi}(\boldsymbol{R}) \to (-\beta \alpha_2 \otimes \mathbbm{1}_{2\times 2})\, \hat{\Psi}^{*}(\boldsymbol{R}) \, ,
\end{align}
i.e.\ in the same way as $\mathrm{P}$, $\mathcal{R}_i$, $\mathcal{T}$ and $\mathcal{C}$ act on the $3+1$~D Dirac fermion in Eqs.~\eqref{eq:3+1D-cont-parity-action}--\eqref{eq:3+1D-cont-charge-action}.
Thus, the Onsager charges and the discrete symmetries preserved by the domain walls act on the boundary fermion in the same way as those of the $3+1$~D staggered fermion system act on its Dirac fermion.

The bilinear mass terms of the boundary fermion~\eqref{eq:4+1D-edge-fermion-Nw2} are given by the mass terms of the $3+1$~D system restricted to the even-$w$ layers,
\begin{align}
  \label{eq:3+1D-boundary-masses-4+1D}
  \delta H^{(0)\mathrm{bdy}} \, , \quad
  \delta H^{(1)\mathrm{bdy}}_i \, , \quad
  \delta H^{(2)\mathrm{bdy}}_i \, , \quad
  \delta H^{(3)\mathrm{bdy}} \, , \qquad (i = x,y,z) \, ,
\end{align}
which are defined by Eqs.~\eqref{eq:on-site-mass-3+1D}, \eqref{eq:one-link-mass-3+1D}, \eqref{eq:two-link-mass-3+1D} and~\eqref{eq:three-link-mass-3+1D}, respectively, with the summand multiplied by $P_{w+}(\boldsymbol{r})$ defined in Eq.~\eqref{eq:projection-d+1D}.
They take the same Dirac forms as in the $3+1$~D system with $\Psi$ replaced by $\hat{\Psi}$, up to normalization.
Since the zero modes extend in the $w$-direction, the mass terms projected onto the zero modes are the sums of these terms on the even-$w$ layers around $R_w \sim \frac{N_w}{2}$ weighted by the profile of the zero modes in the $w$-direction.

The commutation relations between the boundary masses and the symmetries preserved by the domain walls on the lattice are summarized in Table~\ref{table:mass-symmetry-3+1D-boundary}.
\begin{table}[htbp]
    \begin{center}
        \resizebox{\textwidth}{!}{
    \begin{tabular}{|c||c|c|c|c|c|c|c|c||c|c|c|c|c||c|c|c|c|c|c||c|c|c|}\hline
     & $Q_0$ & $Q_x$ & $Q_y$ & $Q_z$ & $G_{xy}$ & $G_{yz}$ & $G_{zx}$ & $G_{w,xyzw}$ & $\mathrm{R}_x$ & $\mathrm{R}_y$ & $\mathrm{R}_z$ & $\mathrm{T}$ & $\mathrm{C}$ & $\mathcal{R}^{\mathrm{bdy}}_x$ & $\mathcal{R}^{\mathrm{bdy}}_y$ & $\mathcal{R}^{\mathrm{bdy}}_z$ & $\mathcal{T}^{\mathrm{bdy}}$ & $\mathcal{C}^{\mathrm{bdy}}$ & $\mathrm{P}^{\mathrm{bdy}}$ & $S_x$ & $S_y$ & $S_z$ \\ \hline
    $\delta H^{(0)\mathrm{bdy}}$      & $\circ$ & $\times$ & $\times$ & $\times$ & $\circ$ & $\circ$ & $\circ$ & $\times$ & $\circ$ & $\circ$ & $\circ$ & $\circ$ & $\times$ & $\times$ & $\times$ & $\times$ & $\circ$ & $\circ$ & $\circ$ & $\times$ & $\times$ & $\times$ \\ \hline
    $\delta H^{(1)\mathrm{bdy}}_x$    & $\circ$ & $\times$ & $\circ$ & $\circ$ & $\times$ & $\circ$ & $\times$ & $\times$ & $\times$ & $\circ$ & $\circ$ & $\circ$ & $\circ$ & $\circ$ & $\circ$ & $\circ$ & $\times$ & $\circ$ & $\times$ & $\times$ & $\circ$ & $\circ$ \\ \hline
    $\delta H^{(1)\mathrm{bdy}}_y$    & $\circ$ & $\circ$ & $\times$ & $\circ$ & $\times$ & $\times$ & $\circ$ & $\times$ & $\circ$ & $\times$ & $\circ$ & $\circ$ & $\circ$ & $\circ$ & $\circ$ & $\circ$ & $\circ$ & $\times$ & $\times$ & $\circ$ & $\times$ & $\circ$ \\ \hline
    $\delta H^{(1)\mathrm{bdy}}_z$    & $\circ$ & $\circ$ & $\circ$ & $\times$ & $\circ$ & $\times$ & $\times$ & $\times$ & $\circ$ & $\circ$ & $\times$ & $\circ$ & $\circ$ & $\circ$ & $\circ$ & $\circ$ & $\times$ & $\circ$ & $\times$ & $\circ$ & $\circ$ & $\times$ \\ \hline
    $\delta H^{(2)\mathrm{bdy}}_x$    & $\circ$ & $\times$ & $\times$ & $\times$ & $\times$ & $\times$ & $\times$ & $\times$ & $\circ$ & $\times$ & $\times$ & $\times$ & $\circ$ & $\times$ & $\times$ & $\times$ & $\times$ & $\times$ & $\times$ & $\times$ & $\times$ & $\times$ \\ \hline
    $\delta H^{(2)\mathrm{bdy}}_y$    & $\circ$ & $\times$ & $\times$ & $\times$ & $\times$ & $\times$ & $\times$ & $\times$ & $\times$ & $\circ$ & $\times$ & $\times$ & $\circ$ & $\times$ & $\times$ & $\times$ & $\times$ & $\times$ & $\times$ & $\times$ & $\times$ & $\times$ \\ \hline
    $\delta H^{(2)\mathrm{bdy}}_z$    & $\circ$ & $\times$ & $\times$ & $\times$ & $\times$ & $\times$ & $\times$ & $\times$ & $\times$ & $\times$ & $\circ$ & $\times$ & $\circ$ & $\times$ & $\times$ & $\times$ & $\times$ & $\times$ & $\times$ & $\times$ & $\times$ & $\times$ \\ \hline
    $\delta H^{(3)\mathrm{bdy}}$      & $\circ$ & $\times$ & $\times$ & $\times$ & $\times$ & $\times$ & $\times$ & $\times$ & $\times$ & $\times$ & $\times$ & $\times$ & $\times$ & $\circ$ & $\circ$ & $\circ$ & $\times$ & $\times$ & $\times$ & $\times$ & $\times$ & $\times$ \\ \hline
\end{tabular}}
\caption{Commutation relations between the boundary mass terms~\eqref{eq:3+1D-boundary-masses-4+1D} and the symmetries in the $3+1$~D boundary lattice, with $Q_0$ and the remnant Onsager charges~\eqref{eq:remnant-Onsager-charges-onelink}.}
\label{table:mass-symmetry-3+1D-boundary}
The symbol $\circ$ denotes commutation and $\times$ denotes noncommutation.
\end{center}
\end{table}
Since the symmetries act on the even-$w$ layers in the same way as those of the $3+1$~D system, the commutation relations coincide with those in Table~\ref{table:mass-symmetry-3+1D} of the $3+1$~D system, and $G_{w,xyzw}$, which acts as $-2Q_A$ on these layers, commutes with none of the boundary masses, as $Q_A$ in Sec.~\ref{subsec:3+1D-anomaly-U1V-SU2}.
Accordingly, as in the $3+1$~D system, no boundary mass commutes with all of $\mathcal{Q}^{L}_i$ or with all of $\mathcal{Q}^{R}_i$ ($i = x,y,z$) in Eq.~\eqref{eq:3+1D-chiral-charges}, nor with $G_{w,xyzw}$.
Hence the anomalies of $\mathrm{U}(1)_V$ and $\mathrm{SU}(2)_{L/R}$ and the chiral anomaly of $\mathrm{U}(1)_A$ on the boundary system are realized by the symmetries defined in the $4+1$~D bulk lattice system.
The boundary also has one Weyl doublet for each of $\mathrm{SU}(2)_L$ and $\mathrm{SU}(2)_R$, and therefore the corresponding Witten global anomalies in its continuum description, just as in Sec.~\ref{subsec:3+1D-anomaly-U1V-SU2}. This identification uses the boundary fermion content. We do not separately evaluate the global anomaly in a lattice background field.

The order of these anomalies is also determined by symmetries realized exactly on the boundary.
For $N_f$ copies of the $4+1$~D system with the domain walls, the remnant charges $Q_0$ and $Q_i$ ($i = x,y,z$), defined as the sums over the copies as in Sec.~\ref{subsec:3+1D-anomaly-U1V-SU2}, act on the even-$w$ layers as those of the $3+1$~D system.
So does the lattice CPT symmetry $\mathrm{C}\,\mathrm{P}^{\mathrm{bdy}}\,\mathrm{T}$, which is exact in the presence of the domain walls, is the product of $\mathrm{C}$, $\mathrm{P}^{\mathrm{bdy}}$ and $\mathrm{T}$, and acts as $a_f(\boldsymbol{r}) \to (-1)^w a_f(\tilde{\boldsymbol{r}})$, $b_f(\boldsymbol{r}) \to (-1)^w b_f(\tilde{\boldsymbol{r}})$ and $\mathrm{i} \to -\mathrm{i}$, with $\tilde{\boldsymbol{r}} := (-x,-y,-z,w)$; on the even-$w$ layers it acts as the lattice CPT symmetry of the $3+1$~D system.
Accordingly, $M_{\mathrm{W}}$ in Eq.~\eqref{eq:3+1D-single-copy-MW} restricted to an even-$w$ layer commutes with $Q_0$, $Q_i$, $G_{ij}$ and $G_{w,xyzw}$, since these charges consist of bilinears within each layer and act on the even-$w$ layers as those of the $3+1$~D system, while it is odd under $\mathrm{C}\,\mathrm{P}^{\mathrm{bdy}}\,\mathrm{T}$.
As shown below, the anomalies on the boundary are therefore trivial with the Onsager charges alone already for a single copy, and are expected to be of infinite order with $\mathrm{C}\,\mathrm{P}^{\mathrm{bdy}}\,\mathrm{T}$ in addition, as in the $3+1$~D system.

As in Sec.~\ref{subsubsec:2+1D-edge-anomaly-order}, we establish the gapping of a single staggered fermion system with the Onsager charges alone by a deformation localized on the domain walls.
We take $L_w \to \infty$, so that the domain walls at $R_w = 0$ and $R_w = \frac{N_w}{2}$ are infinitely separated and each of them hosts the localized modes derived in Sec.~\ref{subsubsec:derivation-3+1Dedgemodes}.
As in Eq.~\eqref{eq:4+1D-DdaggerD-decomposition}, the hoppings along the walls and those in the $w$-direction decouple, so that the localized modes have the single-particle energies $E = \pm \vert \varepsilon_{\parallel}(\boldsymbol{k}) \vert$, where $\varepsilon_{\parallel}(\boldsymbol{k})$ is the single-particle energy of the edge modes, while all the other states are gapped.
We add $M_{\mathrm{W}}$~\eqref{eq:3+1D-single-copy-MW} only on the domain walls, i.e.\ on the layer of each wall on which the localized modes sit,
% \begin{align}
%   \label{eq:4+1D-wall-two-copy-mass}
%   V_{\mathrm{wall}} := \frac{\mathrm{i} g}{2} \sum_{\boldsymbol{r} \in \Lambda_{\mathrm{DW}}} \Big( a_1(\boldsymbol{r})\, a_2(\boldsymbol{r}) + b_1(\boldsymbol{r})\, b_2(\boldsymbol{r}) \Big) \, ,
% \end{align}
\begin{align}
  \label{eq:4+1D-wall-MW}
  M_{\mathrm{W}} = -\mathrm{i} g \sum_{\boldsymbol{r} \in \Lambda_{\mathrm{DW}}} (-1)^{x} \Big[ a(\boldsymbol{r})\, a(\boldsymbol{r}+\hat{x}+\hat{y}) + b(\boldsymbol{r})\, b(\boldsymbol{r}+\hat{x}+\hat{y}) \Big] \, ,
\end{align}
where $\Lambda_{\mathrm{DW}}=\{\boldsymbol{r}\mid w=N_w\ \text{or}\ w=L_w-1\}$ denotes the sites on the two layers.
Although our claim concerns the wall at $R_w = \frac{N_w}{2}$, we also add $M_{\mathrm{W}}$ on the layer $w = L_w - 1$ of the other wall, so that the ground state of the whole system is unique.
Since $Q_0$, $Q_i$, $G_{ij}$ ($i,j = x,y,z$) and $G_{w,xyzw}$ consist of bilinears within each layer and act on each layer as those of the $3+1$~D system up to an overall sign, $M_{\mathrm{W}}$ on these layers commutes with all of them, as in the $3+1$~D system.
For $2-\sqrt{2}<m<\sqrt{2}$ and sufficiently large $\vert g \vert$, the single copy has a unique gapped ground state, as shown in Appendix~\ref{appendix:gap-wall-deformation}. The gap is bounded from below uniformly in all lattice sizes for $L_w\geq8$. 
Hence, with the Onsager charges alone, the anomaly on the boundary is trivial on the lattice, as in the $3+1$~D system.
For small $\vert g \vert$, $M_{\mathrm{W}}$ reduces to the axial-vector term as in the $3+1$~D system and does not gap the boundary modes in the continuum limit; the gap opens only at $\vert g \vert$ of the lattice scale.
Since $M_{\mathrm{W}}$ is odd under $\mathrm{C}\,\mathrm{P}^{\mathrm{bdy}}\,\mathrm{T}$, this deformation is forbidden once the lattice CPT symmetry is imposed.

The $4+1$~D to $3+1$~D reduction completes the Onsager ladder studied here. The remnant charges $Q_0$, $Q_i$ and $G_{ij}$ ($i,j=x,y,z$) act on the boundary as those of the genuine $3+1$~D staggered fermion system, while $G_{w,xyzw}$ supplies the axial generator. The corresponding chiral symmetries are emanant rather than emergent, because they arise from operators defined exactly on the $4+1$~D lattice. Their anomalies, however, are not emanant from the Onsager symmetries alone, since they are trivial on the lattice, and are expected to be emanant from the Onsager symmetries together with $\mathrm{C}\,\mathrm{P}^{\mathrm{bdy}}\,\mathrm{T}$.

%%%%%%%%%%%%%%%%%%%%%%%%%%%%%%%%%%%%%%%%%%%%%%%%%%%%%%%%%%%%%%%%%%%%%%
%%%%%%%%%%%%%%%%%%%%%%%%%%%%%%%%%%%%%%%%%%%%%%%%%%%%%%%%%%%%%%%%%%%%%%
%%%%%%%%%%%%%%%%%%%%%%%%%%%%%%%%%%%%%%%%%%%%%%%%%%%%%%%%%%%%%%%%%%%%%%
%%%%%%%%%%%%%%%%%%%%%%%%%%%%%%%%%%%%%%%%%%%%%%%%%%%%%%%%%%%%%%%%%%%%%%
%%%%%%%%%%%%%%%%%%%%%%%%%%%%%%%%%%%%%%%%%%%%%%%%%%%%%%%%%%%%%%%%%%%%%%%%%%%%%%%%
%%%%%%%%%%%%%%%%%%%%%%%%%%%%%%%%%%%%%%%%%%%%%%%%%%%%%%%%%%%%%%%%%%%%%%%%%%%%%%%%
\section{Taste-splitting two-link masses in $4+1$~D and the edge modes}
\label{sec:edge-modes-twolink-mass}

As in Sec.~\ref{subsubsec:derivation-3+1Dedgemodes}, we take $L_w = 2N_w$ with $N_w$ even and impose the periodic boundary condition.
The unit cells are labeled by $\boldsymbol{R} = (R_x, R_y, R_z, R_w)$, and the mass profile below depends only on the coordinate $R_w$ of the unit cells in the $w$-direction.
Let us consider the following Hamiltonian,
\begin{align}
    \label{eq:DW-Hamiltonian}
    H_{DW} := H + M_0 + M_2 \, ,
\end{align}
where $H$ is the Hamiltonian of the four-flavor Dirac fermions obtained from the staggered fermions in Eq.~\eqref{eq:4by4-Dirac-Hamiltonian}, and
\begin{align}
    \label{eq:DW-fourlinkmass}
    M_0 &= \sum_{\boldsymbol{R}} m_0 \theta_0 (R_w) \Psi^\dagger(\boldsymbol{R}) (\beta  \otimes \mathbbm{1}  )\Psi(\boldsymbol{R})  \, , \\
    \label{eq:DW-two-linkmass}
    M_2 &=- \sum_{\boldsymbol{R}}   \bigg( m_{ij}  \Psi^\dagger(\boldsymbol{R}) (\mathrm{i} \beta  \otimes \beta^T\alpha_i^T \alpha_j^T  )  \Psi  (\boldsymbol{R}) + m_{kl}  \Psi^\dagger(\boldsymbol{R}) (\mathrm{i} \beta  \otimes \beta^T\alpha_k^T \alpha_l^T  )  \Psi  (\boldsymbol{R})   \bigg) \, ,
\end{align}
where $M_0$ is the four-link mass~\eqref{eq:four-link-mass}, written in the Dirac representation, with the profile
\begin{align}
    \label{eq:mass-profile-thetaZERO}
    \theta_0(R_w) &= \begin{cases}
        1 & 0 \leq R_w < \frac{N_w}{2} \quad (\text{Region II}) \, , \\
        3 & -\frac{N_w}{2} \leq R_w < 0 \quad (\text{Region I}) \, ,
    \end{cases}
\end{align}
while the two-link masses have constant coefficients.
By the periodic boundary condition, Region~I is identified with $\frac{N_w}{2} \leq R_w < N_w$.
Up to this point the matrices $\alpha_i$ and $\beta$ are those of Eq.~\eqref{eq:alphaI-alphaR}, written in the
Hamiltonian, i.e.\ Minkowski, convention.
From here on, as in Sec.~\ref{subsubsec:derivation-3+1Dedgemodes}, we use the gamma matrices in the Euclidean space,
\begin{align}
   \label{eq:Minkowski-to-Euclidean}
   \gamma_0^E = \gamma_0 \, , \qquad \gamma_i^E = \mathrm{i} \gamma_i \quad (i = 1,2,3) \, , \qquad \gamma_5^E = \gamma_5 \, ,
\end{align}
omitting the superscript $E$ below, and the matrices $\xi_\mu := \gamma_\mu^T$ ($\mu = 0,1,2,3,5$), which act on the flavor index of $\Psi$.
From $\alpha_i = \gamma_0 \gamma_i = - \mathrm{i} \gamma_0 \gamma_i^E$ and $\alpha_4 = \mathrm{i} \gamma_0 \gamma_5$, one finds

\begin{align}
    \label{eq:alphaT-to-xi}
    \beta^T = \xi_0 \, , \qquad \alpha_i^T = c_i \, \xi_i \xi_0 \quad \text{with} \quad
    ( c_1 , c_2 , c_3 , c_4 ) = ( -\mathrm{i} , -\mathrm{i} , -\mathrm{i} , +\mathrm{i} ) \, , \quad \xi_4 \equiv \xi_5 \, ,
\end{align}
so that, for $i \neq j$,
\begin{align}
    \label{eq:betaT-alphaT-alphaT-general}
    \beta^T \alpha_i^T \alpha_j^T = c_i c_j \, \xi_0 \xi_i \xi_0 \xi_j \xi_0 = - c_i c_j \, \xi_0 \xi_i \xi_j \, ,
\end{align}
where $\xi_0^2 = 1$ and $\{ \xi_0 , \xi_i \} = 0$ have been used.
Hence
\begin{align}
    \label{eq:betaT-alphaT-alphaT-to-xi}
    \beta^T \alpha_i^T \alpha_j^T = \xi_0 \xi_i \xi_j \quad ( i,j = 1,2,3 ) \, , \qquad
    \beta^T \alpha_i^T \alpha_4^T = - \xi_0 \xi_i \xi_5 \quad ( i = 1,2,3 ) \, ,
\end{align}
because $c_ic_j=-1$ for distinct $i,j\in\{1,2,3\}$, whereas $c_ic_4=1$.
These relations agree with $\mathrm{i}\alpha_i^T\beta^T = \xi_i$ and $\mathrm{i}\alpha_4^T\beta^T = -\xi_5$ used in Sec.~\ref{subsubsec:derivation-3+1Dedgemodes}.
With $(i,j)=(1,2)$ and $(k,l)=(3,4)$ one therefore obtains
\begin{align}
    \label{eq:DW-two-linkmass-xi}
     M_2 = - \sum_{\boldsymbol{R}}   \bigg( m_{12}  \Psi^\dagger(\boldsymbol{R}) (\mathrm{i} \beta  \otimes \xi_0 \xi_1 \xi_2  )  \Psi  (\boldsymbol{R}) - m_{34}  \Psi^\dagger(\boldsymbol{R}) (\mathrm{i} \beta  \otimes \xi_0 \xi_3 \xi_5  )  \Psi  (\boldsymbol{R})   \bigg) \, .
\end{align}
In the Weyl representation~\eqref{eq:gamma-WeylRep-3+1D} with $\gamma_5 = \mathbbm{1}_{2\times2} \otimes \sigma_3$, one has $\xi_0 = \mathbbm{1}_{2\times2} \otimes \sigma_1$, $\xi_i = \sigma_i^T \otimes \sigma_2$ ($i = 1,2,3$) and $\xi_5 = \mathbbm{1}_{2\times2} \otimes \sigma_3$, so that
\begin{align}
    \label{eq:xi-products}
    \xi_0 \xi_1 \xi_2 = - \mathrm{i}\, \sigma_3 \otimes \sigma_1 \, , \qquad \xi_0 \xi_3 \xi_5 = \mathrm{i}\, \sigma_3 \otimes \mathbbm{1}_{2\times2} \, .
\end{align}
Hence $\mathrm{i}\beta \otimes \xi_0 \xi_1 \xi_2 = \beta \otimes \sigma_3 \otimes \sigma_1$ and $\mathrm{i}\beta \otimes \xi_0 \xi_3 \xi_5 = - \beta \otimes \sigma_3 \otimes \mathbbm{1}_{2\times2}$ are Hermitian, and so are both terms of Eq.~\eqref{eq:DW-two-linkmass-xi}.

The corresponding action in the Euclidean spacetime is
\begin{align}
    \label{eq:Euclidean-action}
    S &= \int \mathrm{d}t \sum_{\boldsymbol{R}} \bar{\Psi}(\boldsymbol{R},t) \Big[ \gamma_0 \partial_t + \sum_{i=1}^{3} \big( \gamma_i \nabla_i + \xi_i \Delta_i \big) - \gamma_5 \nabla_w - \xi_5 \Delta_w \notag \\
    &\qquad \qquad + m_0 \theta_0 (R_w) - \mathrm{i} m_{12} \xi_0 \xi_1 \xi_2 + \mathrm{i} m_{34} \xi_0 \xi_3 \xi_5 \Big] \Psi(\boldsymbol{R},t) \notag \\
    &= \int \mathrm{d}t \sum_{\boldsymbol{R}} \bar{\Psi}(\boldsymbol{R},t) \Big[ \gamma_0 \partial_t + \sum_{i=1}^{3} \big( \gamma_i \nabla_i + \xi_i \Delta_i \big) - \gamma_5 \nabla_w - \xi_5 \Delta_w \notag \\
    &\qquad \qquad + m_0 \theta_0 (R_w) - m_{12} ( \sigma_3 \otimes \sigma_1 ) - m_{34} ( \sigma_3 \otimes \mathbbm{1}_{2\times2} ) \Big] \Psi(\boldsymbol{R},t) \, ,
\end{align}
where $\bar{\Psi} := \Psi^{\dagger} \gamma_0$, and we have used Eq.~\eqref{eq:xi-products} in the second equality, where $\sigma_3 \otimes \sigma_1$ and $\sigma_3 \otimes \mathbbm{1}_{2\times2}$ act on the flavor index.
After the Fourier transformation in the $t$, $x$, $y$ and $z$ directions, the action becomes
\begin{align}
    \label{eq:Euclidean-action-momentum}
    S = \int \mathrm{d} p^0 \sum_{p_x,p_y,p_z \in \mathrm{BZ}} \sum_{R_w} \bar{\Psi}(p,R_w)  \left[ \mathrm{i} \hat{\slashed{p}} - \gamma_5 \nabla_w  - \hat{W}(p,R_w) \right]  \Psi(p,R_w) \, ,
\end{align}
where
\begin{align}
    \label{eq:pslash-and-W}
    \mathrm{i} \hat{\slashed{p}} &:= \mathrm{i} \gamma_0 p_0 + \sum_{i=1}^{3} \mathrm{i} \gamma_i \sin (p_i) \, , \notag \\
    \hat{W}(p,R_w) &:= \sum_{i=1}^{3}  \xi _i \left( 1 - \cos (p_i )\right)  + \xi_5 \Delta_w - m_0 \theta_0(R_w) + \mathrm{i}m_{12}\xi_0 \xi_1 \xi_2 -  \mathrm{i} m_{34} \xi_0 \xi_3\xi_5  \, ,
\end{align}
with $p = (p^0, p_x, p_y, p_z)$ and $(p_1, p_2, p_3) \equiv (p_x, p_y, p_z)$ as in Eq.~\eqref{eq:Euclidean-action-momentum-onelink}.
The combination $\mathrm{i} \hat{\slashed{p}} - \sum_{i=1}^{3} \xi_i (1 - \cos (p_i))$ is $\slashed{D}^p(p)$ of Eq.~\eqref{eq:4+1D-Diracop-txyz}.
Since $\hat{W}$ is Hermitian and commutes with $\gamma_\mu$ ($\mu = 0,1,2,3$), which anticommute with $\gamma_5$,
\begin{align}
     \left[ \mathrm{i} \hat{\slashed{p}} - \gamma_5 \nabla_w  - \hat{W} \right] ^{\dagger}  \left[ \mathrm{i} \hat{\slashed{p}} - \gamma_5 \nabla_w  - \hat{W} \right] &= \left( \hat{\slashed{p}} \right)^2 + \left(\gamma_5 \nabla_w + \hat{W}  \right)^{\dagger}\left(\gamma_5 \nabla_w + \hat{W}  \right) \, ,
\end{align}
to obtain zero modes localized at the domain walls, we evaluate
the equation of motion given by
\begin{align}
    \label{eq:EOM-to-obtain-edgemodes-two-link}
     \left(\gamma_5 \nabla_w + \hat{W}  \right)  {\Psi}(p,R_w) &= 0 \, .
\end{align}
Since we look for the modes at small $p_x$, $p_y$ and $p_z$, we neglect
\begin{align}
    \label{eq:assumption-eom-two-link}
    \sum_{i=1}^{3}  \xi _i \left( 1 - \cos (p_i )\right) &\simeq 0 \, ,
\end{align}
which vanishes at $p_x = p_y = p_z = 0$.
Then, the EOM~\eqref{eq:EOM-to-obtain-edgemodes-two-link} reads
\begin{align}
    \label{eq:v2-EOM-to-obtain-edgemodes-two-link}
    \bigg[\gamma_5 \nabla_w +  \xi_5 \Delta_w  - m_0 \theta_0(R_w) + (\mathrm{i}m_{12}\xi_0 \xi_1 \xi_2 -  \mathrm{i} m_{34} \xi_0 \xi_3\xi_5 )   \bigg]  {\Psi}(p,R_w) = 0 \, .
\end{align}
Furthermore, the LHS in Eq.~\eqref{eq:v2-EOM-to-obtain-edgemodes-two-link} is rewritten as
\begin{align}
     \label{eq:v3-EOM-to-obtain-edgemodes-two-link}
    &\frac{1}{2} \bigg( ( \gamma_5 + \xi_5  )  {\Psi}(R_w+1) -  ( \gamma_5 - \xi_5  )  {\Psi}(R_w-1) \bigg) \notag \\
    &\qquad -   \bigg( \xi_5 +   m_0 \theta_0(R_w) + \big( - \mathrm{i}m_{12}\xi_0 \xi_1 \xi_2 +  \mathrm{i} m_{34} \xi_0 \xi_3\xi_5 \big)  \bigg) {\Psi}(R_w)  = 0
\end{align}
or
\begin{align}
     \label{eq:v4-EOM-to-obtain-edgemodes-two-link}
    &\frac{1}{2} \bigg( ( \gamma_5 + \xi_5  )  {\Psi}(R_w+1) -  ( \gamma_5 - \xi_5  )  {\Psi}(R_w-1) \bigg) \notag \\
    &\qquad -   \bigg( \xi_5 +   m_0 \theta_0(R_w) - \big(  m_{12} (\sigma_3 \otimes \sigma_1)_f+   m_{34} (\sigma_3 \otimes \mathbbm{1})_f  \big)  \bigg) {\Psi}(R_w)= 0
\end{align}
where we omitted the label of the momentum $p$, and the subscript $f$ indicates a matrix acting on the flavor index of $\Psi$, $A_f \Psi := \Psi A^T$ for a $4\times4$ matrix $A$, as $\xi_5 \Psi = \Psi \gamma_5$.
$\Psi$ can be decomposed into simultaneous eigenstates of the mutually commuting matrices $\gamma_5$, $\xi_5$ and $(\sigma_3 \otimes \mathbbm{1})_f$, as in Eq.~\eqref{eq:eigenstates-onelink},
\begin{align}
    &\gamma_5  \psi_{[\eta \zeta \rho]} =  \eta  \psi_{[\eta \zeta \rho]} \, , \quad  \xi_5  \psi_{[\eta \zeta \rho]} =  \zeta  \psi_{[\eta \zeta \rho]} \, , \quad  (\sigma_3 \otimes \mathbbm{1} )_f \psi_{[\eta \zeta \rho]} =  \rho  \psi_{[\eta \zeta \rho]} \, , \notag \\
    &\qquad (\eta, \zeta, \rho) = (\pm1 ,  \pm1,  \pm1 ) \, ,
\end{align}
on which the mass matrix $(\sigma_3 \otimes \sigma_1)_f$, which anticommutes with $\xi_5$ and commutes with
$\sigma_3 \otimes \mathbbm{1}$, acts as
\begin{align}
    (\sigma_3 \otimes \sigma_1)_f \Psi &= (\sigma_3 \otimes \sigma_1)_f  \begin{pmatrix}
        \psi_{[+++]} & \psi_{[++-]} & \psi_{[+-+]} & \psi_{[+--]} \\
         \psi_{[-++]} & \psi_{[-+-]} & \psi_{[--+]} & \psi_{[---]}
    \end{pmatrix} \notag \\
    &=\begin{pmatrix}
        \psi_{[+-+]} & -\psi_{[+--]} & \psi_{[+++]} & -\psi_{[++-]} \\
         \psi_{[--+]} & -\psi_{[---]} & \psi_{[-++]} & -\psi_{[-+-]}
    \end{pmatrix} \, ,
\end{align}
that is, it flips $\zeta$ and multiplies the state by $\rho$.

%%%%%%%%%%%%%%%%%%%%%%%%%%%%%%%%%%%%%%%%%%
%%%%%%%%%%%%%%%%%%%%%%%%%%%%%%%%%%%%%%%%%%

The EOM~\eqref{eq:v4-EOM-to-obtain-edgemodes-two-link} is decomposed as
\begin{align}
    \label{eq:eom-plus-plus-plus}
    \psi_{[+++]}(R_w+1) - \big( 1 + \mu_+(R_w)\big) \psi_{[+++]}(R_w) + m_{12} \psi_{[+-+]}(R_w) &= 0 \, , \\
    \label{eq:eom-plus-minus-plus}
    -\psi_{[+-+]}(R_w-1) - \big( -1 + \mu_+(R_w)\big) \psi_{[+-+]}(R_w) + m_{12} \psi_{[+++]}(R_w) &= 0 \, ,
\end{align}
\begin{align}
    \label{eq:eom-minus-plus-plus}
    \psi_{[-++]}(R_w-1) - \big( 1 + \mu_+(R_w)\big) \psi_{[-++]}(R_w) + m_{12} \psi_{[--+]}(R_w) &= 0 \, , \\
    \label{eq:eom-minus-minus-plus}
    -\psi_{[--+]}(R_w+1) - \big( -1 + \mu_+(R_w)\big) \psi_{[--+]}(R_w) + m_{12} \psi_{[-++]}(R_w) &= 0 \, ,
\end{align}
\begin{align}
    \label{eq:eom-plus-plus-minus}
    \psi_{[++-]}(R_w+1) - \big( 1 + \mu_-(R_w)\big) \psi_{[++-]}(R_w) - m_{12} \psi_{[+--]}(R_w) &= 0 \, , \\
    \label{eq:eom-plus-minus-minus}
    -\psi_{[+--]}(R_w-1) - \big( -1 + \mu_-(R_w)\big) \psi_{[+--]}(R_w) - m_{12} \psi_{[++-]}(R_w) &= 0 \, ,
\end{align}
\begin{align}
    \label{eq:eom-minus-plus-minus}
    \psi_{[-+-]}(R_w-1) - \big( 1 + \mu_-(R_w)\big) \psi_{[-+-]}(R_w) - m_{12} \psi_{[---]}(R_w) &= 0 \, , \\
    \label{eq:eom-minus-minus-minus}
    -\psi_{[---]}(R_w+1) - \big( -1 + \mu_-(R_w)\big) \psi_{[---]}(R_w) - m_{12} \psi_{[-+-]}(R_w) &= 0 \, ,
\end{align}
where $ \mu_{\pm} (R_w) = m_0 \theta_0 (R_w) \mp m_{34} $.
In the following, we find the localized modes around $R_w=0$, taking the limit $N_w \to \infty$.
Throughout Appendix~\ref{appendix:derivation-edgemodes-twolinkmass}, we set
\begin{align}
    \label{eq:simplification-of-masses}
    m := m_0 = m_{12} = m_{34} \, ,
\end{align}
so that $\mu_{\pm}(R_w) = m \, ( \theta_0(R_w) \mp 1 )$ takes the constant values
\begin{align}
    \label{eq:redefinition-mu-plus}
    \mu_{+}(R_w) &=  \begin{cases}
       \mu_{+,I} =  2m \qquad &\text{Region I}: \, -\frac{N_w}{2} \leq R_w < 0 \, , \\
       \mu_{+,II} =  0 \qquad  &\text{Region II}: \, 0 \leq R_w < \frac{N_w}{2}  \, ,
    \end{cases} \\
    \label{eq:redefinition-mu-minus}
    \mu_{-}(R_w) &=  \begin{cases}
       \mu_{-,I} =  4m \qquad &\text{Region I}: \, -\frac{N_w}{2} \leq R_w < 0 \, , \\
       \mu_{-,II} =  2m \qquad  &\text{Region II}: \, 0 \leq R_w < \frac{N_w}{2}  \, ,
    \end{cases}
\end{align}
in each region.
Note that $\mu_+$ vanishes in region II, whereas $\mu_-$ does not. This distinction is responsible for the different localization intervals of the two taste sectors.

\paragraph{Summary of the localized modes}
\label{subsubsec:summary-of-localized-modes}

Collecting the four cases of Appendix~\ref{appendix:derivation-edgemodes-twolinkmass}, the intervals of the mass in which a mode is bound to the wall at $R_w=0$ are
\begin{align}
    \label{eq:summary-of-localization-windows}
    \psi_{[+++]}, \, \psi_{[+-+]} \, &: \quad 0 < m < \frac{2}{\sqrt{3}} \, , \notag \\
    \psi_{[-++]}, \, \psi_{[--+]} \, &: \quad - \frac{2}{\sqrt{3}} < m < 0 \, , \notag \\
    \psi_{[++-]}, \, \psi_{[+--]} \, &: \quad - \frac{2}{\sqrt{3}} < m < - \frac{2}{\sqrt{15}} \, , \notag \\
    \psi_{[-+-]}, \, \psi_{[---]} \, &: \quad \frac{2}{\sqrt{15}} < m < \frac{2}{\sqrt{3}} \, .
\end{align}
The first two lines are related by $\mu_+ \to -\mu_+$ and the last two by $\mu_- \to -\mu_-$, both of which
amount to $m\to-m$. The difference between the $\rho=+1$ and $\rho=-1$ sectors comes from $\mu_{+,\mathrm{II}}=0$ and $\mu_{-,\mathrm{II}}=2m$, which leads to the narrower localization interval for the latter.

Before counting the modes, we note that each line of Eq.~\eqref{eq:summary-of-localization-windows} lists two functions but describes a single mode.
Since $\gamma_5 = \mathbbm{1}_{2\times2}\otimes\sigma_3$, each eigenspace of $\gamma_5$ is two-dimensional in the Dirac space, and every matrix appearing in the EOM~\eqref{eq:v4-EOM-to-obtain-edgemodes-two-link} acts on it as a number.
Hence each $\psi_{[\eta\zeta\rho]}(R_w)$ carries a free two-component spinor index, and with respect to the $3+1$~D Lorentz group on the wall it is a two-component Weyl spinor of chirality $\eta$ with the definite taste $(\zeta,\rho)$.
The two functions $\psi_{[\eta+\rho]}$ and $\psi_{[\eta-\rho]}$ in each line are not independent. They are coupled by $m_{12}$ through Eqs.~\eqref{eq:eom-plus-plus-plus}--\eqref{eq:eom-minus-minus-minus}. In each interval the localized solution is unique up to overall normalization, with the partner fixed by elimination as shown in Appendix~\ref{appendix:derivation-edgemodes-twolinkmass}.
Therefore each line of Eq.~\eqref{eq:summary-of-localization-windows} represents a single two-component Weyl fermion of chirality $\eta$, whose taste is a fixed superposition of $\zeta = \pm 1$ with common $\rho$, rather than two independent modes.
Denoting by $W_{\eta}[\psi,\psi']$ a single two-component Weyl fermion of chirality $\eta$
built from the pair $(\psi,\psi')$, the field content bound to the $3+1$~D wall at $R_w=0$ is
\begin{align}
    \label{eq:chiral-content-of-localized-modes}
    0 < m \leq \frac{2}{\sqrt{15}} \, &: \quad W_{+}[\psi_{[+++]},\psi_{[+-+]}] \, , \notag \\
    \frac{2}{\sqrt{15}} < m < \frac{2}{\sqrt{3}} \, &: \quad
        W_{+}[\psi_{[+++]},\psi_{[+-+]}] \oplus W_{-}[\psi_{[-+-]},\psi_{[---]}] \, , \notag \\
    - \frac{2}{\sqrt{15}} \leq m < 0 \, &: \quad W_{-}[\psi_{[-++]},\psi_{[--+]}] \, , \notag \\
    - \frac{2}{\sqrt{3}} < m < - \frac{2}{\sqrt{15}} \, &: \quad
        W_{-}[\psi_{[-++]},\psi_{[--+]}] \oplus W_{+}[\psi_{[++-]},\psi_{[+--]}] \, , \notag \\
    \frac{2}{\sqrt{3}} \leq \vert m \vert \, &: \quad \text{none} \, .
\end{align}
Consequently, the number of the modes bound to the wall at zero momentum $\boldsymbol{p} := (p_x, p_y, p_z) = \boldsymbol{0}$ along the wall depends on the mass as

\begin{align}
    \label{eq:number-of-localized-modes}
    \# \{ \text{localized Weyl fermions at } \boldsymbol{p} = \boldsymbol{0} \} =
    \begin{cases}
        1 \, , \qquad & 0 < \vert m \vert \leq \frac{2}{\sqrt{15}} \, , \\
        2 \, , \qquad & \frac{2}{\sqrt{15}} < \vert m \vert < \frac{2}{\sqrt{3}} \, , \\
        0 \, , \qquad & \frac{2}{\sqrt{3}} \leq \vert m \vert \, ,
    \end{cases}
\end{align}
where the unit of counting is a two-component Weyl fermion, rather than a Dirac fermion or a single component $\psi_{[\eta\zeta\rho]}$. For $m=0$, all the mass terms vanish and there is no domain wall or localized mode.
In particular, for $0 < \vert m \vert \leq \frac{2}{\sqrt{15}}$ the $3+1$~D wall supports exactly one
two-component Weyl fermion, whose chirality is $\eta = \operatorname{sgn}(m)$, so that the boundary theory is
chiral.
For $\frac{2}{\sqrt{15}} < \vert m \vert < \frac{2}{\sqrt{3}}$ the two Weyl fermions at $\boldsymbol{p} = \boldsymbol{0}$ have opposite chiralities
and different $\rho$, so that they form a vector-like pair.%
\footnote{%
\label{fn:Weyl-at-nonzero-p}%
For $\vert m \vert > \frac{2}{\sqrt{15}}$ further Weyl fermions are bound to the wall at nonzero momenta $\boldsymbol{p} \in \{ 0 , \pi \}^3$, $\boldsymbol{p} \neq \boldsymbol{0}$, since the bulk energy gap of Region~I closes also at the corners of the Brillouin zone with $p_w = 0$, where $p_w$ denotes the momentum in the $w$-direction, and one component of $\boldsymbol{p}$ equal to $\pi$.
The net chirality of the whole wall is therefore not zero in this window.
}

We note one point on the field content~\eqref{eq:number-of-localized-modes}.
At $\boldsymbol{p} = \boldsymbol{0}$ and at zero momentum $p_w = 0$ in the $w$-direction, the masses of the four tastes are the eigenvalues of the mass matrix
\begin{align}
    \label{eq:taste-mass-matrix-two-link}
    m_0 \theta_0 - m_{12} (\sigma_3 \otimes \sigma_1)_f - m_{34} (\sigma_3 \otimes \mathbbm{1})_f
\end{align}
in the EOM~\eqref{eq:v4-EOM-to-obtain-edgemodes-two-link}.
On the eigenspace of $(\sigma_3 \otimes \mathbbm{1})_f$ with the eigenvalue $\rho = \pm 1$, the matrix $(\sigma_3 \otimes \sigma_1)_f$ has the eigenvalues $\pm 1$, so that the taste masses are $\mu_\rho \pm m_{12}$ with $\mu_\rho$ of Eqs.~\eqref{eq:redefinition-mu-plus} and~\eqref{eq:redefinition-mu-minus}.
With Eq.~\eqref{eq:simplification-of-masses} and $m > 0$, they read
\begin{align}
    \text{Region I} \, &: \quad \mu_{+,\mathrm{I}} \pm m = m , \ 3m \, , \qquad \mu_{-,\mathrm{I}} \pm m = 3m , \ 5m \, , \notag \\
    \label{eq:taste-masses-two-link}
    \text{Region II} \, &: \quad \mu_{+,\mathrm{II}} \pm m = -m , \ m \, , \qquad \mu_{-,\mathrm{II}} \pm m = m , \ 3m \, .
\end{align}
Only the taste mass $\mu_{+} - m$ changes its sign across the wall, from $m$ to $-m$, so that the usual domain-wall mechanism in the continuum theory predicts the single Weyl fermion $W_{+}[\psi_{[+++]},\psi_{[+-+]}]$.
The second Weyl fermion $W_{-}[\psi_{[-+-]},\psi_{[---]}]$ for $\frac{2}{\sqrt{15}} < m < \frac{2}{\sqrt{3}}$ is therefore unexpected from the continuum point of view.
This intuition, however, holds only for low momenta, and the additional mode originates from the closing of the bulk energy gap of Region~I at $p_w = \pi$.%
\footnote{%
The modes bound to the wall in the whole Brillouin zone, including those at $\boldsymbol{p} \neq \boldsymbol{0}$, are left for future work.
}

%%%%%%%%%%%%%%%%%%%%%%%%%%%%%%%%%%%%%%%%%%
%%%%%%%%%%%%%%%%%%%%%%%%%%%%%%%%%%%%%%%%%%

% !TEX root = ../../main_v6.tex
\section{Conclusion}
\label{sec:conclusion}

In this paper, we have studied the Onsager charges, i.e.\ the conserved charges of the staggered fermion system in $d+1$~D spacetime that generate the Onsager algebra $\mathrm{\textbf{Ons}}\, d$ on the lattice, both in the $d+1$~D bulk and on the $(d-1)+1$~D boundary created by domain walls, for $d = 2, 3, 4$.
In the bulk, we have identified the symmetries generated in the continuum limit by a subset of these charges, as summarized in Table~\ref{table:number-of-doublers-Dirac-fermions-Onsager-algebras-symmetries}, and, for $d = 2, 3$, analyzed their 't~Hooft anomalies, including the order.
To this end, we have classified the bilinear mass terms constructed within a unit cell, i.e.\ the on-site and $n$-link masses ($n = 1, \dots, d$), by their commutation relations with the Onsager charges and the discrete symmetries of the lattice.
On the boundary created by a one-link mass with a kink profile, we have studied the remnant Onsager charges and their anomalies.

Our main result is the Onsager ladder.
In the $(d-1)+1$~D boundary system, the remnant Onsager charges and the discrete symmetries preserved by the domain walls act in the same way as the Onsager charges generating $\mathrm{\textbf{Ons}}\, (d-1)$ and the discrete symmetries of a genuine, i.e.\ non-boundary, $(d-1)+1$~D staggered fermion system.
Hence the symmetries and anomalies of a genuine $(d-1)+1$~D staggered system are reproduced on the boundary, including their order on the lattice for the symmetry sets considered. The $2+1$~D to $1+1$~D reduction reproduces the $\mathrm{U}(1)_V\times\mathrm{U}(1)_A$ chiral anomaly. The $3+1$~D to $2+1$~D reduction reproduces the parity anomaly. The $4+1$~D to $3+1$~D reduction yields the anomalies of $\mathrm{U}(1)_V$, $\mathrm{SU}(2)_{L/R}$ and $\mathrm{U}(1)_A$, with $G_{w,xyzw}=-\mathrm{i}[Q_w,Q_{xyzw}]$ acting as the axial generator.
The staggered fermion systems in different dimensions are thus connected by the one-link mass into a single nested structure, $\mathrm{\textbf{Ons}}\, d \to \mathrm{\textbf{Ons}}\, (d-1)$, which we call the Onsager ladder.
These results suggest that the Onsager ladder arises in the reduction from $d+1$~D to $(d-1)+1$~D for arbitrary $d$.

The ladder differs essentially from the conventional domain-wall fermion~\cite{Kaplan:1992bt,Shamir:1993zy}.
For $d=2,4$, where the boundary system has chiral symmetry, conventional domain-wall fermions do not possess an exact chiral-symmetry generator at finite extent $L_s$ in the extra direction. The overlap of the wall modes breaks chiral symmetry, which is recovered as the Ginsparg--Wilson symmetry only in the $L_s\to\infty$ limit~\cite{Ginsparg:1981bj,Luscher:1998pqa,Neuberger:1998wv}.
In contrast, the boundary symmetries on the Onsager ladder are emanant rather than emergent~\cite{Cheng:2022sgb,Seiberg:2023cdc}. Their generators are remnant Onsager charges defined on the full $d+1$~D lattice, and they commute exactly with the domain-wall Hamiltonian even at finite lattice size.
The equality of their action with the lower-dimensional charges on the corresponding layers is independent of wall separation. This exact conservation does not, however, require strictly zero-energy boundary states at finite periodic extent, where the two walls can mix.

The same holds in the bulk.
The chiral flavor symmetries in odd spatial dimensions, such as $\mathrm{U}(2)_L \times \mathrm{U}(2)_R$ in $3+1$~D, and the flavor symmetries in even spatial dimensions, such as $\mathrm{SU}(2)$ in $2+1$~D and $\mathrm{SU}(4)$ in $4+1$~D, are realized already on the lattice by exactly conserved charges forming the Onsager algebras, although their Lie algebras appear only in the continuum limit, and the anomalies we have examined are likewise realized by these charges together with the discrete symmetries of the lattice.
Since 't~Hooft anomaly matching applies to symmetries that are exact along the whole renormalization group flow, these anomalies constrain the ground state of any lattice Hamiltonian, including interacting ones, that preserves the Onsager charges together with the discrete symmetries realizing them, whereas an emergent symmetry may be broken by irrelevant operators and imposes no such constraint.
Hence the infrared symmetries can be studied on the lattice in terms of the Onsager charges, and their anomalies in terms of the Onsager charges together with the discrete symmetries.
With only the corresponding Onsager charges imposed, the anomalies on the $1+1$~D boundary have order two on the lattice, whereas those in $3+1$~D, both in the bulk and on the boundary, are trivial, i.e.\ a single copy admits a symmetric gapped phase. Imposing lattice CPT in addition recovers the infinite order of the continuum anomalies already on the lattice, as shown explicitly for the $3+1$~D system and argued for the boundaries~\cite{Lew-Smith:2026jqb}. In this sense, the anomalies are emanant from the Onsager symmetries together with the lattice CPT symmetry, rather than from the Onsager symmetries alone. 
A similar role of the lattice CPT symmetry has been found in $1+1$~D lattice models without the Onsager symmetry~\cite{Seiberg:2025zqx}.
In the Heisenberg spin chain and the Kitaev Majorana chain, the lattice translation and the Majorana translation, respectively, flow to an emanant $\mathbb{Z}_2$ symmetry whose anomaly in the continuum has order two and eight, respectively.
On the lattice, these translations alone have anomalies of lower order, and the order of the continuum anomaly is reproduced only when the lattice CPT symmetry is imposed in addition.
Thus, both for these discrete symmetries and for the Onsager symmetries studied here, the lattice CPT symmetry is needed to reproduce on the lattice the order of the anomaly in the infrared, and it would be interesting to understand this role of the lattice CPT symmetry more generally.
Without lattice CPT, the symmetries generated by $Q_0$ and $Q_A$ in $3+1$~D do not forbid a symmetric gapped phase either, whereas with lattice CPT the order of the anomaly of $Q_0$ and $Q_A$ remains open beyond free, translation-invariant deformations.
The parity anomaly in $2+1$~D and on the $2+1$~D boundary is, on the other hand, of order two both on the lattice and in the continuum.
The anomaly orders above depend on the precise set of Onsager and discrete symmetries imposed in each case. The boundary correspondence is established through these symmetry actions and the localized fermion content. We do not compute an explicit higher-dimensional bulk response or anomaly-inflow action here.

This is relevant to the construction of lattice chiral gauge theories by symmetric mass generation (SMG)~\cite{Wang:2013yta,Wang:2018ugf,Razamat:2020kyf,Tong:2021phe,Wang:2022ucy,Catterall:2020fep,Butt:2021brl,Onogi:2025tev,Yamaoka:2026xzb,Hasenfratz:2026orf,Butt:2026lkt,Araki:2026mqi,Chi:2026jqr}, in which the mirror fermions are gapped by interactions preserving the chiral symmetry to be gauged, so that no bilinear mass term is allowed.
An emergent chiral symmetry would give no exact criterion on the lattice for which interaction terms preserve it, and the interactions could generate symmetry-breaking terms, including bilinear masses.
For staggered fermions, the Onsager charges give an exact criterion for an interaction to preserve the chosen symmetry. The interaction must commute with the corresponding Onsager charges.\footnote{Constructing such interaction terms is nontrivial. For example, no local interaction commutes with $Q_0$ and all $Q_i$, as discussed in Sec.~\ref{subsec:3+1D-anomaly-U1V-SU2}. In multi-flavor systems, interactions can be constructed by restricting to a subset of the Onsager charges~\cite{Yamaoka:2025sdm,Yamaoka:2026xzb}.}
Generic gauge couplings and interactions need not preserve these charges, so applying this criterion to a gauge theory requires constructing couplings that preserve the chosen exact symmetries.

Besides the ladder, we have studied the taste-splitting two-link masses in Sec.~\ref{sec:edge-modes-twolink-mass}.
In the Hamiltonian formalism, two taste-splitting two-link masses combined with a four-link mass with a kink profile yield a single two-component Weyl fermion on the $3+1$~D domain wall of the $4+1$~D system for $0 < \vert m \vert \leq \frac{2}{\sqrt{15}}$, as far as the modes at zero momentum along the wall are concerned.
In the Lagrangian formalism, staggered domain-wall fermions have been constructed in Refs.~\cite{Hoelbling:2016dug,Hoelbling:2016qfv}, based on the taste-splitting mass terms of Refs.~\cite{Golterman:1984cy,Adams:2009eb,Adams:2010gx,Hoelbling:2010jw,Creutz:2011cd,Misumi:2012sp,Misumi:2012eh,Misumi:2020eyx,Chreim:2024duv,Georgiev-Chreim:2025zgg}.
As in that case, the taste-splitting masses break a large part of the lattice symmetries, such as the shift symmetries, which leads to practical issues.
Contrary to the low-momentum continuum expectation, an additional Weyl fermion of opposite chirality is bound to the wall for $\frac{2}{\sqrt{15}} < \vert m \vert < \frac{2}{\sqrt{3}}$. It arises when the bulk energy gap closes on one side of the wall at normal momentum $p_w=\pi$.

Several directions are left for future work.
First, for the taste-splitting two-link masses, it would be interesting to relax the assumption~\eqref{eq:assumption-eom-two-link} of small momenta along the wall and to study in detail the closing of the bulk energy gap and the resulting modes bound to the wall.
Second, in $3+1$~D, the chiral charges $\mathcal{Q}^{L/R}_i$ and $\tilde{\mathcal{Q}}^{L/R}_i$ of Sec.~\ref{subsec:Onsager-charges-3+1D} have conserved densities and currents defined on the lattice, Eq.~\eqref{eq:3+1D-chiral-density-current}, which become those of $\mathrm{SU}(2)_L \times \mathrm{SU}(2)_R$ in the continuum limit.
They allow current-algebra analyses on the lattice, e.g.\ of how soft-pion theorems and the anomalies are realized there.
Third, because of the mixed anomaly between $\mathrm{U}(1)_V$ and $\mathrm{SU}(2)_{L/R}$, once $\mathrm{U}(1)_V$ is gauged, $\mathrm{SU}(2)_L \times \mathrm{SU}(2)_R$ combines with the magnetic one-form symmetry into a 2-group~\cite{Cordova:2018cvg}.
Since $\tilde{\mathcal{Q}}^{L/R}_i$ commute with $Q_0$, their densities can be made gauge invariant by inserting link variables, which provides a starting point to see how this 2-group structure arises from the Onsager charges on the lattice.

While this paper was being written, a related work appeared~\cite{Kourkoulou:2026lzx}, which also studies the symmetries generated by the Onsager charges of Hamiltonian staggered fermions.
Where the two works overlap, our results are consistent with theirs.

\acknowledgments
The authors thank the Yukawa Institute for Theoretical Physics at Kyoto University, where this work was initiated during the workshop ``Frontiers of Lattice Fermions'' (YITP-W-26-06).
The work of T.M. is supported in part by Japan Society for the Promotion of Science (JSPS) KAKENHI Grant No. 23K03425 and 22H05118.
The work of T.O. is supported in part by JSPS KAKENHI Grant Number 23K03387.
The work of T.Y. is supported in part by JST SPRING, Grant Number JP-MJSP2138.

\appendix
% !TEX root = ../../main_v6.tex

\section[Gap of the deformations on the domain walls]{Gap of the deformations on the domain walls}
\label{appendix:gap-wall-deformation}
\begingroup

We prove the bound on the gap stated in Sec.~\ref{subsubsec:2+1D-edge-anomaly-order}, and then that stated in Sec.~\ref{subsubsec:4+1Dto3+1D-OnsagerLadder}, clarifying where the proofs differ.

\subsection{$1+1$~D boundary of the $2+1$~D system}
\label{appendix:gap-wall-2+1D}
We assume $N_y \geq 4$, so that the rows $y = N_y$ and $y = L_y - 1$ are not adjacent, and write $H_{DW} = \sum_{\boldsymbol{r},\boldsymbol{t}} \chi^\dagger(\boldsymbol{r})\, h_{\boldsymbol{r}\boldsymbol{t}}\, \chi(\boldsymbol{t})$.
In terms of $\chi_\pm$ defined below Eq.~\eqref{eq:2+1D-edge-two-copy-mass}, the single-particle Hamiltonians of the two copies coupled by $V_{\mathrm{wall}}$ are $h \pm g P_{\mathrm{wall}}$, where $P_{\mathrm{wall}}$ is the projector onto the rows $y = N_y$ and $y = L_y - 1$.
Norms of vectors and matrices denote the Euclidean norm and the induced operator norm.

\paragraph{Decoupling.}
By Eqs.~\eqref{eq:staggeredfermion-Hamiltonian-2+1D} and~\eqref{eq:2+1D-kinkmass}, $h = h_x + h_y$ with $h_x = \mathcal{X} \otimes \mathbbm{1}$ and $h_y = \mathcal{Z} \otimes \mathcal{Y}$.
Here $\mathcal{X}$ is the hopping matrix along a row, with eigenvalues $\varepsilon(k)=-2\sin k$. The matrix $\mathcal{Z}:=\mathrm{diag}\big((-1)^x\big)$ arises from $\eta_y(\boldsymbol{r})=(-1)^x$. The matrix $\mathcal{Y}$ is the hopping matrix of the chain along $y$ with the amplitude $\mathrm{i}\, t(y)$ on the link $(y, y+1)$, where $t(y) = 1 + m_1 \theta(R_y = y/2)$ for even $y$ and $t(y) = 1$ for odd $y$, since $M_1$ is the one-link mass~\eqref{eq:2+1D-def-onelinkmass} with the coefficient $-m_1 \theta(R_y)$.
Since $\mathcal{X}$ shifts $x$ by one site, $\{\mathcal{X}, \mathcal{Z}\} = 0$ and hence $\{h_x, h_y\} = 0$.
Therefore $h^2 = \mathcal{X}^2 \otimes \mathbbm{1} + \mathbbm{1} \otimes \mathcal{Y}^2$, and the single-particle energies are $E = \pm\sqrt{\varepsilon(k)^2 + \omega^2}$, where $\omega$ runs over the eigenvalues of $\mathcal{Y}$.
This structure persists when entire rows are removed, with $\mathcal{Y}$ replaced by its restriction to the remaining rows.

\paragraph{Gap for $\vert g \vert \to \infty$.}
Let $\bar{h}$ be the restriction of $h$ to the rows other than $y = N_y$ and $y = L_y - 1$.
Removing these rows cuts $\mathcal{Y}$ into the open chains $0 \leq y \leq N_y - 1$ and $N_y + 1 \leq y \leq L_y - 2$, whose strong and weak amplitudes are $(t_s, t_w) = (1 + m_1, 1)$ and $(1, \vert 1 - m_1 \vert)$, respectively.
Both are Su--Schrieffer--Heeger chains~\cite{Su:1979ss} terminating on strong links at both ends, namely $(0,1)$, $(N_y - 2, N_y - 1)$ and $(N_y + 1, N_y + 2)$, $(L_y - 3, L_y - 2)$, so that all their sites are paired by strong links.
In the basis of the even and odd sites, each chain thus takes the form $\begin{pmatrix} 0 & \mathcal{B} \\ \mathcal{B}^\dagger & 0 \end{pmatrix}$ with a square matrix $\mathcal{B} = \mathcal{B}_s + \mathcal{B}_w$, where $\mathcal{B}_s$ is diagonal with entries of magnitude $t_s$ and $\mathcal{B}_w$ has at most one entry, of magnitude $t_w$, in each row and column, so that $\Vert \mathcal{B}_w \Vert \leq t_w$.
Hence $\Vert \mathcal{B} \phi \Vert \geq (t_s - t_w) \Vert \phi \Vert$ for any $\phi$, and likewise for $\mathcal{B}^\dagger$.
For an eigenvector $(\phi_e, \phi_o)$ with eigenvalue $\omega$, we have $\mathcal{B} \phi_o = \omega \phi_e$ and $\mathcal{B}^\dagger \phi_e = \omega \phi_o$, and adding the norms of both equations yields $\vert \omega \vert \geq t_s - t_w$.
For $0 < m_1 < 2$, the eigenvalues of $\bar{h}$ therefore satisfy
\begin{align}
  \vert E \vert \geq \Delta_0 := \min(m_1,\, 2 - m_1)
\end{align}
uniformly in $L_x$ and $L_y$.
The choice of the rows is essential. If the rows $y = N_y + 1$ and $y = L_y - 1$ are removed instead, the chain $0 \leq y \leq N_y$ has one more even site than odd sites, and $\mathcal{Y}$ has a zero mode on it.

\paragraph{Finite $g$.}
Suppose that $h \pm g P_{\mathrm{wall}}$ has an eigenvalue $E$ with $\vert E \vert < \Delta_0/2$, and let $\phi$ and $\phi'$ be the components of the eigenvector on the remaining and the removed rows, respectively.
The hopping $h_{\mathrm{wall}}$ within the removed rows satisfies $\Vert h_{\mathrm{wall}} \Vert \leq 2$, and the hopping $h_{\mathrm{cpl}}$ between the removed and the remaining rows satisfies $\Vert h_{\mathrm{cpl}} \Vert^2 = \kappa^2 := 1 + (1 - m_1)^2$, since each removed site is coupled to two sites with amplitudes of magnitudes $1$ and $\vert 1 - m_1 \vert$, and each remaining site is coupled to at most one removed site.
In the basis of the remaining and the removed rows, we thus have
\begin{align}
  \label{eq:app-block}
  h \pm g P_{\mathrm{wall}} = \begin{pmatrix} \bar{h} & h_{\mathrm{cpl}} \\ h_{\mathrm{cpl}}^\dagger & h_{\mathrm{wall}} \pm g \end{pmatrix} \, .
\end{align}
For $\vert g \vert > 2 + \vert E \vert$, the matrix $h_{\mathrm{wall}} \pm g - E$ is invertible with $\Vert (h_{\mathrm{wall}} \pm g - E)^{-1} \Vert \leq (\vert g \vert - 2 - \vert E \vert)^{-1}$.
Eliminating $\phi' = -(h_{\mathrm{wall}} \pm g - E)^{-1} h_{\mathrm{cpl}}^\dagger \phi$, which also implies $\phi \neq 0$, we obtain
\begin{align}
  (\bar{h} - E) \phi = \mathcal{K} \phi \, , \qquad
  \mathcal{K} := h_{\mathrm{cpl}} (h_{\mathrm{wall}} \pm g - E)^{-1} h_{\mathrm{cpl}}^\dagger \, , \qquad
  \Vert \mathcal{K} \Vert \leq \frac{\kappa^2}{\vert g \vert - 2 - \vert E \vert} \, .
\end{align}
By the gap of $\bar{h}$, the left-hand side has norm at least $(\Delta_0 - \vert E \vert) \Vert \phi \Vert > \frac{\Delta_0}{2} \Vert \phi \Vert$, whereas the right-hand side has norm at most $\frac{\Delta_0}{2} \Vert \phi \Vert$ provided that
\begin{align}
  \vert g \vert \geq 2 + \frac{\Delta_0}{2} + \frac{2 \kappa^2}{\Delta_0} \, .
\end{align}
Under this condition, all single-particle energies of the two copies satisfy $\vert E\vert\geq\Delta_0/2$, uniformly in $L_x$ and $L_y$. Let $\mathcal{S}$ be the sublattice parity operator acting by multiplication by $(-1)^{x+y}$. Then $\mathcal{S}h\mathcal{S}^{-1}=-h$ and $\mathcal{S}P_{\mathrm{wall}}\mathcal{S}^{-1}=P_{\mathrm{wall}}$, so that $\mathcal{S}(h+gP_{\mathrm{wall}})\mathcal{S}^{-1}=-(h-gP_{\mathrm{wall}})$. The combined spectrum is symmetric about zero. Since no zero-energy state remains, filling all negative-energy levels gives a unique ground state with vanishing total vector charge and a many-body gap of at least $\Delta_0/2$.

\subsection{$3+1$~D boundary of the $4+1$~D system}
\label{appendix:gap-wall-4+1D}

We assume $N_w \geq 4$, so that the layers $w = N_w$ and $w = L_w - 1$, on which $M_{\mathrm{W}}$ is added in Eq.~\eqref{eq:4+1D-wall-MW}, are not adjacent, and write the Hamiltonian of the $4+1$~D system with the domain walls as $\sum_{\boldsymbol{r},\boldsymbol{t}} \chi^\dagger(\boldsymbol{r})\, h_{\boldsymbol{r}\boldsymbol{t}}\, \chi(\boldsymbol{t})$, denoting the single-particle matrix of $M_{\mathrm{W}}$ by the same symbol.

\paragraph{Decoupling.}
The hoppings in the $x$-, $y$- and $z$-directions take the same form on all layers, and anticommute with one another and with the hopping in the $w$-direction, since $\eta_w(\boldsymbol{r})=(-1)^{x+y+z}$.
Hence the decoupling in Sec.~\ref{appendix:gap-wall-2+1D} holds with $\mathcal{Y}$ replaced by the chain along $w$ with the amplitudes $1+m\theta$ and $1$ by Eqs.~\eqref{eq:4+1D-eom-Psi+} and~\eqref{eq:4+1D-eom-Psi-}, and the rows $y = N_y, L_y - 1$ by the layers $w = N_w, L_w - 1$.
The restriction $\bar{h}$ of $h$ to the layers other than $w = N_w$ and $w = L_w - 1$, which we call the removed layers, thus has eigenvalues satisfying $\vert E \vert \geq \Delta_0 = \min(m, 2-m)$, uniformly in the lattice sizes.

\paragraph{Finite $g$.}
Suppose that $h + M_{\mathrm{W}}$ has an eigenvalue $E$ with $\vert E \vert < \Delta_0$, and let $\phi$ and $\phi'$ be the components of the eigenvector on the remaining and the removed layers, respectively.
In the basis of the remaining and the removed layers, $h + M_{\mathrm{W}}$ takes the form of Eq.~\eqref{eq:app-block} with $h_{\mathrm{wall}} \pm g$ replaced by a block $A$, where the hopping $h_{\mathrm{cpl}}$ between them satisfies $\Vert h_{\mathrm{cpl}} \Vert^2 = \kappa^2 = 1 + (1-m)^2$ as in Sec.~\ref{appendix:gap-wall-2+1D}.
Unlike $h_{\mathrm{wall}} \pm g$, the block $A$ is, on each removed layer, the single-particle Hamiltonian of the $3+1$~D system with $M_{\mathrm{W}}$.
Minimizing Eq.~\eqref{eq:3+1D-single-copy-MW-dispersion} first over $k_z$ and then over $\vert\cos(k_x+k_y)\vert$, using $\sin^2 k_x + \sin^2 k_y \geq 1 - \vert \cos(k_x + k_y) \vert$, we find that the eigenvalues $\varepsilon$ of $A$ satisfy
\begin{align}
  \vert \varepsilon \vert \geq \Delta_{\mathrm{W}} := \Big( 4 - \frac{2}{\vert g \vert} - \frac{1}{4 g^2} \Big)^{1/2} > 1 \geq \Delta_0 \qquad (\vert g \vert \geq 1) \, .
\end{align}
Hence $A - E$ is invertible with $\Vert (A - E)^{-1} \Vert \leq (\Delta_{\mathrm{W}} - \vert E \vert)^{-1}$, and eliminating $\phi'$ as in Sec.~\ref{appendix:gap-wall-2+1D} yields
\begin{align}
  (\Delta_0 - \vert E \vert)(\Delta_{\mathrm{W}} - \vert E \vert) \leq \kappa^2 \, .
\end{align}
Since the left-hand side decreases in $\vert E \vert \in [0, \Delta_0)$, no eigenvalue satisfies $\vert E \vert < E_*$ if $\Delta_0 \Delta_{\mathrm{W}} > \kappa^2$, where $E_* \in (0, \Delta_0)$ is the smaller root of $(\Delta_0 - E)(\Delta_{\mathrm{W}} - E) = \kappa^2$.
Unlike $\vert g \vert - 2$, $\Delta_{\mathrm{W}}$ stays below $2$, so that this argument does not give $\Delta_0/2$; since $\Delta_{\mathrm{W}} \to 2$ as $\vert g \vert \to \infty$, the condition $\Delta_0 \Delta_{\mathrm{W}} > \kappa^2$ holds for sufficiently large $\vert g \vert$ if $2\min(m, 2-m) > 1 + (1-m)^2$, i.e.\ $2 - \sqrt{2} < m < \sqrt{2}$.
Under this condition, filling all the negative-energy levels gives a unique ground state with a many-body gap of at least $E_*$, uniformly in the lattice sizes.
The argument with the sublattice parity $\mathcal{S} = (-1)^{x+y+z+w}$ is not used here, since $\mathcal{S} M_{\mathrm{W}} \mathcal{S}^{-1} = M_{\mathrm{W}}$; it is needed only for the vanishing total vector charge.

\endgroup

\section{Derivation of the edge modes with two-link mass}
\label{appendix:derivation-edgemodes-twolinkmass}

We derive the localized zero-momentum solutions used in Sec.~\ref{sec:edge-modes-twolink-mass}.
The four pairs of equations in Eqs.~\eqref{eq:eom-plus-plus-plus}--\eqref{eq:eom-minus-minus-minus}
can be treated by one recurrence relation. This also makes it possible to count independent
solutions without repeating the calculation in each taste sector.
We take the limit of a single wall at $R_w=0$, as in the main text, and write $n=R_w$.
The mass parameters satisfy $m_0=m_{12}=m_{34}=m$.

\subsection{Common recurrence and matching condition}

Let $\eta=\pm1$ denote the eigenvalue of $\gamma_5$ and $\rho=\pm1$ the eigenvalue
of $(\sigma_3\otimes\mathbbm{1})_f$. Define
\begin{align}
 \mu_\rho(n)&=m\theta_0(n)-\rho m
 =\begin{cases}
   (3-\rho)m & n<0\quad\text{(region I)},\\
   (1-\rho)m & n\geq0\quad\text{(region II)}.
 \end{cases}
 \label{eq:compact-mu-rho}
\end{align}
We choose $u_n$ as the component with $\zeta=\eta$ and $v_n$ as its partner with
$\zeta=-\eta$. The four choices are
\begin{align}
 \begin{array}{c|c|c}
  (\eta,\rho)&u_n&v_n\\ \hline
  (+,+)&\psi_{[+++]}(n)&\psi_{[+-+]}(n)\\
  (-,+)&\psi_{[--+]}(n)&\psi_{[-++]}(n)\\
  (+,-)&\psi_{[++-]}(n)&\psi_{[+--]}(n)\\
  (-,-)&\psi_{[---]}(n)&\psi_{[-+-]}(n)
 \end{array}
 \label{eq:compact-components}
\end{align}
For all four pairs, one of the first-order equations gives
\begin{align}
 u_{n+1}-[1+\eta\mu_\rho(n)]u_n=-\eta\rho m\,v_n.
 \label{eq:compact-partner}
\end{align}
Eliminating $v_n$ with the other equation yields
\begin{align}
 &[1-\eta\mu_\rho(n)]u_{n+1}
 -[2-\mu_\rho(n)^2+m^2]u_n
 +[1+\eta\mu_\rho(n-1)]u_{n-1}=0.
 \label{eq:compact-three-term}
\end{align}
Thus a solution for $u_n$ fixes its partner uniquely for $m\neq0$.
In particular, the pairs with opposite $\eta$ are related by changing $m$ to $-m$.

In either region, where $\mu_\rho$ is constant, put $u_n\propto\lambda^n$.
The characteristic equation and its roots are
\begin{align}
 &(1-\eta\mu)\lambda^2-(2-\mu^2+m^2)\lambda+(1+\eta\mu)=0,
 \label{eq:compact-characteristic}\\
 &\lambda_\pm(\eta,\mu)=
 \frac{2-\mu^2+m^2\pm\sqrt{(m^2-\mu^2)^2+4m^2}}
 {2(1-\eta\mu)}.
 \label{eq:compact-roots}
\end{align}
For $n\to-\infty$ a normalizable solution contains only roots with
$|\lambda|>1$. For $n\to+\infty$ it contains only roots with $|\lambda|<1$.
At the wall, Eq.~\eqref{eq:compact-three-term} becomes
\begin{align}
 &[1-\eta\mu_{\rho,\mathrm{II}}]u_1
 -[2-\mu_{\rho,\mathrm{II}}^2+m^2]u_0
 +[1+\eta\mu_{\rho,\mathrm{I}}]u_{-1}=0.
 \label{eq:compact-matching}
\end{align}
This single matching relation determines the relative amplitudes of the decaying
solutions on the two sides.

Since the discriminant in Eq.~\eqref{eq:compact-roots} is strictly positive for $m\neq0$, the two characteristic roots are real and distinct whenever the quadratic does not degenerate. They can cross the unit circle only at $\lambda=\pm1$. The possible changes in the number of decaying solutions follow directly from
Eq.~\eqref{eq:compact-characteristic}. For constant $\mu$, its left-hand side evaluated
at $\lambda=1$ and $\lambda=-1$ is, respectively,
\begin{align}
 \mu^2-m^2,\qquad 4+m^2-\mu^2.
 \label{eq:compact-crossings}
\end{align}
The roots can therefore cross the unit circle at $m=0$ and at
$|m|=2/\sqrt{3}$ or $|m|=2/\sqrt{15}$, depending on the region.
The values where $1-\eta\mu=0$ are handled directly from
Eq.~\eqref{eq:compact-three-term}, rather than by dividing by this coefficient.

\subsection{Counting the localized solutions}

Let $N_{\mathrm I}$ be the number of characteristic roots with $|\lambda|>1$
in region I and $N_{\mathrm {II}}$ the number with $|\lambda|<1$ in region II.
For the four sectors, the intervals with a normalizable solution are
\begin{align}
\begin{array}{c|c|c|c}
 (\eta,\rho)&\text{localized pair}&\text{range of }m
 & (N_{\mathrm I},N_{\mathrm{II}})\\ \hline
 (+,+)&\psi_{[+++]},\ \psi_{[+-+]}&0<m<2/\sqrt3&(2,1)^{\dagger}\\
 (-,+)&\psi_{[-++]},\ \psi_{[--+]}&-2/\sqrt3<m<0&(2,1)^{\dagger}\\
 (+,-)&\psi_{[++-]},\ \psi_{[+--]}&-2/\sqrt3<m<-2/\sqrt{15}&(1,2)\\
 (-,-)&\psi_{[-+-]},\ \psi_{[---]}&2/\sqrt{15}<m<2/\sqrt3&(1,2)
\end{array}
\label{eq:compact-windows}
\end{align}
The entries marked by $\dagger$ give the number of roots at nondegenerate
mass values. At $\eta m=1/2$ with $\rho=+1$, the region-I recurrence becomes
first order and has only one independent left-decaying solution.
At this point the appropriate count is $(N_{\mathrm I},N_{\mathrm{II}})=(1,1)$,
but a localized solution still exists. We check it directly below.

To verify the entries, insert the two values of $\mu_\rho$ from
Eq.~\eqref{eq:compact-mu-rho} into Eq.~\eqref{eq:compact-roots} and use
Eq.~\eqref{eq:compact-crossings}. For $(N_{\mathrm I},N_{\mathrm{II}})=(2,1)$ or $(1,2)$, the decaying solutions on the two sides have three independent amplitudes in total at nondegenerate masses. Matching their values at $n=0$ and imposing Eq.~\eqref{eq:compact-matching} leave one independent amplitude. The explicit construction below verifies that the two matching conditions are independent and the localized profile is unique up to normalization.

For completeness, a pair $(1,1)$ at nondegenerate mass values cannot produce an additional mode for
$m\neq0$. The special first-order case at $\eta m=1/2$ is treated separately below. Indeed, let $\lambda_{\mathrm I}$ and $\lambda_{\mathrm{II}}$ be the
allowed roots on the two sides. Substitution of
$u_{-1}=\lambda_{\mathrm I}^{-1}u_0$ and
$u_1=\lambda_{\mathrm{II}}u_0$ into
Eq.~\eqref{eq:compact-matching}, followed by use of the region-II
characteristic equation, gives
\begin{align}
 s=\frac{1+\eta\mu_{\rho,\mathrm I}}{\lambda_{\mathrm I}}
  =\frac{1+\eta\mu_{\rho,\mathrm{II}}}{\lambda_{\mathrm{II}}}.
 \label{eq:compact-s}
\end{align}
The characteristic equations in both regions then imply
\begin{align}
 s^2-(2-\mu_{\rho,X}^2+m^2)s+1-\mu_{\rho,X}^2=0
 \qquad (X=\mathrm I,\mathrm{II}).
 \label{eq:compact-s-polynomial}
\end{align}
For $m\neq0$, the two values of $\mu_{\rho,X}^2$ are different.
Subtracting these equations therefore requires $s=1$. Either equation
then gives $m=0$, a contradiction. Sectors with no decaying root on one
side cannot contain a localized solution. The exceptional cases in which
a coefficient of the recurrence vanishes are checked directly below.

\subsection{Profiles and exceptional mass values}

The solutions in Eq.~\eqref{eq:compact-windows} can be constructed without
separate formulae for every sector. For the two $\rho=+$ cases, put
$\mu_{\rho,\mathrm{II}}=0$ and denote the smaller positive root of
Eq.~\eqref{eq:compact-characteristic} by
\begin{align}
 \lambda_< =\frac{2+m^2-\sqrt{m^4+4m^2}}{2}.
 \label{eq:compact-small-root}
\end{align}
The normalizable solution in region II is
$u_n=\lambda_<^n u_0$ for $n\geq0$.
Since the other root is $1/\lambda_<$, the matching condition fixes
\begin{align}
 u_{-1}=\frac{u_0}{(1+2|m|)\lambda_<}.
 \label{eq:compact-rhoplus-match}
\end{align}
Except at the exceptional mass value discussed below, both roots in region I have modulus greater than one throughout the respective intervals in Eq.~\eqref{eq:compact-windows}. Hence these data
define a unique solution that decays as $n\to-\infty$.

For the $\rho=-$ cases, let $\lambda_{\mathrm I}$ be the unique root
with $|\lambda_{\mathrm I}|>1$ in region I. The left profile is
$u_n=\lambda_{\mathrm I}^{n}u_0$ for $n\leq0$.
The matching condition gives
\begin{align}
 u_1=\frac{2-\mu_{\rho,\mathrm{II}}^2+m^2
 -(1+\eta\mu_{\rho,\mathrm I})/\lambda_{\mathrm I}}
 {1-\eta\mu_{\rho,\mathrm{II}}}\,u_0.
 \label{eq:compact-rhominus-match}
\end{align}
Both characteristic roots in region II have modulus smaller than one
in the intervals in Eq.~\eqref{eq:compact-windows}. Therefore the solution
determined by $u_0$ and $u_1$ also decays for $n\to+\infty$.

To treat all singular values, write $t=\eta m$.
For $\rho=+1$, the coefficient of $u_{n+1}$ or $u_{n-1}$ vanishes
in region I at $t=1/2$ or $t=-1/2$, respectively.
At $t=1/2$ the recurrence for $n\leq-1$ becomes
$u_n=(8/5)u_{n-1}$. Hence $u_n=(8/5)^{n+1}u_{-1}$ for $n\leq-1$, while $u_n=\lambda_<^n u_0$ for $n\geq0$. Equation~\eqref{eq:compact-matching} fixes $u_{-1}=u_0/(2\lambda_<)$, so the two decaying profiles match uniquely up to normalization.
This is the exceptional localized solution included in the first two rows
of Eq.~\eqref{eq:compact-windows}.
At $t=-1/2$ the recurrence instead becomes $u_{n+1}=(5/8)u_n$
in region I. It has no nonzero solution decaying as $n\to-\infty$.

For $\rho=-1$, the singular values are $t=\pm1/4$ in region I
and $t=\pm1/2$ in region II.
At $t=1/4$ the region-II characteristic roots are
$(29\pm\sqrt{73})/16$, both greater than one, while at $t=1/2$
the region-II recurrence reduces to $u_n=(8/5)u_{n-1}$.
Hence neither case has a right-decaying solution.
At $t=-1/4$ the region-I recurrence reduces to
$u_{n+1}=(17/32)u_n$, while at $t=-1/2$ its characteristic roots are
$(-7\pm\sqrt{241})/24$, both of modulus less than one.
Neither case has a nonzero left-decaying solution.
Thus the singular masses introduce no additional localized modes.
At the threshold values, at least
one root has unit modulus and the corresponding solutions are not
normalizable on the infinite half-line.

The partner $v_n$ is fixed by Eq.~\eqref{eq:compact-partner}.
Since the two spin components are unconstrained by these recurrences,
each line of Eq.~\eqref{eq:compact-windows} represents one two-component
Weyl mode rather than two independent modes. This gives the counting in
Eqs.~\eqref{eq:chiral-content-of-localized-modes} and
\eqref{eq:number-of-localized-modes}.

\bibliographystyle{utphys}
\bibliography{reference}

\end{document}